\documentclass[11pt]{article}
\usepackage[margin=1in]{geometry}
\usepackage{fontspec}
\usepackage{amsmath,amssymb,mathtools}
\usepackage{booktabs}
\usepackage{multirow}
\usepackage{array}
\usepackage{tabularx}
\usepackage{graphicx}
\usepackage{pdflscape}
\usepackage{float}
\usepackage{placeins}
\newfloat{algorithm}{tbp}{loa}
\floatname{algorithm}{Algorithm}
\floatstyle{ruled}
\restylefloat{algorithm}
\floatstyle{plain}
\usepackage{xcolor}
\usepackage{enumitem}
\usepackage{indentfirst}
\usepackage[super,sort&compress]{natbib}
\usepackage{etoolbox}
\usepackage{longtable}
\usepackage[colorlinks=true,allcolors=blue]{hyperref}
\hypersetup{hypertexnames=false,filecolor=blue}
\usepackage{nameref}
\usepackage{url}
\usepackage{caption}

\AtBeginEnvironment{table}{\small}

\newcommand{\suppfigref}[1]{Supplementary Fig.~\ref{#1}}
\newcommand{\supptabref}[1]{Supplementary Table~\ref{#1}}
\newcommand{\suppeqref}[1]{Supplementary Equation~\eqref{#1}}
\newcommand{\suppeqnum}[1]{Supplementary Equation~(#1)}
\newcommand{\suppmethodsref}[1]{Supplementary Methods~\ref{#1}}
\newcommand{\suppdiscussionref}[1]{Supplementary Discussion~\ref{#1}}

\newcolumntype{Y}{>{\raggedright\arraybackslash}X}
\newcolumntype{C}[1]{>{\centering\arraybackslash}p{#1}}
\title{Intrinsic irreducible Cartesian tensor carriers\\for efficient equivariant machine-learning interatomic potentials}

\newcommand{\ictcAuthorAffiliations}{%
\textsuperscript{1} Center for Intelligent Computing, Great Bay Institute for Advanced Study, Great Bay University,\newline
Dongguan 523000, P.~R.~China\par
\textsuperscript{2} Guangzhou Parity Materials Co., Ltd., Guangzhou 510623, P.~R.~China\par
\textsuperscript{3} Department of Chemistry, The Chinese University of Hong Kong, Shatin, N.~T., Hong Kong SAR 999007, P.~R.~China\par
\textsuperscript{4} School of Physical Sciences, Great Bay University, Dongguan 523000, P.~R.~China\par
}

\hypersetup{pdfauthor={Ruixiang Lin, Bojun Xiao, Guang-Jie Xia},pdftitle={Intrinsic irreducible Cartesian tensor carriers for efficient equivariant machine-learning interatomic potentials}}
\newcommand{\ictcAuthorBlockEn}{%
\parbox{0.97\textwidth}{\centering
{\fontsize{12}{14}\selectfont
Ruixiang Lin\textsuperscript{1,2,\ensuremath{\dagger}}\thanks{Corresponding authors: lin2428954396@gmail.com (R.L.), xiagj@gbu.edu.cn (G.-J.X.)}\quad
Bojun Xiao\textsuperscript{1,3,\ensuremath{\dagger}}\quad
Guang-Jie Xia\textsuperscript{1,4,*}\par}
\vspace{6pt}
{\fontsize{9}{12}\selectfont\ictcAuthorAffiliations
\textsuperscript{\ensuremath{\dagger}} These authors contributed equally: Ruixiang Lin, Bojun Xiao.\par}
}}
\author{\ictcAuthorBlockEn}

\date{}

\newcommand{\HPXGridInferCount}{60}

\newcommand{\HPXGridInferMedian}{5.17}

\newcommand{\HPXGridInferSaved}{91.2}
\newcommand{\HPXGridInferMax}{25.72}
\newcommand{\HPXGridInferMaxSaved}{94.6}
\newcommand{\HPXGridTrainCount}{58}

\newcommand{\HPXGridTrainMedian}{2.80}

\newcommand{\HPXGridTrainSaved}{92.5}
\newcommand{\HPXGridTrainMax}{4.56}
\newcommand{\HPXGridTrainMaxSaved}{96.3}
\newcommand{\HPXCoreTrainCount}{39}
\newcommand{\HPXCoreTrainMedian}{2.31}
\newcommand{\HPXCoreTrainSaved}{83.3}
\newcommand{\HPXCoreTrainMax}{4.53}

\newcommand{\supplementarysection}[3]{%
  \renewcommand{\thesection}{#2}%
  \refstepcounter{section}%
  \section*{#1~#2\quad #3}%
  \addcontentsline{toc}{section}{#1~#2\texorpdfstring{\quad}{ }#3}%
}

\newcommand{\supplementarypart}[2]{%
  \FloatBarrier\clearpage
  \phantomsection
  \addcontentsline{toc}{part}{Part #1\texorpdfstring{\quad}{ }#2}%
  \begin{center}\sffamily\large\bfseries Part #1\\[2pt] #2\end{center}%
  \vspace{4pt}%
}
\newcommand{\tablenote}[1]{\par\smallskip\begin{minipage}{\textwidth}\footnotesize #1\end{minipage}}
\makeatletter
\renewcommand{\@pnumwidth}{2.4em}
\renewcommand{\@tocrmarg}{3.4em}
\renewcommand*\l@part[2]{%
  \addpenalty{-\@highpenalty}\addvspace{1.2em \@plus\p@}%
  {\leftskip 0pt \rightskip \@tocrmarg \parfillskip -\rightskip
   \bfseries\sffamily #1\nobreak\hfil\nobreak\hb@xt@\@pnumwidth{\hss #2}\par}%
  \nobreak}
\makeatother
\begin{document}
\addtocontents{toc}{\protect\setcounter{tocdepth}{-2}}
\maketitle

\begin{abstract}
Equivariant machine-learning interatomic potentials (MLIPs) are usually more accurate and transferable but slower than invariant MLIPs. A major cost comes from the tensor products that couple their features. Spherical models store only the $2\ell+1$ independent components of each rank-$\ell$ irreducible feature. Some Cartesian models store $3^\ell$ entries instead. This redundancy increases tensor product runtime and GPU memory use. Here, we introduce intrinsic irreducible Cartesian tensor carriers (ICTC), which store rank-$\ell$ irreducible Cartesian tensors in $2\ell+1$ components instead of $3^\ell$, retaining all symmetry-allowed couplings, including pseudotensor couplings. The construction also extends to planar $O(2)$ and spin-coupled $SU(2)\times C_2$ carriers. An exact basis change converts MACE models to ICTC, preserving energies and forces. For efficient training and inference, we develop High Performance Extreme (HPX), which combines joint mixed adjoints with differentiable radial tables for training from scratch and fine-tuning. HPX can export fine-tuned models as native MACE checkpoints. On one $40$\,GB A100 GPU, HPX achieves median speedups of $\HPXGridInferMedian{}\times$ for inference and $\HPXGridTrainMedian{}\times$ for training over cuEquivariance-accelerated MACE, with over $90\%$ lower median peak memory. In matched fine-tuning steps, HPX processes around $2\times$ as many configurations per second. On four $40$\,GB A100 GPUs, HPX simulates lithium transport in $1.16$-million-atom Li$_7$P$_3$S$_{11}$ for $100$\,ps and completes timesteps for $275$ million atoms using host-assisted paging.
\end{abstract}

\section{Introduction}

Machine-learning interatomic potentials~\cite{refNNP,refSchNet,refDeepPotential} enable molecular dynamics (MD) simulations with near-first-principles accuracy at substantially reduced computational cost. Equivariant architectures~\cite{refTFN} such as NequIP~\cite{ref16}, Allegro~\cite{ref17} and MACE~\cite{ref1} propagate directional information through features that transform under rotations and inversion. Compared with models based on invariant descriptors, equivariant architectures often achieve higher accuracy and better transferability, but at substantially greater computational cost~\cite{ref16,ref1}. These architectures underpin foundation models trained across the periodic table~\cite{refMACEMP,refMaceMH}. A central bottleneck in both training and inference is the representation and coupling of tensor features~\cite{ref1}. Clebsch--Gordan tensor products couple these features~\cite{ref2}, and evaluating them over all neighboring atom pairs at every interaction layer is computationally expensive~\cite{refOpenEq}. Storing the intermediate quantities required for differentiation further increases GPU memory consumption~\cite{refFlashTP}. Libraries such as e3nn~\cite{ref2}, OpenEquivariance~\cite{refOpenEq}, FlashTP~\cite{refFlashTP} and cuEquivariance~\cite{ref3} accelerate these operations. In a spherical-harmonic basis, models store only the $2\ell+1$ independent components of each feature of angular degree $\ell$~\cite{ref2}. The same couplings can be expressed in a Cartesian basis, but Cartesian implementations that store irreducible features as full arrays introduce substantial redundancy in the representation itself.

Cartesian tensors provide a direct representation of physical quantities such as dipole moments, polarizabilities and stresses~\cite{ref52}, and allow equivariant operations to be expressed through standard tensor contractions. MTP~\cite{refMTP}, CACE~\cite{refCACE}, TensorNet~\cite{ref8} and HotPP~\cite{refHotPP} use Cartesian tensors to encode local atomic environments, while CAMP~\cite{refCAMP} employs symmetric Cartesian moment tensors. Irreducible Cartesian approaches further organize these features into components of definite angular momentum. ICTP~\cite{ref23} and CarNet~\cite{ref52} employ irreducible Cartesian tensor products~\cite{refLehmanParke}. Shao et al.~\cite{ref6} derive orthogonal decomposition matrices for Cartesian tensors of arbitrary rank through successive Clebsch--Gordan contractions. Building on this decomposition, the Cartesian-3j framework~\cite{ref4} constructs equivariant tensor products that are subsequently used in TACE~\cite{ref5}.

In three dimensions, a rank-$\ell$ irreducible Cartesian tensor has $2\ell+1$ independent components. ICTP, CarNet, Cartesian-3j and TACE store each such tensor as a full array of $3^\ell$ entries. At rank three, this means storing $27$ entries for seven degrees of freedom. The gap between the exponential growth of the array size and the linear growth of the number of independent components widens rapidly with tensor rank. This redundancy propagates through every interaction layer and compounds in coupling tensors, whose dimensions span two input spaces and one output space. Propagating and differentiating these redundant arrays increases runtime, while storing the features, coupling tensors and their adjoints consumes substantial GPU memory. These costs limit both the training batch size and the number of atoms accessible to molecular dynamics simulations. For matched MACE, NequIP and Allegro architectures, runtime and memory use grow more rapidly with angular degree in full Cartesian implementations than in their spherical counterparts~\cite{ref4}. The central challenge is therefore to eliminate the exponential storage redundancy of Cartesian tensors throughout feature propagation while retaining all symmetry-allowed couplings.

Spherical harmonics are tied to three-dimensional rotations and integer angular momenta, so they cannot represent half-integer spin. Extending equivariant models to other symmetry groups requires suitable feature representations and their allowed couplings. Symmetry generators provide a general route to constructing equivariant couplings. They impose linear constraints on coupling coefficients, and the null space of these constraints gives the allowed maps. EMLP~\cite{refEMLP} applies these constraints directly to full tensor representations, which retain $3^k$ components at rank $k$ in three dimensions. The lie-nn library~\cite{ref10} computes couplings between irreducible representations of reductive Lie groups, but obtains irreducible subspaces of polynomial representations by numerical block diagonalization. For $O(3)$, the correspondence between symmetric traceless tensors and homogeneous harmonic polynomials~\cite{refCoope,refApplequist} provides a compact Cartesian basis. Multiplying two such polynomials generates only a subset of the allowed couplings. For example, the product is symmetric under exchange of the factors and cannot encode the antisymmetric cross product of two polar vectors.

Here we introduce intrinsic irreducible Cartesian tensor carriers (ICTC)~\cite{refICTCPreprint}. We construct both the features and the complete set of symmetry-allowed couplings in the same compact Cartesian basis (\supptabref{SI-tab:construction-comparison}). For $O(3)$, we orthonormalize homogeneous harmonic polynomials of degree $\ell$ under a Gaussian inner product. Fischer decomposition~\cite{refFischer} of polynomial products gives the couplings with even $\ell_1+\ell_2+\ell_3$, the same class covered by Gaunt tensor products~\cite{refGaunt}. We construct the couplings with odd $\ell_1+\ell_2+\ell_3$ by imposing symmetry-generator constraints directly in the $2\ell+1$ coordinates of each carrier. For natural-parity inputs, these couplings produce non-natural-parity outputs, such as the pseudovector obtained from the cross product. The generator construction extends to other reductive matrix Lie groups. In the plane, harmonic polynomials in two Cartesian variables give the $O(2)$ carriers. Coupling orbital and spin angular momenta gives the $SU(2)\times C_2$ carriers, where $C_2$ encodes inversion parity. Fixed linear maps recover physical Cartesian tensors at readout. An exact orthogonal change of basis connects the $O(3)$ carriers to real spherical harmonics. This allows us to convert MACE foundation models, including MACE-OMat-0 (OMat-0)~\cite{refMACEMP} and MACE-MH-1 (MH-1)~\cite{refMaceMH}, without retraining or changing their energy and force predictions.

Our July 2026 preprint~\cite{refICTCPreprint} introduced tensor products in independent Cartesian coordinates. FlashCart~\cite{refFlashCart}, posted in October 2026, also evaluates tensor products in these coordinates using symbolically generated GPU kernels. The reported implementation is restricted to natural-parity outputs and therefore excludes pseudotensors. Other approaches accelerate equivariant operations through local coordinate frames~\cite{refESCN}, Fourier-basis tensor products~\cite{refGaunt} and specialized kernels~\cite{refOpenEq,refNequIPHP}. Symmetrix~\cite{refSymmetrix,refMACEMP,refMACEOFF} supports MACE inference on CPUs and GPUs and integrates with LAMMPS~\cite{ref12} for molecular dynamics. Beyond tensor products, evaluating radial functions for every neighbor pair and differentiating the energy through every interaction layer add substantial costs. To accelerate the whole model, we develop High Performance Extreme (HPX), an engine that jointly optimizes geometric operations, tensor contractions and differentiation in ICTC coordinates.

Training energy-conserving interatomic potentials on energies and forces requires mixed derivatives of the energy with respect to atomic positions and model parameters. Computing these derivatives by double backpropagation~\cite{refDoubleBackprop} can require storing intermediates from both the forward and first backward passes. The streaming kernels of Sobek~\cite{refSobek} accelerate the backward and double-backward passes less than the forward pass. HPX replaces generic double backpropagation with joint mixed adjoints. These evaluate the energy and force contributions to the parameter gradient together, reusing intermediate quantities. The same algorithm supports training from scratch and fine-tuning. At each training step, HPX rebuilds differentiable Hermite interpolation tables from the radial network weights. During fine-tuning, gradients flow through these tables to the original MACE parameters, allowing HPX to export native MACE checkpoints. At inference, the tables remain fixed and explicit reverse passes compute forces. Half-bond execution shares geometric information between opposite edge directions, and common monomials are reused across symmetric contractions. Host-assisted paging extends simulations beyond GPU memory capacity, and a LAMMPS interface combines spatial domain decomposition with layer-wise communication of features and their gradients for multi-GPU molecular dynamics.

We first examine the equivariance of ICTC across the three symmetry groups and verify that converted MACE models preserve energy and force predictions. Performance benchmarks cover individual tensor products and whole-model training and inference, with MACE accelerated by cuEquivariance (MACE-cuEq) as the reference for whole-model comparisons. Ablation studies isolate the contributions of individual HPX algorithms. To assess predictive accuracy, we compare models trained from scratch on nine molecular and materials tasks. We fine-tune OMat-0 and MH-1 on LiPS-25~\cite{refLiPS25} and MH-1 on SPICE2~\cite{refSPICE2}. Finally, we use the complete fine-tuned MH-1 model to simulate $1.16$ million atoms of Li$_7$P$_3$S$_{11}$ for $100$\,ps on four $40$\,GB A100 GPUs. Tracking $387{,}072$ lithium ions reveals anisotropic diffusion and short-range spatial correlations in ionic mobility.

\section{Results}

\subsection{Construction and Numerical Validation of ICTC}\label{sec:construction-validation}

\begin{figure}[tbp]
\centering
\includegraphics[width=15cm]{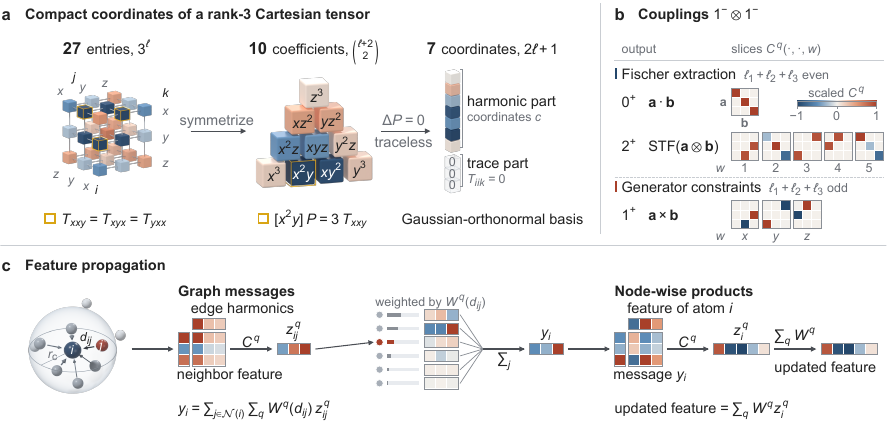}
\caption{Compact Cartesian carriers and feature propagation. \textbf{a}, A symmetric traceless rank-three ($\ell=3$) tensor $T_{ijk}$ in three representations, with blue for negative and orange for positive values. Permutation symmetry reduces the $27$ array entries to the $10$ coefficients of the cubic polynomial $P(\boldsymbol x)=T_{ijk}x_ix_jx_k$. Tracelessness, $T_{iik}=0$, is equivalent to $\Delta P=0$ and leaves $7$ coordinates $c$ in the Gaussian-orthonormal harmonic basis. \textbf{b}, Normalized coupling tensors $C^q$ for two polar vectors $\mathbf a$ and $\mathbf b$. Paths $q=(r_1,r_2;r_3)$ use labels $r=\ell^{p}$ with degree $\ell$ and inversion parity $p$. Each matrix is the slice $C^q(\cdot,\cdot,w)$ for one output component $w$, with rows indexed by the components of $\mathbf a$ and columns by those of $\mathbf b$. Matrices of the same output share a color scale set by their largest absolute entry. \textbf{c}, One interaction layer in compact coordinates. Neighbors $j$ within the cutoff radius $r_{\mathrm c}$ send messages to atom $i$, with arrow widths following a smooth cutoff of the distance $d_{ij}$. For the highlighted neighbor, the cross-product coupling of \textbf{b} contracts its polar-vector feature with the edge harmonics of $\widehat{\boldsymbol d}_{ij}$ to give the pseudovector $z^q_{ij}$. Each row of the stack is one neighbor, ordered by distance with $j$ in red, and its bar shows the weight $W^q(d_{ij})$, drawn as the cutoff envelope. A node-wise product then couples the summed message with a pseudovector feature of atom $i$ through the degree-two coupling of \textbf{b}. Feature values are illustrative, and the edge harmonics are computed from the drawn direction of $j$. Algorithm~\ref{alg:ictc-workflow} gives the complete construction.}
\label{fig:npj-overview}
\end{figure}

A symmetric Cartesian tensor of rank $\ell$ in three dimensions corresponds to a homogeneous polynomial of degree $\ell$ in three variables. Permutation symmetry reduces the $3^\ell$ entries of the full array to $\binom{\ell+2}{2}$ independent coefficients. Taking a tensor trace corresponds to applying the Laplacian to the polynomial. The traceless condition therefore restricts the polynomial to the harmonic subspace \mbox{$H_\ell=\ker(\Delta|_{P_\ell})$}, where $P_\ell$ denotes the space of homogeneous polynomials of degree $\ell$. This leaves $2\ell+1$ independent components. For a rank-three tensor, these successive reductions give \mbox{$27\to10\to7$} (Fig.~\ref{fig:npj-overview}a).

ICTC builds a Gaussian-orthonormal basis of $H_\ell$ directly in monomial coordinates. For two input features $a$ and $b$ and a coupling path $q$, the output components are $z^q_w=\sum_{u,v}C^q(u,v,w)a_u b_v$, where $C^q$ denotes the coupling tensor (Fig.~\ref{fig:npj-overview}b). Feature propagation and tensor contractions operate entirely in these compact coordinates (Fig.~\ref{fig:npj-overview}c).

The planar $O(2)$ construction follows the same procedure in two Cartesian variables and gives two coordinates for each angular frequency $m>0$ (\hyperref[sec:planar-o2]{Methods}). Spin-coupled carriers are constructed from the tensor product of a spatial carrier $H_\ell$ and a spin-$S$ carrier. The eigenspaces of the total angular momentum Casimir operator define the irreducible carriers of angular momentum $j$, each with $2j+1$ complex coordinates. Rotations act through $SU(2)$, the double cover of $SO(3)$. The complete constructions are given in \suppmethodsref{SI-app:ictc-derivations} and~\ref{SI-app:prototype-carriers}.

We evaluated the numerical equivalence of ICTC and spherical representations after the orthogonal change of basis. The comparisons covered node features, tensor contractions and the energy and force predictions of converted MACE models. We used double-precision (FP64) arithmetic for real-valued tests and complex128 arithmetic for spin-coupled representations. The maximum absolute difference in dimensionless node features was $6.07\times10^{-17}$. Across $24$ model-conversion tests, the maximum absolute difference in force components was $3.05\times10^{-16}$\,eV\,\AA$^{-1}$, and the maximum relative energy difference was $3.71\times10^{-16}$. These differences are consistent with numerical round-off in double precision (\supptabref{SI-tab:model-validation}).

We also tested equivariance under the corresponding symmetry groups. For an operator $F:V_{\mathrm{in}}\to V_{\mathrm{out}}$, we define the absolute equivariance residual as
\begin{equation}
\epsilon_{\mathrm{abs}}
=
\|D_{\mathrm{out}}(g)F(x)-F(D_{\mathrm{in}}(g)x)\|_\infty .
\label{eq:equivariance-residual}
\end{equation}

Here, $D_{\mathrm{in}}(g)$ and $D_{\mathrm{out}}(g)$ denote the input and output representations of the group element $g$. The planar tests covered all $85$ admissible coupling paths up to angular frequency six under rotations and reflections. For spin-coupled representations, we tested tensor products under random rotations and verified the covariance of the operator-valued bases (\suppmethodsref{SI-app:o2-carriers} and~\ref{SI-app:spin-carriers}).

Absolute equivariance residuals for the forward evaluations remained below $10^{-14}$ across all three representation families. The maximum values were $2.22\times10^{-16}$ for $O(3)$, $5.88\times10^{-15}$ for $O(2)$ and $8.91\times10^{-15}$ for $SU(2)\times C_2$. For planar tensor products, the vector--Jacobian products (VJPs) with respect to both inputs and the scalar path weight had a maximum absolute covariance residual of $1.87\times10^{-14}$ and a maximum relative covariance residual of $2.55\times10^{-15}$ (\supptabref{SI-tab:o2-validation}).

\subsection{Computational Efficiency of Compact Cartesian Tensor Products}\label{sec:isolated-tp}

We first examined how the choice of coordinates affects the computational cost of equivariant tensor products. We benchmarked isolated tensor products coupling hidden features of maximum angular degree $L_h$ with edge harmonics of maximum degree $L_e$. All implementations used $50{,}000$ independent edges, $C=64$ channels and single-precision (FP32) arithmetic with TensorFloat-32 (TF32) disabled. We included the same set of natural-parity coupling paths in all implementations,
\begin{equation}
\begin{aligned}
\mathcal{P}(L_h,L_e)=\{(\ell_1,\ell_2,\ell_3):\;&0\le\ell_1,\ell_3\le L_h,\quad0\le\ell_2\le L_e,\\
&|\ell_1-\ell_2|\le\ell_3\le\ell_1+\ell_2,\quad\ell_1+\ell_2+\ell_3\ \mathrm{even}\}.
\end{aligned}
\label{eq:operator-path-set}
\end{equation}

Each edge carries $C|\mathcal P|$ external scalar weights, one for each channel and coupling path. Both ICTC and spherical e3nn use $\tilde d_\ell=2\ell+1$ coordinates per irreducible feature, whereas cartnn, ICTP and CarNet use full Cartesian arrays with $\tilde d_\ell=3^\ell$ entries. The total number of coefficients in the corresponding dense coupling tensors is
\begin{equation}
\Xi(L_h,L_e;\tilde d)=\sum_{(\ell_1,\ell_2,\ell_3)\in\mathcal P}\tilde d_{\ell_1}\tilde d_{\ell_2}\tilde d_{\ell_3}.
\label{eq:coefficient-layout-proxy}
\end{equation}

The difference between the two representations grows rapidly with angular degree. At $(L_h,L_e)=(2,2)$, full Cartesian arrays require $1.46\times$ as many output coordinates per edge and $3.42\times$ as many dense coupling coefficients as compact representations. At $(3,3)$, the coordinate ratio increases to $2.49$ and the coefficient ratio to $14.7$ (\supptabref{SI-tab:appendix-operator-path-shape-audit}).

\begin{figure}[p]
\centering
\includegraphics{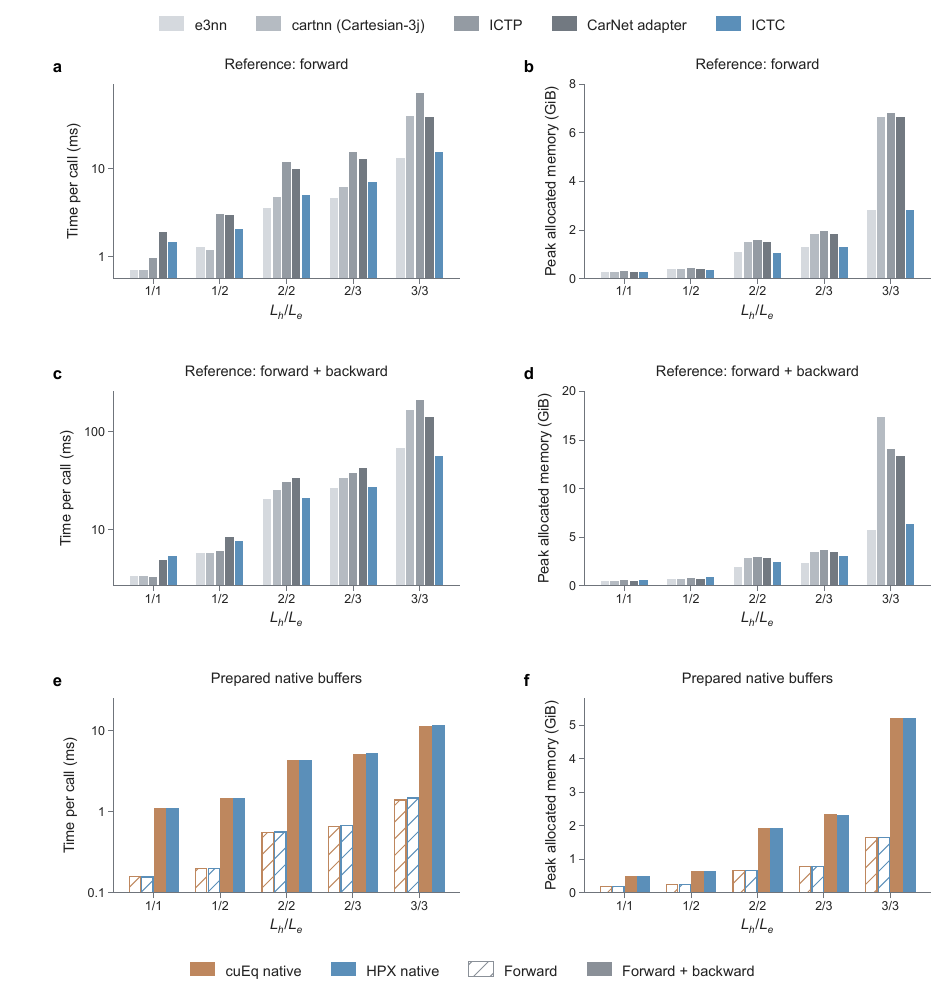}
\caption{Computational efficiency of isolated equivariant tensor products. All tests use a $40$\,GB A100 GPU, $50{,}000$ independent edges, $64$ channels and FP32 with TF32 disabled. \textbf{a}--\textbf{d}, Execution time (\textbf{a},\textbf{c}) and peak allocated memory (\textbf{b},\textbf{d}) of the reference implementations for forward (\textbf{a},\textbf{b}) and combined forward and backward passes (\textbf{c},\textbf{d}). e3nn and cartnn use generated kernels, ICTP and the CarNet adapter use blockwise tensor contractions, and ICTC uses \texttt{torch.compile} with trainable tensor-product multipliers (\supptabref{SI-tab:appendix-operator-backend-scope}). \textbf{e},\textbf{f}, Execution time (\textbf{e}) and peak allocated memory (\textbf{f}) of HPX and cuEq using prepared native buffers, with ICTC multipliers fixed at unity. The backward pass differentiates input features and external path weights at fixed angular inputs. Timing excludes layout preparation. \suppmethodsref{SI-sec:operator-native-interfaces} and~\ref{SI-sec:carnet-operator-audit} describe the protocols and the CarNet adapter.}
\label{fig:operator-time-memory}
\end{figure}

The computational advantage of ICTC over full Cartesian implementations increased with angular degree (Fig.~\ref{fig:operator-time-memory}a--d and Supplementary Tables~\ref{SI-tab:operator-a100-reference-time} and~\ref{SI-tab:operator-a100-reference-memory}). At $(1,1)$, both representations have identical dimensions. A combined forward and backward pass took $5.4$\,ms with ICTC and $3.3$--$4.9$\,ms with the full Cartesian implementations. At $(2,2)$, ICTC required $21.2$\,ms, compared with $25.6$--$33.8$\,ms for the full Cartesian implementations. At $(3,3)$, ICTC required $56.2$\,ms and $6.38$\,GiB of peak allocated memory, compared with $144$--$211$\,ms and $13.3$--$17.3$\,GiB. ICTC thus achieved a $2.55$--$3.75\times$ speedup while using less than half the peak allocated memory of the full Cartesian implementations.

The compact Cartesian and spherical representations exhibited comparable computational costs. At $(3,3)$, spherical e3nn required $69.0$\,ms and $5.78$\,GiB for a combined forward and backward pass. We further compared the optimized HPX and cuEquivariance (cuEq) tensor-product operators using prepared native input buffers (Fig.~\ref{fig:operator-time-memory}e,f and \supptabref{SI-tab:operator-native-scan}). At $(3,3)$, HPX required $11.5$\,ms and $5.19$\,GiB of peak allocated memory, and cuEq required $11.4$\,ms and $5.20$\,GiB. The two implementations therefore achieved nearly identical performance for this workload.

We also evaluated the planar ICTC implementation (ICTC-O2) against the native CUDA implementation of EquivariantX~\cite{o2lookingglass}. The benchmark combined a radial network with an $O(2)$ tensor product. ICTC-O2 achieved lower median latency in all $48$ forward configurations and in $47$ of $48$ configurations including the full VJP. For the largest configuration, with $131{,}072$ rows, $C=256$, $m_{\max}=6$ and full parity, ICTC-O2 reduced the time for the forward pass and full VJP from $798$ to $399$\,ms. Peak allocated memory increased from $13.8$ to $17.7$\,GiB (\supptabref{SI-tab:o2-hp-summary} and \suppfigref{SI-fig:o2-cuda-full-vjp}).

The comparable performance of compact Cartesian and spherical tensor products motivates a closer examination of the factors governing whole-model efficiency.

\FloatBarrier
\subsection{Algorithmic Contributions to Whole-Model Efficiency}\label{sec:hpx-algorithm-ablation}
\expandafter\def\csname HPXC64TrainSpeedup\endcsname{13.60}
\expandafter\def\csname HPXC64TrainMemorySaving\endcsname{92.41}
\expandafter\def\csname HPXC64TrainOriginalTime\endcsname{295.28}
\expandafter\def\csname HPXC64TrainTime\endcsname{21.70}
\expandafter\def\csname HPXC64TrainOriginalMemory\endcsname{9.08}
\expandafter\def\csname HPXC64TrainMemory\endcsname{0.69}
\expandafter\def\csname HPXC64InferSpeedup\endcsname{63.46}
\expandafter\def\csname HPXC64InferMemorySaving\endcsname{88.63}
\expandafter\def\csname HPXC64InferOriginalTime\endcsname{102.44}
\expandafter\def\csname HPXC64InferTime\endcsname{1.61}
\expandafter\def\csname HPXC64InferOriginalMemory\endcsname{5.09}
\expandafter\def\csname HPXC64InferMemory\endcsname{0.58}
\expandafter\def\csname HPXC128TrainSpeedup\endcsname{33.25}
\expandafter\def\csname HPXC128TrainMemorySaving\endcsname{97.00}
\expandafter\def\csname HPXC128TrainOriginalTime\endcsname{809.38}
\expandafter\def\csname HPXC128TrainTime\endcsname{24.34}
\expandafter\def\csname HPXC128TrainOriginalMemory\endcsname{26.60}
\expandafter\def\csname HPXC128TrainMemory\endcsname{0.80}
\expandafter\def\csname HPXC128InferSpeedup\endcsname{134.49}
\expandafter\def\csname HPXC128InferMemorySaving\endcsname{93.68}
\expandafter\def\csname HPXC128InferOriginalTime\endcsname{279.45}
\expandafter\def\csname HPXC128InferTime\endcsname{2.08}
\expandafter\def\csname HPXC128InferOriginalMemory\endcsname{13.35}
\expandafter\def\csname HPXC128InferMemory\endcsname{0.84}
\newcommand{\HPXLargeCSixFourTrainSpeedup}{2.46}
\newcommand{\HPXLargeCSixFourTrainSaved}{84.6}
\newcommand{\HPXLargeCSixFourTrainGeneratedTime}{85.2}
\newcommand{\HPXLargeCSixFourTrainTime}{34.6}
\newcommand{\HPXLargeCSixFourTrainGeneratedMemory}{7.36}
\newcommand{\HPXLargeCSixFourTrainMemory}{1.14}
\newcommand{\HPXLargeCSixFourInferSpeedup}{4.03}
\newcommand{\HPXLargeCSixFourInferSaved}{70.5}
\newcommand{\HPXLargeCSixFourInferGeneratedTime}{29.8}
\newcommand{\HPXLargeCSixFourInferTime}{7.39}
\newcommand{\HPXLargeCSixFourInferGeneratedMemory}{2.61}
\newcommand{\HPXLargeCSixFourInferMemory}{0.77}
\newcommand{\HPXLargeCOneTwoEightTrainSpeedup}{1.86}
\newcommand{\HPXLargeCOneTwoEightTrainSaved}{89.3}
\newcommand{\HPXLargeCOneTwoEightTrainGeneratedTime}{257}
\newcommand{\HPXLargeCOneTwoEightTrainTime}{138}
\newcommand{\HPXLargeCOneTwoEightTrainGeneratedMemory}{24.3}
\newcommand{\HPXLargeCOneTwoEightTrainMemory}{2.60}
\newcommand{\HPXLargeCOneTwoEightInferSpeedup}{2.59}
\newcommand{\HPXLargeCOneTwoEightInferSaved}{67.5}
\newcommand{\HPXLargeCOneTwoEightInferGeneratedTime}{88.6}
\newcommand{\HPXLargeCOneTwoEightInferTime}{34.2}
\newcommand{\HPXLargeCOneTwoEightInferGeneratedMemory}{4.4}
\newcommand{\HPXLargeCOneTwoEightInferMemory}{1.43}
\newcommand{\HPXCurrentOMatInferSpeedup}{3.33}
\newcommand{\HPXCurrentOMatInferSaved}{94.8}
\newcommand{\HPXCurrentMHOneInferSpeedup}{2.08}
\newcommand{\HPXCurrentMHOneInferSaved}{92.1}
\newcommand{\HPXFigFourCoreInferCount}{27}
\newcommand{\HPXFigFourCoreInferMedian}{5.44}
\newcommand{\HPXFigFourCoreInferSaved}{82.6}
\newcommand{\HPXFigFourCoreInferMax}{21.98}
\newcommand{\HPXFigFourCapacityMin}{325}
\newcommand{\HPXFigFourCapacityMax}{2{,}130}
\newcommand{\HPXFigFourOMatCapacity}{1{,}250}
\newcommand{\HPXFigFourMHOneCapacity}{2{,}130}
\newcommand{\HPXFigFourOrdinaryMillion}{44.3}
\newcommand{\HPXFigFourPretrainedMillion}{52.4}
\newcommand{\HPXFigFourFirstOOMMin}{322}
\newcommand{\HPXFigFourFirstOOMMax}{2{,}130}
\newcommand{\HPXElementOMatMaxSpeedup}{2.34}
\newcommand{\HPXElementOMatMaxSaved}{84.8}
\newcommand{\HPXElementOMatAllSpeedup}{1.71}
\newcommand{\HPXElementOMatAllSaved}{75.3}
\newcommand{\HPXElementMHOneMaxSpeedup}{2.36}
\newcommand{\HPXElementMHOneMaxSaved}{76.3}
\newcommand{\HPXElementMHOneAllSpeedup}{1.60}
\newcommand{\HPXElementMHOneAllSaved}{43.8}
\newcommand{\HPXFineOMatLiPSSpeedup}{1.74}
\newcommand{\HPXFineOMatLiPSSaved}{85.5}
\newcommand{\HPXFineOMatLiPSHPXRate}{1268.9}
\newcommand{\HPXFineOMatLiPSHPXProcess}{3.605}
\newcommand{\HPXFineOMatLiPSHPXAllocated}{2.949}
\newcommand{\HPXFineOMatLiPSHPXMeanMS}{187.982}
\newcommand{\HPXFineOMatLiPSCuEqRate}{730.1}
\newcommand{\HPXFineOMatLiPSCuEqProcess}{24.822}
\newcommand{\HPXFineOMatLiPSCuEqAllocated}{19.376}
\newcommand{\HPXFineOMatLiPSCuEqMeanMS}{326.702}
\newcommand{\HPXFineMHOneLiPSSpeedup}{2.22}
\newcommand{\HPXFineMHOneLiPSSaved}{75.8}
\newcommand{\HPXFineMHOneLiPSHPXRate}{552.3}
\newcommand{\HPXFineMHOneLiPSHPXProcess}{6.275}
\newcommand{\HPXFineMHOneLiPSHPXAllocated}{5.066}
\newcommand{\HPXFineMHOneLiPSHPXMeanMS}{214.624}
\newcommand{\HPXFineMHOneLiPSCuEqRate}{249.3}
\newcommand{\HPXFineMHOneLiPSCuEqProcess}{25.908}
\newcommand{\HPXFineMHOneLiPSCuEqAllocated}{24.259}
\newcommand{\HPXFineMHOneLiPSCuEqMeanMS}{475.415}
\newcommand{\HPXFineMHOneSPICESpeedup}{1.71}
\newcommand{\HPXFineMHOneSPICESaved}{63.8}
\newcommand{\HPXFineMHOneSPICEHPXRate}{753.9}
\newcommand{\HPXFineMHOneSPICEHPXProcess}{10.311}
\newcommand{\HPXFineMHOneSPICEHPXAllocated}{9.076}
\newcommand{\HPXFineMHOneSPICEHPXMeanMS}{331.159}
\newcommand{\HPXFineMHOneSPICECuEqRate}{441.7}
\newcommand{\HPXFineMHOneSPICECuEqProcess}{28.445}
\newcommand{\HPXFineMHOneSPICECuEqAllocated}{26.747}
\newcommand{\HPXFineMHOneSPICECuEqMeanMS}{565.234}
\newcommand{\HPXAblationOMatTrainSpeedup}{2.43}
\newcommand{\HPXAblationOMatTrainSaved}{73.1}
\newcommand{\HPXAblationOMatTrainTime}{92.4}
\newcommand{\HPXAblationOMatTrainMemory}{3}
\newcommand{\HPXAblationOMatInferSpeedup}{2.85}
\newcommand{\HPXAblationOMatInferSaved}{74.4}
\newcommand{\HPXAblationOMatInferTime}{23.9}
\newcommand{\HPXAblationOMatInferMemory}{1.29}
\newcommand{\HPXAblationMHOneTrainSpeedup}{2.58}
\newcommand{\HPXAblationMHOneTrainSaved}{73.6}
\newcommand{\HPXAblationMHOneTrainTime}{279}
\newcommand{\HPXAblationMHOneTrainMemory}{8.82}
\newcommand{\HPXAblationMHOneInferSpeedup}{2.25}
\newcommand{\HPXAblationMHOneInferSaved}{79.7}
\newcommand{\HPXAblationMHOneInferTime}{101}
\newcommand{\HPXAblationMHOneInferMemory}{2.02}
\newcommand{\AccHPXLowerHigh}{6}
\newcommand{\AccHPXLowerLow}{9}
\newcommand{\AccHPXLowerSel}{7}
\newcommand{\AccLowRatioMin}{1.03}
\newcommand{\AccLowRatioMax}{2.43}
\newcommand{\AccCuEqImproved}{9}
\newcommand{\AccHPXImproved}{7}
\newcommand{\AccGapWaterHigh}{2}
\newcommand{\AccGapSTIHigh}{4}
\newcommand{\AccGapMALHigh}{25}
\newcommand{\AccGapWaterSel}{2}
\newcommand{\AccGapMALSel}{25}
\newcommand{\AccMALHPXLowMAE}{179}
\newcommand{\AccMALHPXLowRMSE}{522}
\newcommand{\AccMALHPXHighRMSE}{507}
\newcommand{\AccMALCuEqHighRMSE}{488}
\newcommand{\AccMALRMSEGap}{4}
\newcommand{\AccBenzeneHPX}{1.14}
\newcommand{\AccBenzeneCuEq}{2.56}
\newcommand{\AccBuckyHPX}{4.58}
\newcommand{\AccBuckyCuEq}{6.74}
\newcommand{\HPXInterfaceCOneTwoEightSpeedup}{1.13}
\newcommand{\HPXInterfaceCOneTwoEightSaved}{42.9}
\newcommand{\HPXInterfaceOMatSpeedup}{1.28}
\newcommand{\HPXInterfaceOMatSaved}{39.2}
\newcommand{\HPXInterfaceMHOneSpeedup}{1.86}
\newcommand{\HPXInterfaceMHOneSaved}{52.9}
\newcommand{\HPXMatchedMinSpeedup}{2.64}
\newcommand{\HPXMatchedMaxSpeedup}{4.43}
\newcommand{\HPXMatchedMinSaved}{84.0}
\newcommand{\HPXMatchedMaxSaved}{94.0}
\newcommand{\HPXMatchedCSixFourStrongThroughput}{2.56}
\newcommand{\HPXMatchedCSixFourWeakThroughput}{3.66}
\newcommand{\HPXMatchedCOneTwoEightStrongThroughput}{0.969}
\newcommand{\HPXMatchedCOneTwoEightWeakThroughput}{1.71}
\newcommand{\HPXMatchedHPXStrongMinEfficiency}{37.1}
\newcommand{\HPXMatchedHPXStrongMaxEfficiency}{49.8}
\newcommand{\HPXMatchedHPXWeakMinEfficiency}{65.4}
\newcommand{\HPXMatchedHPXWeakMaxEfficiency}{71.2}
\newcommand{\HPXMatchedCuEqStrongMinEfficiency}{53.6}
\newcommand{\HPXMatchedCuEqStrongMaxEfficiency}{65.6}
\newcommand{\HPXMatchedCuEqWeakMinEfficiency}{80.6}
\newcommand{\HPXMatchedCuEqWeakMaxEfficiency}{86.0}
\newcommand{\HPXScalingStrongRateMin}{0.516}
\newcommand{\HPXScalingStrongRateMax}{4.09}
\newcommand{\HPXScalingStrongMemoryMin}{4.54}
\newcommand{\HPXScalingStrongMemoryMax}{6.09}
\newcommand{\HPXScalingWeakRateMin}{0.564}
\newcommand{\HPXScalingWeakRateMax}{3.69}
\newcommand{\HPXScalingWeakMemoryMin}{15.53}
\newcommand{\HPXScalingWeakMemoryMax}{30.72}
\newcommand{\HPXScalingCSixFourMPIWeakEfficiency}{91.0}
\newcommand{\HPXScalingCSixFourMPIStrongEfficiency}{101.5}
\newcommand{\HPXScalingCOneTwoEightMPIWeakEfficiency}{95.4}
\newcommand{\HPXScalingCOneTwoEightMPIStrongEfficiency}{93.1}
\newcommand{\HPXScalingOMatMPIWeakEfficiency}{93.1}
\newcommand{\HPXScalingOMatMPIStrongEfficiency}{87.7}
\newcommand{\HPXScalingMHOneMPIWeakEfficiency}{97.9}
\newcommand{\HPXScalingMHOneMPIStrongEfficiency}{89.1}
\newcommand{\HPXOMatLMPOneSpeedup}{3.16}
\newcommand{\HPXOMatLMPOneSaved}{90.5}
\newcommand{\HPXOMatLMPFourSpeedup}{2.59}
\newcommand{\HPXOMatLMPFourSaved}{90.0}
\newcommand{\HPXOMatLMPFourRateMillion}{1.03}
\newcommand{\HPXOMatLMPFourPeak}{5.5}

\begin{figure}[p]
\centering
\includegraphics{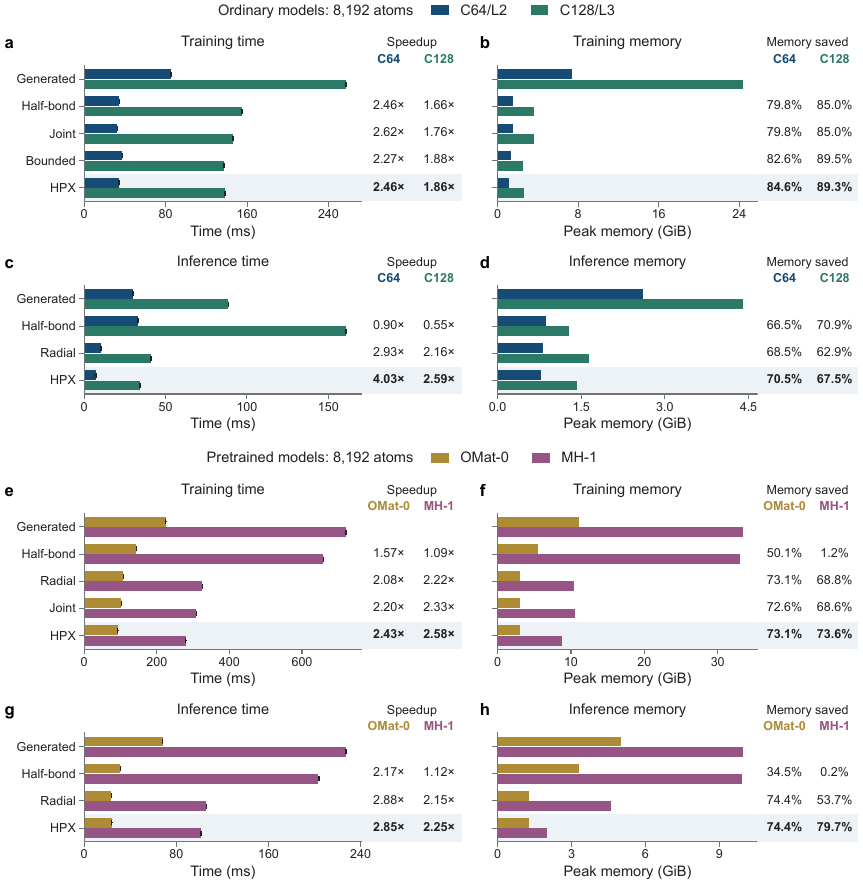}
\caption{Contributions of HPX optimizations to whole-model efficiency on $40$\,GB A100 GPUs. \textbf{a}--\textbf{d}, C64/L2 ($64$ channels, $(L_h,L_e)=(2,2)$) and C128/L3 ($128$ channels, $(L_h,L_e)=(3,3)$). Both models have two interaction layers, full CG and $\nu=3$. \textbf{e}--\textbf{h}, Complete OMat-0 and MH-1 foundation models. All stages use identical initial weights and graphs with $50$ directed edges per atom. \textit{Generated} denotes the baseline with specialized operators on directed graphs, and the columns beside each panel give the speedup or memory reduction of each stage relative to it, with the HPX row shaded. Timing bars show medians, with whiskers indicating interquartile ranges across two independent trials. Memory bars show the maximum GPU process memory recorded by the NVIDIA Management Library (NVML) during timed execution. \suppmethodsref{SI-sec:hpx-algorithm-ablation} and~\ref{SI-sec:hpx-pretrained-ablation} describe the individual stages and protocols. \suppfigref{SI-fig:hpx-ablation-fullchain} shows the ablation sequences starting from standard ICTC.}
\label{fig:hpx-algorithm-ablation}
\end{figure}

To identify the factors governing whole-model efficiency, we systematically evaluated the contributions of individual HPX optimizations while keeping the compact Cartesian representation fixed (Fig.~\ref{fig:hpx-algorithm-ablation}). We considered two MACE models with two interaction layers, correlation order three ($\nu=3$) and unreduced Clebsch--Gordan coupling banks (full CG)~\cite{refMACESoftware}. C64/L2 denotes a model with $64$ channels and $(L_h,L_e)=(2,2)$, and C128/L3 denotes a model with $128$ channels and $(L_h,L_e)=(3,3)$.

Symmetric contractions were a major source of computational and memory overhead. The dense reference implementation constructs high-order coefficient tensors separately for each atom and channel. HPX instead combines permutation-equivalent monomials, shares coefficients among atoms of the same element and reuses intermediate products across paths (\hyperref[sec:hpx-execution]{Methods}). For C64/L2, these optimizations reduced whole-model inference time from $531$ to $30$\,ms and training step time from $2{,}126$ to $85$\,ms (\supptabref{SI-tab:hpx-ablation-operators}). The resulting implementation, denoted \textit{Generated}, serves as the baseline for subsequent optimizations.

During inference, half-bond execution reduced peak GPU memory but increased execution time when the radial network was evaluated directly. Frozen radial tables provided most of the subsequent speedup, with further gains from explicit force propagation (Fig.~\ref{fig:hpx-algorithm-ablation}c,d). During training, the half-bond stage, which also introduces differentiable radial tables, accounted for most of the memory savings (Fig.~\ref{fig:hpx-algorithm-ablation}a,b). Relative to \textit{Generated}, HPX accelerated C64/L2 inference by $\HPXLargeCSixFourInferSpeedup\times$ and training by $\HPXLargeCSixFourTrainSpeedup\times$, and C128/L3 inference by $\HPXLargeCOneTwoEightInferSpeedup\times$ and training by $\HPXLargeCOneTwoEightTrainSpeedup\times$. Peak process memory decreased by $\HPXLargeCOneTwoEightInferSaved$--$\HPXLargeCSixFourInferSaved\%$ during inference and $\HPXLargeCSixFourTrainSaved$--$\HPXLargeCOneTwoEightTrainSaved\%$ during training.

Joint mixed adjoints were particularly important for training on forces. We isolated their contribution by replacing them with generic double backpropagation through identical forward messages (\supptabref{SI-tab:hpx-adjoint-controls}). At $1{,}024$ atoms, joint mixed adjoints gave a $6.0\times$ training speedup and a $43\times$ reduction in peak allocated memory for C64/L2. For C128/L3, the corresponding speedup was $25\times$ and the memory reduction was $63\times$. These memory savings allowed both models to train on $64\times$ as many atoms. At $10{,}240$ atoms, the joint evaluation was $1.09\times$ faster for C64/L2 and $1.14\times$ faster for C128/L3 than evaluating the energy- and force-loss adjoints separately, with similar memory requirements. With radial tables enabled, half-bond execution provided speedups of up to $1.21\times$ (\supptabref{SI-tab:hpx-pairing-controls}).

These gains extended to the complete OMat-0 and MH-1 foundation models, which retained their original architectures, element banks and prediction heads. Relative to their respective \textit{Generated} baselines, HPX achieved training speedups of $\HPXAblationOMatTrainSpeedup\times$ and $\HPXAblationMHOneTrainSpeedup\times$ and reduced peak GPU memory by $\HPXAblationOMatTrainSaved\%$ and $\HPXAblationMHOneTrainSaved\%$ (Fig.~\ref{fig:hpx-algorithm-ablation}e,f). Inference speedups were $\HPXAblationOMatInferSpeedup\times$ and $\HPXAblationMHOneInferSpeedup\times$, with memory reductions of $\HPXAblationOMatInferSaved\%$ and $\HPXAblationMHOneInferSaved\%$ (Fig.~\ref{fig:hpx-algorithm-ablation}g,h). For MH-1, radial tables accounted for most of the memory savings. Dedicated mixed adjoints enabled both models to train on a $9{,}364$-atom LiPS-25 minibatch that exceeded GPU memory capacity with generic double backpropagation.

\FloatBarrier
\subsection{Whole-Model Comparisons}\label{sec:wholemodel}\label{sec:resource-grid}

We compared HPX with MACE-cuEq for energy-and-force inference and training on energies and forces, and with Symmetrix-XL~\cite{refSymmetrixXL} for host-to-host evaluation and complete LAMMPS timesteps. All comparisons used $40$\,GB A100 GPUs with the precision and execution settings given in \hyperref[sec:benchmark-protocols]{Methods}.

\begin{figure}[p]
\centering
\includegraphics{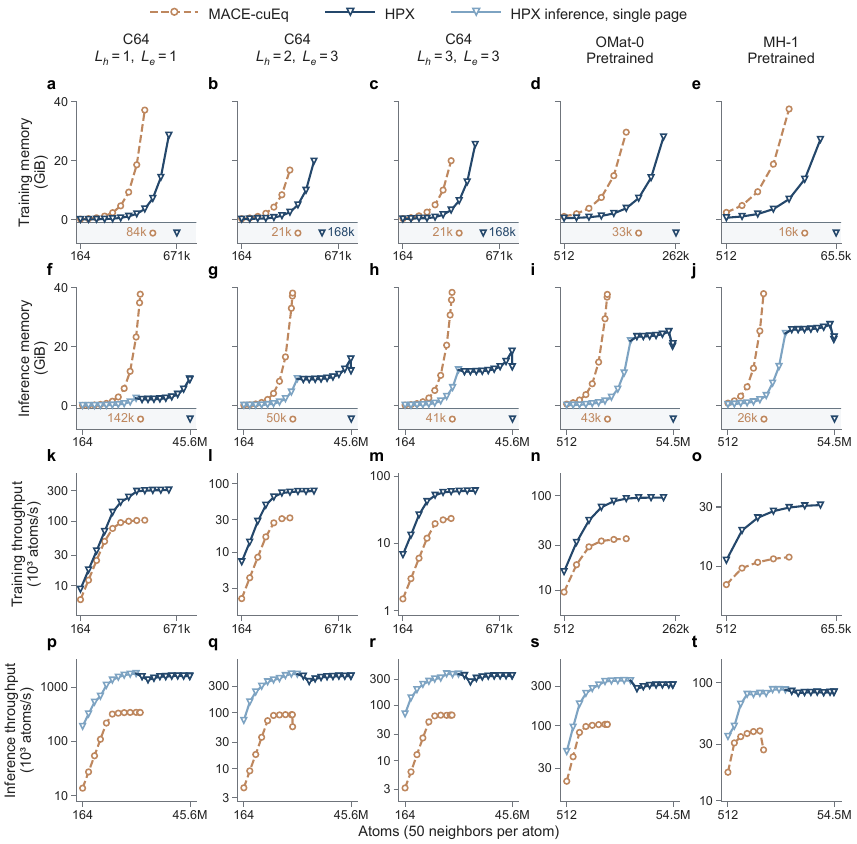}
\caption{Whole-model memory usage and throughput on a single $40$\,GB A100 GPU. \textbf{a}--\textbf{e}, Peak GPU memory during training. \textbf{f}--\textbf{j}, Peak GPU memory during inference. \textbf{k}--\textbf{o}, Training throughput. \textbf{p}--\textbf{t}, Inference throughput. The first three columns show $64$-channel (C64) models with $(L_h,L_e)=(1,1)$, $(2,3)$ and $(3,3)$, where $L_h$ and $L_e$ are the maximum angular degrees of hidden features and edge harmonics. The last two columns show the pretrained OMat-0 and MH-1 models. The C64 models have two interaction layers and $\nu=3$. All benchmarks use reciprocal synthetic graphs. For $E$ directed edges and elapsed time $t$, the equivalent atom count at $50$ neighbors per atom is $E/50$ and throughput is $E/(50t)$. Memory is the peak GPU memory allocated by PyTorch during timed execution. \supptabref{SI-tab:fig4-endpoint-resources} lists full-process NVML peaks at the paged endpoints. HPX inference uses host-assisted paging, while MACE-cuEq inference holds the full graph on the GPU. Light blue marks HPX inference that fits in a single page. Increasing the number of HPX pages can reduce the memory required per page and lower peak allocated memory as the system grows. Symbols in the shaded strips mark confirmed CUDA out-of-memory (OOM) failures. Numerical labels give the first confirmed OOM size in equivalent atoms. \suppmethodsref{SI-sec:hp-wholemodel} describes the protocols.}
\label{fig:hp-a100-core-throughput}
\end{figure}

Fig.~\ref{fig:hp-a100-core-throughput} compares HPX with MACE-cuEq on three ordinary C64 models and the complete OMat-0 and MH-1 checkpoints, with identical weights and graphs for both backends. Across jointly completed C64 sizes, the $\HPXCoreTrainCount{}$ training pairs from five angular configurations, including $(L_h,L_e)=(1,2)$ and $(2,2)$ shown in Supplementary Figs.~\ref{SI-fig:hp-a100-memory}--\ref{SI-fig:hp-a100-throughput-full}, gave a median HPX throughput ratio of $\HPXCoreTrainMedian{}$, a maximum of $\HPXCoreTrainMax{}$ and a median reduction in peak allocated memory of $\HPXCoreTrainSaved{}\%$. The $\HPXFigFourCoreInferCount{}$ inference pairs from the three plotted configurations gave a median throughput ratio of $\HPXFigFourCoreInferMedian{}$, a maximum of $\HPXFigFourCoreInferMax{}$ and a median memory reduction of $\HPXFigFourCoreInferSaved{}\%$ (Supplementary Tables~\ref{SI-tab:hp-core-pair-summary} and~\ref{SI-tab:fig4-paged-ordinary}). In the C64 training scan, HPX supported $8\times$ as many atoms as MACE-cuEq (\supptabref{SI-tab:hp-cor3-capacity}). At the largest jointly completed sizes, HPX trained OMat-0 $2.65\times$ faster with an $87.1\%$ lower allocated peak and MH-1 $2.50\times$ faster with an $81.5\%$ lower peak. In energy-and-force evaluation, it was $\HPXCurrentOMatInferSpeedup\times$ faster for OMat-0 with a $\HPXCurrentOMatInferSaved\%$ lower peak and $\HPXCurrentMHOneInferSpeedup\times$ faster for MH-1 with a $\HPXCurrentMHOneInferSaved\%$ lower peak (Supplementary Tables~\ref{SI-tab:fig4-current-omat} and~\ref{SI-tab:fig4-current-mh1}).

\begin{figure}[p]
\centering
\includegraphics{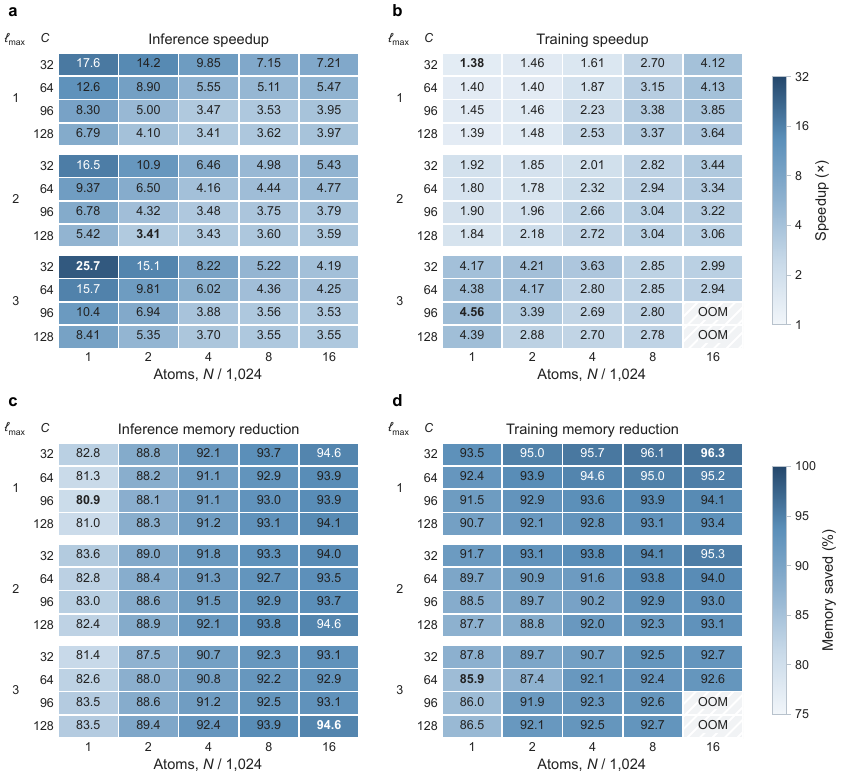}
\caption{Whole-model energy-and-force inference and training on $40$\,GB A100 GPUs. Cells give the throughput speedup (\textbf{a},\textbf{b}) and the percentage reduction in timed peak allocated memory (\textbf{c},\textbf{d}) relative to MACE-cuEq, and bold values mark the minimum and maximum in each panel. Rows are grouped by $\ell_{\mathrm{max}}=L_h=L_e$. All models have two interaction layers, $\nu=3$, full CG and $50$ directed edges per atom. Protocols and absolute measurements are in \suppmethodsref{SI-sec:hp-cueq-grid}.}
\label{fig:hp-cueq-grid-overview}
\end{figure}

A grid of $60$ full-CG configurations, with $N$ from $1{,}024$ to $16{,}384$ atoms, $C\in\{32,64,96,128\}$ and $L_h=L_e\in\{1,2,3\}$, maps these gains across model and system size (Fig.~\ref{fig:hp-cueq-grid-overview}). HPX inference was faster in all $\HPXGridInferCount{}$ pairs, with a median throughput ratio of $\HPXGridInferMedian{}$ and a maximum of $\HPXGridInferMax{}$, and median peak allocated memory fell by $\HPXGridInferSaved{}\%$, reaching $\HPXGridInferMaxSaved{}\%$. Across $\HPXGridTrainCount{}$ completed training pairs, the median and maximum throughput ratios were $\HPXGridTrainMedian{}$ and $\HPXGridTrainMax{}$, and median peak allocated memory fell by $\HPXGridTrainSaved{}\%$, reaching $\HPXGridTrainMaxSaved{}\%$ (Supplementary Figs.~\ref{SI-fig:hp-cueq-grid-throughput} and~\ref{SI-fig:hp-cueq-grid-memory}).

The same configurations were extended to $65{,}536$ atoms for a comparison with FlashCart~\cite{refFlashCart}, which ran its own published model configuration on identical graphs. On graphs of at least $8{,}192$ atoms, HPX was $2.8$--$9.6\times$ faster in inference and $2.0$--$4.2\times$ faster in training, with $92$--$95\%$ lower peak allocated memory. HPX completed all $12$ configurations up to $65{,}536$ atoms, whereas FlashCart ran out of memory at smaller sizes in $5$ of $12$ inference and $11$ of $12$ training configurations (\suppmethodsref{SI-sec:flashcart-comparison}).

We also compared HPX with Symmetrix-XL, which runs pretrained MACE checkpoints through streamed-edge kernels specialized to each model. Both engines were scanned over system size on one GPU with the same checkpoints and physical motifs, and we report the highest throughput measured for each engine across the public configurations in its size scan (\supptabref{SI-tab:hpx-xl-peak}). In host-to-host energy-and-force evaluation, the peak throughput of HPX was $1.47\times$ and $1.44\times$ that of Symmetrix-XL for the ordinary C64/L3 and C128/L3 models and $1.10\times$ and $1.06\times$ for the OMat-0 and MH-1 foundation models. In complete LAMMPS timesteps, it was $1.30\times$ that of Symmetrix-XL for C128/L3, and the two engines reached nearly the same OMat-0 peak. HPX reached this OMat-0 peak at $64{,}512$ atoms with a $3.9$\,GiB process peak, whereas Symmetrix-XL reached it at $625{,}632$ atoms with $38.6$\,GiB. Symmetrix-XL runs MH-1 only through its Python interface and not in LAMMPS.

Host-assisted paging extends inference beyond the memory of one GPU. HPX evaluates disjoint sets of atoms as pages, each with its complete dependencies, and reuses the same GPU buffers across pages (\hyperref[sec:hpx-execution]{Methods}). On one $40$\,GB A100, the largest completed synthetic systems corresponded to $\HPXFigFourOrdinaryMillion$ million atoms at $50$ neighbors per atom for each C64 configuration and contained $\HPXFigFourPretrainedMillion$ million atoms for the complete OMat-0 and MH-1 checkpoints, with peak host memory of $118.2$--$134.8$\,GiB (Fig.~\ref{fig:hp-a100-core-throughput} and \supptabref{SI-tab:fig4-endpoint-resources}). At these endpoints the timed allocated peaks were $8.9$--$23.3$\,GiB, and full-process GPU peaks reached $38.8$--$39.3$\,GiB during page construction, when the planner holds the complete half-bond indices on the GPU. This construction step sets the paging limit, so the three C64 configurations shared the same largest size. With a physical $6$\,\AA{} cutoff graph, OMat-0 evaluated the energy and all forces of a $45{,}158{,}400$-atom Li$_7$P$_3$S$_{11}$ supercell in $164$\,s, at $274.6$ thousand atoms\,s$^{-1}$, with a $38.63$\,GiB GPU process peak and $133.0$\,GiB peak host memory (\supptabref{SI-tab:hpx-unified-capacity}). In host-to-host timing on one $40$\,GB A100, the largest completed systems of HPX were $10.8$--$134\times$ those of Symmetrix-XL across the four models, and the throughput of HPX at its own endpoint was $1.47$--$9.04\times$ that of Symmetrix-XL at its endpoint (\supptabref{SI-tab:hpx-xl-capacity}). Complete LAMMPS timesteps at larger scale are reported with the \hyperref[sec:distributed-lammps]{distributed benchmarks}.

\subsection{Predictive Accuracy after Training from Scratch}

Table~\ref{tab:accuracy-test} reports independent test errors after training from scratch on nine molecular and materials tasks. MACE-cuEq and HPX started from the same initial function and shared the full-CG architecture, parameter count, data splits, minibatch order, optimizer, learning-rate schedule and epoch budget. Averaged over three seeds, HPX gave lower test force mean absolute errors (MAEs) than MACE-cuEq on six tasks, including revised MD17 benzene, \AccBenzeneHPX\,meV\,\AA$^{-1}$ against \AccBenzeneCuEq\,meV\,\AA$^{-1}$, and the buckyball catcher, \AccBuckyHPX\,meV\,\AA$^{-1}$ against \AccBuckyCuEq\,meV\,\AA$^{-1}$. Its force MAEs were higher by \AccGapWaterHigh\% on liquid water, \AccGapSTIHigh\% on stilbene and \AccGapMALHigh\% on malonaldehyde. A comparison with ICTP~\cite{ref23}, a Cartesian MACE that stores $3^\ell$ entries per feature, with the same $10^{-2}$ schedule and epoch budgets is given in \supptabref{SI-tab:ictp-test}.

\begin{table}[!htbp]
\centering
\caption{Independent test errors across nine tasks.}
\label{tab:accuracy-test}
\small\setlength{\tabcolsep}{3pt}\renewcommand{\arraystretch}{1.12}
\begin{tabular*}{\textwidth}{@{\extracolsep{\fill}}llrrrrr@{}}
\toprule
& & & \multicolumn{2}{c}{Energy (meV\,atom$^{-1}$)} & \multicolumn{2}{c}{Force (meV\,\AA$^{-1}$)} \\
\cmidrule(lr){4-5}\cmidrule(l){6-7}
Dataset & Backend & $N_\theta$ & MAE & RMSE & MAE & RMSE \\
\midrule
Ethanol & MACE-cuEq & 155,392 & 0.238 {\footnotesize(0.039)} & 0.336 {\footnotesize(0.035)} & 9.87 {\footnotesize(0.13)} & 15.25 {\footnotesize(0.33)} \\
 & HPX &  & \textbf{0.167} {\footnotesize(0.009)} & \textbf{0.251} {\footnotesize(0.010)} & \textbf{8.54} {\footnotesize(0.24)} & \textbf{13.71} {\footnotesize(0.36)} \\
\addlinespace[3pt]
Benzene & MACE-cuEq & 146,304 & 0.076 {\footnotesize(0.062)} & 0.084 {\footnotesize(0.060)} & 2.56 {\footnotesize(0.38)} & 3.74 {\footnotesize(0.56)} \\
 & HPX &  & \textbf{0.023} {\footnotesize(0.016)} & \textbf{0.028} {\footnotesize(0.013)} & \textbf{1.14} {\footnotesize(0.08)} & \textbf{2.08} {\footnotesize(0.22)} \\
\addlinespace[3pt]
Aspirin & MACE-cuEq & 155,392 & 0.542 {\footnotesize(0.123)} & 0.677 {\footnotesize(0.122)} & 17.77 {\footnotesize(0.29)} & 26.06 {\footnotesize(0.60)} \\
 & HPX &  & \textbf{0.324} {\footnotesize(0.009)} & \textbf{0.436} {\footnotesize(0.009)} & \textbf{16.75} {\footnotesize(0.60)} & \textbf{25.39} {\footnotesize(1.15)} \\
\addlinespace[3pt]
Water & MACE-cuEq & 146,304 & \textbf{1.45} {\footnotesize(0.11)} & \textbf{2.02} {\footnotesize(0.13)} & \textbf{26.66} {\footnotesize(0.17)} & \textbf{57.18} {\footnotesize(3.92)} \\
 & HPX &  & 1.48 {\footnotesize(0.13)} & 2.06 {\footnotesize(0.15)} & 27.25 {\footnotesize(0.49)} & 62.24 {\footnotesize(1.15)} \\
\addlinespace[3pt]
MAL & MACE-cuEq & 631,872 & \textbf{16.75} {\footnotesize(4.80)} & \textbf{29.64} {\footnotesize(5.62)} & \textbf{167.60} {\footnotesize(11.81)} & \textbf{488.31} {\footnotesize(11.32)} \\
 & HPX &  & 21.62 {\footnotesize(0.71)} & 36.63 {\footnotesize(1.25)} & 210.30 {\footnotesize(3.93)} & 506.80 {\footnotesize(1.42)} \\
\addlinespace[3pt]
STI & MACE-cuEq & 588,224 & 24.66 {\footnotesize(6.85)} & 39.63 {\footnotesize(0.79)} & \textbf{166.49} {\footnotesize(14.50)} & \textbf{477.84} {\footnotesize(9.48)} \\
 & HPX &  & \textbf{17.13} {\footnotesize(2.65)} & \textbf{32.83} {\footnotesize(3.06)} & 172.64 {\footnotesize(9.63)} & 499.85 {\footnotesize(10.34)} \\
\addlinespace[3pt]
Buckyball & MACE-cuEq & 588,224 & 0.175 {\footnotesize(0.002)} & 0.219 {\footnotesize(0.002)} & 6.74 {\footnotesize(0.16)} & 9.16 {\footnotesize(0.22)} \\
 & HPX &  & \textbf{0.146} {\footnotesize(0.001)} & \textbf{0.184} {\footnotesize($<$0.001)} & \textbf{4.58} {\footnotesize(0.10)} & \textbf{6.39} {\footnotesize(0.14)} \\
\addlinespace[3pt]
MgO & MACE-cuEq & 588,224 & \textbf{0.038} {\footnotesize(0.002)} & \textbf{0.052} {\footnotesize(0.003)} & 3.64 {\footnotesize(0.04)} & 4.73 {\footnotesize(0.07)} \\
 & HPX &  & 0.047 {\footnotesize(0.007)} & 0.057 {\footnotesize(0.006)} & \textbf{3.11} {\footnotesize(0.02)} & \textbf{4.33} {\footnotesize(0.07)} \\
\addlinespace[3pt]
HEA & MACE-cuEq & 719,168 & 11.00 {\footnotesize(0.11)} & 13.71 {\footnotesize(0.12)} & 6.59 {\footnotesize(0.14)} & 8.93 {\footnotesize(0.29)} \\
 & HPX &  & \textbf{9.76} {\footnotesize(0.44)} & \textbf{12.67} {\footnotesize(0.44)} & \textbf{5.92} {\footnotesize(0.31)} & \textbf{8.11} {\footnotesize(0.37)} \\
\bottomrule
\end{tabular*}
\par\smallskip\begin{minipage}{\textwidth}\footnotesize
Values are three-seed means with sample standard deviations in parentheses. MAE and RMSE denote mean absolute and root-mean-square errors. Energy metrics use per-atom errors across structures. Force metrics pool all Cartesian force components across the test set. Bold marks the lower mean for each dataset and metric. Ethanol, benzene and aspirin come from revised MD17~\cite{refrMD17}, water from Cheng et al.~\cite{refChengWater}, MAL and STI from xxMD~\cite{refxxMD}, Buckyball from MD22~\cite{ref40}, and MgO and HEA from MS25~\cite{refMS25}. MAL is malonaldehyde, STI is stilbene and HEA is the high-entropy alloy. $N_\theta$ denotes the number of trainable parameters, which is the same for both backends. Both backends use full CG and start from the same initial function (\suppdiscussionref{SI-sec:accuracy-protocol} and \suppdiscussionref{SI-sec:training-parameter-counts}). Ethanol, benzene, aspirin and water use $C=64$, $(L_h,L_e)=(1,2)$ and $\nu=2$. These models are smaller than published MACE models for revised MD17. The other tasks use $C=128$, $(L_h,L_e)=(2,2)$ and $\nu=3$. Both backends share data splits, minibatch order, the AdamW optimizer and the epoch budget of each task (\supptabref{SI-tab:accuracy-protocol}). The learning rate is $10^{-2}$ for the first $75\%$ of optimizer updates and then decays exponentially to $10^{-5}$. For each seed and backend, the checkpoint with the lowest force RMSE on the full validation set is selected to evaluate all four metrics on the independent test set. \suppdiscussionref{SI-sec:accuracy-protocol} details the GPU assignments.
\end{minipage}
\end{table}

Table~\ref{tab:lr-pair} compares test force MAEs under two learning-rate schedules. With a peak of $10^{-3}$ and exponential decay from the first update, HPX had the lower force MAE on all nine tasks. The force MAEs of MACE-cuEq were $\AccLowRatioMin$--$\AccLowRatioMax\times$ those of HPX. With a peak of $10^{-2}$ and decay after $75\%$ of the updates, MACE-cuEq improved on all nine tasks, although only marginally on stilbene. It achieved lower force MAEs than HPX on three tasks. HPX improved on seven tasks and lost accuracy on malonaldehyde and stilbene.

\begin{table}[!htbp]
\centering
\caption{Test force MAE under two learning-rate schedules.}
\label{tab:lr-pair}
\small\setlength{\tabcolsep}{3pt}\renewcommand{\arraystretch}{1.12}
\begin{tabular*}{\textwidth}{@{\extracolsep{\fill}}lrrrr@{}}
\toprule
& \multicolumn{2}{c}{Peak $10^{-3}$, decay from start} & \multicolumn{2}{c}{Peak $10^{-2}$, decay after $75\%$} \\
\cmidrule(lr){2-3}\cmidrule(l){4-5}
Dataset & MACE-cuEq & HPX & MACE-cuEq & HPX \\
\midrule
Ethanol & 41.40 {\footnotesize(2.59)} & 17.49 {\footnotesize(0.50)} & 9.87 {\footnotesize(0.13)} & 8.54 {\footnotesize(0.24)} \\
Benzene & 15.62 {\footnotesize(2.44)} & 6.44 {\footnotesize(0.79)} & 2.56 {\footnotesize(0.38)} & 1.14 {\footnotesize(0.08)} \\
Aspirin & 60.82 {\footnotesize(3.79)} & 27.95 {\footnotesize(0.22)} & 17.77 {\footnotesize(0.29)} & 16.75 {\footnotesize(0.60)} \\
Water & 58.41 {\footnotesize(2.58)} & 35.31 {\footnotesize(0.59)} & 26.66 {\footnotesize(0.17)} & 27.25 {\footnotesize(0.49)} \\
MAL & 217.21 {\footnotesize(8.06)} & 179.20 {\footnotesize(2.49)} & 167.60 {\footnotesize(11.81)} & 210.30 {\footnotesize(3.93)} \\
STI & 166.81 {\footnotesize(7.02)} & 161.34 {\footnotesize(4.78)} & 166.49 {\footnotesize(14.50)} & 172.64 {\footnotesize(9.63)} \\
Buckyball & 20.84 {\footnotesize(0.91)} & 10.73 {\footnotesize(0.08)} & 6.74 {\footnotesize(0.16)} & 4.58 {\footnotesize(0.10)} \\
MgO & 9.29 {\footnotesize(0.33)} & 4.94 {\footnotesize(0.07)} & 3.64 {\footnotesize(0.04)} & 3.11 {\footnotesize(0.02)} \\
HEA & 21.47 {\footnotesize(0.43)} & 9.54 {\footnotesize(0.41)} & 6.59 {\footnotesize(0.14)} & 5.92 {\footnotesize(0.31)} \\
\bottomrule
\end{tabular*}
\par\smallskip\begin{minipage}{\textwidth}\footnotesize
Values are three-seed means of the test force MAE in meV\,\AA$^{-1}$, with sample standard deviations in parentheses. The $10^{-3}$ schedule decays exponentially from the first optimizer update to $10^{-6}$. The $10^{-2}$ schedule is that of Table~\ref{tab:accuracy-test}. Both schedules use the same initial functions, data splits, epoch budgets and checkpoint selection. \suppdiscussionref{SI-sec:accuracy-protocol} details the GPU assignments.
\end{minipage}
\end{table}

The two backends represent the same initial function with different parameterizations. Converting normalized MACE weights into effective ICTC channel matrices preserves the function but rescales its derivatives with respect to the stored parameters. On malonaldehyde, we compared the predicted forces before and after one AdamW step at $10^{-2}$ from the same initial function and minibatch. Across three seeds, the $\ell_2$ norm of the force change in HPX was $9.2$--$15.0\times$ that in MACE-cuEq (\supptabref{SI-tab:onestep}). Both backends trained stably on malonaldehyde under the $10^{-2}$ schedule (\supptabref{SI-tab:mal-curves}). The test force MAE of HPX was \AccGapMALHigh\% higher than that of MACE-cuEq, while its force RMSE was within \AccMALRMSEGap\% of the MACE-cuEq value (\supptabref{SI-tab:force-quantiles}).

\subsection{Fine-Tuning Foundation Models}\label{sec:lips-finetuning}

We fine-tuned the pretrained OMat-0 medium~\cite{refMACEMP,refOMat24,refMACESoftware} and MH-1~\cite{refMaceMH} checkpoints on the LiPS-25 electrolyte dataset~\cite{refLiPS25} for $200$ epochs, with $10{,}018$ training, $1{,}251$ validation and $1{,}256$ test configurations and a $6$\,\AA{} cutoff. MH-1 was also fine-tuned on molecular SPICE 2.0.1 (SPICE2)~\cite{refSPICE2} for ten epochs and $70{,}100$ optimizer updates. Its molecule-group split has $1{,}816{,}691$ training, $95{,}809$ validation and $95{,}614$ test configurations. Both models kept all $89$ elements and their original heads. For each model, HPX and MACE-cuEq started from the same checkpoint and used the same atomic reference energies, minibatch order and optimizer.

\begin{table}[!htbp]
\centering\small
\setlength{\tabcolsep}{3pt}\renewcommand{\arraystretch}{1.12}
\caption{Foundation-model fine-tuning. Test MAEs are for checkpoints selected by validation over $200$ epochs on LiPS-25 and $10$ epochs on SPICE2. Separate measurements on one $40$\,GB A100 give throughput and peak GPU memory per process during complete training steps. \supptabref{SI-tab:lips-runtime-map} identifies the HPX implementations used for training and timing.}
\label{tab:lips-finetuning-main}
\begin{tabular*}{\textwidth}{@{\extracolsep{\fill}}lllrrrr@{}}
\toprule
Dataset & Model & Backend & Energy MAE & Force MAE & Throughput & Process peak \\
 & & & meV\,atom$^{-1}$ & meV\,\AA$^{-1}$ & config.\,s$^{-1}$ & GiB \\
\midrule
LiPS-25 & OMat-0 & HPX & 19.657 & 72.127 & \HPXFineOMatLiPSHPXRate & \HPXFineOMatLiPSHPXProcess \\
 &  & MACE-cuEq & 19.657 & 72.127 & \HPXFineOMatLiPSCuEqRate & \HPXFineOMatLiPSCuEqProcess \\
LiPS-25 & MH-1 & HPX & 12.755 & 59.394 & \HPXFineMHOneLiPSHPXRate & \HPXFineMHOneLiPSHPXProcess \\
 &  & MACE-cuEq & 13.083 & 60.181 & \HPXFineMHOneLiPSCuEqRate & \HPXFineMHOneLiPSCuEqProcess \\
SPICE2 & MH-1 & HPX & 20.456 & 21.387 & \HPXFineMHOneSPICEHPXRate & \HPXFineMHOneSPICEHPXProcess \\
 &  & MACE-cuEq & 20.459 & 21.389 & \HPXFineMHOneSPICECuEqRate & \HPXFineMHOneSPICECuEqProcess \\
\bottomrule
\end{tabular*}
\end{table}

The two backends reached comparable test errors (Table~\ref{tab:lips-finetuning-main}). The OMat-0 runs on LiPS-25 agreed to the reported precision, and with MH-1, HPX gave $12.8$\,meV\,atom$^{-1}$ for energy and $59.4$\,meV\,\AA$^{-1}$ for force, whereas MACE-cuEq gave $13.1$\,meV\,atom$^{-1}$ and $60.2$\,meV\,\AA$^{-1}$. Both SPICE2 runs gave $21.4$\,meV\,\AA$^{-1}$. Validation selected the same epoch for both backends in every case. For OMat-0, the validation energy and force MAEs of the two backends agreed to within $4\times10^{-6}$ relative at every epoch (\suppfigref{SI-fig:lips-latest-training}).

We measured fine-tuning throughput separately on matched minibatches, starting from the pretrained weights. Each step included host batching, GPU transfer, energy and force evaluation, parameter gradients and the AdamW update. On LiPS-25, HPX processed $\HPXFineOMatLiPSSpeedup\times$ as many configurations per second as MACE-cuEq for OMat-0 and $\HPXFineMHOneLiPSSpeedup\times$ as many for MH-1. Peak GPU memory per process fell by $\HPXFineOMatLiPSSaved\%$ for OMat-0 and $\HPXFineMHOneLiPSSaved\%$ for MH-1. On SPICE2, HPX achieved $\HPXFineMHOneSPICESpeedup\times$ the throughput of MACE-cuEq with $\HPXFineMHOneSPICESaved\%$ lower peak memory (Supplementary Discussion~\ref{SI-sec:lips-finetuning} and~\ref{SI-sec:spice-finetuning}).

The gains shrank as more elements became active. In an $8{,}788$-atom scan from $1$ to $89$ active elements, HPX reached its largest training-throughput ratios, $\HPXElementOMatMaxSpeedup$ and $\HPXElementMHOneMaxSpeedup$ for OMat-0 and MH-1, and its largest full-process peak reductions, $\HPXElementOMatMaxSaved\%$ and $\HPXElementMHOneMaxSaved\%$, with one to four active elements. With all $89$ elements active, the ratios were $\HPXElementOMatAllSpeedup$ and $\HPXElementMHOneAllSpeedup$, with $\HPXElementOMatAllSaved\%$ and $\HPXElementMHOneAllSaved\%$ lower memory. MACE-cuEq throughput and memory stayed nearly constant across the scan, whereas HPX throughput fell and its memory rose between $1$ and $89$ active elements (Supplementary Tables~\ref{SI-tab:mh1-elements-8788} and~\ref{SI-tab:omat-elements-8788}). In MH-1, whose radial network depends on the elements at both ends of each edge, HPX builds differentiable radial tables for each occupied directed element pair and radial interval, and the occupied pairs grew from $1$ to $7{,}921$ across the scan. This larger table workspace reduced the memory saving at $89$ active elements.

\subsection{Distributed LAMMPS Throughput and Memory}\label{sec:distributed-lammps}

We measured complete LAMMPS timesteps on $1$, $2$, $4$ and $8$ $40$\,GB A100 GPUs, with HPX running through its dedicated LAMMPS interface and MACE-cuEq through ML-IAP~\cite{refMLIAP} with Kokkos~\cite{refKokkos}. Each timestep includes neighbor-list handling, communication, force evaluation and microcanonical (NVE) integration. Periodic rocksalt MgO supercells with a $6$\,\AA{} cutoff served as test systems for C64 and C128 models, which have two interaction layers, $(L_h,L_e)=(1,3)$ and correlation order three, and for the official OMat-0 and MH-1 checkpoints. Both backends used the same parameters and geometry construction for each model.

\begin{figure}[!htbp]
\centering
\includegraphics{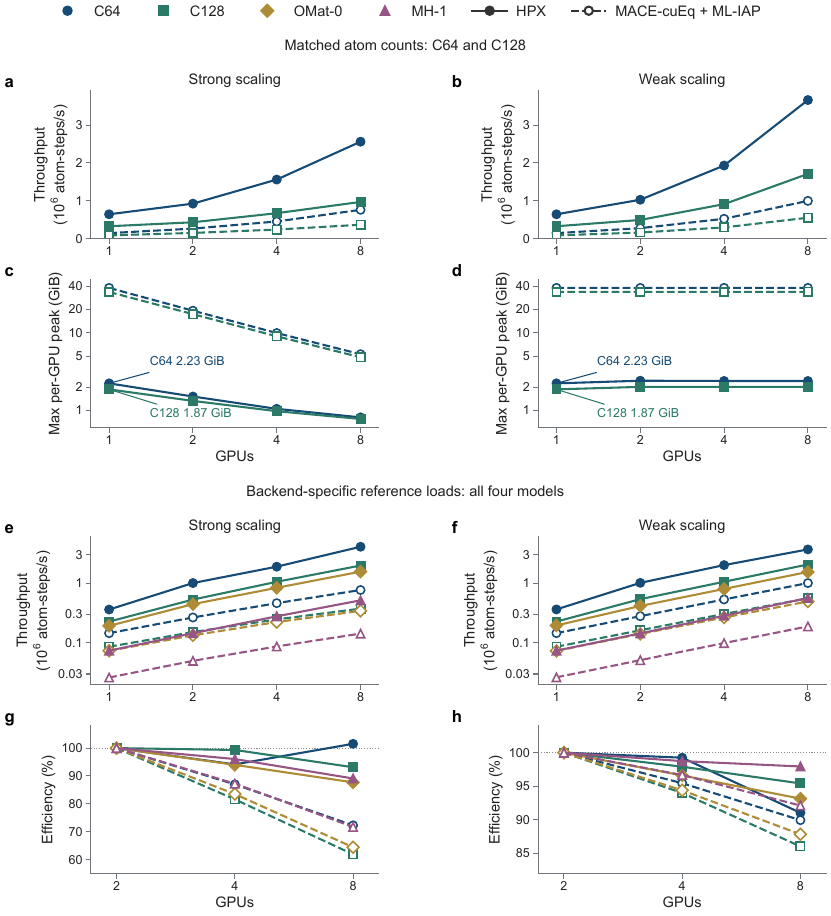}
\caption{LAMMPS timestep scaling on $40$\,GB A100 GPUs. C64 and C128 have $(L_h,L_e)=(1,3)$. \textbf{a}--\textbf{d}, Throughput and largest per-GPU full-process NVML peak at identical C64 and C128 loads for both backends. Strong scaling fixes the total count at $46{,}656$ atoms for C64 and $21{,}952$ atoms for C128, and weak scaling fixes the same counts per GPU. \textbf{e}--\textbf{h}, Throughput and efficiency at reference loads selected separately for each backend from its single-GPU capacity scan. Efficiencies are referenced to each backend's own two-GPU time at its selected load (Methods), and the dotted line marks ideal scaling. The C64 HPX strong-scaling point above $100\%$ arises because the eight-GPU load per rank fits resident execution. \suppmethodsref{SI-sec:distributed-lammps} gives the timing protocols, exact loads and memory records.}
\label{fig:distributed-scaling}
\end{figure}

At identical C64 and C128 loads, HPX delivered $\HPXMatchedMinSpeedup$--$\HPXMatchedMaxSpeedup\times$ the timestep throughput of MACE-cuEq at every GPU count, and its largest per-GPU process peaks on eight GPUs were $\HPXMatchedMinSaved$--$\HPXMatchedMaxSaved\%$ lower (Fig.~\ref{fig:distributed-scaling}a--d). On eight GPUs, C64 reached $\HPXMatchedCSixFourStrongThroughput$ million atom-steps\,s$^{-1}$ at the strong-scaling load of $46{,}656$ atoms and $\HPXMatchedCSixFourWeakThroughput$ million atom-steps\,s$^{-1}$ at the weak-scaling load of $373{,}248$ atoms. C128 reached $\HPXMatchedCOneTwoEightStrongThroughput$ and $\HPXMatchedCOneTwoEightWeakThroughput$ million atom-steps\,s$^{-1}$ at its loads of $21{,}952$ and $175{,}616$ atoms. Referenced to one GPU, the eight-GPU efficiencies at these loads were $\HPXMatchedHPXStrongMinEfficiency$--$\HPXMatchedHPXStrongMaxEfficiency\%$ for strong and $\HPXMatchedHPXWeakMinEfficiency$--$\HPXMatchedHPXWeakMaxEfficiency\%$ for weak scaling with HPX, and $\HPXMatchedCuEqStrongMinEfficiency$--$\HPXMatchedCuEqStrongMaxEfficiency\%$ and $\HPXMatchedCuEqWeakMinEfficiency$--$\HPXMatchedCuEqWeakMaxEfficiency\%$ with MACE-cuEq. In weak scaling from one to eight GPUs, the timestep grew by $29.4$ and $35.6$\,ms for HPX and by $52.3$ and $61.6$\,ms for MACE-cuEq at C64 and C128. On one GPU, a MACE-cuEq timestep took $3.8$--$4.4\times$ as long as an HPX timestep. The smaller overhead of HPX therefore accounted for a larger fraction of its step time, reducing its scaling efficiency.

With reference loads chosen from each backend's single-GPU capacity scan, HPX ran all four models on one to eight GPUs (Fig.~\ref{fig:distributed-scaling}e--h). At these loads, one GPU and several GPUs use different HPX schedules. A single GPU evaluates the load in pages that recompute their overlapping dependencies. With two or more GPUs, the owner-based layer schedule exchanges projected features and, within the memory budget, caches intermediate messages that would otherwise be recomputed. Going from one to two GPUs therefore gave a $1.96$--$2.78\times$ speedup in HPX strong scaling through parallel execution and reduced recomputation. We report efficiencies from two GPUs, where all runs used the distributed schedule. Referenced to two GPUs, the HPX strong-scaling efficiencies were $\HPXScalingCSixFourMPIStrongEfficiency\%$, $\HPXScalingCOneTwoEightMPIStrongEfficiency\%$, $\HPXScalingOMatMPIStrongEfficiency\%$ and $\HPXScalingMHOneMPIStrongEfficiency\%$ for C64, C128, OMat-0 and MH-1, and weak-scaling efficiencies were $\HPXScalingCSixFourMPIWeakEfficiency\%$, $\HPXScalingCOneTwoEightMPIWeakEfficiency\%$, $\HPXScalingOMatMPIWeakEfficiency\%$ and $\HPXScalingMHOneMPIWeakEfficiency\%$. Eight-GPU strong-scaling throughput reached $\HPXScalingStrongRateMin$--$\HPXScalingStrongRateMax$ million atom-steps\,s$^{-1}$ with per-GPU peaks of $\HPXScalingStrongMemoryMin$--$\HPXScalingStrongMemoryMax$\,GiB (Supplementary Tables~\ref{SI-tab:distributed-own-strong-c64}--\ref{SI-tab:distributed-own-strong-mh1}). In weak scaling, eight GPUs advanced $8{,}489{,}664$, $4{,}096{,}000$, $5{,}088{,}448$ and $2{,}097{,}152$ atoms per timestep at $\HPXScalingWeakRateMin$--$\HPXScalingWeakRateMax$ million atom-steps\,s$^{-1}$, with per-GPU peaks of $\HPXScalingWeakMemoryMin$--$\HPXScalingWeakMemoryMax$\,GiB. For HPX C64, HPX OMat-0 and MACE-cuEq MH-1, the weak-scaling load per GPU was one cubic cell per side smaller than the single-GPU capacity, because the full capacity exceeded the GPU memory on several GPUs (\supptabref{SI-tab:distributed-single-capacity} and Supplementary Tables~\ref{SI-tab:distributed-weak-c64}--\ref{SI-tab:distributed-weak-original-failures}).

Ablations of the communication schedule quantify the layer-wise exchange. As in spatial decomposition for short-range molecular dynamics~\cite{refPlimpton}, each domain evaluates its owned atoms, and like SevenNet~\cite{refSevenNet} for message-passing potentials, it exchanges projected features before every interaction layer (\hyperref[sec:hpx-distributed-execution]{Methods}). Starting from a halo that spans all interaction layers (A0), the chains add owner-based layer exchange (A1), compact receiver storage (A2), GPU packet processing (A3) and lossless forward packing (A4). MH-1 has no separate A2 stage. On eight GPUs, with $512{,}000$ atoms for C128 and OMat-0 and $262{,}144$ for MH-1, A4 delivered $\HPXInterfaceCOneTwoEightSpeedup\times$, $\HPXInterfaceOMatSpeedup\times$ and $\HPXInterfaceMHOneSpeedup\times$ the A0 throughput with $\HPXInterfaceCOneTwoEightSaved\%$, $\HPXInterfaceOMatSaved\%$ and $\HPXInterfaceMHOneSaved\%$ lower per-GPU peaks. For C128, owner-based layer exchange lowered the per-GPU peak from $8.07$ to $5.74$\,GiB but lengthened the timestep from $310$ to $601$\,ms. GPU packet processing brought it back to $300$\,ms, and lossless packing shortened it to $275$\,ms (Supplementary Tables~\ref{SI-tab:interface-ablation-stages}--\ref{SI-tab:interface-ablation-precision}).

For Li$_7$P$_3$S$_{11}$ simulated with the OMat-0 checkpoint fine-tuned on LiPS-25, HPX ran $\HPXOMatLMPOneSpeedup\times$ faster than MACE-cuEq for $21{,}504$ atoms on one GPU and $\HPXOMatLMPFourSpeedup\times$ faster for $86{,}016$ atoms on four GPUs, with $\HPXOMatLMPOneSaved\%$ and $\HPXOMatLMPFourSaved\%$ lower full-process peaks. On one GPU, MACE-cuEq exceeded the GPU memory at $86{,}016$ atoms, where HPX used $4.9$\,GiB. At $344{,}064$ atoms on four GPUs, HPX reached $\HPXOMatLMPFourRateMillion$ million atom-steps\,s$^{-1}$ with about $\HPXOMatLMPFourPeak$\,GiB per GPU, a load at which MACE-cuEq exceeded the GPU memory (Supplementary Tables~\ref{SI-tab:omat-lips-fixed-load-current} and~\ref{SI-tab:omat-lips-fixed-load-device-peaks}).

Host-assisted paging took HPX far beyond this load. With the complete official OMat-0 medium checkpoint, which has the same $9{,}063{,}204$ parameters and element banks as the fine-tuned model, HPX completed full LAMMPS NVE timesteps for $275{,}079{,}168$ atoms of Li$_7$P$_3$S$_{11}$ on the same four GPUs, about $800\times$ the load at which MACE-cuEq exceeded the GPU memory. From each of two initial states, three warmup steps preceded six timed steps with neighbor rebuilding enabled. With physical cutoff neighbor lists, each timestep took about $396$\,s, or $0.694$ million atom-steps\,s$^{-1}$. The largest per-GPU process peak was $37.07$\,GiB, and the four ranks used $571.9$\,GiB of host memory in total. With MH-1 at the same atom count, HPX reached $0.245$ million atom-steps\,s$^{-1}$, $78\%$ of the rate of the resident million-atom production run below (\suppmethodsref{SI-sec:hpx-four-gpu-capacity-current}).

\FloatBarrier

\subsection{Million-Atom Lithium Transport with Fine-Tuned Foundation Models}\label{sec:lips-mh1-md}

We ran Li$_7$P$_3$S$_{11}$ molecular dynamics with validation-selected checkpoints from HPX fine-tuning on LiPS-25. Both checkpoints are the ones tested in Table~\ref{tab:lips-finetuning-main}. The $672$-atom cell, the $500$\,ps canonical (NVT) trajectories at $800$\,K and the $1$\,fs timestep followed the diffusion protocol of the LiPS-25 benchmark~\cite{refLiPS25}. For each model, HPX and MACE-cuEq started from the same exported checkpoint and equilibrated state, including coordinates, velocities and periodic images, and each ran on one $40$\,GB A100 GPU, HPX through its LAMMPS interface and MACE-cuEq through ML-IAP (Supplementary Methods~\ref{SI-sec:lips-md-protocol} and~\ref{SI-sec:lips-omat-md}).

HPX ran these trajectories $2.37\times$ and $2.69\times$ faster than MACE-cuEq for MH-1 and OMat-0, at $15.4$ and $10.8$\,ms per timestep, with $53.1\%$ and $41.3\%$ lower process peaks. The timings covered the complete $500$\,ps production loops, including trajectory output (Supplementary Tables~\ref{SI-tab:lips-md-performance} and~\ref{SI-tab:omat-md-performance}). A replay of the saved MH-1 states without output gave the same HPX step time of $15.4$\,ms (\supptabref{SI-tab:lips-current-finite-replay}).

\begin{figure}[p]
\centering
\includegraphics{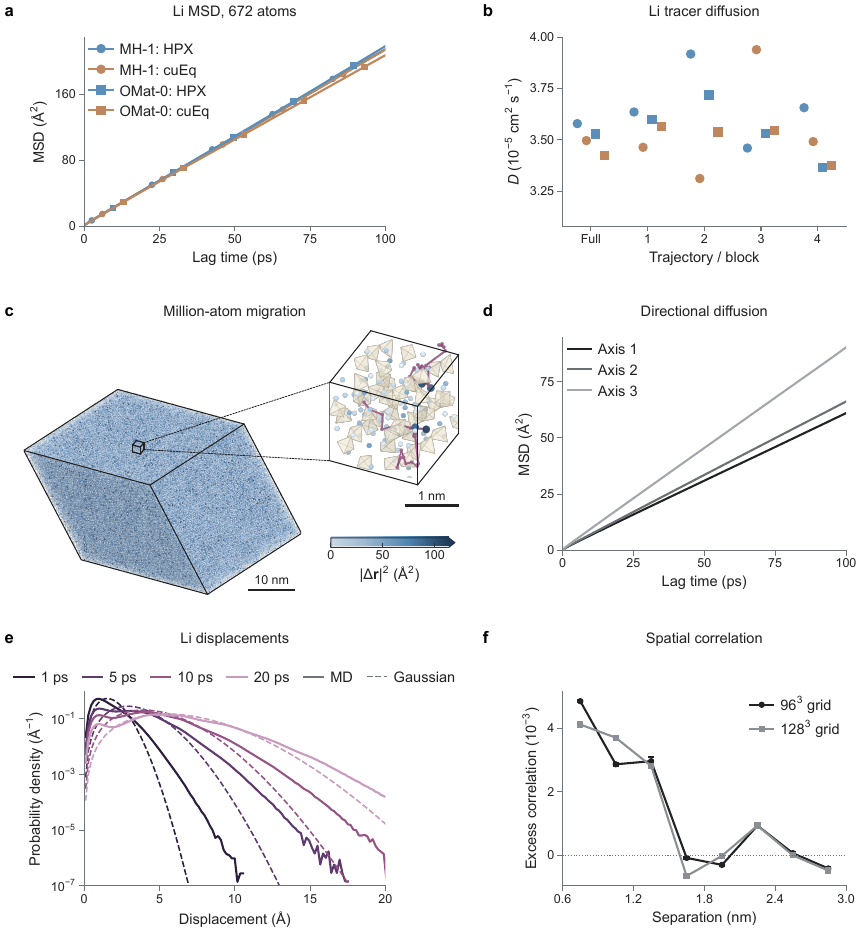}
\caption{Li transport in paired $500$\,ps simulations and a million-atom trajectory, all at $800$\,K with $1$\,fs steps. \textbf{a},\textbf{b}, Li mean-squared displacement (MSD) and tracer diffusivity for MH-1 and OMat-0 in $672$-atom cells, with one trajectory per backend from a shared checkpoint and initial state. Diffusivities are fitted to the full analysis interval and to four $100$\,ps blocks. \textbf{c}--\textbf{f}, Complete fine-tuned MH-1 with $1{,}161{,}216$ atoms over $100$\,ps. \textbf{c}, Li ions at $50$\,ps, colored by squared displacement over the following $10$\,ps, with framework atoms omitted and the color scale saturated at the $99$th percentile. The inset enlarges a $1.8$\,nm cube with its P--S tetrahedra and traces the $50$--$60$\,ps paths of Li ions with squared displacements above $91$\,\AA$^2$. \textbf{d}, MSDs along the three principal diffusion axes. \textbf{e}, Displacement-length densities from MD and from Gaussian references with matched means and full covariances. \textbf{f}, Excess normalized $10$\,ps mobility covariance relative to shuffling among replicas of the same initial atom. Error bars show one standard deviation across three permutation curves. \suppmethodsref{SI-sec:lips-md-transport} and~\ref{SI-sec:lips-million-md} describe the analyses.}
\label{fig:lips-foundation-md}
\label{fig:lips-million-transport}
\end{figure}

We obtained Li tracer diffusivities from the slope of the mean-squared displacement (MSD)~\cite{refTransport} over lag times of $10$--$50$\,ps, after removing the drift of the P/S framework and the first $10$\,ps of production (Fig.~\ref{fig:lips-foundation-md}a,b). For MH-1, HPX and MACE-cuEq gave $3.58\times10^{-5}$ and $3.50\times10^{-5}$\,cm$^2$\,s$^{-1}$, and for OMat-0 they gave $3.53\times10^{-5}$ and $3.42\times10^{-5}$\,cm$^2$\,s$^{-1}$. These differences, $0.8$ and $1.0\times10^{-6}$\,cm$^2$\,s$^{-1}$ or $2.3\%$ and $3.0\%$, were comparable to or smaller than the standard deviations of diffusivities fitted to separate $100$\,ps blocks of each trajectory, $1.9$--$2.7\times10^{-6}$\,cm$^2$\,s$^{-1}$ for MH-1 and $0.9$--$1.5\times10^{-6}$\,cm$^2$\,s$^{-1}$ for OMat-0. Over lags of $10$--$100$\,ps, the MSD curves of the two backends differed by $1.2\%$ and $4.6\%$ in root-mean-square terms (Supplementary Methods~\ref{SI-sec:lips-md-transport} and~\ref{SI-sec:lips-omat-md}). On saved frames from these trajectories with MH-1, the largest absolute force-component errors relative to native FP64 MACE were $2.8\times10^{-6}$\,eV\,\AA$^{-1}$ for HPX and $1.5\times10^{-5}$\,eV\,\AA$^{-1}$ for MACE-cuEq, and with OMat-0 they were $6.4\times10^{-6}$ and $2.2\times10^{-5}$\,eV\,\AA$^{-1}$ (Supplementary Methods~\ref{SI-sec:lips-md-precision} and~\ref{SI-sec:lips-omat-md}). Across $42$ frames from two $20$\,ps NPT trajectories, HPX and native FP64 MACE stress components differed by at most $6.93\times10^{-8}$\,eV\,\AA$^{-3}$ (\mbox{\suppmethodsref{SI-sec:lips-stress-npt}}).

With the complete fine-tuned MH-1 checkpoint, HPX ran $100$\,ps of dynamics for $1{,}161{,}216$ atoms, including $387{,}072$ Li ions, at $800$\,K on four $40$\,GB A100 GPUs with $1$\,fs steps. The production loops sustained $0.315$ million atom-steps\,s$^{-1}$, or $3.69$\,s per timestep, with a largest per-GPU process peak of $36.7$\,GiB. The Li tracer diffusivity of $3.62\times10^{-5}$\,cm$^2$\,s$^{-1}$, fitted over lags of $10$--$30$\,ps, agreed with the $3.58\times10^{-5}$\,cm$^2$\,s$^{-1}$ obtained in the $672$-atom cell over $10$--$50$\,ps, and extending the analyzed interval from $50$ to $100$\,ps changed it by $0.39\%$ (\suppmethodsref{SI-sec:lips-million-md}). Previous simulations of crystalline Li$_7$P$_3$S$_{11}$ at $800$\,K gave Li diffusivities of approximately $3.4\times10^{-5}$\,cm$^2$\,s$^{-1}$ for the $\beta$ phase with a sparse Gaussian process potential~\cite{refHajibabaeiLi} and $4\times10^{-5}$\,cm$^2$\,s$^{-1}$ with a moment tensor potential~\cite{refQiLiDiffusion}.

The million-atom trajectory also resolved anisotropic Li diffusion, non-Gaussian displacements and short-range spatial correlations in Li mobility (Fig.~\ref{fig:lips-million-transport}c--f). The principal diffusivities were $(3.05,3.30,4.50)\times10^{-5}$\,cm$^2$\,s$^{-1}$, with the fastest $1.48\times$ the slowest (Fig.~\ref{fig:lips-million-transport}d). The triclinic Li$_7$P$_3$S$_{11}$ lattice imposes no symmetry relation among the three values, and each $50$\,ps half of the trajectory reproduced them to within $0.71\%$ along the same axes. At lower temperatures, both ab initio and machine-learning molecular dynamics simulations found that Li mean-squared displacements differed along the crystallographic axes~\cite{refHajibabaeiLi,refChuLi}. Standardized by the full displacement covariance, the Li displacements remained non-Gaussian. Their normalized fourth-moment excess $A_4$, an anisotropic form of the non-Gaussian parameter~\cite{refRahman}, fell from $0.51$ at $1$\,ps to $0.16$ at $20$\,ps (Fig.~\ref{fig:lips-million-transport}e and \suppmethodsref{SI-sec:lips-million-md}). At separations of $0.6$--$1.5$\,nm, squared Li displacements over $10$\,ps were more strongly correlated than in a reference that shuffles them among periodic replicas of the same atom (Fig.~\ref{fig:lips-million-transport}f). The pair-weighted mean excess normalized covariance over this range was $3.24\times10^{-3}$ and $3.30\times10^{-3}$ on the $96^3$ and $128^3$ grids and was close to zero at $3.0$--$8.1$\,nm (\suppfigref{SI-fig:lips-million-transport-controls}).

\FloatBarrier

\section{Discussion}

ICTC constructs irreducible Cartesian carriers and all symmetry-allowed couplings directly in $2\ell+1$ independent coordinates. Symmetry-generator constraints supply the pseudotensor couplings that polynomial products alone cannot produce. The savings from removing redundant coordinates compound across the two inputs and the output of each tensor product. At $L_h=L_e=3$, full Cartesian arrays need $2.49\times$ as many output coordinates and $14.7\times$ as many dense coupling coefficients as ICTC (\supptabref{SI-tab:appendix-operator-path-shape-audit}). The corresponding ICTC tensor products were $2.55$--$3.75\times$ faster and used less than half the peak allocated memory (Fig.~\ref{fig:operator-time-memory}a--d).

The comparable performance of optimized Cartesian and spherical tensor products highlights the importance of whole-model execution and differentiation. At $L_h=L_e=3$, a combined forward and backward pass took $11.5$\,ms with HPX and $11.4$\,ms with cuEq. In the complete C64/L2 model, combining permutation-equivalent monomials and reusing intermediate products shortened the training step from $2{,}126$ to $85$\,ms relative to the dense reference contraction (\supptabref{SI-tab:hpx-ablation-operators}). Differentiable radial tables extend the reuse of radial evaluations to training. With identical forward messages, replacing generic double backpropagation with dedicated mixed adjoints allowed training on $64\times$ as many atoms for both C64/L2 and C128/L3 (\supptabref{SI-tab:hpx-adjoint-controls}). Across matched configurations, HPX reached median throughput ratios of $\HPXGridInferMedian{}$ for inference and $\HPXGridTrainMedian{}$ for training over MACE-cuEq, and median peak allocated memory fell by $\HPXGridInferSaved\%$ in inference and $\HPXGridTrainSaved\%$ in training.

Models representing the same potential energy function can follow different optimization trajectories. The orthogonal change of angular basis preserves energies and forces, whereas absorbing normalization factors into trainable channel matrices rescales the derivatives with respect to the stored parameters. Learning rates for training from scratch should therefore account for the model parameterization. During fine-tuning, both backends updated the original MACE parameters and achieved comparable test errors on LiPS-25 and SPICE2. HPX achieved $\HPXFineMHOneSPICESpeedup$--$\HPXFineMHOneLiPSSpeedup\times$ the fine-tuning throughput of MACE-cuEq and exported the fine-tuned models as native MACE checkpoints. In $500$\,ps simulations with these checkpoints, HPX ran $2.37$--$2.69\times$ faster than MACE-cuEq, and the Li diffusivities of the two backends agreed to within $3.0\%$.

At identical LAMMPS loads for the C64 and C128 models, HPX achieved $\HPXMatchedMinSpeedup$--$\HPXMatchedMaxSpeedup\times$ the timestep throughput of MACE-cuEq on one to eight GPUs. On four GPUs, host-assisted paging allowed OMat-0 to complete molecular dynamics timesteps for $275$ million atoms, and the fine-tuned MH-1 model ran $100$\,ps of dynamics for $1.16$ million atoms of Li$_7$P$_3$S$_{11}$. This trajectory gave displacement statistics for $387{,}072$ Li ions. The largest principal diffusivity was $1.48\times$ the smallest. Li displacements remained non-Gaussian after standardization by the full displacement covariance. Squared Li displacements were also correlated at short range relative to a reference that shuffles them among periodic replicas of the same initial atom.

The compact Cartesian construction extends to other symmetry groups. Future work will explore the use of planar $O(2)$ carriers in local edge frames for three-dimensional interatomic potentials and in systems with a distinguished axis. Another direction is to incorporate spinor and pseudotensor features into equivariant models of electronic Hamiltonians~\cite{refNigamHam} through spin-coupled $SU(2)\times C_2$ carriers and non-natural-parity couplings. The computational reuse and differentiation strategies of HPX could carry over to other equivariant architectures with a similar structure.

\FloatBarrier

\section{Methods}\label{sec:methods}

ICTC separates the construction of an irreducible Cartesian representation from the arrays that support model computations. Cartesian polynomials provide the basis and coupling tensors, while the model stores and contracts coefficients in the resulting irreducible space. We first describe the spatial $O(3)$ construction and its compact tensor products, followed by the planar $O(2)$ construction. We then apply the spatial construction to MACE and describe physical tensor reconstruction. The remaining subsections describe HPX execution, its distributed form and the benchmark protocols.

\subsection{Intrinsic Irreducible Cartesian Tensor Carriers}\label{sec:compact-carrier}

Let $P_\ell$ be the space of degree-$\ell$ homogeneous polynomials in the Cartesian position variable $\mathbf r$, with $s_\ell=\dim P_\ell=\binom{\ell+2}{2}$ monomials. A symmetric tensor defines a polynomial by contraction with $\ell$ copies of $\mathbf r$, and its trace corresponds to the Laplacian. For $\ell\ge2$, the Laplacian maps $P_\ell$ onto $P_{\ell-2}$, giving
\begin{equation}
  \begin{aligned}
    H_\ell
    &=\ker(\Delta|_{P_\ell}),\\
    d_\ell
    &=\dim P_\ell-\dim P_{\ell-2}\\
    &=\binom{\ell+2}{2}-\binom{\ell}{2}
    =2\ell+1
  \end{aligned}
  \label{eq:compact-space}
\end{equation}

For $\ell=0$ and $1$, all constant and linear polynomials are harmonic, so $H_0$ has dimension $1$ and $H_1$ has dimension $3$. Rotations preserve $H_\ell$, so features can be propagated entirely within this space. Identifying each irreducible subspace as a Laplacian kernel avoids the numerical block diagonalization~\cite{ref10} of reducible polynomial representations.

To choose coordinates, index the degree-$\ell$ monomials by $\boldsymbol\alpha=(\alpha_1,\alpha_2,\alpha_3)$ with $|\boldsymbol\alpha|=\ell$. Let $L_\ell$ denote the monomial-coordinate Laplacian (the zero map for $\ell=0,1$) and $G_\ell$ the Gram matrix of these monomials under a standard isotropic Gaussian measure. A basis matrix $B_\ell$ is obtained by finding the null space of $L_\ell$ and orthonormalizing it with respect to $G_\ell$:
\begin{equation}
B_\ell\in\mathbb R^{s_\ell\times d_\ell},\qquad
L_\ell B_\ell=0,\qquad B_\ell^T G_\ell B_\ell=I_{d_\ell}.
\label{eq:compact-basis}
\end{equation}

Each column of $B_\ell$ represents one harmonic polynomial. The monomial coefficient vector $\mathbf t_\ell$ of a polynomial in $H_\ell$ and its compact coordinates $c_\ell$
satisfy 
\begin{equation}
  \mathbf t_\ell=B_\ell c_\ell,\qquad
  c_\ell=B_\ell^{T}G_\ell\mathbf t_\ell.
  \label{eq:compact-coordinates}
\end{equation}

The metric fixes normalization, while column ordering and signs fix the coordinate convention. These objects are constructed once for each degree and reused across structures.

The corresponding rotation matrix is obtained by restricting the polynomial rotation action to this basis:
\begin{equation}
D_\ell(R)=B_\ell^T G_\ell\rho_\ell(R)B_\ell,\qquad
(\rho_\ell(R)h)(\mathbf r)=h(R^{-1}\mathbf r).
\label{eq:compact-rotation}
\end{equation}

The matrix $\rho_\ell(R)$ on the right is the monomial-coordinate form of the stated action. The result $D_\ell(R)$ is a $d_\ell\times d_\ell$ orthogonal matrix. Inversion is specified separately by a parity label $p\in\{+1,-1\}$. A feature block is stored as $x^{(\ell,p)}\in\mathbb R^{N\times C\times d_\ell}$, where $N$ is the number of atoms and $C$ the number of channels. For each atom and channel, the stored row transforms as $x^{(\ell,p)}\mapsto x^{(\ell,p)}D_\ell(R)^T$ under a proper rotation and as $x^{(\ell,p)}\mapsto p\,x^{(\ell,p)}$ under inversion. This keeps the angular degree $\ell$, inversion parity $p$ and channel multiplicity distinct.

Edge features are evaluated in the same coordinates. For a unit edge direction $\hat{\mathbf n}$, let $v_\ell(\hat{\mathbf n})$ be the monomial coefficient vector of $(\hat{\mathbf n}\cdot\mathbf r)^\ell$. Then
\begin{equation}
\phi_\ell(\hat{\mathbf n})
=\gamma_\ell v_\ell(\hat{\mathbf n})^T G_\ell B_\ell
\in\mathbb R^{1\times d_\ell}.
\label{eq:compact-edge}
\end{equation}

The degree-dependent scalar $\gamma_\ell$ sets the chosen harmonic normalization. Projection and normalization are fixed algebraic operations. Only the direction varies from edge to edge. The resulting edge block has natural parity $(-1)^\ell$. Radial functions supply the distance dependence separately.

The Gaussian inner product, projector and edge-normalization derivations are collected in \suppmethodsref{SI-app:ictc-derivations}. The next subsection constructs the operators acting directly on these compact coordinates.

\subsection{Tensor Products in Compact Coordinates}\label{sec:compact-products}

A tensor product combines two feature blocks into an output block with specified degree and parity. For one channel pair, write the input coordinates as $a_u$ and $b_v$. Its angular operation is
\begin{equation}
z_w=\sum_{u=1}^{d_{\ell_1}}\sum_{v=1}^{d_{\ell_2}}
C^{\ell_3}_{\ell_1,\ell_2}(u,v,w)\,a_u b_v,
\qquad w=1,\ldots,d_{\ell_3}.
\label{eq:compact-product}
\end{equation}

The lower angular labels $\ell_1,\ell_2$ identify the inputs, and the upper label $\ell_3$ identifies the output. The indices $u,v,w$ enumerate components within those carriers. The two sums in Eq.~\eqref{eq:compact-product} contract the input indices. Channel mixing and radial weights combine or scale these angular paths without changing their component dimensions.

Allowed rotation paths obey $|\ell_1-\ell_2|\le\ell_3\le\ell_1+\ell_2$. For $O(3)$, their parity labels additionally satisfy $p_3=p_1p_2$. Each allowed triple of ordinary $SO(3)$ irreducible representations has one independent coupling~\cite{ref28}, up to normalization. ICTC constructs its coefficients in the chosen Cartesian harmonic basis through two complementary routes.

For the polynomial route, set $L=\ell_1+\ell_2$ and multiply the input harmonic basis polynomials. The Fischer decomposition~\cite{refFischer} expresses the resulting polynomial uniquely as
\begin{equation}
h_{\ell_1,u}h_{\ell_2,v}
=\sum_{q=0}^{\lfloor L/2\rfloor}r^{2q}h^{[u,v]}_{L-2q},
\qquad h^{[u,v]}_{L-2q}\in H_{L-2q},
\quad r^2=\mathbf r\cdot\mathbf r.
\label{eq:compact-fischer}
\end{equation}

Here $h_{\ell,u}$ is the polynomial represented by column $u$ of $B_\ell$. The bracketed superscripts merely identify which input pair produced a harmonic factor. Selecting the factor of degree $\ell_3$ yields the corresponding coupling coefficients. In matrix form,
\begin{equation}
C^{\ell_3}_{\ell_1,\ell_2}(u,v,w)
=e_w^T P_{L\to\ell_3}M_{\ell_1,\ell_2}
\bigl(B_{\ell_1}e_u\otimes B_{\ell_2}e_v\bigr).
\label{eq:compact-coupling-construction}
\end{equation}

The vectors $e_u,e_v,e_w$ are coordinate unit vectors in their respective compact spaces. The multiplication matrix $M_{\ell_1,\ell_2}$ maps a pair of monomial vectors into $P_L$, and $P_{L\to\ell_3}$ extracts the $d_{\ell_3}$ coefficients of the requested harmonic factor. The extractor is computed by a linear solve in the Fischer basis. This gives a direct Cartesian construction for paths with $\ell_1+\ell_2+\ell_3$ even.

The remaining paths are obtained from the rotation generators. Let $J_{\ell,\mu}$ be the matrix generating infinitesimal rotations about axis $\mu\in\{x,y,z\}$ in $H_\ell$. For a coupling written as a matrix $T:\mathbb R^{d_{\ell_1}d_{\ell_2}}\to\mathbb R^{d_{\ell_3}}$, solve
\begin{equation}
J_{\ell_3,\mu}T
=T\bigl(J_{\ell_1,\mu}\otimes I_{d_{\ell_2}}
+I_{d_{\ell_1}}\otimes J_{\ell_2,\mu}\bigr),
\qquad \mu=x,y,z.
\label{eq:compact-generator}
\end{equation}

Both sides have shape $d_{\ell_3}\times(d_{\ell_1}d_{\ell_2})$. Stacking these linear constraints and taking their null space~\cite{refEMLP} produces all rotation-equivariant couplings for the requested path. Reshaping $T$ with $C^{\ell_3}_{\ell_1,\ell_2}(u,v,w)=e_w^TT(e_u\otimes e_v)$ gives the coefficient tensor in Eq.~\eqref{eq:compact-product}. The parity selection rule then specifies the permitted $O(3)$ copies. This route includes the non-natural-parity couplings, such as the cross product of two polar vectors, that symmetric polynomial multiplication does not generate.

Each coupling path is determined up to a scalar factor, so its normalization and sign are fixed after construction. New models use a fixed convention, and converted models adopt the convention of the source checkpoint. Polynomial multiplication shows the Cartesian origin of each coupling, and the generator identity verifies its transformation law. Explicit projector matrices, vectorization conventions and the proof of the generator criterion are given in \suppmethodsref{SI-app:ictc-derivations}.

\begingroup\clubpenalty=10000
EMLP~\cite{refEMLP} and lie-nn~\cite{ref10} solve generator constraints on full tensor representations or on tabulated spherical-harmonic bases. ICTC imposes them directly on the constructed compact carriers, so each solve has only $d_{\ell_1}d_{\ell_2}d_{\ell_3}$ unknowns. With continuous and discrete generators, the same route yields coupling bases for other reductive Lie groups, as the spin-coupled $SU(2)\times C_2$ prototype in \suppmethodsref{SI-app:spin-carriers} illustrates.
\par\endgroup

\subsection{Planar \texorpdfstring{$O(2)$}{O(2)}
Carriers and Tensor Products}
\label{sec:planar-o2}

The planar $O(2)$ carriers~\cite{refE2Steerable} follow the
same polynomial construction in two Cartesian variables.
A rank-$m$ planar array contains $2^m$ entries, while its
symmetric monomial space has dimension $m+1$.
For $m>0$, the harmonic subspace is two-dimensional,
giving the dimension chain $2^m\to m+1\to2$.
Let $\boldsymbol p_m(\boldsymbol r)$ collect the degree-$m$
monomials in $\boldsymbol r=(x,y)^{T}$, and let
$G_m$ be their Gaussian Gram matrix. Gaussian normalization
of the real and imaginary coefficient columns of $(x+iy)^m$
gives
\begin{equation}
\begin{aligned}
H_m^{(2)}
&=\operatorname{span}
\{\operatorname{Re}(x+iy)^m,\operatorname{Im}(x+iy)^m\},\\
B_m&\in\mathbb R^{(m+1)\times2},
\qquad B_m^{T}G_mB_m=I_2,\\
\boldsymbol h_m(\boldsymbol r)
&=B_m^{T}\boldsymbol p_m(\boldsymbol r).
\end{aligned}
\label{eq:o2-harmonic-carrier}
\end{equation}

A compact coefficient vector $c\in\mathbb R^2$ reconstructs
the polynomial $\boldsymbol p_m^{T}B_mc$.

In this real--imaginary basis, the column features satisfy
$\boldsymbol h_m(g\boldsymbol r)
=\rho_m(g)\boldsymbol h_m(\boldsymbol r)$.
For a counterclockwise rotation $R_\theta$ and the reflection
$\sigma:(x,y)\mapsto(x,-y)$,
\begin{equation}
\begin{aligned}
\rho_m(R_\theta)
&=
\begin{pmatrix}
\cos(m\theta)&-\sin(m\theta)\\
\sin(m\theta)&\cos(m\theta)
\end{pmatrix},\\
\rho_m(\sigma)
&=\operatorname{diag}(1,-1).
\end{aligned}
\label{eq:o2-group-action}
\end{equation}

The two scalar carriers have
$\rho_{0^+}(g)=1$ and $\rho_{0^-}(g)=\det g$.
Thus carrier labels are
$\lambda\in\{0^+,0^-,1,2,\ldots\}$, with
$d_{0^+}=d_{0^-}=1$ and $d_m=2$ for $m>0$.
A row-stored feature transforms as
$x^{(\lambda)}\mapsto
x^{(\lambda)}\rho_\lambda(g)^{T}$,
consistent with the spatial feature convention.

Two positive input frequencies couple to their sum and
absolute difference. Equal frequencies give both scalar
branches at zero frequency. Polynomial multiplication and
Fischer extraction construct the frequency and even-scalar
couplings, while antisymmetric products supply the odd-scalar
branch. These couplings enter the compact contraction in
Eq.~\eqref{eq:compact-product}, with angular labels replaced
by $\lambda_i$ and dimensions by $d_{\lambda_i}$.
For
$V_1\otimes V_1=V_{0^+}\oplus V_{0^-}\oplus V_2$,
inputs $\boldsymbol a=(a_x,a_y)^{T}$ and
$\boldsymbol b=(b_x,b_y)^{T}$ give the normalized
outputs
\begin{equation}
\begin{aligned}
s&=\frac{a_xb_x+a_yb_y}{\sqrt2},\\
\omega&=\frac{a_xb_y-a_yb_x}{\sqrt2},\\
\boldsymbol t
&=\frac{1}{\sqrt2}
\begin{pmatrix}
a_xb_x-a_yb_y\\
a_xb_y+a_yb_x
\end{pmatrix}.
\end{aligned}
\label{eq:o2-vector-product}
\end{equation}

These trace, antisymmetric and symmetric traceless
coordinates reconstruct the full planar rank-two tensor.
Explicit basis coefficients, extractor systems,
normalization conventions and validation records are
given in \suppmethodsref{SI-app:o2-carriers}.

\subsection{Application in MACE}\label{sec:mace-utilization}

In MACE~\cite{ref1,refDesignSpace}, the spatial $O(3)$ construction supplies the angular coordinates for edge attributes, node features, tensor products and higher-body contractions built from ACE~\cite{refACEOriginal}
polynomial features.
Scalar embeddings, radial functions, aggregation and scalar readout are unchanged. For an existing checkpoint, the conversion also preserves the source implementation's component ordering, harmonic normalization and path convention.

Let $Y_\ell$ be the row of real spherical harmonics of the source model, normalized consistently with $\phi_\ell$. The fixed orthogonal bridge is defined by
\begin{equation}
\phi_\ell(\hat{\mathbf n})Q_\ell=Y_\ell(\hat{\mathbf n}),
\qquad Q_\ell^TQ_\ell=I_{d_\ell}.
\label{eq:compact-bridge}
\end{equation}

Such a $Q_\ell$ exists because the Gaussian inner product is rotation invariant, so $\phi_\ell$ and $Y_\ell$ are orthonormal bases of the same irreducible space under proportional inner products. Thus a row of ICTC feature coordinates becomes a spherical row by right multiplication with $Q_\ell$, and the inverse is right multiplication by $Q_\ell^T$. Libraries such as sphericart~\cite{refSphericart} evaluate real spherical harmonics as Cartesian polynomials, and $Q_\ell$ is the orthogonal change between the two polynomial bases. The bridge depends on the two bases and their conventions. It is constructed once, independently of the training data and learned parameters.

For a feature matrix $x^{(\ell)}\in\mathbb R^{C_{\mathrm{in}}\times d_\ell}$ at one atom, let $A^{(\ell)}\in\mathbb R^{C_{\mathrm{out}}\times C_{\mathrm{in}}}$ be its effective channel-mixing matrix. Channel mixing acts on the left and the angular bridge on the right:
\begin{equation}
\bigl(A^{(\ell)}x^{(\ell)}\bigr)Q_\ell
=A^{(\ell)}\bigl(x^{(\ell)}Q_\ell\bigr).
\label{eq:compact-associativity}
\end{equation}

Channel mixing and the angular change of basis therefore commute. When two implementations normalize their raw weights differently, conversion reproduces the same effective channel map in the target convention, and the optimizer acts on the target parameters.

For a higher-body contraction, let $U$ denote the source angular tensor and $M_U$ its contraction map, including learned path weights. If $x$ collects the input feature blocks, the corresponding ICTC contraction is
\begin{equation}
f_{\mathrm{ICTC}}(x)=M_U(xQ_{\mathrm{in}})Q_{\mathrm{out}}^T.
\label{eq:compact-mace-contraction}
\end{equation}

Here $Q_{\mathrm{in}}$ and $Q_{\mathrm{out}}$ collect the degree-wise bridges for their respective feature blocks. The notation $xQ_{\mathrm{in}}$ means that each input block is transformed on its angular axis before contraction. We call this operation bridge-U contraction. Equivalently, the bridge can be folded into every input and output index of $U$ when the operator is constructed. Both forms give the same compact angular map with the source normalization and path weights.

Applying these rules at each representation boundary preserves the scalar function of a supported checkpoint:
\begin{equation}
E_{\mathrm{ICTC}}(Z,\mathbf R)=E_{\mathrm{sph}}(Z,\mathbf R),
\qquad
\mathbf F_{\mathrm{ICTC}}
=-\nabla_{\mathbf R}E_{\mathrm{ICTC}}
=\mathbf F_{\mathrm{sph}}.
\label{eq:compact-energy-force}
\end{equation}

Here $Z$ denotes the atomic numbers and $\mathbf R$ the atomic coordinates, distinct from the rotation matrix $R$ in Eq.~\eqref{eq:compact-rotation}. The force identity holds where the common energy and graph construction are differentiable. The conversion tests use the same graph and coordinate ordering. With radial tables enabled, HPX evaluates and differentiates Hermite tables of the radial network in Eq.~\eqref{eq:hpx-radial-polynomial}.

A model trained directly in ICTC uses the generated compact couplings in every layer with one convention. Converted checkpoints compute the same function as their source and test the compact representation, and models trained from scratch test its optimization. \suppmethodsref{SI-app:mace-conversion} records the edge-message and product-basis transformations, parameter-transfer rules and supported architecture scope.

\subsection{Physical Tensor Reconstruction}\label{sec:physical-readout}

Equivariant models such as PaiNN~\cite{refPaiNN} predict tensorial properties such as dipoles and polarizabilities~\cite{refTensorML}. The compact coordinates also provide a direct route back to Cartesian physical tensors. Let $c_{i,k}^{(\ell)}$ be the coefficients produced by an equivariant readout at atom $i$, with the natural parity $(-1)^\ell$ of a polar rank-$\ell$ tensor. The fixed reconstruction tensor $\mathcal B^{(\ell)}$ maps these coefficients to
\begin{equation}
\mathcal T^{(\ell)}_{i;a_1\cdots a_\ell}
=\sum_{k=1}^{d_\ell}
\mathcal B^{(\ell)}_{a_1\cdots a_\ell;k}\,c_{i,k}^{(\ell)},
\qquad a_1,\ldots,a_\ell\in\{x,y,z\}.
\label{eq:compact-tensor-readout}
\end{equation}

The index $i$ labels the atom, $k$ the compact component and $a_1,\ldots,a_\ell$ the Cartesian tensor axes. The columns of $\mathcal B^{(\ell)}$ are the symmetric traceless tensors corresponding to the basis polynomials in $B_\ell$, with any chosen physical readout normalization included. Thus the same stored coefficients serve both compact internal operations and the reconstruction of an explicit Cartesian observable at the output.

Degree zero gives a scalar, degree one gives a dipole, and degree two gives the symmetric traceless anisotropic part of a polarizability tensor. A general symmetric rank-two tensor decomposes into scalar and degree-two parts:
\begin{equation}
\alpha_{i,ab}=\alpha_i^{\mathrm{iso}}\delta_{ab}
+\alpha^{\mathrm{aniso}}_{i,ab},\qquad
\sum_{a\in\{x,y,z\}}\alpha^{\mathrm{aniso}}_{i,aa}=0.
\label{eq:compact-polarizability-decomposition}
\end{equation}

Here $a,b$ are Cartesian axes, and $\alpha_i^{\mathrm{iso}}=\mathrm{tr}(\alpha_i)/3$. The five anisotropic components are represented by the $\ell=2$ carrier. Coefficients with the non-natural parity $-(-1)^\ell$ pass through the same $\mathcal B^{(\ell)}$ and give rank-$\ell$ pseudotensors, which acquire an extra sign under inversion. At degree one these are axial vectors, such as the pseudovector component of p--p Hamiltonian blocks, equivalent to the antisymmetric rank-two tensor $\epsilon_{abc}v_c$.

\paragraph*{Construction workflow.}
Algorithm~\ref{alg:ictc-workflow} collects the carrier construction, cached coupling maps and compact computations described above for the spatial, planar and spin-coupled families.

\begin{algorithm}[H]
\caption{ICTC construction and compact computation across carrier families}
\label{alg:ictc-workflow}
\footnotesize
\textbf{Input.} Carrier family and labels, coupling paths, model weights and geometry/features.\newline
\textbf{Output.} Cached carrier bases, actions and couplings, together with compact output features.
Spatial carrier dimensions are $d_\ell=2\ell+1$ for $O(3)$ and $d_m=2$ for $O(2)$ with $m>0$. Spin sectors have $d_r=2j+1$.
\par\vspace{0.4em}
\begingroup
\renewcommand{\arraystretch}{1.08}
\begin{tabularx}{\linewidth}{@{}>{\centering\arraybackslash}p{1.85em}>{\raggedright\arraybackslash}X>{\raggedright\arraybackslash}p{0.25\linewidth}@{}}
\toprule
Step & Operation & Space dimension / shape\\
\midrule
\multicolumn{3}{@{}l}{\textbf{A. Construction}\quad Once per representation configuration}\\
1 & Select the ambient spaces and retained carrier labels:\newline
$\displaystyle P_a^{(n)}=\operatorname{span}\{\boldsymbol x^\alpha:|\alpha|=a\},\quad n=2,3.$\newline
Spin: $H_\ell\otimes V_S$, with $j=|\ell-S|,\ldots,\ell+S$.
& Spatial: $s_\ell=\binom{\ell+2}{2}$\newline or $m+1$\newline Spin: $D_r=(2\ell+1)(2S+1)$\\
2 & Construct orthonormal basis columns:\newline
$\displaystyle\begin{aligned}
&\text{Spatial: }U_a=\operatorname{null}(L_a),\\[-1pt]
&B_a=U_a(U_a^\top G_aU_a)^{-1/2}.\\
&\text{Spin: }K_\nu=J_\nu^{(\ell)}\otimes I+I\otimes S_\nu,\\[-1pt]
&\Omega=-\sum_\nu K_\nu^2,\quad E_r=\operatorname{orth}(\ker(\Omega-j(j+1)I)).
\end{aligned}$
& $B_\ell:\ s_\ell\times d_\ell$\newline $B_m:\ (m+1)\times2$\newline $E_r:\ D_r\times d_r$\\
3 & Restrict generators and cache harmonic maps $\phi_a$ and discrete actions $D_r(s)$:\newline
$\displaystyle\begin{aligned}
J_\nu^{(r)}&=B_a^\top G_a A_{a,\nu}B_a&&\text{(spatial)},\\
J_\nu^{(r)}&=E_r^\dagger K_\nu E_r&&\text{(spin)}.
\end{aligned}$
& $J_\nu^{(r)},D_r(s):\ d_r\times d_r$\newline $\phi_a:\ \text{output }d_a$\\
4 & Build allowed paths $q=(r_1,r_2;r_3)$ by polynomial multiplication and Fischer extraction where applicable, or solve\newline
$\displaystyle\begin{aligned}
J_{3,\nu}T&=T(J_{1,\nu}\otimes I+I\otimes J_{2,\nu}),\\
D_{r_3}(s)T&=T(D_{r_1}(s)\otimes D_{r_2}(s)).
\end{aligned}$\newline
Normalize, fix signs and cache $C^q(u,v,w)=T_{w,(u,v)}$.
& $T:\ d_{r_3}\times(d_{r_1}d_{r_2})$\newline $C^q:\ d_{r_1}\times d_{r_2}\times d_{r_3}$\\
\midrule
\multicolumn{3}{@{}l}{\textbf{B. Compact computation}\quad Reuse the constructed carriers and couplings}\\
5 & Evaluate geometric maps or project spatial--spin inputs:\newline
$\displaystyle e_{ij}^a=\phi_a(\widehat{\boldsymbol d}_{ij}),\qquad x^{(r)}=E_r^\dagger f.$\newline
Store and propagate node features in compact carrier coordinates.
& Spatial edge blocks:\newline $E\times d_a$\newline Node blocks: $N\times C\times d_r$\\
6 & For each path $q=(r_1,r_2;r_3)$ and input-channel pair $\kappa=(c_1,c_2)$, contract\newline
$\displaystyle z^q_{\kappa,w}=\sum_{u=1}^{d_{r_1}}\sum_{v=1}^{d_{r_2}}C^q(u,v,w)\,a_{c_1,u}b_{c_2,v}.$
& $a_{c_1}:\ d_{r_1}$\newline $b_{c_2}:\ d_{r_2}$\newline $z^q_\kappa:\ d_{r_3}$\\
7 & Apply path/channel weights. For graph messages, aggregate\newline
$\displaystyle y_{i,c,w}^{(r_3)}=\sum_{j\in\mathcal N(i)}\sum_{q,\kappa}W^q_{c\kappa}(d_{ij})\,z^q_{ij,\kappa,w}.$\newline
Node-wise products combine $z^q_{i,\kappa,w}$ with constant $W^q$, without the neighbor sum.
& Output feature block:\newline $N\times C_{\mathrm{out}}\times d_{r_3}$\\
\bottomrule
\end{tabularx}
\endgroup
\par\vspace{0.3em}
\textit{Notation.} Spatial degree $a$ denotes $\ell$ in three variables or $m>0$ in two. The matrices $L_a,G_a,A_{a,\nu}$ are the monomial Laplacian, Gaussian Gram matrix and continuous generators. The operation $\operatorname{null}$ returns basis columns. Spin generators are anti-Hermitian, $\operatorname{orth}$ gives orthonormal columns and $\dagger$ denotes conjugate transpose. Labels are $r=(\ell,p)$ for $O(3)$, $r\in\{0^+,0^-,1,2,\ldots\}$ for $O(2)$ and $r=(\ell,S,j,p)$ for spin coupling, with inversion parity $p=\pm1$. Planar $0^+$ is the constant carrier, and $0^-$ is the sign carrier, with $D_{0^-}(s)=\det s$. Both scalars have $d_r=1$ and zero continuous generators. The index $\nu$ runs over continuous generators and $s$ over discrete generators, with $J_{k,\nu}=J_\nu^{(r_k)}$. For $O(3)$, $p_3=p_1p_2$. Each $q$ identifies a coupling, including its multiplicity index when needed. Step~7 sums over paths with the specified output $r_3$.
\par
$N,E$ count nodes and directed edges, and $C,C_{\mathrm{out}}$ count channels. Here $\boldsymbol d_{ij}$ is an edge vector and $d_{ij}=\|\boldsymbol d_{ij}\|$. Spatial features are real, and spin features may be complex. Operator-valued targets are expressed in row $\otimes$ column$^*$ coordinates. Spatial, planar and spin construction details are in Supplementary Methods~\ref{SI-app:ictc-derivations}, \ref{SI-app:o2-carriers} and~\ref{SI-app:spin-carriers}.
\end{algorithm}

\subsection{HPX Execution and Differentiation}\label{sec:hpx-execution}

\paragraph*{Generated operators and half-bond messages.}
HPX specializes the fixed angular coupling tensors and their first and mixed derivative contractions for the model's channel and angular dimensions. Tensor products fuse angular contraction with message accumulation. Graph connectivity, positions, periodic shifts and atom count remain runtime inputs. In half-bond execution, HPX stores one displacement $\boldsymbol d_{ij}=\mathbf R_j-\mathbf R_i+s_{ij}H$ per pair of reverse graph edges and evaluates both directed messages. A half neighbor list in classical force fields evaluates one pair interaction for both atoms~\cite{refAllenTildesley}. Here the two directed messages differ because each carries the features of its source atom, so the pair shares only its geometry. The identity $\phi_\ell(-\widehat{\boldsymbol d})=(-1)^\ell\phi_\ell(\widehat{\boldsymbol d})$ supplies the reverse angular feature. A half-bond message evaluates both receiving endpoints with their own node features, species weights and radial factors. The direct first-layer schedule applies the same half-bond contraction to embedded scalar inputs. Species-dependent linear maps are packed into bounded batches of matrix multiplications.

\paragraph*{Symmetric contractions.}
HPX sums the coupling coefficients of monomials that differ only by a permutation of feature indices. It selects a linearly independent set of coupling paths and projects the original trainable weights onto this basis for each element and channel. Atoms of the same element share the projected coefficients, avoiding dense coefficient tensors for each atom. Cubic terms reuse quadratic intermediates across coupling paths.

\paragraph*{Differentiable radial tables.}
HPX keeps its radial tables differentiable in the network parameters, so training also runs through them. Tabulated pair functions in classical simulation~\cite{refAllenTildesley} and the radial tables of the atomic cluster expansion in PACE~\cite{refPACE} are fixed after fitting and serve evaluation only.
Radial tables replace the radial network on each interval by a polynomial. On an interval with center $r_q$ and half-width $h_q$, the table takes the form
\begin{equation}
\widehat w_\theta(r)=\sum_{k=0}^{d}a_{qk}(\theta)s^k,
\qquad s=(r-r_q)/h_q.
\label{eq:hpx-radial-polynomial}
\end{equation}

Endpoint network values and radial derivatives determine the Hermite interpolation~\cite{refHermite} coefficients. Frozen inference prepares them once, whereas training rebuilds the live coefficients from the current model parameters at every forward call. Consequently,
\begin{equation}
\partial_\theta\widehat w_\theta
=\sum_{k=0}^{d}(\partial_\theta a_{qk})s^k,
\qquad
\partial_\theta\partial_r\widehat w_\theta
=h_q^{-1}\sum_{k=1}^{d}k(\partial_\theta a_{qk})s^{k-1}.
\label{eq:hpx-radial-mixed}
\end{equation}

The coefficient pullback trains the original radial parameters through the interpolated function and its force derivatives. Tables are prepared on $[r_{\min},r_{\mathrm c}]$ with a user-selected constant $0<r_{\min}<r_{\mathrm c}$, fixed when preparing the execution plan. Matching endpoint values and slopes gives $C^1$ cubic pieces for frozen inference, and matching curvature as well gives $C^2$ quintic pieces for training across internal knots. Radial contributions vanish for $r\ge r_{\mathrm c}$, and a configuration containing a bond below $r_{\min}$ falls back to the original radial network for that call. Forces and mixed pullbacks differentiate the selected route's energy within each fixed-route region. \suppmethodsref{SI-sec:hpx-numerical-paths} lists the lower bound, interval settings and radial route of each experiment, and \suppmethodsref{SI-sec:hpx-rmin-sensitivity} reports the effect of $r_{\min}$.

\paragraph*{Joint mixed adjoints and tensor lifetimes.}
For an energy--force loss, the parameter gradient is
\begin{equation}
\nabla_\theta\mathcal L
= (\partial_\theta E)^T\bar E
+ (\partial_\theta\mathbf F)^T\bar{\mathbf F},
\qquad \bar E=\partial_E\mathcal L,\quad
\bar{\mathbf F}=\partial_{\mathbf F}\mathcal L.
\label{eq:hpx-joint-adjoint}
\end{equation}

We call the local evaluation of these two terms the joint mixed adjoint. Adjoints and cotangents denote reverse-mode sensitivities in automatic differentiation, and a pullback maps the cotangent of an output to the cotangents of its inputs. Let $M(z,A)$ denote a message contraction with geometric and feature inputs $z$ and live radial coefficients $A$. Its first adjoint is $(D_zM)^Tv$. During force-loss backward, a cotangent $t$ to this adjoint produces the tangent $D_zM\,t$. With direct output cotangent $a$, the shared parameter and input pullbacks are obtained from
\begin{equation}
\Psi=a^T M(z,A)+v^T D_zM(z,A)t,
\qquad
(\bar z,\bar A)=\partial_{(z,A)}\Psi,
\label{eq:hpx-local-mixed-pullback}
\end{equation}
holding the incoming seeds $a,v,t$ fixed. Joint kernels consume these seeds together, reuse angular factors and projected cotangents, and return $\bar A$ through the live coefficient graph to the original radial weights. Generated symmetric contractions provide the corresponding first and mixed pullbacks for node updates. These dedicated adjoint kernels replace generic double backpropagation through the forward messages.

\begin{algorithm}[p]
\caption{Dynamic HPX energy, force and force-loss execution}
\label{alg:hpx-execution}
\footnotesize
\textbf{Input.} Model parameters $\theta=(\theta_r,\vartheta)$, positions $\mathbf R$, species $Z$, cell $H$, current neighbor graph $\mathcal E$ and execution mode. Training also supplies a loss $\mathcal L$ and optimizer state $\sigma$.\newline
\textbf{Output.} Energy $E$ and forces $\mathbf F$, with updated $(\theta,\sigma)$ in training.
\par\vspace{0.4em}
\begingroup
\renewcommand{\arraystretch}{1.08}
\begin{tabularx}{\linewidth}{@{}>{\centering\arraybackslash}p{1.85em}>{\raggedright\arraybackslash}X@{}}
\toprule
Step & Operation and retained state\\
\midrule
1 & Cache compact couplings and kernel plans. Index the current graph:\newline
$\displaystyle\begin{aligned}
\mathcal E^+&\gets\operatorname{Rep}(\mathcal E/\!\sim),\qquad (i,j,s)\sim(j,i,-s),\\
\mathsf B_{b,:}&=e_j^T-e_i^T,\quad b=(i,j,s)\in\mathcal E^+,\qquad
\mathcal P_{\rm topo}\gets\operatorname{CSR}(\mathcal E^+).
\end{aligned}$\newline
Retain $\mathcal P_{\rm topo}$ while connectivity is unchanged and rebuild it after a topology change.\\
2 & Evaluate pair geometry and select frozen, live-table or direct radial evaluation:\newline
$\displaystyle \boldsymbol d_b=\mathbf R_j-\mathbf R_i+s_bH,\quad r_b=\|\boldsymbol d_b\|,\quad
\phi_{\ell,b}^{\pm}=\phi_\ell(\pm\boldsymbol d_b/r_b),\quad
\phi_{\ell,b}^-=(-1)^\ell\phi_{\ell,b}^+.$\newline
$\displaystyle
A=\begin{cases}
A^0,&\text{frozen inference},\\
\mathcal H(J_{\theta_r}),&\text{live-table training},
\end{cases}\qquad
g_b=\begin{cases}
\sum_{a=0}^{d}A_{q(b),a}\xi_b^a,&\text{table},\\
w_{\theta_r}(r_b),&\text{direct}.
\end{cases}$\newline
Rebuild live coefficients each forward. Retain pair geometry and the route's coefficient rows or radial activations.\\
3 & Initialize $h_i^{(0)}=\operatorname{Embed}_\theta(Z_i)$, propagate $k=0,\ldots,D-1$, then sum all atomic energy contributions:\newline
$\displaystyle\begin{aligned}
z_i^{(k)}&=P_{\theta,Z_i}^{(k)}h_i^{(k)}+b_{\theta,Z_i}^{(k)},\\
(m_{i\leftarrow j}^{(k)},m_{j\leftarrow i}^{(k)})
&=\mathcal M_{\theta,b}^{(k)}(z_i^{(k)},z_j^{(k)},g_b,\phi_b^+,\phi_b^-),\\
a_i^{(k)}&=\sum_{j\in\mathcal N(i)}m_{i\leftarrow j}^{(k)},\qquad
h_i^{(k+1)}=\mathcal S_\theta^{(k)}(a_i^{(k)},h_i^{(k)},Z_i),\\
e_{i,k}&=\mathcal R_\theta^{(k)}(h_i^{(k+1)}),\\
E&=\operatorname{Sum}_{64}\{e_{i,\alpha}\}_{i,\alpha}.
\end{aligned}$\newline
Retain layer boundaries $\{h^{(k)}\}_{k=0}^{D}$ and route-specific radial state. Reuse workspace for the active edge chunk, node chunk or output-degree group.\\
4 & Initialize first adjoints and traverse every operation in reverse topological order:\newline
$\displaystyle \lambda_x\gets0,\quad\lambda_E\gets1;\qquad
\text{for }[y=f(z,\eta)]\in\pi^{\rm rev}:\quad
\lambda_z\mathrel{+}=(D_zf)^T\lambda_y.$\newline
$\displaystyle \boldsymbol q_b=\lambda_{\boldsymbol d_b},\qquad
\mathbf F=-\mathsf B^T\boldsymbol q.$\newline
Retain required primal/adjoint state. Inference returns here.\\
5 & Training: seed the force-loss direction and traverse the complete energy graph in forward order:\newline
$\displaystyle \bar E=\partial_E\mathcal L,\quad
\bar{\mathbf F}=\partial_{\mathbf F}\mathcal L,\quad
t_{\boldsymbol d}\gets-\mathsf B\bar{\mathbf F},\quad
t_{\eta_\theta}\gets0,\quad t_c\gets0.$\newline
$\displaystyle \text{for }[y=f(z,\eta)]\in\pi:\qquad
t_y\gets D_zf\,t_z=\sum_{x\in z}(D_xf)t_x.$\newline
Visit geometry, radial, residual, readout and ZBL operations, ending at the FP64 sum.\\
6 & Initialize loss cotangents, then apply joint pullbacks in reverse graph order:\newline
$\displaystyle a_x\gets0,\quad\bar\eta_\theta\gets0,\quad a_E\gets\bar E;\qquad
\text{for }[y=f(z,\eta)]\in\pi^{\rm rev}:$\newline
$\displaystyle\begin{aligned}
\Psi_y&=a_y^Tf(z,\eta)+\lambda_y^T D_zf(z,\eta)t_z,\\
a_z&\mathrel{+}=\partial_z\Psi_y,\qquad
\bar\eta\mathrel{+}=\partial_\eta\Psi_y.
\end{aligned}$\newline
With $a_y,\lambda_y,t_z$ fixed locally, sum all consumer/alias contributions into $a_z$ and the shared bank $\bar\eta_\theta$.\\
7 & Pull active-parameter cotangents back to the model weights:\newline
$\displaystyle
\eta_\theta=\begin{cases}
(\mathcal H(J_{\theta_r}),\vartheta),&\text{table training},\\
(\theta_r,\vartheta),&\text{direct training},
\end{cases}\qquad
g_\theta=(D_\theta\eta_\theta)^T\bar\eta_\theta.$\newline
$\displaystyle (\theta,\sigma)\gets\operatorname{OptStep}(\theta,g_\theta,\sigma).$\newline
Release step-local primal/adjoint state and workspaces while retaining fixed couplings, kernel plans and optimizer state.\\
\bottomrule
\end{tabularx}
\endgroup
\par\vspace{0.3em}
\textit{Notation.} $\pi$ orders every primitive of the complete energy computation from $(\boldsymbol d,\eta_\theta)$ to $E$. The index $\alpha$ runs over all atomic energy contributions, including layer readouts, atomic reference energies and ZBL terms. Here, $z$ lists state arguments, $c$ fixed inputs and $\eta$ local entries of the shared bank. $J_{\theta_r}$ collects the required endpoint values and derivatives, $\mathcal H$ forms coefficients, $\xi_b=(r_b-r_{q(b)})/h_{q(b)}$ and $A^0$ is frozen. CSR denotes compressed sparse row indexing.
\par
The forward direction gives $t_E=\lambda_{\boldsymbol d}^Tt_{\boldsymbol d}$ and $g_\theta=\partial_\theta(\bar E E+t_E)$ at fixed $\bar E,t_{\boldsymbol d}$. Step 6 reuses the complete first adjoints from step 4, with $(a,v,t)=(a_y,\lambda_y,t_z)$ in Eq.~\eqref{eq:hpx-local-mixed-pullback}. All consumer contributions precede the producer's pullback. Tangents are stored or recomputed within the workspace schedule. Radial routes and tensor lifetimes follow \suppmethodsref{SI-sec:hpx-numerical-paths}.
\end{algorithm}

Algorithm~\ref{alg:hpx-execution} specifies the execution order. In resident execution, which evaluates the complete graph in one block, saved layer-boundary features, pair geometry, coefficient rows and incoming adjoints support reverse evaluation. The bounded workspace schedule reconstructs message weights or contraction intermediates when needed and reuses temporary storage across edge chunks, node chunks or output-degree groups. For $D$ layers, $N$ atoms, $E/2$ neighbor pairs and compact angular width $Q$, layer-boundary feature storage scales as $O(DNCQ)$ and graph geometry as $O(E)$. A bank of $K$ radial cells with width $W_r$ requires $O(K(d+1)W_r)$ coefficient storage. The active message workspace is sized for the largest scheduled edge chunk, node chunk or output-degree group. \suppmethodsref{SI-sec:hpx-numerical-paths} details workspace sizes and which tensors are saved or recomputed. In inference, explicit first adjoints traverse the same message, contraction and readout stages. For $\boldsymbol q_{ij}=\partial E/\partial\boldsymbol d_{ij}$, force assembly adds $\boldsymbol q_{ij}$ to $i$ and $-\boldsymbol q_{ij}$ to $j$. Scalar energy terms, including Ziegler--Biersack--Littmark (ZBL) repulsion~\cite{refZBL}, accumulate in FP64.

\paragraph*{Paged inference.}
For a complete cell on one device, HPX uses resident execution when the complete graph fits within the workspace bounds. Otherwise, it partitions atomic readouts among disjoint owner sets $\mathcal O_t$ and reuses the active workspace across pages. For two-layer models, each page contains its owners' complete two-hop dependency graph. Energy and forces are assembled as
\[
E_t=\sum_{i\in\mathcal O_t}e_i,
\qquad E=\sum_t E_t,
\qquad \mathbf F_j=-\sum_t\frac{\partial E_t}{\partial\mathbf R_j}.
\]
For two interaction layers, the first layer updates owners and their one-hop neighbors, and the second updates owners. Atomic energies are counted once, while overlapping halo force contributions accumulate in FP64. Canonical topology and page indices remain on the host. Compatible deeper ordinary models page layer by layer. All pages complete a layer before the next projected feature field is assembled, and reverse boundaries follow the opposite order. This schedule keeps messages, projected features and evaluation-local page geometry on the GPU alongside the global node and output fields. Positions and cells remain live inputs, and topology changes rebuild the page plan. \suppmethodsref{SI-sec:hpx-paged-inference} specifies the schedules and capacity-recording protocol.

\subsection{Distributed HPX Execution and Adjoint Communication}\label{sec:hpx-distributed-execution}

In distributed inference, rank $p$ owns an atom set $\mathcal O_p$ and imports a one-hop halo covering the physical cutoff and neighbor-list skin. It evaluates the atomic energies of its owners, $E_p=\sum_{i\in\mathcal O_p}E_i$, with $E=\sum_p E_p$. Layer exchanges supply the feature dependencies across domains. Paged execution completes each layer's owner pages before its feature exchange and assembles all page cotangents before the corresponding reverse communication. The half-bond force evaluator accumulates derivatives at both edge endpoints, including ghost endpoints. Reverse communication assembles $\mathbf F_i=-\sum_p\partial E_p/\partial\mathbf R_i$ at the owner of atom $i$.

Let $\mathbf h_k$ concatenate the owned feature vectors at layer $k$, let $P_k$ be their block-diagonal node-wise linear projection, and let $\mathbf b_k$ contain any folded species-dependent bias. Let $\mathcal C_{p,k}$ copy the projected owner field into the local and ghost rows required by rank $p$. The forward and reverse schedules are
\begin{equation}
\begin{aligned}
\widetilde{\mathbf z}_{p,k}&=\mathcal C_{p,k}(P_k\mathbf h_k+\mathbf b_k),\\
\overline{\mathbf h}_k
&=P_k^T\sum_p\mathcal C_{p,k}^T\overline{\widetilde{\mathbf z}}_{p,k}
+\overline{\mathbf h}^{\mathrm{local}}_k.
\end{aligned}
\label{eq:hpx-domain-exchange}
\end{equation}

Bars denote adjoints, and the local term contains residual and readout contributions. The same species-dependent affine map acts on an owner and its ghost copies, so projection commutes with the owner-copy operation. HPX therefore projects on owners before exchange and returns projected adjoints before applying the owner's linear transpose. Local residuals use the original owner features. Receiver workspaces hold owner rows, while exchanged fields and force adjoints hold the required ghost entries.

Reverse packets are grouped by destination row. Distinct rows and channels are processed in parallel, with each scalar accumulated in FP64 in the original packet and contribution order. Only ghost rows that relay packets onward and owners receiving multiple packets keep persistent FP64 partial sums. An owner's result is cast to FP32 once after its contributions are collected. Forward packets place two original FP32 bit patterns in each 64-bit word, padding the unused slot for odd widths. MPI transports these words without arithmetic on their contents. Atom migration and changed send lists invalidate communication plans. All execution remains dynamic, with FP64 energy accumulation including ZBL. \suppmethodsref{SI-sec:distributed-hpx-algorithm} gives the exchange identity, storage organization and packet payloads.

\subsection{Benchmark Protocols}\label{sec:benchmark-protocols}

Unless stated otherwise, HPX and MACE-cuEq performance and molecular dynamics comparisons use $40$\,GB A100 GPUs, FP32 neural weights and features, and FP64 scalar-energy accumulation. Execution is dynamic, with CUDA Graph, TF32, automatic mixed precision (AMP) and bfloat16 (BF16) compensation disabled. TF32, AMP and BF16 are disabled to keep FP32 precision in forces and their derivatives. CUDA Graph is disabled because a captured graph fixes tensor shapes, whereas atom, edge and halo counts change between molecular dynamics steps and between benchmark sizes.

An energy-and-force evaluation returns the total energy and all atomic forces. A training step additionally evaluates the energy--force loss, all parameter gradients including force-loss mixed derivatives, an AdamW~\cite{refAdamW} update and gradient clearing. Whole-model benchmarks time evaluations and training steps with GPU-resident coordinate inputs after preparation, compilation and warmup. Graph sizes in Figs.~\ref{fig:hpx-algorithm-ablation}--\ref{fig:hp-cueq-grid-overview} are atom counts at $50$ neighbors per atom, $E/50$ for $E$ directed edges, and Fig.~\ref{fig:hp-a100-core-throughput} reports throughput as $E/(50t)$ for elapsed time $t$. All models in Fig.~\ref{fig:hp-a100-core-throughput} use reciprocal synthetic graphs, with Li/P/S graphs, all $89$ element banks and the checkpoint heads for the foundation models.

PyTorch allocated peaks measure resident tensors and live temporaries, including gradients and optimizer state in training. Sampled NVIDIA Management Library (NVML) process peaks measure GPU memory attributed to the process. Timed peaks cover the measured evaluations or training steps, and full-process peaks also include initialization and warmup. The staged ablations in Fig.~\ref{fig:hpx-algorithm-ablation} and the fine-tuning runs report timed NVML process peaks, and the whole-model scans in Figs.~\ref{fig:hp-a100-core-throughput} and~\ref{fig:hp-cueq-grid-overview} report timed allocated peaks. The element scan, the Symmetrix-XL comparison and all LAMMPS runs, including the molecular dynamics simulations, report full-process NVML peaks. GPU out-of-memory failures are denoted OOM. All training runs and the MACE-cuEq inference controls evaluate the complete graph in one block. HPX inference uses host-assisted paging once a graph exceeds one page, except in the resident HPX references of the Supplementary Information, which also evaluate the complete graph in one block. Algorithm~\ref{alg:hpx-execution} gives the execution order. Supplementary Methods~\ref{SI-sec:hp-wholemodel}, \ref{SI-sec:hp-cueq-grid} and~\ref{SI-sec:hpx-xl-inference} give the repeated-process timing protocols.

Symmetrix-XL~\cite{refSymmetrixXL} evaluates large graphs in tiles that reuse a fixed device workspace while the graph and inter-layer features stay on the GPU. Its tiled mode is the \texttt{capacity} profile with \texttt{allow\_fixed\_workspace}.

Fine-tuning throughput is measured from the shared pretrained weights on the saved minibatches. Each backend runs in two fresh processes with the backend order reversed between trials, prewarms every measured minibatch and restores the initial weights and optimizer state before measurement. The OMat-0 comparison covers all $42$ minibatches of the first LiPS-25 epoch, and the MH-1 comparisons cover the first $30$ minibatches of their plans. Full-validation weighted energy--force mean squared error selects the reported checkpoints.

Distributed LAMMPS benchmarks use strong scaling with a fixed total atom count and weak scaling with a fixed count per GPU. At identical loads, efficiencies are referenced to one GPU, $T_1/(PT_P)$ for strong scaling and $T_1/T_P$ for weak scaling, where $T_P$ is the complete timestep time on $P$ GPUs. At backend-specific reference loads (Fig.~\ref{fig:distributed-scaling}g,h), they are referenced to two GPUs, $2T_2/(PT_P)$ and $T_2/T_P$. The communication ablations hold the half-bond and radial kernels, weights and initial states fixed within each model, and MH-1 keeps its existing receiver layout at stages A0, A1, A3 and A4.

\section*{Data Availability}
The training and test data come from public datasets, including revised MD17~\cite{refrMD17}, liquid water~\cite{refChengWater}, xxMD~\cite{refxxMD}, MD22~\cite{ref40}, MS25~\cite{refMS25}, LiPS-25~\cite{refLiPS25} and SPICE 2.0.1~\cite{refSPICE2}. The pretrained MACE-OMat-0 and MACE-MH-1 checkpoints~\cite{refOMat24,refMaceMH} are distributed by the MACE project~\cite{refMACESoftware}. Records of the earlier ICTC operator and whole-model benchmarks are available on Zenodo (\href{https://doi.org/10.5281/zenodo.23206205}{\nolinkurl{10.5281/zenodo.23206205}}). Source data are provided with this paper. A separate public Zenodo deposit (DOI \href{https://doi.org/10.5281/zenodo.25800153}{\nolinkurl{10.5281/zenodo.25800153}}) contains these source data, timing and memory measurements, training and test records, model checkpoints, molecular dynamics trajectories and run configurations.

\section*{Code Availability}

The source code for \href{https://github.com/Parity-LRX/MACE-ICTC}{MACE-ICTC} and \href{https://github.com/Parity-LRX/MACE-ICTC-HPX}{MACE-ICTC-HPX} is publicly available on GitHub. The Zenodo deposit (DOI \href{https://doi.org/10.5281/zenodo.25800153}{\nolinkurl{10.5281/zenodo.25800153}}) includes the MACE-ICTC-HPX v0.1.0 source release and scripts for benchmarking, training, fine-tuning and molecular dynamics. The archive keys in \supptabref{SI-tab:lips-runtime-map} link the fine-tuning results to the software versions and configurations used in each experiment. Newly authored HPX components are licensed under PolyForm Noncommercial 1.0.0, and incorporated MIT components retain their MIT notices.

\clearpage
\section*{Acknowledgements}

G.-J.X. acknowledges the financial support from the Guangdong Basic and Applied Basic Research Foundation (No.~2024A1515140163). Computational resources were provided by the Songshan Lake HPC Center (SSL-HPC) at Great Bay University and the Dongguan Key Laboratory of Artificial Intelligence Design for Advanced Materials (LAIDAM).

\section*{Author Contributions}

R.L. and B.X. contributed equally to this work. R.L. developed the mathematical formulation, implemented the spatial $O(3)$ ICTC code, designed and implemented HPX, and advised on whole-model compilation for MACE-ICTC. B.X. developed the generated operator kernels, optimized the ICTC implementation and performed the benchmark tests, including the $O(2)$ comparisons. B.X. also performed the molecular dynamics simulations, curated the data, prepared the figures, contributed to interpreting the results, wrote the original draft and revised the manuscript. G.-J.X. provided computational resources, contributed to interpreting the results, and substantially revised the manuscript. All authors reviewed and approved the manuscript.

\section*{Competing Interests}

R.L. serves as the legal representative of Guangzhou Parity Materials Co., Ltd, but the company had no role in the study design, data collection and analysis, decision to publish, or preparation of the manuscript. All other authors declare no competing interests.

\clearpage
\pdfbookmark[0]{Supplementary Information}{Supplement}
\addtocontents{toc}{\protect\setcounter{tocdepth}{2}}
\setcounter{secnumdepth}{3}
\setcounter{section}{0}
\setcounter{subsection}{0}
\setcounter{table}{0}
\setcounter{figure}{0}
\setcounter{algorithm}{0}
\setcounter{equation}{0}
\setcounter{footnote}{0}
\AtBeginEnvironment{table}{\renewcommand{\arraystretch}{1.12}}
\setcounter{tocdepth}{2}
\renewcommand{\topfraction}{0.9}
\renewcommand{\bottomfraction}{0.9}
\renewcommand{\textfraction}{0.1}
\renewcommand{\floatpagefraction}{0.75}
\setcounter{topnumber}{3}
\setcounter{bottomnumber}{2}
\setcounter{totalnumber}{5}
\pretocmd{\subsection}{\FloatBarrier}{}{}
\renewcommand{\thefigure}{\arabic{figure}}
\renewcommand{\figurename}{Supplementary Fig.}
\renewcommand{\tablename}{Supplementary Table}
\renewcommand{\refname}{Supplementary References}
\renewcommand{\thetable}{\arabic{table}}
\renewcommand{\theequation}{\arabic{equation}}
\renewcommand{\thealgorithm}{\arabic{algorithm}}
\renewcommand{\thepage}{\arabic{page}}

\begin{center}
{\LARGE Supplementary Information\par}
\vspace{8pt}
{\large Intrinsic irreducible Cartesian tensor carriers for efficient equivariant machine-learning interatomic potentials\par}
\vspace{12pt}
\begingroup
\renewcommand{\thefootnote}{\fnsymbol{footnote}}
\def\thanks#1{\footnotemark[1]}
\ictcAuthorBlockEn
\endgroup
\end{center}
\begingroup
\renewcommand{\thefootnote}{\fnsymbol{footnote}}
\footnotetext[1]{Corresponding authors: lin2428954396@gmail.com (R.L.), xiagj@gbu.edu.cn (G.-J.X.)}
\endgroup
\setcounter{footnote}{0}
\medskip
\noindent Supporting information for the accompanying article. Figures, tables and equations are numbered independently of the main text. Supplementary Methods and Supplementary Discussion are identified separately. References to the main text are identified explicitly. High Performance Extreme (HPX) denotes the optimized ICTC implementation.

The sections follow the order in which the main text cites them. Part A gives the carrier and coupling derivations, the MACE conversion rules, the planar and spin-coupled extensions, the reproducibility protocols and the operator benchmarks. Part B gives the HPX algorithmic ablations and the whole-model throughput and memory benchmarks. Part C gives the test-accuracy, convergence and foundation-model fine-tuning records. Part D gives the distributed execution benchmarks and the molecular-dynamics records. For physical tensor reconstruction, see main-text Eqs.~\eqref{eq:compact-tensor-readout} and~\eqref{eq:compact-polarizability-decomposition} and Supplementary Methods~\ref{SI-sec:ictc-harmonic-basis}.

\tableofcontents
\clearpage

\supplementarypart{A}{Carrier Constructions and Operator Benchmarks}

\supplementarysection{Supplementary Methods}{1}{Detailed ICTC Constructions and MACE Conversion}
\label{SI-app:ictc-derivations}

This section provides the coordinate conventions, carrier derivations, coupling constructions, and layer-level conversion rules supporting the main-text \nameref{sec:methods}.

\subsection{Representation and Index Conventions}

The notation is chosen to separate the abstract representation from the coordinate frame for stored features. Let $G$ denote a symmetry group, mainly $SO(3)$ and parity-extended $O(3)$. A carrier is denoted by $V_r$ over a scalar field $\mathbb{F}_r$, where $\mathbb{F}_r=\mathbb{R}$ for ordinary spatial carriers and $\mathbb{F}_r=\mathbb{C}$ for spin-coupled $SU(2)$ carriers. The label $r$ may be $(\ell,p)$ for an ordinary spatial $O(3)$ angular block or $(\ell,S,j,p)$ for a spin-coupled $SU(2)$ carrier with an external inversion-parity label. The dimension of $V_r$ is denoted by $d_r$. A group element $g\in G$ acts on $V_r$ through a matrix $D_r(g)\in\mathbb{F}_r^{d_r\times d_r}$, and an infinitesimal generator in direction $a$ is denoted by $J_{r,a}$.

The finite-dimensional carriers considered here are equipped with invariant inner products. In the storage bases this inner product is Euclidean in real carriers and Hermitian in complex carriers, so the representation matrices are orthogonal or unitary for compact groups:

\begin{equation}
D_r(g)^\dagger D_r(g)=I.
\end{equation}

A tensor contraction sums over paired index axes. Changing the coordinate frame of a carrier by an orthogonal or unitary matrix $Q_r$ conjugates its representation matrices and transforms equivariant tensors along the corresponding index axes, while preserving the abstract representation. In real $O(3)$ carriers, $D^\dagger$ and $Q^\dagger$ reduce to ordinary transposes. This basis covariance explains why an ICTC carrier and a spherical carrier can represent the same irreducible representation (irrep) in different component coordinates.

The algebraic equations in this section are written in column-vector convention. Thus a linear map $T:V_{\mathrm{in}}\to V_{\mathrm{out}}$ is equivariant when

\begin{equation}
D_{\mathrm{out}}(g)T=T D_{\mathrm{in}}(g)
\end{equation}

for all $g$ in the relevant group. The implementation-oriented feature formulas are written in row-vector form, so the same column-coordinate action appears there as right multiplication by the algebraic transpose of the representation matrix. For complex carriers the storage action involves the algebraic transpose, while the inner product requires the Hermitian adjoint. These formulas express the same action in the chosen storage convention. All representation-theoretic statements are invariant under transposition if the convention is applied consistently.

For a binary tensor product from $V_{r_1}\otimes V_{r_2}$ to $V_{r_3}$, the input representation is

\begin{equation}
D_{\mathrm{in}}(g)=D_{r_1}(g)\otimes D_{r_2}(g),
\end{equation}

and the corresponding Lie-algebra generator is the Kronecker sum

\begin{equation}
J_{\mathrm{in},a}=J_{r_1,a}\otimes I+I\otimes J_{r_2,a}.
\end{equation}

The output generator is $J_{r_3,a}$. The space of equivariant linear maps is

\begin{equation}
\mathcal{I}(r_1,r_2;r_3)
=
\{T:V_{r_1}\otimes V_{r_2}\to V_{r_3}:D_{r_3}(g)T=T D_{\mathrm{in}}(g)\ \mathrm{for\ all}\ g\}.
\end{equation}

When a coupling tensor is written as $C^{r_3}_{r_1,r_2}(i,j,k)$, it is the coordinate form of such a linear map $T$, with input index pair $(i,j)$ and output index $k$. Higher-body tensors follow the same rule: each input or output index transforms by the corresponding carrier matrix, and equivariance means that transforming the inputs before applying the tensor gives the same result as applying the tensor and then transforming the output.

For $O(3)$, the Lie algebra only sees the connected identity component $SO(3)$. The improper component is handled by an explicit parity rule. For a product path, the parity labels must satisfy $p_{\mathrm{out}}=\prod_i p_i$. Thus the null-space equations below generate the continuous rotation intertwiners, while the parity rule selects the allowed $O(3)$ copies.

\subsection{Harmonic Basis and Parity}\label{SI-sec:ictc-harmonic-basis}

The first construction step turns Cartesian polynomials into the compact carrier stored by the model. The ambient polynomial space makes rotations, traces, and multiplication explicit, but is not the desired runtime layout because it contains trace directions outside the irreducible angular block. ICTC therefore constructs the harmonic subspace in the ambient space, then stores features in an orthonormal coordinate frame inside that subspace.

Let $P_\ell$ be the space of homogeneous polynomials of degree $\ell$ in $x,y,z$. In the monomial basis indexed by $\alpha=(\alpha_1,\alpha_2,\alpha_3)$ with $\alpha_1+\alpha_2+\alpha_3=\ell$, its dimension is $s_\ell=(\ell+1)(\ell+2)/2$. A polynomial is represented as

\begin{equation}
p(r)=\sum_{\alpha} t_\alpha x^{\alpha_1} y^{\alpha_2} z^{\alpha_3}.
\end{equation}

Rotations act on polynomials by pullback. For $R\in SO(3)$,

\begin{equation}
(\rho_\ell(R)p)(r)=p(R^{-1}r).
\end{equation}

This action preserves degree, so it gives a representation of $SO(3)$ on $P_\ell$. In monomial coordinates, it is the degree-$\ell$ symmetric power of the defining three-dimensional representation. This representation is reducible for $\ell\ge2$ because traces can be formed by contracting tensor indices, or equivalently because powers of $r^2=x^2+y^2+z^2$ can be factored out of homogeneous polynomials.

For $\ell\ge2$, the Laplacian maps $P_\ell$ to $P_{\ell-2}$. It vanishes for $\ell=0,1$. The irreducible Cartesian harmonic subspace is the null space

\begin{equation}
H_\ell=\{p\in P_\ell:\Delta p=0\}.
\end{equation}

For $\ell\ge2$, rotational invariance of the Laplacian gives the intertwining identity

\begin{equation}
\Delta(\rho_\ell(R)p)=\rho_{\ell-2}(R)(\Delta p).
\end{equation}

Therefore, if $\Delta p=0$, then $\Delta(\rho_\ell(R)p)=0$. For $\ell\ge2$, the Laplacian from $P_\ell$ to $P_{\ell-2}$ is surjective, so

\begin{equation}
\dim H_\ell=\dim P_\ell-\dim P_{\ell-2}=2\ell+1.
\end{equation}

For $\ell=0$ and $\ell=1$, the same formula gives dimensions $1$ and $3$. Thus $H_\ell$ carries exactly the real degree-$\ell$ irreducible representation of $SO(3)$. ICTC chooses coordinates directly inside $H_\ell$ and avoids storing a general symmetric tensor for later projection.

For the reconstruction in main-text Eq.~\eqref{eq:compact-tensor-readout}, a tensor component with $\alpha_j$ occurrences of axis $j$ corresponds to the monomial coefficient $(B_\ell)_{\boldsymbol\alpha k}$ divided by the multinomial multiplicity: $\mathcal B^{(\ell)}_{a_1\cdots a_\ell;k}=(\alpha_1!\alpha_2!\alpha_3!/\ell!)(B_\ell)_{\boldsymbol\alpha k}$, before any degree-wise readout scaling. This accounts for the repeated permutations in contraction with $\mathbf r^{\otimes\ell}$.

This choice can be viewed as an intrinsic symmetric-traceless tensor representation. A homogeneous polynomial of degree $\ell$ corresponds to a fully symmetric rank-$\ell$ tensor. Applying the Laplacian corresponds to taking traces. The harmonic condition removes all traces and leaves precisely the irreducible component. Instead of storing the tensor with its redundant trace directions, ICTC stores coefficients in a basis of the trace-free subspace. The construction is therefore Cartesian in how the basis is generated, but irreducible in how features are stored and propagated.

The coordinate system is fixed by an invariant inner product. Let $G_\ell$ be the Gram matrix of monomials under the standard isotropic Gaussian measure $X\sim\mathcal N(0,I_3)$, so

\begin{equation}
(G_\ell)_{\alpha\beta}=\mathbb{E}[x^{\alpha_1+\beta_1}y^{\alpha_2+\beta_2}z^{\alpha_3+\beta_3}].
\end{equation}

Because the Gaussian measure is rotation-invariant, this inner product is invariant under the $SO(3)$ action. ICTC constructs a matrix

\begin{equation}
B_\ell\in \mathbb{R}^{s_\ell\times d_\ell}
\end{equation}

whose columns are harmonic monomial-coordinate vectors satisfying

\begin{equation}
\Delta B_\ell=0,\qquad B_\ell^T G_\ell B_\ell=I.
\end{equation}

Equivalently, if $L_\ell$ denotes the matrix of the Laplacian in monomial coordinates, then the columns of $B_\ell$ form a $G_\ell$-orthonormal basis of $\ker L_\ell$. The corresponding harmonic projector in monomial coordinates is

\begin{equation}
\Pi_\ell=B_\ell B_\ell^T G_\ell.
\end{equation}

This projector satisfies $\Pi_\ell^2=\Pi_\ell$ and maps $P_\ell$ onto $H_\ell$ with respect to the Gaussian inner product. The formula separates the construction into two operations: project into the harmonic subspace to remove traces, then express the result in the compact frame $B_\ell$.

The Gaussian metric defines a rotation-invariant inner product and an orthonormal frame for the harmonic coordinates. Any rotation-invariant inner product would make different irreducible subspaces orthogonal. The Gaussian choice has a direct closed-form moment matrix in monomial coordinates. It also avoids choosing a sphere quadrature rule or a coordinate chart. The basis convention is fixed by the monomial ordering, null-space procedure, and orthonormalization rule. The bridge described below is the orthogonal change of basis from this internal frame to an external spherical-harmonic convention.

A feature block of degree $\ell$ and inversion parity $p$ is then stored as $x^{(\ell,p)}\in \mathbb{R}^{N\times C\times d_\ell}$. The $SO(3)$ matrix in the ICTC basis is obtained by restricting the polynomial action to $H_\ell$:

\begin{equation}
D_\ell(R)=B_\ell^T G_\ell \rho_\ell(R) B_\ell .
\end{equation}

This formula follows from $G_\ell$-orthonormality of $B_\ell$ and from invariance of $H_\ell$ under $\rho_\ell(R)$. The parity-extended $O(3)$ carrier is defined by

\begin{equation}
D_{\ell,p}(g)=\chi_p(g)D_\ell((\det g)g),
\end{equation}

where $\chi_p(g)=1$ if $\det g=1$ and $\chi_p(g)=p$ if $\det g=-1$. Since $(\det g)g\in SO(3)$ and $\chi_p$ is a one-dimensional character of $O(3)$, $D_{\ell,p}$ is a representation of $O(3)$. For row-vector features, the angular action is

\begin{equation}
x^{(\ell,p)}\mapsto x^{(\ell,p)}D_{\ell,p}(g)^T.
\end{equation}

The sign $p$ is an external one-dimensional inversion representation: the compact carrier describes the rotation type, while parity distinguishes polar tensors and pseudotensors.

Separating rotation type from inversion parity makes the construction an $O(3)$ representation. The polynomial harmonic space supplies the real $SO(3)$ carrier, and the additional sign label determines how that carrier transforms under improper rotations. Both cases occur in molecular force fields: displacement vectors are polar, while pseudovector-like channels arise through antisymmetric products. Treating parity as a label avoids rebuilding separate Cartesian bases, keeps the implementation compact, and makes parity selection rules explicit.

\subsection{Edge Normalization and Spherical Correspondence}\label{SI-sec:edge-normalization}

The carrier construction gives coordinates for hidden features, but a molecular model also needs edge features in the same coordinates. In native ICTC this means evaluating the solid harmonic associated with an edge direction. In checkpoint correspondence it means something stricter: the ICTC edge feature must be related to the exact real spherical convention of the source model. The two requirements are linked. The same projection that evaluates the Cartesian harmonic also gives an orthonormal coordinate system that can be bridged to spherical harmonics by a degree-wise orthogonal map.

Thus the edge embedding evaluates the harmonics exactly. The Gaussian inner product gives an algebraic projection in monomial coordinates. By invariance, its restriction to each harmonic degree differs from the sphere inner product only by a scalar. The bridge then matches the remaining component conventions.

For a unit edge direction $\hat n$, let $v_\ell(\hat n)$ be the monomial coefficient vector of $(\hat n\cdot r)^\ell$. Its projection onto $H_\ell$ gives a degree-$\ell$ Cartesian harmonic feature,

\begin{equation}
\phi_\ell(\hat n)=\gamma_\ell v_\ell(\hat n)^T G_\ell B_\ell.
\end{equation}

The Gaussian projection in \suppeqnum{18} is equivalent, up to a degree-dependent scalar, to spherical harmonic evaluation. Let $\langle\cdot,\cdot\rangle_G$ denote the Gaussian inner product on $H_\ell$ and let $\langle\cdot,\cdot\rangle_{S^2}$ denote the rotation-invariant $L^2$ inner product on the unit sphere, restricted to the boundary values of the same harmonic polynomials. Both forms are positive definite and $SO(3)$ invariant on the irreducible real representation space $H_\ell$. Schur's lemma for real irreducible $SO(3)$ representations therefore gives a scalar $c_\ell>0$ such that

\begin{equation}
\langle h_1,h_2\rangle_G
=c_\ell\langle h_1|_{S^2},h_2|_{S^2}\rangle_{S^2},
\qquad h_1,h_2\in H_\ell .
\label{SI-eq:gaussian-sphere-inner-product}
\end{equation}

Thus a Gaussian-orthonormal basis of $H_\ell$ becomes an $L^2(S^2)$-orthonormal spherical harmonic basis after multiplying all components by the single scalar $\sqrt{c_\ell}$. After this rescaling, the remaining choice is an orthogonal change of basis within each degree.

The reproducing identity follows from the same invariance. For $b\in H_\ell$,

\begin{equation}
v_\ell(\hat n)^TG_\ell b
=\langle(\hat n\cdot r)^\ell,b\rangle_G
=a_\ell b(\hat n),
\qquad a_\ell\ne0 .
\label{SI-eq:harmonic-zonal-reproducing}
\end{equation}

Indeed, the first equality is the monomial-coordinate definition of the Gaussian inner product. For the second equality, the left-hand side is a rotation-covariant linear functional of $b$ depending on $\hat n$. Equivalently, it is the pairing of $b$ with the harmonic projection of the zonal polynomial $(\hat n\cdot r)^\ell$. The space of such stabilizer-invariant zonal functionals is one-dimensional on $H_\ell$~\cite{supp-ref29}, so it must be proportional to point evaluation at $\hat n$. The proportionality constant is nonzero because the harmonic projection of $(\hat n\cdot r)^\ell$ has a nonzero degree-$\ell$ component. Combining Eqs.~\eqref{SI-eq:gaussian-sphere-inner-product} and~\eqref{SI-eq:harmonic-zonal-reproducing}, the normalized ICTC edge feature is obtained by choosing

\begin{equation}
\gamma_\ell=\sqrt{c_\ell}/a_\ell,
\end{equation}

or by the corresponding scalar required by the reference implementation's spherical-harmonic normalization. With this choice, $\phi_\ell$ and the real spherical-harmonic vector $Y_\ell$ are two orthogonal bases with the same normalization for the degree-$\ell$ function space. For two fixed ordered bases, the bridge is the unique orthogonal change of basis at each degree,

\begin{equation}
Q_\ell\in O(d_\ell),\qquad \phi_\ell(\hat n)Q_\ell=Y_\ell(\hat n).
\end{equation}

The bridge $Q_\ell$ depends only on the two normalized harmonic bases and their component conventions. Let $\mathcal{H}_\ell(S^2)$ be the degree-$\ell$ harmonic function space on the unit sphere with its standard rotation-invariant inner product. For Eqs.~\eqref{SI-eq:harmonic-coordinate-isometry}--\eqref{SI-eq:harmonic-bridge-orthogonality}, use the orthonormal normalization in \suppeqnum{21}. A reference convention with a common degree-wise scale is handled by dividing both harmonic rows by that scale before taking inner products. This leaves $Q_\ell$ unchanged. Define two coordinate isometries

\begin{equation}
E_\phi:\mathbb{R}^{d_\ell}\to\mathcal{H}_\ell(S^2),
\qquad
E_\phi c=\phi_\ell(\cdot)c,
\label{SI-eq:harmonic-coordinate-isometry}
\end{equation}

and

\begin{equation}
E_Y:\mathbb{R}^{d_\ell}\to\mathcal{H}_\ell(S^2),
\qquad
E_Y c=Y_\ell(\cdot)c.
\label{SI-eq:spherical-coordinate-isometry}
\end{equation}

Since both coordinate systems are orthonormal bases of the same finite-dimensional function space, the bridge is

\begin{equation}
Q_\ell=E_\phi^\ast E_Y,
\qquad
Q_\ell(a,b)=\langle \phi_{\ell,a},Y_{\ell,b}\rangle_{S^2}.
\label{SI-eq:harmonic-orthogonal-bridge}
\end{equation}

It is orthogonal because

\begin{equation}
Q_\ell^TQ_\ell
=
E_Y^\ast E_\phi E_\phi^\ast E_Y
=
E_Y^\ast E_Y
=I,
\label{SI-eq:harmonic-bridge-orthogonality}
\end{equation}

where $E_\phi E_\phi^\ast$ is the identity projector on $\mathcal{H}_\ell(S^2)$. Moreover $E_Y=E_\phi Q_\ell$, so $\phi_\ell(\hat n)Q_\ell=Y_\ell(\hat n)$ holds for every direction $\hat n$.

Numerically, the same matrix can be recovered from a finite set of directions. Let $\Phi_\ell\in\mathbb{R}^{M\times d_\ell}$ and $\mathcal{Y}_\ell\in\mathbb{R}^{M\times d_\ell}$ contain rows $\phi_\ell(\hat n_s)$ and $Y_\ell(\hat n_s)$. If $\Phi_\ell$ has full column rank, the least-squares bridge is

\begin{equation}
\widehat Q_\ell=(\Phi_\ell^T\Phi_\ell)^{-1}\Phi_\ell^T\mathcal{Y}_\ell.
\end{equation}

Equivalently, one may solve the orthogonal Procrustes problem~\cite{supp-refProcrustes}

\begin{equation}
\min_{Q\in O(d_\ell)}\|\Phi_\ell Q-\mathcal{Y}_\ell\|_F^2.
\end{equation}

When the two harmonic systems are normalized consistently, satisfy $\mathcal Y_\ell=\Phi_\ell Q_\ell$, and the sampled directions give $\operatorname{rank}\Phi_\ell=d_\ell$, both constructions recover the same $Q_\ell$ exactly in exact arithmetic. Oversampling gives an overdetermined solve, whose conditioning depends on the direction set. If either normalization is inconsistent or the samples are rank deficient, a Procrustes solution is a best orthogonal fit. Residuals on independent directions check convention consistency and sample-rank adequacy. For a collection of degrees, the bridge is block diagonal. The conversion changes coordinates on the angular axis alone. It does not mix atoms, channels, radial features, or learned scalar weights.

The bridge also determines how every multilinear angular tensor transforms between conventions. If $C_{\mathrm{sph}}$ is a tensor-product coupling in the spherical frame and $C_{\mathrm{ictc}}$ is the same coupling in ICTC coordinates, then for the output index $k$ and the two input indices $i,j$ the relation is

\begin{equation}
C_{\mathrm{ictc}}(i,j,k)=\sum_{a,b,c}Q_{\ell_1}(i,a)Q_{\ell_2}(j,b)C_{\mathrm{sph}}(a,b,c)Q_{\ell_3}(k,c).
\end{equation}

Here $i$ and $a$ index the ICTC and spherical components at degree $\ell_1$, $j$ and $b$ those at $\ell_2$, and $k$ and $c$ those at $\ell_3$. The first two $Q$ factors convert the input coordinates, $C_{\mathrm{sph}}$ couples them in the spherical frame, and the final factor expresses the output in ICTC coordinates. This changes the coordinates of a bilinear map without changing the map itself. The same rule applies to higher-body tensors: the corresponding degree-wise bridge acts on each input or output irrep index. ICTC can therefore regenerate tensor products directly in its coordinates or evaluate an existing spherical tensor with changes of basis on its inputs and output. The two routes are mathematically equivalent only with the same normalization and path convention.

\subsection{Coupling Construction and Proofs}

The carrier and edge constructions are useful only if feature products can be evaluated within the compact irreducible coordinates. ICTC constructs the angular tensor product from the input and output carriers. Radial networks and channel weights may scale paths, while the equivariant angular map remains fixed. There are two complementary ways to construct this map. Polynomial multiplication gives explicit Cartesian formulas for natural solid-harmonic paths. Generator null spaces give the full representation-theoretic space of intertwiners and cover couplings that symmetric multiplication alone does not generate.

The subsection follows the same order as an implementation. It first writes the polynomial-product coupling, then gives a harmonic-component extractor for selecting the requested harmonic output, and finally explains how the resulting ICTC Clebsch--Gordan tensors are normalized or aligned to an external convention when checkpoint correspondence is required.

The basic equivariant product takes two irreducible feature vectors of degrees $\ell_1$ and $\ell_2$ and produces an output of degree $\ell_3$. In coordinates, the coupling tensor has entries

\begin{equation}
C^{\ell_3}_{\ell_1,\ell_2}(i,j,k),
\end{equation}

and the product is

\begin{equation}
z_k=\sum_{i,j} a_i b_j C^{\ell_3}_{\ell_1,\ell_2}(i,j,k).
\end{equation}

For natural solid-harmonic paths, the coupling is obtained without spherical Clebsch--Gordan tables. Let $b_{\ell,i}=B_\ell e_i$ be the $i$-th harmonic basis polynomial in monomial coordinates. Let $M_{\ell_1,\ell_2}$ be exact monomial multiplication from $P_{\ell_1}\otimes P_{\ell_2}$ to $P_L$, where $L=\ell_1+\ell_2$. The Fischer decomposition states that

\begin{equation}
P_L=H_L\oplus r^2H_{L-2}\oplus r^4H_{L-4}\oplus\cdots .
\end{equation}

Thus a degree-$L$ polynomial has a unique expansion

\begin{equation}
u=\sum_{q=0}^{\lfloor L/2\rfloor} r^{2q}h_{L-2q},
\qquad h_{L-2q}\in H_{L-2q}.
\end{equation}

For a requested output degree $\ell_3$, define $q=(L-\ell_3)/2$. If $q$ is not an integer in $0\le q\le\lfloor L/2\rfloor$, the projection is zero. A nonzero coupling also requires $|\ell_1-\ell_2|\le\ell_3\le L$. For an allowed path, $P_{L\to\ell_3}$ returns the compact ICTC coordinates of the harmonic factor $h_{\ell_3}$ in the Fischer component $r^{2q}H_{\ell_3}$. Then

\begin{equation}
C^{\ell_3}_{\ell_1,\ell_2}(i,j,k)
=e_k^T P_{L\to\ell_3} M_{\ell_1,\ell_2}(b_{\ell_1,i}\otimes b_{\ell_2,j}).
\end{equation}

The extractor $P_{L\to\ell_3}$ follows directly from the Fischer decomposition: the degree-$L$ harmonic blocks $r^{2q}H_\ell$ assemble into a square monomial-coordinate matrix, which is nonsingular because the decomposition is a direct sum, and its inverse yields the coordinate extractor onto the requested harmonic component (the explicit blocks are given in Eqs.~\eqref{SI-eq:fischer-lift}--\eqref{SI-eq:fischer-extractor} below).

In code this inverse is a linear solve or cached factorization, avoiding an explicit dense inverse and giving an operational construction of the harmonic-component extractor in \suppeqnum{34}: multiply the two input harmonic polynomials in the monomial basis, solve for their unique Fischer coordinates, and select the requested harmonic block.

This formula fixes a nonzero natural-parity intertwiner in the chosen polynomial convention. Its overall scale is still a normalization convention. In an implementation it may be rescaled to match a component, norm, or path normalization specified by the surrounding model. The construction is equivariant because both polynomial multiplication and the Fischer decomposition commute with rotations. More explicitly, for $R\in SO(3)$,

\begin{equation}
M_{\ell_1,\ell_2}(\rho_{\ell_1}(R)u\otimes\rho_{\ell_2}(R)v)
=
\rho_L(R)M_{\ell_1,\ell_2}(u\otimes v),
\end{equation}

and the subspace $r^{2q}H_{\ell_3}$ is invariant. Therefore extracting the $H_{\ell_3}$ factor after multiplication is an intertwining operation. It naturally produces those paths for which $\ell_3$ has the same parity as $\ell_1+\ell_2$. The $O(3)$ inversion rule is handled separately by the parity labels: a path is permitted only when $p_3=p_1p_2$.

The formula also clarifies the role of radial functions in a molecular model. Radial networks provide scalar coefficients attached to edges or paths. The angular intertwiner stays fixed. A potential architecture may weight, sum, or contract these paths in different ways. The equivariant angular map is fixed once the input and output carriers and parity labels are chosen.

The polynomial projection formula can be related directly to the usual Clebsch--Gordan view. The tensor product representation on $H_{\ell_1}\otimes H_{\ell_2}$ decomposes into irreducibles with degrees

\begin{equation}
\lvert\ell_1-\ell_2\rvert,\ \lvert\ell_1-\ell_2\rvert+1,\ldots,\ell_1+\ell_2.
\end{equation}

For ordinary $SO(3)$ irreps each admissible degree appears with multiplicity one. Therefore, after fixing normalization, any nonzero equivariant map from $H_{\ell_1}\otimes H_{\ell_2}$ to $H_{\ell_3}$ must be proportional to the corresponding Clebsch--Gordan coupling. ICTC keeps the same multiplicity structure and constructs the maps in Cartesian coordinates. Polynomial multiplication gives the subset of couplings for which $\ell_1+\ell_2-\ell_3$ is even. Generator null spaces supply the remaining orientation-sensitive couplings.

Before model-specific path scaling, the ICTC Clebsch--Gordan coefficients are the coordinate entries of a basis of the intertwiner space, normalized according to the chosen irrep convention,

\begin{equation}
\mathrm{CG}_{\mathrm{ICTC}}(\ell_1,\ell_2;\ell_3)
=
\{C_q\}_{q=1}^{m_{\ell_1\ell_2}^{\ell_3}},
\qquad
C_q\in\mathcal{I}(\ell_1,\ell_2;\ell_3),
\end{equation}

where $m_{\ell_1\ell_2}^{\ell_3}$ is the multiplicity of $H_{\ell_3}$ in $H_{\ell_1}\otimes H_{\ell_2}$. For the usual integer-spin $SO(3)$ blocks this multiplicity is one whenever the triangle inequality holds and zero otherwise. Products of individual complex $SU(2)$ irreducible carriers also have multiplicity one for each allowed output spin. Repeated copies in direct-sum carriers or products for other groups are handled by the same intertwiner-space construction.

Operationally, ICTC builds these coefficients in three steps. First, it constructs the carrier generators in the chosen ICTC bases. For harmonic polynomial carriers these generators are obtained by differentiating the restricted action,

\begin{equation}
J_{\ell,a}
=
\left.\frac{d}{dt}\right|_{t=0}
B_\ell^T G_\ell \rho_\ell(\exp(tA_a))B_\ell ,
\end{equation}

where $A_a$ is a basis element of the Lie algebra $\mathfrak{so}(3)$, the space of real antisymmetric $3\times3$ matrices generating infinitesimal rotations. The lowercase fraktur symbol denotes this algebra. $SO(3)$ denotes the group of finite rotations. Second, it forms the homogeneous intertwiner system for the requested path and computes a numerical basis of its null space. If

\begin{equation}
\mathcal{A}_{\ell_1,\ell_2}^{\ell_3}\,\mathrm{vec}(T)=0
\end{equation}

is the stacked generator system, then a null-space basis $N=[n_1,\ldots,n_m]$ satisfies

\begin{equation}
\mathcal{A}_{\ell_1,\ell_2}^{\ell_3}N=0,\qquad N^TN=I.
\end{equation}

Each vector $n_q$ is reshaped into a linear map $T_q:H_{\ell_1}\otimes H_{\ell_2}\to H_{\ell_3}$. In component form, the ICTC Clebsch--Gordan tensor is

\begin{equation}
C_{q;\ell_1,\ell_2}^{\ell_3}(i,j,k)
=
e_k^T T_q(e_i\otimes e_j).
\end{equation}

For the real spatial carriers in this subsection, the orthonormality condition is imposed with the Frobenius inner product on multilinear tensors,

\begin{equation}
\langle C_q,C_{q'}\rangle_F
=
\sum_{i,j,k}
C_{q;\ell_1,\ell_2}^{\ell_3}(i,j,k)
C_{q';\ell_1,\ell_2}^{\ell_3}(i,j,k)
=\delta_{qq'}.
\end{equation}

For complex spin-coupled carriers the same condition is evaluated with the Hermitian Frobenius inner product, conjugating the first factor.

For the real carriers considered here, normalization leaves a sign choice in a multiplicity-one path and an orthogonal basis choice in a higher-multiplicity space. Complex carriers have the corresponding phase and unitary basis freedoms. At the mathematical level this freedom can be fixed by aligning the null-space basis to a reference convention. If a polynomial-projection tensor $C_{\mathrm{poly}}$ serves as the reference for a natural-parity path, the sign condition is

\begin{equation}
\langle C_q,C_{\mathrm{poly}}\rangle_F>0.
\end{equation}

If strict correspondence to a spherical implementation is required, the reference tensor is instead the spherical tensor transformed to ICTC coordinates,

\begin{equation}
C_{\mathrm{ref};q}(i,j,k)
=
\sum_{a,b,c}
Q_{\ell_1}(i,a)Q_{\ell_2}(j,b)
C_{\mathrm{sph};q}(a,b,c)
Q_{\ell_3}(k,c),
\end{equation}

which applies the same change of basis to each input and output index as above. The ICTC null-space basis is then rotated within the null space to match $C_{\mathrm{ref}}$. For higher multiplicity, this matching is a small orthogonal Procrustes problem on the null-space basis:

\begin{equation}
O_\star=\arg\min_{O\in O(m)}\|NO-R\|_F^2,
\end{equation}

where the columns of $R$ are the vectorized reference tensors in the same ICTC coordinate frame. Thus ICTC has two convention-compatible routes to Clebsch--Gordan coefficients. In native mode, the coefficients may be generated intrinsically from Cartesian harmonic carriers by solving the intertwiner equations and fixing a deterministic normalization and phase convention. In correspondence mode, the null space is additionally aligned to the external spherical convention by the degree-wise bridge. After this alignment the two descriptions represent the same abstract intertwiner, but without alignment they may differ by signs, rotations inside a multiplicity space, path ordering, or normalization. The correspondence route is therefore the one required for agreement within floating-point tolerance with a stored checkpoint.

Some valid $SO(3)$ couplings are not generated by symmetric polynomial multiplication alone. The standard example is an antisymmetric vector path, such as the cross-product coupling in $1\otimes 1\to 1$. ICTC obtains these remaining paths from the infinitesimal intertwiner condition. Flatten the tensor product map as

\begin{equation}
\widetilde C:\mathbb{R}^{d_{\ell_1}}\otimes \mathbb{R}^{d_{\ell_2}}\to \mathbb{R}^{d_{\ell_3}}.
\end{equation}

For each axis $a\in\{x,y,z\}$ and its carrier generators $J_{\ell,a}$, equivariance requires

\begin{equation}
J_{\ell_3,a}\widetilde C-\widetilde C(J_{\ell_1,a}\otimes I_{d_{\ell_2}}+I_{d_{\ell_1}}\otimes J_{\ell_2,a})=0.
\end{equation}

Stacking the three equations gives a homogeneous linear system. Its null space is the space of allowed rotation intertwiners. The resulting basis is normalized. When external checkpoint correspondence is required, it is additionally matched to the same path convention as the source spherical implementation. This generator route also applies to other carrier families for which a closed-form polynomial projection is less convenient.

The exactness of this null-space construction is the standard equivalence between group intertwiners and Lie-algebra intertwiners for connected matrix Lie groups: a linear map is group equivariant if and only if it intertwines the input and output generators, $J_{\mathrm{out},a}T=TJ_{\mathrm{in},a}$ (the proof follows in Eqs.~\eqref{SI-eq:generator-group-intertwiner}--\eqref{SI-eq:generator-integrated-intertwiner}).

Since $SO(3)$ is connected and generated by one-parameter rotations, satisfying the generator equations is equivalent to $SO(3)$ equivariance. Under any fixed vectorization, each equation $J_{\mathrm{out},a}T-TJ_{\mathrm{in},a}=0$ is linear in the entries of $T$, so the stacked system has the form

\begin{equation}
\mathcal{A}\,\mathrm{vec}(T)=0.
\end{equation}

With column-major vectorization, the block corresponding to generator $a$ is

\begin{equation}
\mathcal{A}_a
=
I_{\mathrm{in}}\otimes J_{\mathrm{out},a}
-J_{\mathrm{in},a}^T\otimes I_{\mathrm{out}},
\end{equation}

because $\mathrm{vec}(AXB)=(B^T\otimes A)\mathrm{vec}(X)$. The full matrix $\mathcal{A}$ is obtained by stacking $\mathcal{A}_x$, $\mathcal{A}_y$, and $\mathcal{A}_z$. Solving the homogeneous system therefore gives all linear maps satisfying $J_{\mathrm{out},a}T=TJ_{\mathrm{in},a}$ for each rotation generator.

Its null space is exactly $\mathcal{I}(r_1,r_2;r_3)$ for the connected rotation group. For the real spatial and complex spin-coupled irreducible carriers considered here, the dimension of this space equals the multiplicity of $V_{r_3}$ inside $V_{r_1}\otimes V_{r_2}$. In multiplicity-one cases, any nonzero null vector gives the unique coupling up to scale. In higher-multiplicity cases, an orthonormal basis of the null space gives a basis of independent equivariant channels. For $O(3)$, the same null space gives the rotation intertwiners, and the parity rule selects which of those intertwiners are allowed under the disconnected improper component.

The polynomial and generator constructions are complementary. Polynomial multiplication gives an explicit constructive formula for natural solid-harmonic couplings and exposes the Cartesian origin of the tensor. The generator equation gives a uniform representation-theoretic test for all couplings, including antisymmetric, parity-twisted, and spinorial cases. In practice, one can generate a candidate tensor by polynomial algebra and verify it by the generator equation, or solve the generator equation directly when no simple polynomial formula is available. Comparing both constructions helps detect sign and normalization errors in equivariant tensor products that can be hard to identify from end-to-end model outputs alone.

Normalization is part of the representation convention. A tensor-product path scaled by a constant can still be equivariant. Reproducing a trained model requires transforming the corresponding learned weights consistently. For a new model trained entirely inside ICTC, any fixed orthonormal convention would be acceptable. For checkpoint correspondence with MACE, the path convention must be matched to the source implementation. The method therefore separates intrinsic construction from external convention matching.

\subsubsection*{Harmonic-component extraction matrix}

For each admissible pair $(\ell,q)$ with $\ell+2q=L$, let $R_{\ell,q}\in\mathbb{R}^{s_L\times d_\ell}$ be the monomial-coordinate matrix whose columns are the degree-$L$ polynomials $r^{2q}B_\ell e_i$:
\begin{equation}
R_{\ell,q}e_i=r^{2q}B_\ell e_i\in P_L .
\label{SI-eq:fischer-lift}
\end{equation}

Collecting these blocks in descending harmonic degree gives
\begin{equation}
\mathcal{R}_L=
\left[
R_{L,0}\; R_{L-2,1}\; R_{L-4,2}\; \cdots
\right]\in\mathbb{R}^{s_L\times s_L}.
\label{SI-eq:fischer-frame}
\end{equation}

The Fischer decomposition is a direct sum, so $\mathcal{R}_L$ is nonsingular. If $S_{\ell_3,q}$ selects the coordinate block associated with $r^{2q}H_{\ell_3}$, then the coordinate extractor in \suppeqnum{34} is
\begin{equation}
P_{L\to\ell_3}=S_{\ell_3,q}\mathcal{R}_L^{-1}.
\label{SI-eq:fischer-extractor}
\end{equation}

\subsubsection*{Exactness of the generator null space}

The generator construction of main-text Methods subsection \nameref{sec:compact-products} is exact because of the standard equivalence between group intertwiners and Lie-algebra intertwiners for connected matrix Lie groups. Let $T:V_{\mathrm{in}}\to V_{\mathrm{out}}$ be a linear map, and let $J_{\mathrm{in},a}$ and $J_{\mathrm{out},a}$ be the input and output generators. If $T$ is group equivariant, then for any one-parameter subgroup $\exp(tA)$,
\begin{equation}
D_{\mathrm{out}}(\exp(tA))T=T D_{\mathrm{in}}(\exp(tA)).
\label{SI-eq:generator-group-intertwiner}
\end{equation}

Differentiating at $t=0$ gives
\begin{equation}
J_{\mathrm{out}}(A)T-TJ_{\mathrm{in}}(A)=0.
\label{SI-eq:generator-infinitesimal-intertwiner}
\end{equation}

Thus every group-equivariant map lies in the generator null space. Conversely, suppose the generator equation holds for a basis of the Lie algebra and hence for every $A$ in the Lie algebra. Define
\begin{equation}
F_A(t)=D_{\mathrm{out}}(\exp(tA))T D_{\mathrm{in}}(\exp(-tA)).
\label{SI-eq:generator-conjugated-map}
\end{equation}

Then
\begin{equation}
\frac{d}{dt}F_A(t)
=
D_{\mathrm{out}}(\exp(tA))
(J_{\mathrm{out}}(A)T-TJ_{\mathrm{in}}(A))
D_{\mathrm{in}}(\exp(-tA))
=0.
\label{SI-eq:generator-conjugated-derivative}
\end{equation}

Therefore $F_A(t)=F_A(0)=T$, which is equivalent to
\begin{equation}
D_{\mathrm{out}}(\exp(tA))T=T D_{\mathrm{in}}(\exp(tA)).
\label{SI-eq:generator-integrated-intertwiner}
\end{equation}

Since the group is connected and generated by one-parameter subgroups, satisfying the generator equations is equivalent to full group equivariance.

For finite-dimensional representations of other reductive matrix Lie groups, the same system is assembled from a basis of the target Lie algebra. Discrete component generators $h$ add the constraints
\[
D_{\mathrm{out}}(h)T=T D_{\mathrm{in}}(h)
\]
for disconnected groups. An irreducible block is stored at width $d_r=\dim V_r$. The spatial value $2\ell+1$ is replaced by the dimension of the chosen representation. Compact groups admit positive-definite invariant inner products and hence orthogonal or unitary carrier coordinates. The generator constraints also apply to noncompact representations, whose metric and normalization are specified for the chosen representation.

\subsection{MACE Layer and Parameter Conversion}\label{SI-app:mace-conversion}

The previous subsections define ICTC as a representation layer independent of any particular force-field architecture. MACE then provides a convention-sensitive checkpoint test: an already trained spherical-basis model should be evaluable in ICTC coordinates while representing the same scalar function. In addition to equivariance, checkpoint conversion requires the converted model to preserve energies and differentiated forces to floating-point tolerance.

\subsubsection{Basis-Change Principle for MACE Conversion}

A trained MACE model depends on more than abstract irreps. Its predictions also depend on radial embeddings, path ordering, product normalization, higher-body symmetric contractions, learned scale-shift parameters, and readout conventions. Checkpoint conversion is therefore checked against the source model's outputs. Conversion must apply the change of angular basis consistently at every nonscalar feature boundary while preserving the learned role of scalar and channel parameters. If this is done correctly, a model trained in the source spherical convention produces the same scalar energy after conversion, without refitting learned parameters.

For MACE conversion, the bridge matrices $Q_\ell$ are fixed before any learned state is transferred. The ICTC side supplies $\phi_\ell$ from harmonic projection, while the source side supplies the actual real spherical harmonics $Y_\ell$ supplied by the MACE implementation. The degree-wise bridge is the orthogonal matrix defined by

\begin{equation}
Q_\ell(a,b)=\langle \phi_{\ell,a},Y_{\ell,b}\rangle_{S^2},
\end{equation}

using the orthonormalized rows specified in \suppmethodsref{SI-sec:edge-normalization}, or, in the numerical implementation, by the finite-direction Procrustes construction described above. The scalar $\gamma_\ell$ matches the harmonic normalization. The orthogonal bridge matches component order, signs, and the real-harmonic basis. Once determined, $Q_\ell$ is held fixed. For a flattened angular feature containing several degrees, the bridge is the block-diagonal matrix

\begin{equation}
Q_{\le L}=\mathrm{diag}(Q_0,Q_1,\ldots,Q_L),
\end{equation}

with repeated blocks when the architecture stores separate path groups in the same degree. This is the matrix denoted schematically by $Q_{\mathrm{in}}$ or $Q_{\mathrm{out}}$ below.

The central observation is that channel mixing and an angular basis change act on different axes. Write $x^{(\ell)}\in\mathbb R^{C_{\mathrm{in}}\times(2\ell+1)}$ and $A^{(\ell)}\in\mathbb R^{C_{\mathrm{out}}\times C_{\mathrm{in}}}$. Associativity then gives

\begin{equation}
(A^{(\ell)}x^{(\ell)})Q_\ell=A^{(\ell)}(x^{(\ell)}Q_\ell).
\end{equation}

Left multiplication by $A^{(\ell)}$ mixes channels, while right multiplication by $Q_\ell$ changes angular coordinates. \suppeqnum{60} therefore allows either operation order with the same effective channel-mixing matrix. Stored weights follow the implementation-specific normalization. Scalar nonlinearities and radial functions act outside the angular coordinate system and are carried over directly. The higher-body contraction tensor also needs a consistent change of basis. Let $U$ denote the source contraction tensor in its native spherical frame, and let $M_U$ denote the corresponding higher-body contraction map, including its learned path weights. In \suppeqnum{61}, $x$ collects the input feature blocks $x^{(\ell)}$ over all retained degrees and multiplicities. The checkpoint-compatible ICTC computation applies the bridge before and after this contraction:

\begin{equation}
f_{\mathrm{ICTC}}(x)=M_U(xQ_{\mathrm{in}})Q_{\mathrm{out}}^T.
\end{equation}

Equivalently, the matrices $Q$ could be contracted with the corresponding input or output indices of $U$. Applying all internal changes of basis consistently preserves the scalar function. Energies are therefore identical up to floating-point ordering, and forces agree as derivatives of the same scalar energy.

\subsubsection{Layer-Level Application in MACE}

The abstract basis-change rule becomes concrete at two locations in a MACE interaction: the edge tensor products and the higher-body product-basis contractions. Scalar operations, radial functions, species embeddings, and channel mixing are carried over directly. Angular operations are evaluated either in the source frame with explicit bridges or with tensors with the basis change applied to each angular index. Let $h_i^{(\ell)}$ denote the degree-$\ell$ feature block on atom $i$. For an edge $j\to i$, the spherical implementation constructs angular edge attributes $Y_{\ell_e}(\hat r_{ij})$ and scalar radial weights depending on $|r_{ij}|$ and atom types. The angular part of a message path has the schematic form

\begin{equation}
m_{ij}^{(\ell_o)}
=
\sum_{\ell_h,\ell_e}
T_{\ell_h,\ell_e}^{\ell_o}
\big(h_j^{(\ell_h)},\,Y_{\ell_e}(\hat r_{ij})\big),
\end{equation}

Here $\ell_h$ is the angular degree of the sending atom feature, $\ell_e$ is the edge-harmonic degree, and $\ell_o$ is the output-message degree. The sum runs over allowed coupling paths, and $T_{\ell_h,\ell_e}^{\ell_o}$ is a weighted equivariant tensor product. In ICTC coordinates, the corresponding edge attribute is $\phi_{\ell_e}(\hat r_{ij})$. To preserve the checkpoint function, each path follows the source convention, with a bridge on each angular input:

\begin{equation}
h_{j,\mathrm{sph}}^{(\ell_h)}=h_{j,\mathrm{ictc}}^{(\ell_h)}Q_{\ell_h},
\qquad
Y_{\ell_e}(\hat r_{ij})=\phi_{\ell_e}(\hat r_{ij})Q_{\ell_e}.
\end{equation}

The output is then converted back to ICTC coordinates by right multiplication with $Q_{\ell_o}^T$. Scalar radial weights, cutoff functions, species embeddings, and scalar nonlinearities are unchanged because they carry the trivial representation.

After edge aggregation, MACE forms higher-body node features through a symmetric product basis. Abstractly, if $a_i$ denotes the aggregated equivariant node feature in the source angular frame, a correlation-order-$\nu$ contribution containing $\nu$ factors can be written as

\begin{equation}
b_{i,c,m_o}^{(\nu,\ell_o)}
=
\sum_q w_{i,c,q}
\sum_{\mu_1,\ldots,\mu_\nu}
U_{m_o,\mu_1,\ldots,\mu_\nu,q}^{(\nu,\ell_o)}
a_{i,c,\mu_1}\cdots a_{i,c,\mu_\nu}.
\end{equation}

Here $\mu_k$, $k=1,\ldots,\nu$, is a flattened angular-path index. $i$ labels atoms, $c$ channels, $m_o$ output angular components, and $q$ product-basis paths. The coefficients $w_{i,c,q}$ are the path weights, and $U$ is the fixed symmetric contraction tensor associated with the MACE product basis. This tensor is highly convention-dependent: its entries encode degree ordering, path normalization, and the basis assigned to each irrep index. ICTC preserves $U$ during exact checkpoint conversion. It first maps the aggregated ICTC feature to the source spherical frame, evaluates the original product-basis contraction there, and maps the nonscalar output back:

\begin{equation}
b_{i,\mathrm{ictc}}^{(\nu,\ell_o)}
=
M_U^{(\nu,\ell_o)}
\big(a_{i,\mathrm{ictc}}Q_{\mathrm{in}}\big)Q_{\ell_o}^T.
\end{equation}

We choose the same positive scalar basis in both frames, so $Q_0=1$ and the final bridge is the identity for $\ell_o=0$. For nonscalar intermediate outputs, the bridge is the degree block associated with that output. The same rule applies to each irrep index of a higher-body tensor if the bridge is folded into $U$. It can instead be applied explicitly at the contraction's inputs and output.

Checkpoint conversion treats scalar model quantities, channel-mixing weights, and angular tensors separately. Scalar quantities include atomic reference energies, scale-shift parameters, radial basis parameters, and cutoff parameters. These are copied without angular transformation. Effective channel-mixing matrices, including scalar readout maps, are preserved because they act on the channel axis, while $Q_\ell$ acts on the angular axis, as in \suppeqnum{60}. Stored weights are converted according to the source and target normalization conventions. Angular tensors include edge harmonic bases, tensor-product path tensors, and product-basis contractions. These tensors enter contractions either with explicit bridges in the source frame or after applying $Q$ to each irrep index.

Energy, force, and stress consistency follow from the same scalar-function identity. If the converted model computes

\begin{equation}
E_{\mathrm{ictc}}(Z,\mathbf R)=E_{\mathrm{sph}}(Z,\mathbf R)
\end{equation}

for all atomic numbers $Z$ and coordinates $\mathbf R$ in a region where the graph construction and scalar energy are differentiable, then forces satisfy

\begin{equation}
\mathbf F_{\mathrm{ictc}}=-\nabla_{\mathbf R} E_{\mathrm{ictc}}
=
-\nabla_{\mathbf R} E_{\mathrm{sph}}
=\mathbf F_{\mathrm{sph}}.
\end{equation}

The same reasoning applies to virial or stress quantities derived by differentiating the scalar energy with respect to a cell deformation, provided the graph, periodic images, and edge ordering are held fixed in the differentiable comparison. At neighbor-list switching surfaces the energy identity can still hold pointwise while an ordinary derivative need not exist. In finite precision, graph construction and accumulation order can introduce small residuals, so numerical tests compare energies, forces, and equivariance residuals within the precision expected from the selected execution mode.

\subsubsection{Supported Scope}

The implemented MACE conversion path covers the standard scale-shifted architecture of the tested checkpoints: contiguous angular degrees, standard interaction and readout blocks, ordinary radial bases, and uniform nonscalar channel widths. Within this scope, the degree-wise bridge and transformed contractions preserve the learned scalar energy. Long-range heads, custom readouts, altered contraction semantics, changed path conventions, heterogeneous channel layouts, or modified higher-body contraction shapes define new correspondence problems and require a separate check that the converted checkpoint reproduces the source model's outputs.

Parameters acting only on scalar or channel axes transfer by ordinary state loading, while the bridge acts on angular components.

\subsection{Relation to Existing Cartesian Constructions}\label{SI-sec:cartesian-construction-context}

Zaverkin et al.~\cite{supp-ref23} give a concrete higher-rank irreducible construction for message passing. Although a rank-$n$, weight-$\ell$ Cartesian irrep may be embedded in $(\mathbb{R}^3)^{\otimes n}$, they avoid the non-unique $n>\ell$ embeddings and represent features as tensors whose rank equals their weight, $n=\ell$. From a unit direction $\hat{\mathbf r}$ they form
\begin{equation}
T_\ell(\hat{\mathbf r})
=C_\ell\sum_{m=0}^{\lfloor\ell/2\rfloor}(-1)^m
\frac{(2\ell-2m-1)!!}{(2\ell-1)!!}
\left\{\hat{\mathbf r}^{\otimes(\ell-2m)}\otimes I^{\otimes m}\right\},
\qquad C_\ell=\frac{(2\ell-1)!!}{\ell!},
\label{SI-eq:zaverkin-stf}
\end{equation}
where braces sum the distinct arrangements of the free Cartesian indices without averaging, and the constant $C_\ell$ is chosen so that the $\ell$-fold contraction of $T_\ell$ with the unit direction $\hat{\mathbf r}$ equals unity. The identity-tensor terms remove traces, so $T_\ell$ is symmetric and traceless and carries the degree-$\ell$ irrep. Their irreducible Cartesian tensor product then couples ranks $\ell_1$ and $\ell_2$ to every allowed $\ell_3$: when $\ell_1+\ell_2-\ell_3$ is even, the construction combines contractions, symmetrization, and identity insertions. When it is odd, it also incorporates the Levi--Civita tensor. MACE~\cite{supp-ref1} combines multistep coupling paths in generalized Clebsch--Gordan tensors and evaluates the resulting many-body features by symmetric contraction. Zaverkin et al.'s construction makes the irreducible algebra explicit in Cartesian indices and represents a rank-$\ell$ feature as a $3^\ell$-component tensor subject to symmetry and trace constraints, which has $2\ell+1$ independent degrees of freedom.

The decomposition of an arbitrary rank-$n$ Cartesian tensor is a more general problem. Shao et al.~\cite{supp-ref6} write
$\operatorname{vec}\widehat T^{(n;\ell;q)}=H^{(n;\ell;q)}\operatorname{vec}T^{(n)}$, where $q$ distinguishes repeated copies of the same angular degree and each equivariant decomposition matrix $H^{(n;\ell;q)}\in\mathbb R^{3^n\times3^n}$ has rank $2\ell+1$. They construct these matrices from parentage paths: Clebsch--Gordan tensors are contracted sequentially along every admissible chain of intermediate angular degrees, the resulting path matrices are column-normalized, and their columns together give an orthonormal change of basis between $(\mathbb{R}^3)^{\otimes n}$ and its direct sum of irreducible spaces. If $\widehat P^{(p)}$ is the normalized matrix for path $p$, then $H^{(n;\ell;q)}=\widehat P^{(p)}\widehat P^{(p)T}$. The method produces complete orthogonal decompositions through rank nine and orthogonal bases of equivariant maps. Zaverkin et al.\ provide explicit symmetric-traceless carriers and products for message passing, and Shao et al.\ resolve every multiplicity copy in a general tensor-power decomposition.

TACE~\cite{supp-ref5} constructs many-body features through irreducible Cartesian tensor decomposition, with spectral and spatial ACE routes. The Cartesian-3j framework and its cartnn implementation~\cite{supp-ref4} supply tensor-product operators and support Cartesian versions of MACE, NequIP, and Allegro. We take cartnn as an operator reference to examine the effect of compact coordinates on storage and contraction efficiency.

CarNet~\cite{supp-ref52} provides another closely related irreducible Cartesian framework. It combines symmetric-traceless natural tensors, explicit product projectors built from Kronecker deltas and Levi--Civita tensors, and decomposition/reconstruction maps for physical tensors with prescribed index symmetries. It stores rank-$\ell$ features with $3^\ell$ Cartesian components.

FlashCart~\cite{supp-refFlashCart}, posted after the ICTC preprint, also stores rank-$\ell$ symmetric-traceless tensors in their $2\ell+1$ independent components and generates GPU kernels from symbolically simplified products and derivatives. Its couplings are restricted to natural parity, $\ell_1+\ell_2+\ell_3$ even, for the group $O(3)$, and its readout maps scalar channels to energies. Pseudotensor outputs such as the cross product of two vectors, planar $O(2)$ carriers and spin-coupled carriers therefore lie outside its construction.

Equivariant layers can also be obtained from generator constraints alone. EMLP~\cite{supp-refEMLP} shows that equivariance to a matrix group with finitely many connected components holds if and only if it holds for the Lie-algebra and discrete generators, and it solves the stacked constraints for a null space by singular value decomposition or Krylov iteration. It applies this solver directly to tensor representations, so an $O(3)$ feature of rank $k$ keeps $3^k$ components and no irreducible decomposition or Clebsch--Gordan coefficient is formed. lie-nn~\cite{supp-ref10} generalizes MACE to reductive Lie groups. Its appendix outlines an alternative in which polynomials of an input representation are block-diagonalized numerically and couplings are computed within the resulting irreducible subspaces. Its library tabulates irreducible representations with explicit generators, using real spherical harmonics for $SO(3)$ and $O(3)$, and infers the couplings of other representations numerically from the generator null-space equation. Generic representations are reduced numerically, which returns irreducible components in a numerically determined basis.

ICTC uses the generator criterion of EMLP for the couplings that polynomial multiplication does not generate. It differs in how the carriers are obtained and represented. The Laplacian kernel identifies each spatial irreducible subspace in closed form, and the Gaussian inner product fixes orthonormal Cartesian coordinates for it. Fischer decomposition gives the couplings with $\ell_1+\ell_2-\ell_3$ even directly from polynomial products, and the generator constraints act on the compact carriers with $d_{\ell_1}d_{\ell_2}d_{\ell_3}$ unknowns. For spin-coupled carriers, the Casimir operator of the combined spatial and spin generators selects each total-angular-momentum eigenspace, which is then embedded orthonormally (Section~\ref{SI-app:spin-carriers}). \supptabref{SI-tab:construction-comparison} summarizes these differences.

\begin{table}[!htbp]
\centering\footnotesize
\caption{Constructions of equivariant features and couplings. Storage is the number of components held for one rank-$\ell$ irreducible feature, or for a rank-$k$ tensor where features are not decomposed. Readout states how physical Cartesian tensors are obtained.}
\label{SI-tab:construction-comparison}
\setlength{\tabcolsep}{3pt}
\begin{tabularx}{\textwidth}{@{}>{\raggedright\arraybackslash}p{2.1cm}>{\raggedright\arraybackslash}p{1.3cm}>{\raggedright\arraybackslash}X>{\raggedright\arraybackslash}X>{\raggedright\arraybackslash}p{2.3cm}>{\raggedright\arraybackslash}p{2.2cm}@{}}
\toprule
Method & Storage & Irreducible space and coordinates & Couplings & Readout & Groups \\
\midrule
e3nn, MACE~\cite{supp-ref2,supp-ref1} & $2\ell+1$ & Real spherical harmonics & Tabulated Clebsch--Gordan coefficients & Fixed linear maps & $O(3)$ \\
ICTP~\cite{supp-ref23} & $3^\ell$ & Symmetric-traceless tensors in Cartesian indices & Contractions, identity insertions and Levi--Civita tensors & Direct & $O(3)$ \\
Shao et al.~\cite{supp-ref6} & $3^n$ & Decomposition matrices from Clebsch--Gordan parentage paths & Orthogonal bases of equivariant maps & Direct & $O(3)$ \\
Cartesian-3j, TACE~\cite{supp-ref4,supp-ref5} & $3^\ell$ & Irreducible Cartesian decomposition matrices & Cartesian-3j tensor products & Direct & $O(3)$ \\
CarNet~\cite{supp-ref52} & $3^\ell$ & Symmetric-traceless natural tensors & Projectors from Kronecker deltas and Levi--Civita tensors & Direct & $O(3)$ \\
FlashCart~\cite{supp-refFlashCart} & $2\ell+1$ & Independent components of symmetric-traceless tensors & Symbolically simplified natural-parity products & Scalar energies & $O(3)$ \\
EMLP~\cite{supp-refEMLP} & $3^k$ & Not decomposed & Numerical generator null space on full tensor representations & Direct & Matrix groups \\
lie-nn~\cite{supp-ref10} & Irrep dimension & Tabulated bases, real spherical harmonics for $O(3)$, or numerical reduction of generic representations & Tabulated formulas or numerical generator null space & Not provided & Reductive Lie groups \\
ICTC (this work) & $2\ell+1$ & Laplacian kernel or Casimir eigenspace with orthonormal Cartesian polynomial coordinates & Fischer decomposition of polynomial products, generator null space on compact carriers for remaining paths & Fixed linear maps & $O(3)$, $O(2)$, $SU(2)\times C_2$ \\
\bottomrule
\end{tabularx}
\end{table}

\supplementarysection{Supplementary Methods}{2}{Additional Carrier and Operator Constructions}

\label{SI-app:prototype-carriers}

The planar implementation and spin-coupled prototype extend the polynomial and generator constructions to different carrier families. Each stores features at the dimension of its irreducible representation and applies couplings in the same coordinates.

\subsection{Planar \texorpdfstring{$O(2)$}{O(2)} Carriers and Tensor Products}
\label{SI-app:o2-carriers}

A symmetric rank-$m$ planar tensor has $m+1$ independent monomials. Its harmonic subspace has dimension two for $m>0$. Write $V_\lambda$ for a carrier with label $\lambda\in\{0^+,0^-,1,2,\ldots\}$ and $d_\lambda=\dim V_\lambda$. The scalar dimensions are $d_{0^+}=d_{0^-}=1$, and $d_m=2$ for positive frequency $m$.

For $m>0$ and $\boldsymbol r=(x,y)^{\mathsf T}$, order the degree-$m$ monomials as $\boldsymbol p_m=(y^m,xy^{m-1},\ldots,x^m)^{\mathsf T}$. Expanding $(x+iy)^m$ gives the real and imaginary coefficient columns of $A_m\in\mathbb R^{(m+1)\times2}$:
\[
(A_m)_{a+1,1}=\binom{m}{a}\operatorname{Re}(i^{m-a}),\qquad
(A_m)_{a+1,2}=\binom{m}{a}\operatorname{Im}(i^{m-a}),\qquad a=0,\ldots,m.
\]

These columns span $H_m$, the kernel of $\partial_x^2+\partial_y^2$ in the degree-$m$ homogeneous polynomial space. Independent standard-normal variables $X,Y$ define the monomial Gram matrix
\[
(G_m)_{a+1,a'+1}=\mu_{a+a'}\mu_{2m-a-a'},\qquad
\mu_n=\mathbb E[X^n]=
\begin{cases}0,&n\text{ odd},\\(n-1)!!,&n\text{ even},\end{cases}
\qquad \mu_0=1.
\]

Gram--Schmidt in this metric, followed by the code's sign convention, gives the basis at $m=1,\ldots,6$:
\[
B_m=\frac{\eta_m}{\sqrt{2^{m-1}m!}}A_m,\qquad
\eta_m=(-1)^{\lfloor(m-1)/2\rfloor},\qquad
B_m^{\mathsf T}G_mB_m=I_2.
\]

At $m=0$, the polynomial construction selects the even scalar, with $B_0=\boldsymbol p_0=[1]$ and $d_0=1$. The harmonic values are $\boldsymbol h_m=B_m^{\mathsf T}\boldsymbol p_m$, and a compact coefficient vector $c\in\mathbb R^{d_m}$ reconstructs the polynomial $\boldsymbol p_m^{\mathsf T}B_mc$. For example, $\boldsymbol h_1=(x,y)^{\mathsf T}$ and $\boldsymbol h_2=((x^2-y^2)/2,xy)^{\mathsf T}$.

For $m>0$, the column features satisfy $\boldsymbol h_m(g\boldsymbol r)=\rho_m(g)\boldsymbol h_m(\boldsymbol r)$. For a rotation $R_\theta$ and the reflection $\sigma:(x,y)\mapsto(x,-y)$,
\[
\rho_m(R_\theta)=
\begin{pmatrix}\cos(m\theta)&-\sin(m\theta)\\
\sin(m\theta)&\cos(m\theta)\end{pmatrix},\qquad
\rho_m(\sigma)=\begin{pmatrix}1&0\\0&-1\end{pmatrix}.
\]

The scalar actions are $\rho_{0^+}(g)=1$ and $\rho_{0^-}(g)=\det g$ for $g\in O(2)$.

Two positive input frequencies couple to $m_1+m_2$ and $|m_1-m_2|$. Equal frequencies give both scalar branches $0^+$ and $0^-$ at zero frequency. Polynomial multiplication and Fischer extraction construct the frequency and even-scalar couplings. Set $L=m_1+m_2$ and $m=L-2k$, with $k=0,\ldots,\lfloor L/2\rfloor$. The matrix $F_{m,k}\in\mathbb R^{(L+1)\times(m+1)}$ multiplies monomial coefficients by $r^{2k}$, where $r^2=x^2+y^2$. The lifted basis $Q_{L,m}=F_{m,k}B_m$ has shape $(L+1)\times d_m$. Its extractor $\Pi_{L\to m}\in\mathbb R^{d_m\times(L+1)}$ solves
\[
\bigl(Q_{L,m}^{\mathsf T}G_LQ_{L,m}\bigr)\Pi_{L\to m}
=Q_{L,m}^{\mathsf T}G_L.
\]

Distinct frequencies are orthogonal in $G_L$, so this extracts the coefficients of the $r^{2k}H_m$ block. With the planar monomial multiplication matrix $M^{(2)}_{m_1,m_2}$ of shape $(L+1)\times[(m_1+1)(m_2+1)]$, the unnormalized coupling is
\[
\widetilde C^{m_3}_{m_1,m_2}(u,v,w)
=e_w^{\mathsf T}\Pi_{L\to m_3}M^{(2)}_{m_1,m_2}
\bigl(B_{m_1}e_u\otimes B_{m_2}e_v\bigr).
\]

Here $m_3=0$ denotes the even scalar. The unit vectors $e_u,e_v,e_w$ select the two input components and the output component. The stored axes are $(u,v,w)$, with shape $d_{m_1}\times d_{m_2}\times d_{m_3}$.

For equal input frequencies, the odd scalar follows from $a_1b_2-a_2b_1$. Scalar--scalar products multiply their reflection parities. In scalar--frequency products, $0^+$ acts by the identity and $0^-$ by $J=\left(\begin{smallmatrix}0&-1\\1&0\end{smallmatrix}\right)$, giving $\omega J\boldsymbol a$ for an odd scalar $\omega$. The input axis precedes the output axis, so the stored matrix is $J^{\mathsf T}$. Operator initialization applies component normalization to every allowed path:
\[
\begin{aligned}
C^{\lambda_3}_{\lambda_1,\lambda_2}
&=\frac{\sqrt{d_{\lambda_3}}}{\|\widetilde C^{\lambda_3}_{\lambda_1,\lambda_2}\|_F}
\,\widetilde C^{\lambda_3}_{\lambda_1,\lambda_2},\\
\|C^{\lambda_3}_{\lambda_1,\lambda_2}\|_F^2&=d_{\lambda_3}.
\end{aligned}
\]

The basis, extractors, and coupling coefficients are constructed and cached in FP64. Model computation contracts compact features with these coefficients and trainable path weights.

For $V_1\otimes V_1=V_{0^+}\oplus V_{0^-}\oplus V_2$, column vectors $\boldsymbol a=(a_x,a_y)^{\mathsf T}$ and $\boldsymbol b=(b_x,b_y)^{\mathsf T}$ give the normalized outputs
\[
\begin{aligned}
s&=(a_xb_x+a_yb_y)/\sqrt2,\\
\omega&=(a_xb_y-a_yb_x)/\sqrt2,\\
\boldsymbol t&=(a_xb_x-a_yb_y,\;a_xb_y+a_yb_x)^{\mathsf T}/\sqrt2.
\end{aligned}
\]

These trace, antisymmetric, and symmetric-traceless coordinates form an orthogonal basis change on $\mathbb R^2\otimes\mathbb R^2$ and reconstruct the full planar rank-two tensor.

\begin{table}[H]
\centering
\caption{Construction and compact computation of planar ICTC.}
\label{SI-tab:o2-construction}
\footnotesize\setlength{\tabcolsep}{4pt}
\begin{tabularx}{\textwidth}{@{}>{\raggedright\arraybackslash}p{.16\textwidth}Y>{\raggedright\arraybackslash}p{.26\textwidth}@{}}
\toprule
Stage & Operation & Dimensions \\
\midrule
Construction & Enumerate the independent monomials of a symmetric rank-$m$ planar tensor & $2^m\to m+1$ \\
 & Expand $(x+iy)^m$. Orthonormalize its real coefficient columns in $G_m$ and fix their signs & $m+1\to d_m=2$\newline $B_m:(m+1)\times2$ \\
 & Lift by $r^{2k}$ and solve the Gram system for Fischer extraction & $\Pi_{L\to m}:$\newline $d_m\times(L+1)$ \\
 & Multiply basis polynomials and extract the allowed output block & $\widetilde C:$\newline $d_{\lambda_1}\times d_{\lambda_2}\times d_{\lambda_3}$ \\
 & Add odd-scalar branches. Normalize and cache every allowed coupling & $\|C^{\lambda_3}_{\lambda_1,\lambda_2}\|_F^2=d_{\lambda_3}$ \\
\addlinespace[3pt]
Model computation & Contract compact features with cached coefficients and path weights & Angular axes\newline $d_{\lambda_1},d_{\lambda_2},d_{\lambda_3}$ \\
\bottomrule
\end{tabularx}
\tablenote{
$m$ is the frequency, $L=m_1+m_2$ the product degree, and $k=(L-m)/2$. $\lambda_i$ labels a carrier: $d_{0^+}=d_{0^-}=1$, and $d_m=2$ for $m>0$. $G_m$ is the monomial Gram matrix, $B_m$ the harmonic basis, $\Pi_{L\to m}$ the Fischer extractor, and $\widetilde C$ the unnormalized coupling. The first two rows show the full, symmetric, and harmonic dimensions for $m>0$. Construction starts from the monomials.
}
\end{table}

The FP64 validation covers all 85 admissible angular paths with input and output frequencies up to six, with 16 random inputs and 15 angles for rotations and rotated reflections. It also checks vector--Jacobian product (VJP) covariance with respect to both inputs and a scalar path weight (\supptabref{SI-tab:o2-validation}).

\begin{table}[H]
\centering
\caption{FP64 validation of the planar carrier and coupling construction.}
\label{SI-tab:o2-validation}
\footnotesize\setlength{\tabcolsep}{3pt}
\begin{tabular*}{\textwidth}{@{\extracolsep{\fill}}llrr@{}}
\toprule
Check & Precision & Max. abs. & Relative residual \\
\midrule
Planar harmonic values & FP64 & $2.22\times10^{-16}$ & $1.03\times10^{-15}$ \\
Tensor products, 85 paths & FP64 & $5.88\times10^{-15}$ & $2.08\times10^{-15}$ \\
Input and weight VJPs & FP64 & $1.87\times10^{-14}$ & $2.55\times10^{-15}$ \\
\bottomrule
\end{tabular*}
\tablenote{
The checks are run with seed 20261011, 16 random samples, 15 angles, rotations and rotated reflections, with input/output frequency cutoff six. Absolute residuals are the largest componentwise difference. Relative residuals are normalized by the reference Euclidean norm. VJPs cover both inputs and a scalar path weight.
}
\end{table}

\subsection{Spin-Coupled Carriers}\label{SI-app:spin-carriers}

The spin prototype augments a spatial ICTC carrier by an explicit spin carrier. It is intended for settings where spinorial channels, spin-resolved features, or operator-valued targets require a total-angular-momentum convention. DeepH-E3~\cite{supp-ref25} and MACE-H~\cite{supp-ref26} predict Hamiltonians with spin--orbit coupling through equivariant orbital and spin-block constructions. The prototype here combines spatial and spin carriers in a total-angular-momentum basis. Rotations act through the double cover $SU(2)$, and an independent $C_2$ factor carries the inversion-parity label.

Start from a spatial ICTC carrier $H_\ell$ and a spin-$S$ carrier $V_S$. The unreduced carrier is
\begin{equation}
H_\ell\otimes V_S .
\end{equation}

With anti-Hermitian generators, the simultaneous spatial-spin rotation generator is
\begin{equation}
K_a=J_a^{(\ell)}\otimes I+I\otimes S_a .
\end{equation}

The compact spin-coupled carrier is selected by total angular momentum,
\begin{equation}
r=(\ell,S,j,p),
\end{equation}
where $p$ is the external inversion-parity label. It is the eigenspace of the positive Casimir operator
\begin{equation}
\Omega=-(K_x^2+K_y^2+K_z^2)
\end{equation}
with eigenvalue $j(j+1)$. If $E_r$ is an orthonormal embedding of this eigenspace into $H_\ell\otimes V_S$, the restricted carrier generator is
\begin{equation}
J_a^{(r)}=E_r^\dagger K_a E_r .
\end{equation}

Here $E_r^\dagger$ is the conjugate transpose. For spin-zero real carriers it reduces to the ordinary transpose.

Tensor products between two such carriers are obtained from the generator null-space equation with $J_a^{(r)}$ substituted for ordinary spatial generators. The selection rules are the carrier-construction condition $|\ell-S|\le j\le\ell+S$, the total-angular-momentum product rule $|j_1-j_2|\le j_3\le j_1+j_2$, and the parity rule $p_3=p_1p_2$. The allowed values advance in unit steps: $j=|\ell-S|,|\ell-S|+1,\ldots,\ell+S$ and $j_3=|j_1-j_2|,|j_1-j_2|+1,\ldots,j_1+j_2$. For an operator-valued basis, each matrix $T_q$ with row carrier $r_{\mathrm{row}}$, column carrier $r_{\mathrm{col}}$, and output carrier $r_{\mathrm{out}}$ satisfies
\begin{equation}
J_a^{(\mathrm{row})}T_q-T_qJ_a^{(\mathrm{col})}
=\sum_p J_a^{(\mathrm{out})}(p,q)T_p .
\end{equation}

This is the covariance condition for an operator-valued basis: rotating row and column spaces must be equivalent to rotating the output carrier. Tensor-product rotation covariance is summarized in \supptabref{SI-tab:equivariance-residuals}. Carrier and path labels and discrete-action checks are detailed below.

\paragraph{Validation paths and discrete actions.}
\supptabref{SI-tab:spin-validation-paths} lists the carriers and all six paths in the archived continuous-rotation validation. Its three tensor-product paths supply the spin-coupled entry in \supptabref{SI-tab:equivariance-residuals}. A spin-$j$ carrier stores $2j+1$ complex coefficients. The three tensor-product tests comprise six independent trials per path and use seeds $881$, $882$ and $883$ in the order listed. Each trial draws a three-component standard Gaussian axis, normalizes it in the rotation routine, draws a standard Gaussian angle and independent Gaussian real and imaginary input coefficients. Matrix-basis covariance is tested about the axis $(0.2,0.3,0.4)$ at angle $0.37$ radians for every output-basis component. The MACE-ICTC repository provides the \href{https://github.com/Parity-LRX/MACE-ICTC/blob/main/benchmarks/paper/scripts/validate_representation_equivariance.py}{validation script} and \href{https://github.com/Parity-LRX/MACE-ICTC/blob/main/benchmarks/paper/validation/representation_equivariance_validation.md}{residual report}.

\begin{table}[!htbp]
\centering\small
\caption{Carriers and coupling paths in the archived spin-coupled validation. The labels denote $(\ell,S,j,p)$. The symbols $+$ and $-$ are the external inversion eigenvalues. All calculations run on CPUs in complex128. A matrix path denotes row $\otimes$ column$^\ast\to$ output.}
\label{SI-tab:spin-validation-paths}
\setlength{\tabcolsep}{5pt}
\begin{tabular*}{\textwidth}{@{\extracolsep{\fill}}llrllr@{}}
\toprule
Label & $(\ell,S,j,p)$ & Dimension & Label & $(\ell,S,j,p)$ & Dimension\\
\midrule
A & $(0,\tfrac12,\tfrac12,+)$ & 2 & E & $(2,1,1,+)$ & 3\\
B & $(1,0,1,-)$ & 3 & F & $(2,1,2,-)$ & 5\\
C & $(1,\tfrac12,\tfrac32,-)$ & 4 & G & $(1,\tfrac12,\tfrac12,-)$ & 2\\
D & $(0,0,0,+)$ & 1 & H & $(1,0,1,+)$ & 3\\
\bottomrule
\end{tabular*}
\smallskip
\begin{tabular*}{\textwidth}{@{\extracolsep{\fill}}llll@{}}
\toprule
Test & Left / row & Right / column & Output\\
\midrule
Tensor product, seed 881 & A & B & C\\
Tensor product, seed 882 & A & A & D\\
Tensor product, seed 883 & E & B & F\\
Matrix basis & A & A & D\\
Matrix basis & A & G & B\\
Matrix basis & G & C & H\\
\bottomrule
\end{tabular*}
\end{table}

The $SU(2)$ center and the external inversion act as
\[
D_j(-I_{SU(2)})=(-1)^{2j}I_{2j+1},\qquad D_r(\mathcal I)=pI_{2j+1}.
\]

A supplementary CPU validation evaluates these identities on all eight carriers, including half-integer $j=\tfrac12,\tfrac32$, and changes the output parity in each tensor-product path. \supptabref{SI-tab:spin-discrete-audit} gives the measured residuals. The largest center residual is $2.68\times10^{-15}$. The inversion residuals and coupling tensors with the altered output parity are zero.

\begin{table}[!htbp]
\centering\small
\caption{Supplementary discrete-action validation for the archived spin-coupled carrier set. The carrier labels are defined in \supptabref{SI-tab:spin-validation-paths}. The center check evaluates a $2\pi$ rotation about $(0.2,0.3,0.4)$ and compares it with $(-1)^{2j}I$. The inversion check compares the external $C_2$ action with $pI$. All operations use CPU complex128.}
\label{SI-tab:spin-discrete-audit}
\begin{tabular*}{\textwidth}{@{\extracolsep{\fill}}lrrr@{}}
\toprule
Carrier & Complex dimension & Center residual & Inversion residual \\
\midrule
A & 2 & 8.649033e-16 & 0.0 \\
B & 3 & 1.720846e-15 & 0.0 \\
C & 4 & 2.678689e-15 & 0.0 \\
D & 1 & 0.000000e+00 & 0.0 \\
E & 3 & 1.665462e-15 & 0.0 \\
F & 5 & 1.402276e-15 & 0.0 \\
G & 2 & 1.319445e-15 & 0.0 \\
H & 3 & 1.720846e-15 & 0.0 \\
\bottomrule
\end{tabular*}
\par\smallskip\begin{minipage}{\textwidth}\footnotesize
Changing the output parity in each of the three archived tensor-product paths gives an identically zero coupling tensor.
\end{minipage}
\end{table}

\paragraph{Validation summary.} \supptabref{SI-tab:model-validation} collects the maximum errors and residuals of the representation, conversion and equivariance tests reported in the main text for the spatial, planar and spin-coupled carriers.

\begin{table}[H]
\centering
\footnotesize
\setlength{\tabcolsep}{4pt}

\captionsetup{font=small,skip=4pt}
\renewcommand{\arraystretch}{0.87}
\caption{Maximum errors and residuals by representation family. Real-valued tests use FP64 and spin-coupled tests use complex128. All tests run on CPU except the cuEq contraction test (A100 GPU). Relative residuals divide the Euclidean norm of the difference in main-text Eq.~\eqref{eq:equivariance-residual} by that of the reference output. Node features are dimensionless. For the model-conversion tests, energies and positions are expressed in eV and \AA, giving force differences in eV\,\AA$^{-1}$. Energy differences are reported as relative errors. Dashes denote unreported metrics.}
\label{SI-tab:model-validation}
\label{SI-tab:equivariance-residuals}
\begin{tabularx}{\textwidth}{@{}>{\centering\arraybackslash}p{0.18\textwidth}>{\centering\arraybackslash}p{0.32\textwidth}>{\centering\arraybackslash}X>{\centering\arraybackslash}X@{}}
\toprule
Representation family & Validation test & Absolute error / residual & Relative error / residual \\
\midrule
\multirow{4}{0.18\textwidth}{\centering $O(3)$\\\scriptsize Spatial carriers\\and MACE} & Node features after basis conversion (FP64) & $6.07\times10^{-17}$ & \textemdash \\
 & Converted MACE model & Force $3.05\times10^{-16}$ & Energy $3.71\times10^{-16}$ \\
 & cuEq contraction (FP64) & $1.67\times10^{-16}$ & $5.42\times10^{-16}$ \\
 & Equivariance test & $2.22\times10^{-16}$ & $5.76\times10^{-16}$ \\
\midrule
\shortstack{$O(2)$\\{\scriptsize Planar carriers}} & Equivariance test & $5.88\times10^{-15}$ & $2.08\times10^{-15}$ \\
\midrule
\shortstack{$SU(2)\times C_2$\\{\scriptsize Spin-coupled carriers}} & Equivariance test & $8.91\times10^{-15}$ & $2.79\times10^{-15}$ \\
\bottomrule
\end{tabularx}
\end{table}

\supplementarysection{Supplementary Methods}{3}{Reproducibility Environment and Benchmark Conventions}\label{SI-sec:benchmark-validation-records}

HPX denotes the optimized $O(3)$ backend throughout this work. Per-experiment settings are given with each protocol. In retained validation figures, the labels ``HP'' and ``ICTC HP'' denote HPX.

The protocols below specify the training scans, inference size searches and fixed-load deployment measurements.

\subsection{Hardware and Software Environment}

TF32 matrix multiplication rounds FP32 inputs to 10 fraction bits and accumulates in FP32, compared with 23 fraction bits in full FP32. The benchmark disables TF32~\cite{supp-refPyTorchCUDA} for matrix multiplication and convolution to retain FP32 precision in forces and their derivatives. CUDA Graph replay is also disabled. A captured graph fixes tensor shapes and memory addresses, whereas the number of atoms, edges and halo entries changes between molecular-dynamics steps and between benchmark sizes, so every backend runs in dynamic execution.

The isolated-operator comparison in main-text Figure~\ref{fig:operator-time-memory} runs on $40$\,GB A100 GPUs in FP32. Archived RTX 4090D reference measurements are retained separately. The HPX whole-model comparison in \suppmethodsref{SI-sec:hp-wholemodel} also runs on $40$\,GB A100 GPUs, with Triton 3.3.1 and FP32 arithmetic with TF32 disabled on both platforms. The software stack for the spatial benchmark runs included PyTorch 2.7.1, e3nn 0.5.9, MACE 0.3.16, cuEquivariance 0.10.0, cartnn 0.5.8, and official ICTP at commit \texttt{f40592a}. The ICTP software in the isolated-operator benchmark was developed by NEC Laboratories Europe GmbH and was included as an unmodified external non-commercial research dependency.

The numerical checks in \supptabref{SI-tab:model-validation} run with PyTorch 2.7.1, MACE 0.3.16, e3nn 0.5.6 and NumPy 2.4.4. The representation and model-conversion tests run on CPU. The archived angular-basis test compares post-product features after the orthogonal change of angular basis at each degree in a two-interaction, $C=16$, $L=2$, $40$-atom model. The conversion results summarize $24$ graph/backend/first-layer cases. The spatial harmonic test covers $\ell=0,\ldots,3$. Planar and spin tests follow the protocols in Sections~\ref{SI-app:o2-carriers} and~\ref{SI-app:spin-carriers}. An A100 test compares seven cuEq symmetric-contraction configurations with the MACE reference, covering correlation orders $1$--$4$, with cuEquivariance 0.10.0 and cuEquivariance-Torch 0.10.0. FP64 is selected before backend import and coefficient construction. The corresponding FP32 adapter checks give a maximum absolute difference of $8.94\times10^{-8}$. See the \href{https://github.com/Parity-LRX/MACE-ICTC/tree/main/benchmarks/paper}{MACE-ICTC benchmarks} and the \href{https://doi.org/10.5281/zenodo.23206205}{earlier ICTC archive} for validation protocols and numerical records.

The isolated tensor-product benchmark fixes the edge count, angular configuration, precision, and channel count to expose the cost of angular coupling. The whole-model synthetic benchmark embeds the angular operators in complete equivariant graph workloads implemented by the MACE test harness to expose the effect of graph size, aggregation, radial terms, compilation, and backend overhead. Dataset-level accuracy and long-time molecular-dynamics validation are supplied by the training and MD experiments of the main text.

Compiled and generated-kernel timings are measured after warmup under the recorded precision, graph shapes, and software versions. Numerical correspondence checks cover basis and equivariance residuals and converted-model energy/force differences at fixed precision and graph ordering.

\subsection{Backend Labels and Retained Records}

Benchmark scripts and selected records are available under \texttt{benchmarks/paper/} in the public MACE-ICTC repository. The published experiment archive contains reference operator and whole-model measurements, rMD17 and liquid-water training records, empirical NTK spectra, representation-layer validation, environment metadata, and plotting assets. The \href{https://doi.org/10.5281/zenodo.25800153}{companion Zenodo deposit} contains the molecular dynamics inputs, trajectories, precision checks, HPX benchmarks and HPX source release. The Source Data include the figure inputs and tables.

In the archived reference whole-model benchmark, MACE e3nn denotes native mace-torch with the e3nn spherical tensor-product path, and MACE-cuEq denotes native mace-torch with cuEquivariance enabled for eligible spherical contractions. ICTC eager denotes MACE-ICTC with the bridge-U symmetric-contraction backend in PyTorch eager execution. ICTC compiled retains the same bridge-U backend, but the meaning of compilation depends on the workload: training follows a make\_fx/Inductor force-loss path in which the forward pass and inner force derivative are flattened before the outer loss backward. For inference, AOTInductor export captures the forward pass and first-order force derivative in a deployable energy-and-force artifact. ICTC+cuEq compiled denotes the same MACE-ICTC surrounding model with a cuEquivariance-compatible symmetric-contraction backend before the corresponding training or inference compilation route.

For each benchmark figure, the retained records include the model configuration, hidden and edge angular cutoffs, channel count, graph or directed-edge count, precision, backend mode, warmup policy, number of timed iterations, and whether the measurement covers forward only or forward + backward. For model-correspondence validation, the retained records include the source model metadata when applicable, bridge residuals on held-out directions, energy and force residuals against the source implementation, and the rotation-invariance or equivariance residuals that detect convention errors.

For the matched training runs, the archived records include per-mode logs, per-seed force and energy RMSE curves, aggregate best-force and final-energy summaries, and the plotting script that generated the manuscript figures. The reported comparison fixes the training recipe, channel scale, interaction depth, loss weighting, and optimizer settings. The archive includes the three revised MD17 molecules and the completed 300-epoch Cheng liquid-water split, together with the corresponding dataset-preparation metadata, unit-conversion notes, and empirical NTK spectra.

The experiments test whether ICTC preserves the scalar function of the source model, how the representation-layer implementation affects throughput under controlled workloads, and how the matched parameterizations behave during finite training runs.

\paragraph{Raw benchmark data.}\label{SI-sec:raw-benchmark-data}

\supptabref{SI-tab:operator-a100-reference-time} and~\supptabref{SI-tab:operator-native-scan} give the $40$\,GB A100 operator timings shown in main-text Figure~\ref{fig:operator-time-memory}. Archived RTX 4090D isolated-operator data are given in \supptabref{SI-tab:operator-time-50k} and~\supptabref{SI-tab:appendix-operator-throughput}. Whole-model data for $\nu=3$ are reported in \supptabref{SI-tab:hp-wholemodel-8192}, Supplementary Tables~\ref{SI-tab:hpx-grid-c32}--\ref{SI-tab:hpx-grid-c128}, and \suppmethodsref{SI-sec:hp-wholemodel}.

\supplementarysection{Supplementary Methods}{4}{Operator-Level Benchmarks}

\subsection{Archived Reference Operator Benchmark}

\supptabref{SI-tab:appendix-operator-backend-scope} records the backend and fusion level associated with each label, \supptabref{SI-tab:appendix-operator-fwbw-timing-audit} records representative forward-plus-backward timings for the archived $100{,}000$-edge workload, and \supptabref{SI-tab:appendix-operator-path-shape-audit} records the path set size, per-edge tensor-product weight count, and coordinate counts for the plotted angular configurations. ``Codegen fused'' denotes the generated tensor-product contraction implemented by e3nn and cartnn, ``native per-block opt\_einsum\_fx'' denotes the unmodified official ICTP execution path, and ``compiled wrapper'' denotes the flat-input/output ICTC wrapper captured by torch.compile. cartnn and ICTP both represent irreducible content in constrained $3^\ell$ Cartesian coordinates. cartnn contracts Cartesian-3j coefficients, and ICTP applies explicit symmetrization and trace-removal blocks. ICTC and spherical e3nn instead store compact $2\ell+1$ component carriers. The ICTP adapter verifies equality of the natural-parity path set and path-preserving output width, finite input/weight gradients, and rotation covariance plus symmetry/traceless residuals below $10^{-15}$ in float64 before timing. cartnn and ICTP are reported at the isolated-operator level because neither provides the MACE higher-body symmetric contraction used in the whole-model workload. The $(1,1)$ row is the dimensional control, because compact and ambient Cartesian coordinate counts coincide there.

\begin{table}[H]
\centering
\scriptsize
\caption{Operator-benchmark backend and fusion scope. All rows share the same path set in main-text Eq.~\eqref{eq:operator-path-set}, the same channel count $C=64$, the same directed-edge count in the plotted operator figure, and externally supplied per-edge tensor-product weights.}
\label{SI-tab:appendix-operator-backend-scope}
\begin{tabularx}{\textwidth}{@{}>{\raggedright\arraybackslash}p{0.17\textwidth}>{\raggedright\arraybackslash}p{0.34\textwidth}>{\raggedright\arraybackslash}p{0.29\textwidth}Y@{}}
\toprule
Label & Operator & Angular coordinate layout & Fusion level \\
\midrule
e3nn & e3nn.o3.TensorProduct with Wigner-$3j$ coefficients & compact spherical, $\tilde d_\ell=2\ell+1$ & codegen fused \\
cartnn & cartnn.o3.TensorProduct with Cartesian-3j coefficients & Cartesian tensor-coordinate layout, $\tilde d_\ell=3^\ell$ & codegen fused \\
ICTP & Official ICTP WeightedTensorProduct with external per-edge \texttt{uvu} weights & constrained Cartesian tensor-coordinate layout, $\tilde d_\ell=3^\ell$ & native per-block opt\_einsum\_fx \\
CarNet primitive adapter & Official weighted natural-tensor primitive, concatenated per path & constrained Cartesian coordinates, $\tilde d_\ell=3^\ell$ & native per-path einsum. No wrapper compilation \\
ICTC compiled & MACE-ICTC edge-weighted path-preserving tensor product & compact ICTC harmonic coordinates, $\tilde d_\ell=2\ell+1$ & compiled wrapper \\
\bottomrule
\end{tabularx}
\end{table}

\begin{table}[H]
\centering
\scriptsize
\setlength{\tabcolsep}{2.5pt}
\caption{Representative FP32 forward-plus-backward timing for the isolated operator benchmark on RTX 4090D for the archived $100{,}000$-edge comparison. All rows correspond to $C=64$, $10^5$ directed edges, identical natural-parity paths, and identical per-edge tensor-product weight counts. ``OOM'' denotes the recorded CUDA out-of-memory cell for that backend and configuration.}
\label{SI-tab:appendix-operator-fwbw-timing-audit}
\begin{tabular}{crrrr}
\toprule
$(L_h,L_e)$ & e3nn ms & cartnn ms & ICTP ms & ICTC ms \\
\midrule
(1,1) & 7.66 & 7.66 & 7.54 & 10.85 \\
(1,2) & 13.48 & 13.49 & 11.98 & 14.39 \\
(2,2) & 50.80 & 62.64 & 67.25 & 45.64 \\
(2,3) & 67.47 & 81.61 & 82.33 & 56.91 \\
(3,3) & 174.80 & OOM & OOM & 128.67 \\
\bottomrule
\end{tabular}
\end{table}

\begin{table}[H]
\centering
\scriptsize
\caption{Path, tensor-product weight, and coordinate counts for the isolated operator benchmark. The path set is main-text Eq.~\eqref{eq:operator-path-set}, with output cutoff equal to $L_h$. The tensor-product weight count is $C|\mathcal{P}|$ for $C=64$. The coordinate columns report flattened hidden-input, edge-input, and path-preserving output sizes per edge before graph aggregation. The final columns count the entries in dense angular coupling tensors, $\sum_{(\ell_1,\ell_2,\ell_3)\in\mathcal{P}} \tilde d_{\ell_1}\tilde d_{\ell_2}\tilde d_{\ell_3}$, for either compact $\tilde d_\ell=2\ell+1$ or Cartesian-coordinate $\tilde d_\ell=3^\ell$ dimensions.}
\label{SI-tab:appendix-operator-path-shape-audit}
\begin{tabularx}{\textwidth}{@{}C{0.075\textwidth}C{0.065\textwidth}C{0.080\textwidth}C{0.135\textwidth}C{0.135\textwidth}C{0.135\textwidth}C{0.135\textwidth}@{}}
\toprule
$(L_h,L_e)$ & $|\mathcal{P}|$ & TP weights & Compact coords & Ambient coords & Compact dense entries & Ambient dense entries \\
\midrule
(1,1) & 4  & 256  & 256 / 4 / 512     & 256 / 4 / 512      & 28   & 28 \\
(1,2) & 5  & 320  & 256 / 9 / 704     & 256 / 13 / 704     & 73   & 109 \\
(2,2) & 11 & 704  & 576 / 9 / 2240    & 832 / 13 / 3264    & 363  & 1243 \\
(2,3) & 13 & 832  & 576 / 16 / 2752   & 832 / 40 / 4032    & 573  & 2701 \\
(3,3) & 23 & 1472 & 1024 / 16 / 6336  & 2560 / 40 / 15808  & 1875 & 27487 \\
\bottomrule
\end{tabularx}
\end{table}

\paragraph{Reference operator time and memory.}
The archived RTX 4090D reference comparison is measured with $50{,}000$ directed edges, FP32 and 64 channels on RTX 4090D. Every backend/configuration/mode runs in an independent process with PyTorch 2.7.1, CUDA 12.8, TF32 disabled and \texttt{expandable\_segments:True}. After 20 warmup calls, including compilation, outputs are released, leaf gradients are set to \texttt{None}, unused objects are collected, the allocator cache is cleared and CUDA is synchronized. Five isolated complete calls record peak allocated memory. The largest value is reported in GiB ($2^{30}$ bytes). Timing comprises five groups of 20 complete calls measured with CUDA events and reports the median group mean. Forward + backward includes the squared-output loss and gradients of input features and external tensor-product weights. Edge features remain fixed. Both measurements release the previous output and clear gradients before each call. Input construction and compilation are outside the measurements. \supptabref{SI-tab:operator-memory-50k} and~\supptabref{SI-tab:operator-time-50k} contain all results. Baseline, incremental and reserved allocations, individual timing means and peak samples are archived. Allocated memory excludes CUDA driver/context allocations. These ICTC reference rows retain the extra trainable TP base coefficients. The fixed-base comparison with cuEq is reported separately in \suppmethodsref{SI-sec:operator-native-interfaces}.

\begin{figure}[!htbp]
\centering
\includegraphics[width=0.98\textwidth]{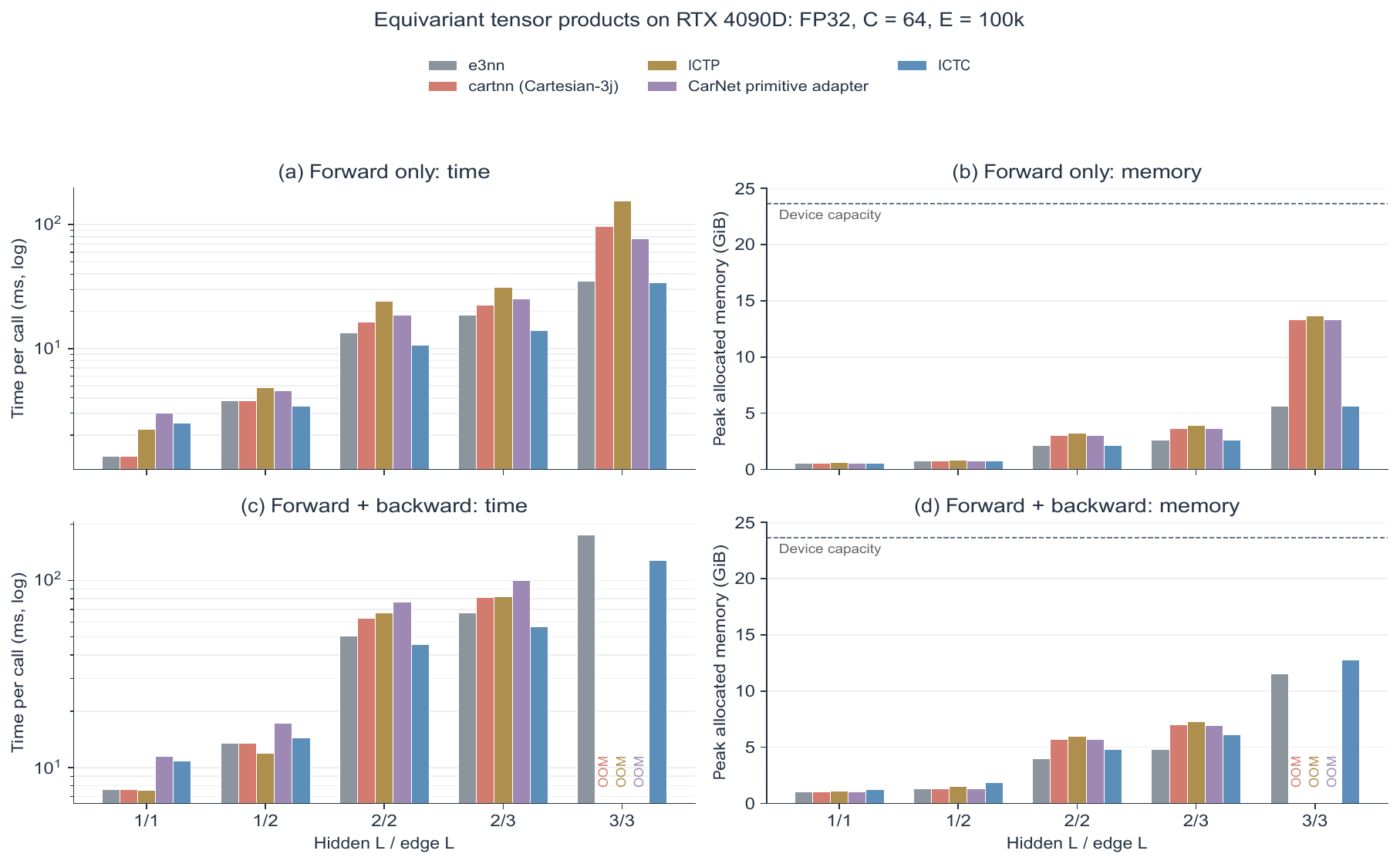}
\caption{Operator time and memory at $E=100{,}000$. Timings follow the archived protocol. Memory is the maximum allocated value from five complete calls after warmup. OOM denotes a failed configuration.}
\label{SI-fig:operator-100k}
\end{figure}

\paragraph{Larger workload.}
The $100{,}000$-edge results follow the same memory protocol and are retained in \supptabref{SI-tab:operator-memory} and \suppfigref{SI-fig:operator-100k}. Their archived timing protocol measures 50 calls after 20 warmups (30 for ICTC) and sums separate forward/backward medians. The new $50{,}000$-edge timings measure complete calls directly.

\begin{table}[H]
\centering
\caption{Peak allocated GPU memory in GiB at $E=50{,}000$ after warmup. Each entry is the maximum of five calls in an independent process.}
\label{SI-tab:operator-memory-50k}
\small\setlength{\tabcolsep}{5pt}
\begin{tabular*}{\textwidth}{@{\extracolsep{\fill}}llrrrrr@{}}
\toprule
Mode & $(L_h,L_e)$ & e3nn & cartnn & ICTP & CarNet & ICTC \\
\midrule
Forward & (1,1) & 0.29 & 0.29 & 0.31 & 0.29 & 0.29 \\
 & (1,2) & 0.38 & 0.38 & 0.43 & 0.38 & 0.38 \\
 & (2,2) & 1.08 & 1.51 & 1.61 & 1.51 & 1.07 \\
 & (2,3) & 1.30 & 1.83 & 1.96 & 1.83 & 1.30 \\
 & (3,3) & 2.84 & 6.66 & 6.83 & 6.66 & 2.83 \\
\addlinespace[3pt]
Forward + backward & (1,1) & 0.52 & 0.52 & 0.55 & 0.52 & 0.65 \\
 & (1,2) & 0.68 & 0.68 & 0.76 & 0.67 & 0.95 \\
 & (2,2) & 1.99 & 2.85 & 3.00 & 2.84 & 2.41 \\
 & (2,3) & 2.40 & 3.50 & 3.66 & 3.49 & 3.07 \\
 & (3,3) & 5.78 & 17.32 & 14.07 & 13.33 & 6.38 \\
\bottomrule
\end{tabular*}
\end{table}

\begin{table}[H]
\centering
\caption{Complete-call operator time in ms at $E=50{,}000$, FP32 and $C=64$ on RTX 4090D. Values are medians of five CUDA-event group means, each covering 20 calls after warmup.}
\label{SI-tab:operator-time-50k}
\small
\begin{tabular*}{\textwidth}{@{\extracolsep{\fill}}llrrrrr@{}}
\toprule
Mode & $(L_h,L_e)$ & e3nn & cartnn & ICTP & CarNet & ICTC \\
\midrule
Forward & (1,1) & 0.60 & 0.60 & 0.94 & 1.25 & 1.15 \\
 & (1,2) & 1.86 & 1.87 & 2.26 & 2.05 & 1.61 \\
 & (2,2) & 6.53 & 7.99 & 11.80 & 8.95 & 5.24 \\
 & (2,3) & 9.14 & 11.02 & 15.14 & 12.16 & 6.76 \\
 & (3,3) & 17.21 & 48.57 & 76.82 & 37.58 & 16.00 \\
\addlinespace[3pt]
Forward + backward & (1,1) & 3.71 & 3.71 & 3.54 & 5.42 & 5.44 \\
 & (1,2) & 6.81 & 6.80 & 5.83 & 8.59 & 7.99 \\
 & (2,2) & 26.31 & 32.98 & 34.92 & 39.95 & 25.24 \\
 & (2,3) & 35.01 & 43.00 & 42.82 & 51.84 & 30.21 \\
 & (3,3) & 91.06 & 217.48 & 265.54 & 172.35 & 68.49 \\
\bottomrule
\end{tabular*}
\end{table}

\begin{table}[H]
\centering
\caption{Peak allocated GPU memory in GiB at $E=100{,}000$ after warmup. Each entry is the maximum of five calls in an independent process.}
\label{SI-tab:operator-memory}
\small\setlength{\tabcolsep}{5pt}
\begin{tabular*}{\textwidth}{@{\extracolsep{\fill}}llrrrrr@{}}
\toprule
Mode & $(L_h,L_e)$ & e3nn & cartnn & ICTP & CarNet & ICTC \\
\midrule
Forward & (1,1) & 0.58 & 0.58 & 0.61 & 0.58 & 0.57 \\
 & (1,2) & 0.75 & 0.75 & 0.85 & 0.75 & 0.74 \\
 & (2,2) & 2.16 & 3.02 & 3.21 & 3.02 & 2.15 \\
 & (2,3) & 2.59 & 3.65 & 3.91 & 3.65 & 2.58 \\
 & (3,3) & 5.66 & 13.30 & 13.66 & 13.30 & 5.66 \\
\addlinespace[3pt]
Forward + backward & (1,1) & 1.02 & 1.02 & 1.09 & 1.02 & 1.27 \\
 & (1,2) & 1.33 & 1.34 & 1.50 & 1.32 & 1.86 \\
 & (2,2) & 3.96 & 5.68 & 5.98 & 5.67 & 4.82 \\
 & (2,3) & 4.78 & 6.98 & 7.30 & 6.96 & 6.11 \\
 & (3,3) & 11.54 & OOM & OOM & OOM & 12.74 \\
\bottomrule
\end{tabular*}
\end{table}

\begin{table}[H]
\centering
\caption{Total forward and backward time (ms) for isolated equivariant tensor products on an RTX 4090D in FP32 with $C{=}64$ and $10^5$ directed edges, by $(L_h,L_e)$ configuration. The last column is the ICTC speedup over the e3nn spherical baseline.}
\label{SI-tab:appendix-operator-throughput}
\begin{tabular}{lrrrrr}
\toprule
Config $(L_h,L_e)$ & e3nn & cartnn & ICTP & ICTC & ICTC speedup \\
\midrule
$(1,1)$ & 7.66 & 7.66 & 7.54 & 10.85 & 0.71$\times$ \\
$(1,2)$ & 13.48 & 13.49 & 11.98 & 14.39 & 0.94$\times$ \\
$(2,2)$ & 50.80 & 62.64 & 67.25 & 45.64 & 1.11$\times$ \\
$(2,3)$ & 67.47 & 81.61 & 82.33 & 56.91 & 1.19$\times$ \\
$(3,3)$ & 174.80 & -- & -- & 128.67 & 1.36$\times$ \\
\bottomrule
\end{tabular}
\end{table}

\subsection{Generated Tensor Products and Buffer Interfaces}\label{SI-sec:operator-native-interfaces}

The comparison runs in FP32 with TF32 and AMP disabled, $C=64$, $50{,}000$ independent edges, and $(L_h,L_e)=(1,1),(1,2),(2,2),(2,3),(3,3)$. The output cutoff is $L_h$. Natural-parity paths and path-preserving output multiplicities follow main-text Eq.~\eqref{eq:operator-path-set}. Forward + backward includes squared-output loss and gradients of input features and external tensor-product weights, with angular inputs fixed. Additional TP base coefficients are fixed to unity. The ICTC reference rows in main-text Figure~\ref{fig:operator-time-memory}(a--d) retain their trainable coefficients.

cuEq evaluates \texttt{ChannelWiseTensorProduct} through its \texttt{uniform\_1d} CUDA implementation with external weights. HPX runs \texttt{EdgeTensorProduct} through its general execution route: the Cartesian coefficient generator emits direct stores and joint adjoints, with \texttt{mul\_ir} conversions inside the TP autograd boundary. Both \texttt{ir\_mul} interfaces consume prepared native buffers. Both \texttt{mul\_ir} interfaces include internal layout conversions in the complete call. Basis, path-order, and normalization adaptation is prepared before measurement. These isolated calls consume supplied tensor-product weights. Whole-model message-weight generation and graph-message scheduling are outside their scope.

Each backend, operation, and angular configuration is measured in an independent process. After 20 warmups, time is the median of five synchronized CUDA-event means, each covering 20 complete calls. Peak allocated memory is the maximum of five isolated complete calls. Baseline and reserved counters are archived separately. All 60 fixed-base measurements and 50 reference measurements complete successfully. The software stack is PyTorch 2.7.1/CUDA 12.8, Triton 3.3.1, e3nn 0.5.9, MACE 0.3.16, and cuEquivariance 0.10.0.

All configurations and interfaces pass e3nn comparisons for outputs, first gradients, and mixed second gradients between angular inputs and input features or external tensor-product weights at 257 and 4096 rows. The elementwise tolerance is $2\times10^{-5}+2\times10^{-5}|\mathrm{reference}|$ and the global relative-$L^2$ tolerance is $10^{-5}$. Full $50{,}000$-row outputs and gradients of input features and external tensor-product weights are checked before timing. Separate regressions cover nonunit fixed coefficients, restricted paths, unused input blocks, nonmultiples of 32 channels, and serialization.

Times, memory and main-text Figure~\ref{fig:operator-time-memory}(e,f) come from these independent-process scans.

\begin{table}[H]
\centering
\caption{Independent-process native-buffer measurements on $40$\,GB A100 GPUs.}
\label{SI-tab:operator-native-scan}
\small\setlength{\tabcolsep}{3pt}
\begin{tabular*}{\textwidth}{@{\extracolsep{\fill}}llrrrr@{}}
\toprule
Mode & $(L_h,L_e)$ & \multicolumn{2}{c}{Time (ms)} & \multicolumn{2}{c}{Peak allocated (GiB)} \\
\cmidrule(lr){3-4}\cmidrule(l){5-6}
 & & cuEq & HPX & cuEq & HPX \\
\midrule
Forward & (1,1) & 0.158 & 0.157 & 0.199 & 0.192 \\
 & (1,2) & 0.199 & 0.198 & 0.248 & 0.240 \\
 & (2,2) & 0.554 & 0.563 & 0.665 & 0.658 \\
 & (2,3) & 0.660 & 0.677 & 0.786 & 0.778 \\
 & (3,3) & 1.401 & 1.487 & 1.656 & 1.649 \\
\midrule
Forward + backward & (1,1) & 1.110 & 1.098 & 0.486 & 0.478 \\
 & (1,2) & 1.441 & 1.439 & 0.641 & 0.634 \\
 & (2,2) & 4.252 & 4.239 & 1.917 & 1.909 \\
 & (2,3) & 5.134 & 5.160 & 2.324 & 2.316 \\
 & (3,3) & 11.385 & 11.500 & 5.197 & 5.189 \\
\bottomrule
\end{tabular*}
\tablenote{
ir\_mul buffers are prepared before calls. Every point comes from an independent process. Times are medians of five 20-call group means. Peak allocated memory is the maximum over five isolated calls, both after 20 warmups. Main-text Figure~\ref{fig:operator-time-memory}(e,f) presents these measurements.
}
\end{table}

\begin{table}[H]
\centering
\caption{Independent-process mul\_ir complete-call time in ms.}
\label{SI-tab:operator-compat-scan-time}
\small\setlength{\tabcolsep}{3pt}
\begin{tabular*}{\textwidth}{@{\extracolsep{\fill}}llrrrr@{}}
\toprule
Mode & $(L_h,L_e)$ & e3nn & cuEq & \shortstack{Standard ICTC\\compiled} & HPX API \\
\midrule
Forward & (1,1) & 0.711 & 0.402 & 1.300 & 0.659 \\
 & (1,2) & 1.272 & 0.534 & 1.999 & 0.848 \\
 & (2,2) & 3.588 & 1.646 & 5.038 & 2.451 \\
 & (2,3) & 4.695 & 2.059 & 7.139 & 2.849 \\
 & (3,3) & 13.044 & 5.335 & 15.469 & 6.331 \\
\midrule
Forward + backward & (1,1) & 3.345 & 1.610 & 4.983 & 2.267 \\
 & (1,2) & 5.725 & 2.135 & 6.613 & 2.806 \\
 & (2,2) & 20.326 & 6.331 & 18.338 & 8.271 \\
 & (2,3) & 26.784 & 7.727 & 23.215 & 9.862 \\
 & (3,3) & 68.948 & 19.210 & 64.770 & 21.813 \\
\bottomrule
\end{tabular*}
\tablenote{
C64, 50,000 independent edges, FP32, TF32 disabled. Internal mul\_ir API layout handling is timed. Additional TP base coefficients are fixed to unity. Times in ms are medians of five 20-call group means after warmup. Memory in GiB is the maximum PyTorch peak allocated memory over five isolated post-warmup calls in independent processes.
}
\end{table}

\begin{table}[H]
\centering
\caption{Independent-process mul\_ir complete-call peak allocated memory in GiB.}
\label{SI-tab:operator-compat-scan-memory}
\small\setlength{\tabcolsep}{3pt}
\begin{tabular*}{\textwidth}{@{\extracolsep{\fill}}llrrrr@{}}
\toprule
Mode & $(L_h,L_e)$ & e3nn & cuEq & \shortstack{Standard ICTC\\compiled} & HPX API \\
\midrule
Forward & (1,1) & 0.295 & 0.342 & 0.295 & 0.406 \\
 & (1,2) & 0.379 & 0.427 & 0.379 & 0.527 \\
 & (2,2) & 1.083 & 1.190 & 1.083 & 1.564 \\
 & (2,3) & 1.298 & 1.406 & 1.298 & 1.875 \\
 & (3,3) & 2.836 & 3.027 & 2.836 & 4.152 \\
\midrule
Forward + backward & (1,1) & 0.518 & 0.533 & 0.648 & 0.609 \\
 & (1,2) & 0.675 & 0.689 & 0.947 & 0.741 \\
 & (2,2) & 1.986 & 2.024 & 2.426 & 2.041 \\
 & (2,3) & 2.398 & 2.431 & 3.071 & 2.388 \\
 & (3,3) & 5.779 & 5.387 & 6.468 & 5.332 \\
\bottomrule
\end{tabular*}
\tablenote{
C64, 50,000 independent edges, FP32, TF32 disabled. Internal mul\_ir API layout handling is timed. Additional TP base coefficients are fixed to unity. Times in ms are medians of five 20-call group means after warmup. Memory in GiB is the maximum PyTorch peak allocated memory over five isolated post-warmup calls in independent processes.
}
\end{table}

At $(3,3)$, complete layout-converting \texttt{mul\_ir} calls take $6.3324$ and $21.8328$\,ms for HPX forward and forward + backward, versus $5.3513$ and $19.2277$\,ms for cuEq.

\begin{table}[H]
\centering
\caption{Paired comparison of HPX tensor-product execution strategies.}
\label{SI-tab:operator-execution-routes}
\small
\begin{tabular*}{\textwidth}{@{\extracolsep{\fill}}llrrr@{}}
\toprule
Layout & Mode & direct (ms) & legacy (ms) & Speedup ($\times$) \\
\midrule
ir\_mul & Forward & 1.4613 & 1.4612 & 1.000 \\
ir\_mul & Forward + backward & 11.5164 & 11.5033 & 1.001 \\
mul\_ir & Forward & 6.3338 & 6.3358 & 1.000 \\
mul\_ir & Forward + backward & 46.9519 & 21.8269 & 2.151 \\
\bottomrule
\end{tabular*}
\tablenote{
$40$\,GB A100, C64, $50{,}000$ edges, $(3,3)$, FP32, TF32 disabled. Both strategies are evaluated with identical input buffers and fixed coefficients. Four AB/BA rounds comprise five 20-call groups per strategy per round after 20 warmups. Speedup is the direct/legacy time ratio.
}
\end{table}

\begin{table}[H]
\centering
\caption{Reference tensor products on $40$\,GB A100 GPUs: complete-call time in ms.}
\label{SI-tab:operator-a100-reference-time}
\small\setlength{\tabcolsep}{3pt}
\begin{tabular*}{\textwidth}{@{\extracolsep{\fill}}llrrrrr@{}}
\toprule
Mode & $(L_h,L_e)$ & e3nn & cartnn & ICTP & CarNet & ICTC \\
\midrule
Forward & (1,1) & 0.711 & 0.710 & 0.977 & 1.908 & 1.467 \\
 & (1,2) & 1.275 & 1.203 & 3.094 & 2.976 & 2.088 \\
 & (2,2) & 3.579 & 4.730 & 11.854 & 9.891 & 5.037 \\
 & (2,3) & 4.689 & 6.222 & 15.332 & 12.811 & 7.126 \\
 & (3,3) & 13.073 & 39.295 & 71.925 & 38.078 & 15.535 \\
\midrule
Forward + backward & (1,1) & 3.347 & 3.349 & 3.279 & 4.905 & 5.407 \\
 & (1,2) & 5.726 & 5.733 & 5.992 & 8.317 & 7.608 \\
 & (2,2) & 20.345 & 25.609 & 31.021 & 33.766 & 21.204 \\
 & (2,3) & 26.799 & 33.401 & 37.673 & 42.970 & 27.248 \\
 & (3,3) & 68.994 & 168.996 & 210.704 & 143.555 & 56.226 \\
\bottomrule
\end{tabular*}
\tablenote{
FP32, TF32 disabled, C64, 50,000 independent edges. Each cell is measured in a separate process. After 20 warmups, time is the median of five 20-call group means. Memory is the maximum PyTorch peak allocated memory over five isolated complete calls. Standard ICTC retains its extra trainable TP coefficients.
}
\end{table}

\begin{table}[H]
\centering
\caption{Reference tensor products on $40$\,GB A100 GPUs: complete-call peak allocated memory in GiB.}
\label{SI-tab:operator-a100-reference-memory}
\small\setlength{\tabcolsep}{3pt}
\begin{tabular*}{\textwidth}{@{\extracolsep{\fill}}llrrrrr@{}}
\toprule
Mode & $(L_h,L_e)$ & e3nn & cartnn & ICTP & CarNet & ICTC \\
\midrule
Forward & (1,1) & 0.295 & 0.295 & 0.307 & 0.295 & 0.287 \\
 & (1,2) & 0.379 & 0.380 & 0.428 & 0.380 & 0.371 \\
 & (2,2) & 1.083 & 1.512 & 1.608 & 1.512 & 1.075 \\
 & (2,3) & 1.298 & 1.827 & 1.958 & 1.827 & 1.290 \\
 & (3,3) & 2.836 & 6.655 & 6.834 & 6.655 & 2.828 \\
\midrule
Forward + backward & (1,1) & 0.518 & 0.518 & 0.553 & 0.518 & 0.633 \\
 & (1,2) & 0.675 & 0.676 & 0.757 & 0.667 & 0.932 \\
 & (2,2) & 1.986 & 2.849 & 2.999 & 2.841 & 2.418 \\
 & (2,3) & 2.398 & 3.496 & 3.659 & 3.488 & 3.063 \\
 & (3,3) & 5.779 & 17.322 & 14.066 & 13.334 & 6.377 \\
\bottomrule
\end{tabular*}
\tablenote{
FP32, TF32 disabled, C64, 50,000 independent edges. Each cell is measured in a separate process. After 20 warmups, time is the median of five 20-call group means. Memory is the maximum PyTorch peak allocated memory over five isolated complete calls. Standard ICTC retains its extra trainable TP coefficients.
}
\end{table}

\subsection{CarNet Operator Compatibility Checks}\label{SI-sec:carnet-operator-audit}

The inspected CarNet source is revision \texttt{cb70ee4}, with \texttt{natt} revision \texttt{828b9a7}. For \texttt{TensorProduct} in \texttt{carnet.module.product}, feature arrays have shape $(E,C,\sum_{\ell=0}^{L}3^\ell)$. The atomic-moment mode accepts external weights of shape $(E,|\mathcal P|,C)$ and additionally applies learned path-combination weights. Its final contraction sums over the path index. This reduced-output operator does not give the per-path outputs that the main benchmark compares. The lower-level weighted natural-tensor primitive evaluates one specified path, and the benchmark assembles these primitives into a path-preserving adapter without changing the upstream source. The adapter keeps the supplied normalization. The alignment with e3nn is checked below.

An initial check was performed with PyTorch 2.7.1, CUDA 12.8, float64, $E=16$, $C=4$, and seed 20260921 on an RTX 4090D. The settings $(L_h,L_e)=(1,1)$, $(1,2)$, $(2,2)$, $(2,3)$ and $(3,3)$ contain 4, 5, 11, 13 and 23 paths in that order, matching the main-text path sets. The native reduced outputs have 4, 4, 13, 13, and 40 components per channel. Retaining paths requires 8, 11, 51, 63, and 247 components. Summing the official single-path primitives with the module's learned weights reproduces its output to a maximum absolute difference of $8.9\times10^{-16}$. For random symmetric-traceless inputs and one random proper rotation, the largest pathwise covariance residual is $5.4\times10^{-15}$. Gradients of inputs and external tensor-product weights are finite. The checks below apply to the path-preserving adapter.

For an independent e3nn comparison, orthonormal maps from real spherical coordinates to Cartesian symmetric-traceless tensors are constructed through rank three. Transforming each CarNet coefficient tensor into these coordinates gives the e3nn coupling tensor up to a fixed, nonzero path-dependent scalar. Absorbing these constants into the external tensor-product weights yields matching outputs and input/external-weight vector--Jacobian products in float64 for all five configurations (maximum absolute residual below $10^{-10}$). Each backend is timed in its native convention without these constants.

Timing is measured with the same RTX 4090D, PyTorch 2.7.1, CUDA 12.8, fp32, $C=64$, and $E=10^5$ as the archived comparison, with TF32 disabled. Each configuration runs in a fresh process. Symmetric-traceless (STF) input construction is outside the timer. CUDA events measure 50 calls after 20 warmups. Forward-only disables autograd. Forward + backward differentiates the squared-output loss with respect to hidden features and external tensor-product weights, with edge features fixed. Loss construction is outside the reported intervals. A repeated e3nn measurement differs from the reported values by at most 3.76\% (forward) and 0.26\% (forward + backward). \supptabref{SI-tab:carnet-timing} records CarNet's added measurements.

\begin{table}[H]
\centering
\small
\caption{Matched operator timings for the CarNet primitive adapter. Memory is peak PyTorch allocation in decimal GB. OOM denotes exhaustion of the 24-GB GPU.}
\label{SI-tab:carnet-timing}
\begin{tabular}{crrrr}
\toprule
$(L_h,L_e)$ & Fwd ms & Fwd+bwd ms & Fwd GB & Fwd+bwd GB \\
\midrule
(1,1) & 3.00 & 11.51 & 0.83 & 1.10 \\
(1,2) & 4.56 & 17.33 & 1.09 & 1.42 \\
(2,2) & 18.66 & 77.13 & 4.55 & 6.09 \\
(2,3) & 25.24 & 100.34 & 5.53 & 7.48 \\
(3,3) & 77.01 & OOM & 20.62 & OOM \\
\bottomrule
\end{tabular}
\end{table}

\subsection{Planar \texorpdfstring{$O(2)$}{O(2)} Operator Benchmarks}

\label{SI-sec:o2-operator-benchmarks}

This section benchmarks the planar $O(2)$ operators of \suppmethodsref{SI-app:o2-carriers} against EquivariantX.

\paragraph{CUDA radial-network--tensor-product comparison.}
The principal planar comparison evaluates ICTC-O2 HP and the unchanged CUDA radial-network fusion kernels in EquivariantX (EQX), which implements the $O(2)$ framework of Xu and Xie~\cite{supp-o2lookingglass}. Both compute a radial MLP followed by the same $O(2)$ tensor product with second-input multiplicity $V=1$ on identity source/target index maps, with one tensor-product instance per row. The radial network is $\operatorname{Linear}(16,64)\to\operatorname{SiLU}\to\operatorname{Linear}(64,64)\to\operatorname{SiLU}\to\operatorname{Linear}(64,PC)$, with no bias in the final projection. $P$ counts the retained paths. The layout labeled canonical contains the even scalar and one copy of each positive-frequency carrier. The full-parity layout contains both scalar parities and two equivalent copies at each positive frequency, related by a fixed change of reflection basis. The first-input and output feature blocks are tested in either layout, while the angular feature block with multiplicity one is stored in the canonical layout. All paths and radial-network parameters remain trainable. Each implementation consumes its native layout, with input-layout preparation outside timing. Phase and normalization factors are folded into the trainable final-projection parameters.

EQX is fixed to the upstream snapshot retrieved on 21 October 2026, revision \href{https://github.com/xvzemin/tace/commit/930c67dbacc2e91c79cc18c1624d1ca168f884ec}{\texttt{930c67db}}, committed on 20 October 2026 at 13:28:34 UTC. The CUDA harness supplies sparse $O(2)$ Clebsch--Gordan/path metadata to \nolinkurl{eqx.conv.network.convolve} and \nolinkurl{eqx.conv.o3.convolution.contraction}. The upstream source, kernel generators and autograd definitions are unchanged. Identity index maps specify the measured radial-network--tensor-product workload.

The grid contains $E=32{,}768,131{,}072$ rows, $C=64,256$ channels, $m_{\max}=1,\ldots,6$, two parity layouts, and forward or forward-plus-full-VJP execution: $48$ shapes, $96$ comparisons and $192$ fresh-process measurements. Full VJP includes the forward call, all three input adjoints and every radial-network parameter gradient. The runs are performed on $40$\,GB A100-SXM4 with PyTorch 2.7.1, Triton 3.3.1~\cite{supp-refTriton}, e3nn 0.5.6, FP32, and \texttt{torch.compile(fullgraph=True,dynamic=False)}, with TF32, AMP and CUDA Graph disabled. Each implementation/operation has its own process with $20$ post-compilation warmups and $21$ CUDA-event samples. The two implementations for each configuration run on the same GPU. Times are process-specific medians. Interquartile ranges are retained in the CSV. PyTorch~\cite{supp-refPyTorchCUDA} peak allocated memory is reset and measured after warmup. Reserved peaks and sampled NVIDIA Management Library (NVML) process peaks~\cite{supp-refNVML} are recorded separately.

Every measured configuration is checked against unchanged eager EQX with arbitrary angular inputs. The checks include outputs, all input adjoints and all network-parameter gradients (\supptabref{SI-tab:o2-hp-validation}). The maximum normalized discrepancy is $5.54\times10^{-6}$. ICTC's checks cross the saved-prefix boundary of its radial backward. The ICTC-O2 implementation reuses dedicated, uncached weight blocks for weight-adjoint storage, with fixed groups of $16$ path stores. Its block limit is $8192$ rows and saved-prefix limit $9216$ rows across the measured channel and row counts.

\begin{table}[H]
\centering
\caption{FP32 validation of the matched radial-network--$O(2)$ tensor-product kernels against unchanged eager EQX.}
\label{SI-tab:o2-hp-validation}
\footnotesize\setlength{\tabcolsep}{4pt}\renewcommand{\arraystretch}{1.12}
\begin{tabular*}{\textwidth}{@{\extracolsep{\fill}}lrr@{}}
\toprule
Quantity & ICTC-O2 HP & EQX CUDA \\
\midrule
Output & $2.26\times10^{-7}$ & $2.85\times10^{-7}$ \\
First-input adjoints & $2.74\times10^{-7}$ & $2.12\times10^{-7}$ \\
Second-input adjoints & $2.63\times10^{-7}$ & $2.48\times10^{-7}$ \\
Radial-input adjoints & $2.06\times10^{-6}$ & $1.12\times10^{-6}$ \\
Radial-network parameter gradients & $5.54\times10^{-6}$ & $1.05\times10^{-6}$ \\
\bottomrule
\end{tabular*}
\par\smallskip\begin{minipage}{\textwidth}\footnotesize
For each implementation, the normalized discrepancy is $\|u-u_{\rm ref}\|_\infty/(\|u_{\rm ref}\|_\infty+10^{-6})$. Maxima cover all recorded shape/mode checks and every input and network-parameter gradient. ICTC uses $10{,}017$ rows, crossing its $9216$-row saved-prefix boundary. EQX CUDA uses $1033$ rows. The numerical acceptance threshold is $10^{-5}$.
\end{minipage}
\end{table}

\begin{figure}[!htbp]
\centering
\includegraphics{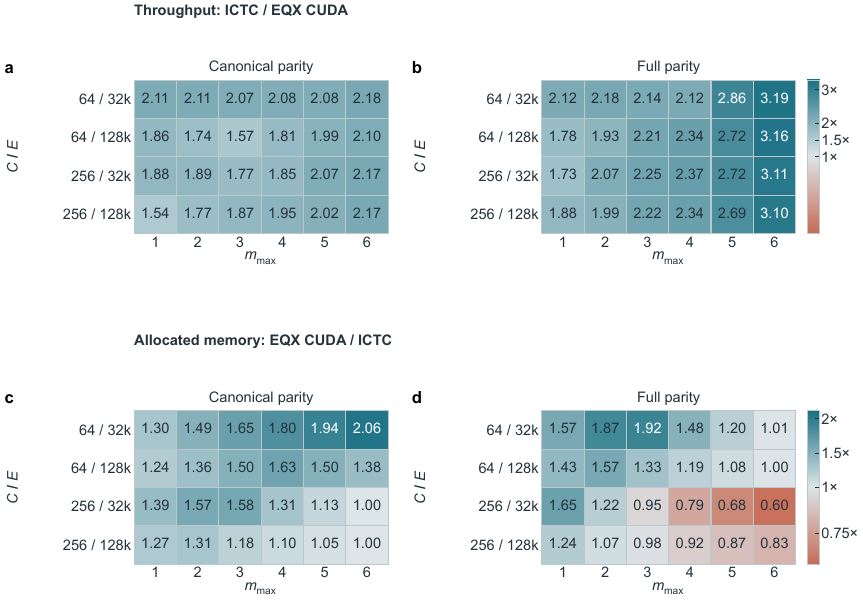}
\caption{Forward execution of matched radial-network--$O(2)$ tensor-product kernels: ICTC-O2 HP versus EQX CUDA from the 21 October 2026 snapshot. \textbf{a},\textbf{b}, ICTC/EQX throughput. \textbf{c},\textbf{d}, EQX/ICTC peak allocated memory. Columns show canonical and full parity. Row labels identify $(C,E)$, with $32$k and $128$k denoting $32{,}768$ and $131{,}072$ tensor-product rows. Each cell is a measured configuration. Ratios above one favor ICTC. Both run in FP32 with TF32, AMP and CUDA Graph disabled, and retain the matched radial network, paths and trainable parameters.}
\label{SI-fig:o2-cuda-forward}
\end{figure}

\begin{figure}[!htbp]
\centering
\includegraphics{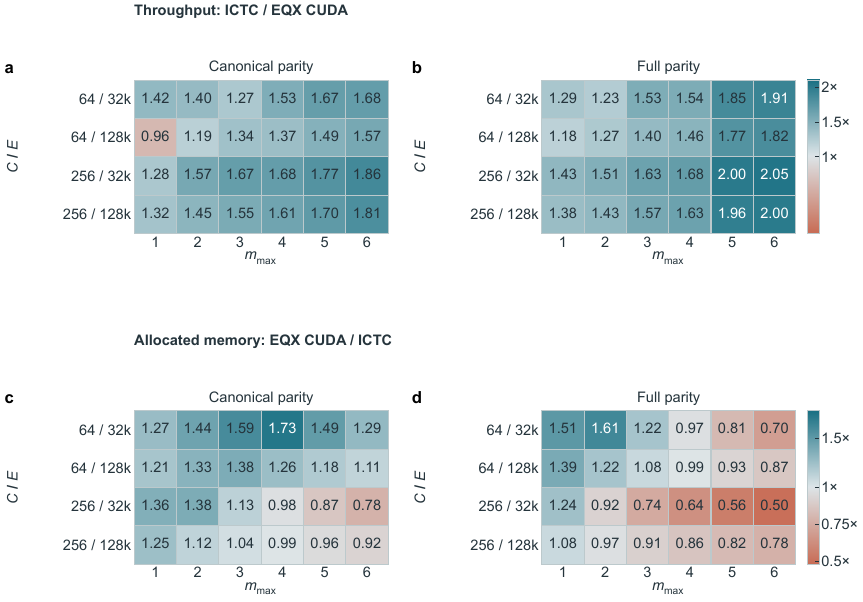}
\caption{Forward plus full VJP of the matched radial-network--$O(2)$ kernels. VJP differentiates all three inputs and every radial-network parameter. Panel layout and ratio definitions follow \suppfigref{SI-fig:o2-cuda-forward}. Each implementation/operation is measured in a fresh process after $20$ warmups, from $21$ CUDA-event samples. Peak allocated memory is the post-warmup PyTorch peak. Panels \textbf{a}--\textbf{d} are arranged by row.}
\label{SI-fig:o2-cuda-full-vjp}
\end{figure}

ICTC has lower forward median latency in all $48$ shapes and lower full-VJP median latency in $47$. Forward throughput ratios span $1.54$--$3.19$, while full-VJP ratios span $0.96$--$2.05$. Peak allocated memory is lower for ICTC in $40$ forward and $26$ full-VJP configurations. All $96$ comparisons complete. At $E=131{,}072$, $m_{\max}=6$ and full parity, the $C=64$ full VJP takes $111.088$\,ms for ICTC and $202.455$\,ms for EQX CUDA, with allocated peaks of $4.575$ and $3.982$\,GiB. At $C=256$, the times are $399.132$ and $798.406$\,ms, with peaks of $17.707$ and $13.775$\,GiB. \supptabref{SI-tab:o2-hp-summary} gives the complete largest-row-count full-VJP scan. \suppfigref{SI-fig:o2-cuda-forward} and~\suppfigref{SI-fig:o2-cuda-full-vjp} show all measured configurations.

\begin{table}[H]
\centering
\caption{Radial-network--$O(2)$ full-VJP comparison at $E=131{,}072$ tensor-product rows on $40$\,GB A100 GPUs.}
\label{SI-tab:o2-hp-summary}
\footnotesize\setlength{\tabcolsep}{3.2pt}\renewcommand{\arraystretch}{1.08}
\begin{tabular*}{\textwidth}{@{\extracolsep{\fill}}rllrrrrr@{}}
\toprule
 & & & \multicolumn{2}{c}{Time (ms)} & & \multicolumn{2}{c}{Allocated (GiB)} \\
\cmidrule(lr){4-5}\cmidrule(l){7-8}
$C$ & Parity & $m_{\max}$ & ICTC & EQX CUDA & Speedup ($\times$) & ICTC & EQX CUDA \\
\midrule
64 & Canonical & 1 & 5.336 & 5.137 & 0.963 & 0.579 & 0.701 \\
64 & Canonical & 2 & 7.519 & 8.984 & 1.195 & 0.858 & 1.141 \\
64 & Canonical & 3 & 11.575 & 15.515 & 1.340 & 1.150 & 1.583 \\
64 & Canonical & 4 & 17.179 & 23.459 & 1.366 & 1.457 & 1.836 \\
64 & Canonical & 5 & 23.108 & 34.452 & 1.491 & 1.776 & 2.091 \\
64 & Canonical & 6 & 31.069 & 48.891 & 1.574 & 2.109 & 2.346 \\
64 & Full & 1 & 9.169 & 10.861 & 1.184 & 1.000 & 1.387 \\
64 & Full & 2 & 19.431 & 24.612 & 1.267 & 1.608 & 1.954 \\
64 & Full & 3 & 35.176 & 49.393 & 1.404 & 2.269 & 2.460 \\
64 & Full & 4 & 56.867 & 83.277 & 1.464 & 2.984 & 2.967 \\
64 & Full & 5 & 81.897 & 145.234 & 1.773 & 3.753 & 3.474 \\
64 & Full & 6 & 111.088 & 202.455 & 1.822 & 4.575 & 3.982 \\
256 & Canonical & 1 & 10.271 & 13.535 & 1.318 & 1.757 & 2.200 \\
256 & Canonical & 2 & 20.063 & 29.159 & 1.453 & 2.865 & 3.204 \\
256 & Canonical & 3 & 35.115 & 54.388 & 1.549 & 4.030 & 4.210 \\
256 & Canonical & 4 & 55.089 & 88.502 & 1.607 & 5.246 & 5.218 \\
256 & Canonical & 5 & 78.223 & 133.157 & 1.702 & 6.512 & 6.225 \\
256 & Canonical & 6 & 105.668 & 191.132 & 1.809 & 7.836 & 7.232 \\
256 & Full & 1 & 26.881 & 36.998 & 1.376 & 3.435 & 3.701 \\
256 & Full & 2 & 66.623 & 95.053 & 1.427 & 5.864 & 5.709 \\
256 & Full & 3 & 122.255 & 192.384 & 1.574 & 8.504 & 7.719 \\
256 & Full & 4 & 196.176 & 319.910 & 1.631 & 11.359 & 9.738 \\
256 & Full & 5 & 290.874 & 570.334 & 1.961 & 14.426 & 11.758 \\
256 & Full & 6 & 399.132 & 798.406 & 2.000 & 17.707 & 13.775 \\
\bottomrule
\end{tabular*}
\par\smallskip\begin{minipage}{\textwidth}\footnotesize
Speedup is the ratio of median call times, EQX CUDA/ICTC. Each entry uses an isolated process for its implementation and operation, with $20$ post-compilation warmup calls and $21$ CUDA-event samples. Memory is the post-warmup PyTorch peak allocated memory. The complete $96$-comparison CSV also retains interquartile ranges, reserved peaks and sampled NVML process peaks.
\end{minipage}
\end{table}

\paragraph{Independent tensor-product comparison.}
An independent weighted-$O(2)$ tensor-product comparison evaluates ICTC-O2 HP and \nolinkurl{eqx.o2.TensorProduct} from the same EQX revision. Its workload contains the two feature inputs and trainable path weights. The canonical-parity layout contains $0^+$ and one $V_m$ at each positive frequency. The full-parity layout contains $0^+,0^-$ and two equivalent $V_m$ copies. The grid covers $E=16{,}384,32{,}768,65{,}536,131{,}072$, $C=32,64,96,128,256$, $m_{\max}=1,\ldots,6$, and forward/full-VJP execution: $240$ shapes and $480$ operation records. Channel connections are \texttt{uuu}, with component normalization, shared internal weights and path normalization disabled. A static representation-metadata adapter retains the original EQX tensor operations and is checked against its unchanged eager operator before compilation.

The independent scan runs on $40$\,GB A100 GPUs with PyTorch 2.7.1, Triton 3.3.1 and FP32, with TF32 and AMP disabled. Same-process timing alternates the two execution orders after compilation and warmup. Memory is measured in separate processes. The prepared VJP cotangent remains resident in both operations. All outputs, both input adjoints and every trainable path-weight gradient are checked against the Cartesian/Fischer reference at maximum $E$ for all $60$ channel/frequency/parity families. The largest normalized discrepancies are $1.91\times10^{-7}$ for outputs, $2.04\times10^{-7}$ and $3.10\times10^{-7}$ for the two input adjoints, and $8.11\times10^{-7}$ for path-weight gradients. Normalization divides the maximum component difference by the larger branch maximum, with denominator floor $10^{-7}$. The acceptance threshold is $10^{-5}$.

\begin{figure}[!htbp]
\centering
\includegraphics{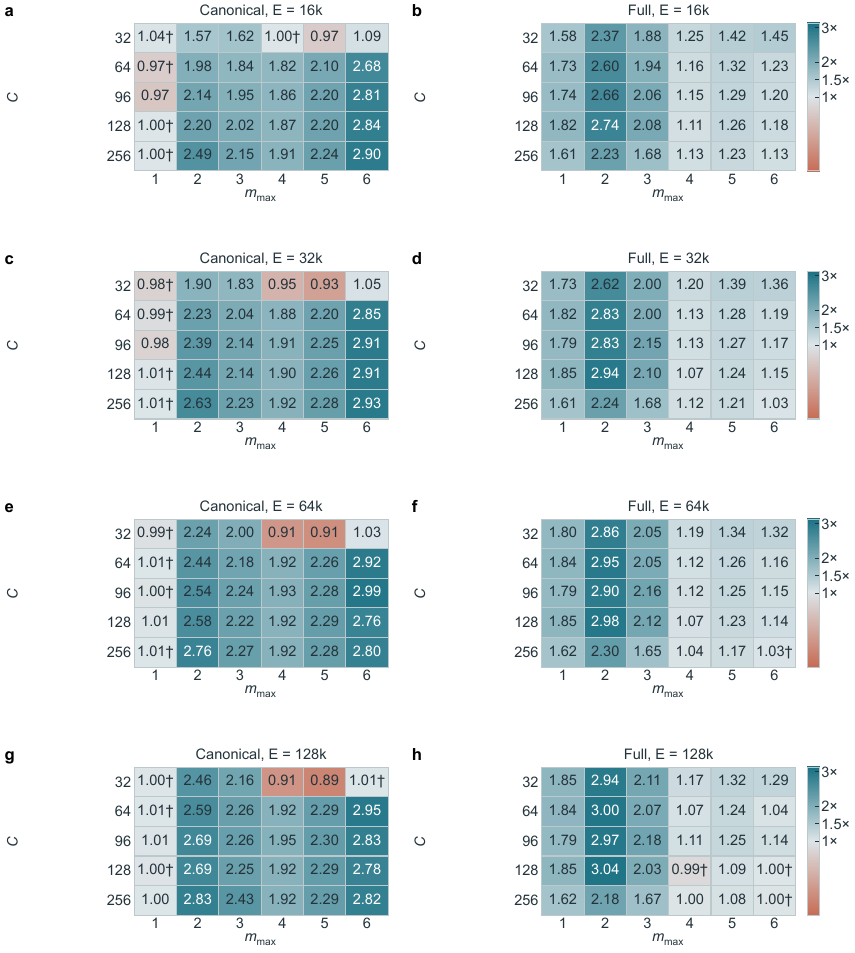}
\caption{Independent planar tensor-product forward throughput for ICTC-O2 HP and compiled \nolinkurl{eqx.o2.TensorProduct}. Cells give ICTC/EQX throughput ratios. Headers identify tensor-product row count $E$, while columns show the parity layouts, with measured channels on each vertical axis. Values above one favor ICTC. A dagger denotes overlapping paired interquartile ranges. Panels \textbf{a}--\textbf{h} are arranged by row.}
\label{SI-fig:o2-operator-benchmark-forward}
\end{figure}

\begin{figure}[!htbp]
\centering
\includegraphics{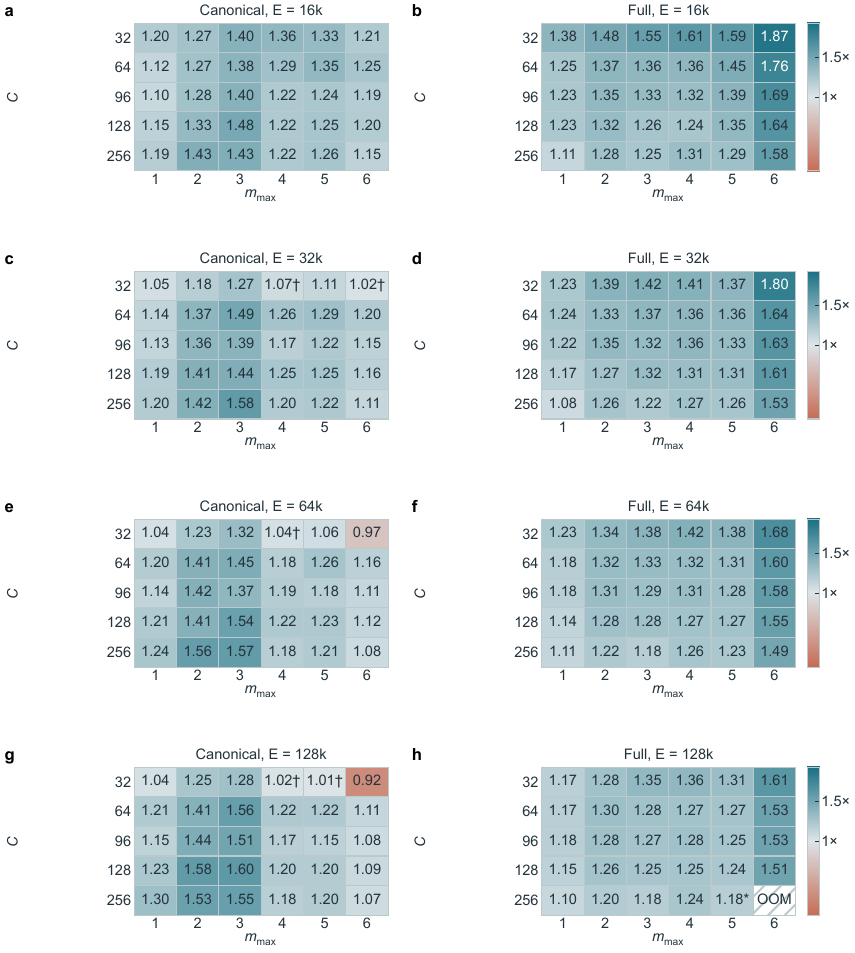}
\caption{Independent planar tensor-product forward-plus-full-VJP throughput. The VJP includes both feature-input adjoints and all trainable path-weight gradients. Ratios, hardware, precision and panel layout follow \suppfigref{SI-fig:o2-operator-benchmark-forward}. A dagger denotes overlapping paired interquartile ranges. An asterisk denotes isolated timing after the joint process exhausted memory. The recorded EQX isolated OOM is hatched. Panels \textbf{a}--\textbf{h} are arranged by row.}
\label{SI-fig:o2-operator-benchmark}
\end{figure}

\begin{figure}[!htbp]
\centering
\includegraphics{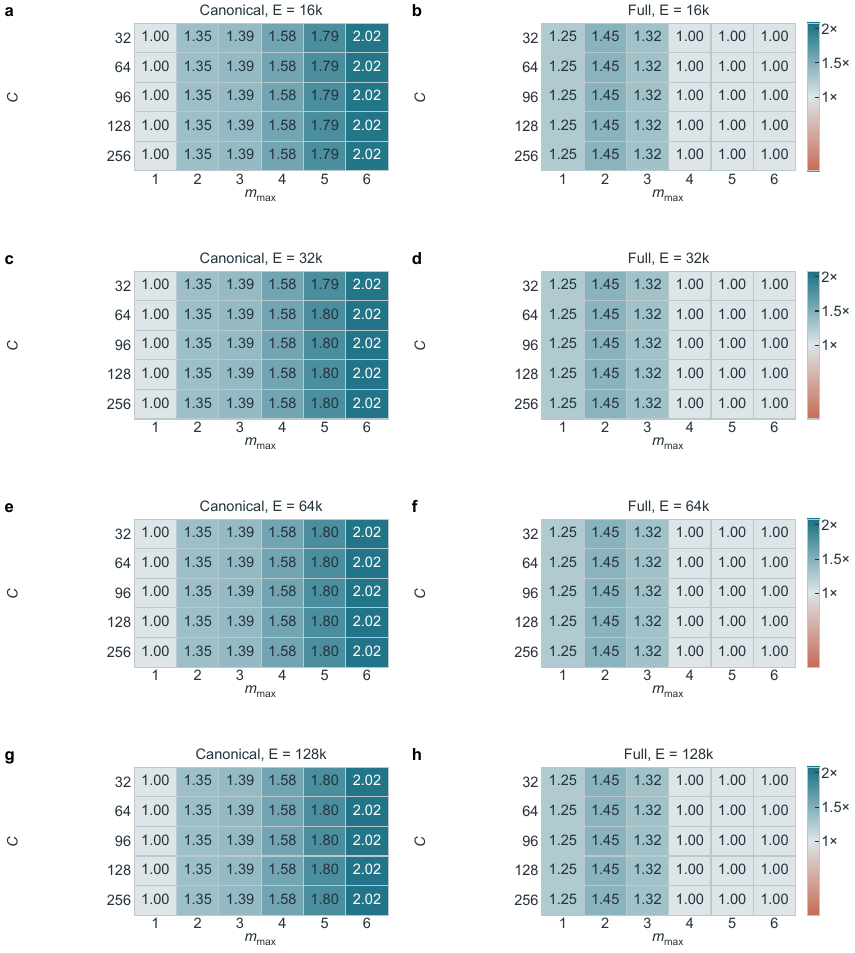}
\caption{Independent planar tensor-product forward peak allocated memory, measured after warmup in fresh implementation-specific processes. Cells give EQX/ICTC ratios, with values above one favoring ICTC. The prepared VJP cotangent remains resident. Panel layout follows \suppfigref{SI-fig:o2-operator-benchmark-forward}. Panels \textbf{a}--\textbf{h} are arranged by row.}
\label{SI-fig:o2-operator-memory-forward}
\end{figure}

\begin{figure}[!htbp]
\centering
\includegraphics{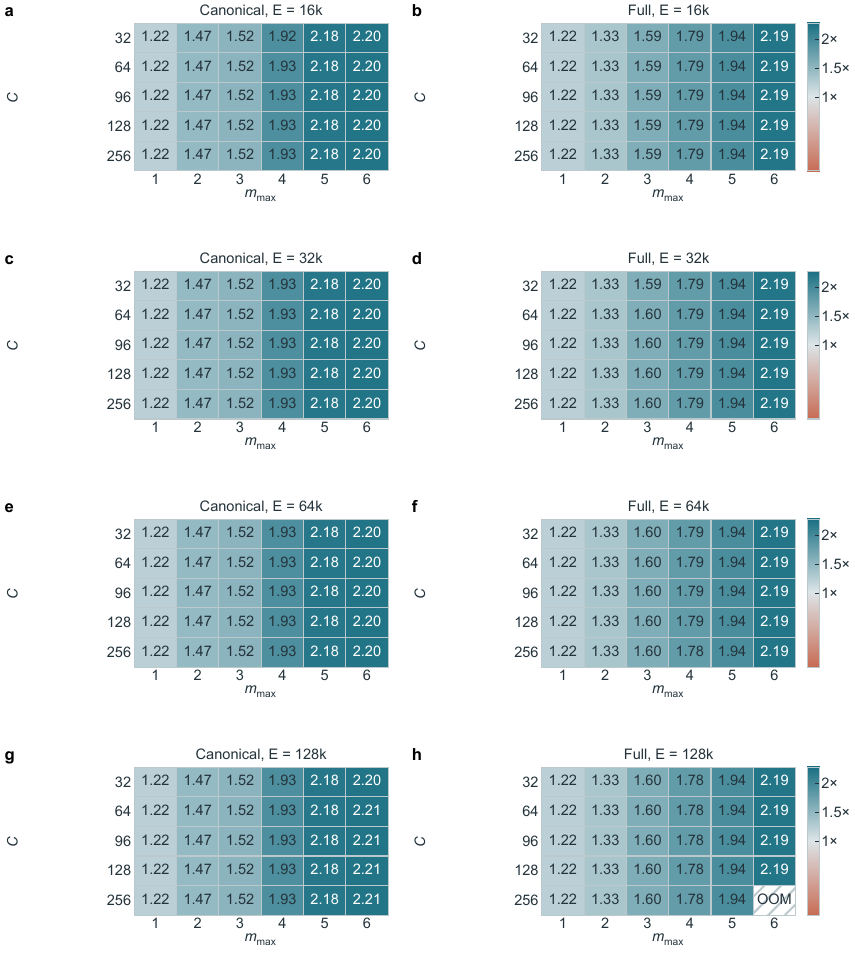}
\caption{Independent planar tensor-product forward-plus-full-VJP peak allocated memory. Cells give EQX/ICTC ratios. The isolated-process peaks include both feature-input adjoints and all path-weight gradients. Panel layout follows \suppfigref{SI-fig:o2-operator-benchmark-forward}. EQX's recorded isolated OOM is hatched. Panels \textbf{a}--\textbf{h} are arranged by row.}
\label{SI-fig:o2-operator-memory}
\end{figure}

ICTC completes all $480$ operation records and EQX completes $479$. Among comparable measurements, ICTC has lower median latency in $456$, higher latency in $20$, and equal latency in three. All $239$ comparable full-VJP cases have lower ICTC allocated peaks. Forward allocated peaks are lower in $160$ configurations and higher in $80$, with maximum increase $0.63$\,MiB. The full-parity, $C=256$, $m_{\max}=6$, $E=131{,}072$ EQX full VJP exhausts memory. Supplementary Figs.~\ref{SI-fig:o2-operator-benchmark-forward}--\ref{SI-fig:o2-operator-memory} retain every measured ratio and the recorded OOM.

The Source Data include the $96$ CUDA comparisons and $480$ independent tensor-product records used for Supplementary Figs.~\ref{SI-fig:o2-cuda-forward}--\ref{SI-fig:o2-operator-memory}. The companion Zenodo deposit includes the $85$-path FP64 validation, the $192$ raw CUDA measurements, the independent tensor-product runs and the benchmark code with the October EQX snapshot. A separate December benchmark measured only EQX. Its ICTC columns reproduce the October measurements.

\supplementarypart{B}{HPX Algorithms and Whole-Model Benchmarks}

\supplementarysection{Supplementary Methods}{5}{Algorithmic Ablations of HPX}\label{SI-sec:hpx-algorithm-ablation}

\subsection{Staged Ablation Protocol}

\paragraph{Matched models and workloads.}
Main-text Figure~\ref{fig:hpx-algorithm-ablation} compares Generated-to-HPX stages at $8192$ atoms for ordinary C64/L2 and C128/L3 models in (a--d) and OMat-0 and MH-1 foundation models in (e--h). In these model labels, C gives the channel count and L the common maximum angular degree of hidden features and edge harmonics. C64/L2 has $64$ channels and $(L_h,L_e)=(2,2)$, and C128/L3 has $128$ channels and $(L_h,L_e)=(3,3)$. Both models have two interaction layers, full CG and correlation order three. The foundation models retain their original architectures. All four graph families have $50$ directed edges per atom. \suppfigref{SI-fig:hpx-ablation-fullchain} shows the ablation sequences from standard ICTC to HPX at $1024$ atoms for C64/L2 and $256$ atoms for the other three models. \supptabref{SI-tab:hpx-ablation-fullchain} retains the ordinary-model complete chains. \supptabref{SI-tab:hpx-ablation-whole} retains all ordinary-model $8192$-atom stages and the extended ablations. The five configurations comprise a C64 model with $\nu=3$ and $(L_h,L_e)=(2,3)$ and four full-CG grid models (C32/L1, C64/L2, C96/L2 and C128/L3). Each was tested at $1024$ and $8192$ atoms. The C64 model with $(L_h,L_e)=(2,3)$ uses $16$ directed edges per atom. The four grid models use $50$. All graphs retain unique reciprocal edges and their periodic shifts. Within each configuration and atom count, the stages share the same initial checkpoint, geometry and graph. \suppmethodsref{SI-sec:hpx-pretrained-ablation} gives the foundation-model protocols.

\paragraph{Staged training.}
For the ordinary models, the ICTC stage runs the reference bridge-U implementation. Runtime checks verify that generated forward, first-adjoint and mixed-adjoint messages, CSR generation, compact/factorized/indexed symmetric contractions, and deployment contractions are disabled. Generated evaluates specialized compact operators on the directed graph, with fused feature packing, indexed element contractions, role-specific messages, and CSR aggregation. Half-bond evaluates both directions of each periodic edge from one shared geometry and introduces parameter-dependent radial tables with the joint mixed adjoint disabled. Joint enables the combined energy/force-loss adjoint. Bounded enables the bounded training workspace. Direct replaces the first-layer moment construction by direct messages while retaining grouped element-linear operations. HPX retains direct first-layer messages and switches element-linear operations to batched matrix multiplications. The main figure shows HPX as the final stage, and the tables also report the separate Direct variant. All learned radial, linear, readout, and symmetric-contraction weights remain trainable.

\paragraph{Staged inference.}
ICTC and Generated retain the directed energy-and-force evaluation. Half-bond shares the geometry of reverse periodic edges and evaluates the radial network directly. Radial enables the frozen polynomial representation while retaining coordinate autograd. HPX enables explicit force propagation and its workspace schedule. In the extended C128/L3 measurements, an additional Explicit variant disables the degree-group workspace, separating explicit force evaluation from workspace reuse.

\paragraph{Timing and memory.}
Each ordinary-model stage is measured in two independent GPU processes on the same physical device. The second trial reverses stage order. Setup, compilation, graph preparation and warmup precede timing. Five warmup calls precede nine synchronized timing groups for the grid configurations, with three complete training steps or five energy-and-force evaluations per group. The C64 model with $(L_h,L_e)=(2,3)$ is measured in five timing groups, with five training steps or ten inference evaluations per group. Training includes the SmoothL1 energy/force objective with $\beta=0.5$, energy per atom, force weight $10$, mixed second derivatives, AdamW~\cite{supp-refAdamW} and gradient clearing. The learning rate is $10^{-3}$ and weight decay is $0.01$. Times are medians of grouped-call means. The process memory value is the maximum NVML observation during the timed interval over both trials. The main figure reports the $8192$-atom medians, quartiles and process peaks, while \suppfigref{SI-fig:hpx-ablation-fullchain} reports the smaller-graph chains. Paired annotations divide the Generated median by each stage's median for time, and give $100(1-M_{\mathrm{stage}}/M_{\mathrm{Generated}})$ for memory, separately for each model and atom count. Weights and message features are FP32. Energy reductions and live training radial endpoint values and derivatives are computed in FP64. TF32, BF16 compensation and CUDA graph replay are disabled.

\subsection{Operator Controls and Numerical Records}

\paragraph{Generated-operator controls.}
The operator-level decomposition covers C32/L1, C64/L2, C65/L2 and C128/L3 at both atom counts. Symmetric-contraction controls separately evaluate reference, compact, factorized, and grouped implementations. Message controls select the common or generic generated kernel. Further controls vary atomic versus CSR reduction, feature layout, message roles, dedicated mixed second derivatives, radial checkpointing, and materialized or recomputed radial message weights. Runtime call counters and compiled-kernel keys identify the evaluated routes. \supptabref{SI-tab:hpx-ablation-operators} gives the complete measurements.

\paragraph{Numerical records.}
For each whole-model configuration and atom count, an independent CPU implementation evaluates compact-polynomial contractions in FP64 and in FP32 with the recorded (canonical) and reversed edge orders. The same energy/force objective is differentiated with respect to the complete set of trainable parameters. For a parameter-gradient tensor $g$, we record
\begin{equation}
e=\|g-g_{64}\|_\infty,\qquad
\tau=\max_{o\in\{\mathrm{canonical},\mathrm{reverse}\}}
\|g_{32,o}-g_{64}\|_\infty+2^{-24}\|g_{64}\|_\infty.
\label{SI-eq:hpx-ablation-numerical-scale}
\end{equation}

\supptabref{SI-tab:hpx-ablation-fullchain-gradients} and~\supptabref{SI-tab:hpx-ablation-gradients} report the largest $e/\tau$ across parameter tensors and the two repetitions, together with the corresponding absolute error and comparison scale, for the ordinary-model complete chains and extended measurements. Here $\tau$ is an empirical reference scale measured from two native FP32 reduction orders. The ratio $e/\tau$ compares each implementation with those observed orders. The accompanying absolute and relative residuals quantify numerical correspondence. The archived records retain the energy, force, atomic-energy, and individual parameter-gradient comparisons for every stage.

\begingroup
\small
\setlength{\tabcolsep}{4pt}
\begin{longtable}{ll ll rr}
\caption{Complete ordinary-model ablation sequences from original ICTC to HPX in \suppfigref{SI-fig:hpx-ablation-fullchain}a--d. All stages use the same initial weights and graph within each configuration. Timings combine two independent processes with reversed stage order. Memory is the timed NVML process peak.}\label{SI-tab:hpx-ablation-fullchain}\\
\toprule
Configuration & $N$ & Task & Stage & Time (ms) & Memory (GiB)\\
\midrule
\endfirsthead
\toprule
Configuration & $N$ & Task & Stage & Time (ms) & Memory (GiB)\\
\midrule
\endhead
\bottomrule
\endfoot
$C=64,\;L_h=2,\;L_e=2$ & 1024 & Train & ICTC & 295.2777 & 9.0820 \\
$C=64,\;L_h=2,\;L_e=2$ & 1024 & Train & Generated & 29.3040 & 1.4102 \\
$C=64,\;L_h=2,\;L_e=2$ & 1024 & Train & Half-bond & 27.5737 & 0.6953 \\
$C=64,\;L_h=2,\;L_e=2$ & 1024 & Train & Joint & 26.2612 & 0.6953 \\
$C=64,\;L_h=2,\;L_e=2$ & 1024 & Train & Bounded & 27.5140 & 0.6953 \\
$C=64,\;L_h=2,\;L_e=2$ & 1024 & Train & Direct & 25.5821 & 0.6758 \\
$C=64,\;L_h=2,\;L_e=2$ & 1024 & Train & HPX & 21.7049 & 0.6895 \\
$C=64,\;L_h=2,\;L_e=2$ & 1024 & Infer & ICTC & 102.4446 & 5.0859 \\
$C=64,\;L_h=2,\;L_e=2$ & 1024 & Infer & Generated & 9.5961 & 0.9961 \\
$C=64,\;L_h=2,\;L_e=2$ & 1024 & Infer & Half-bond & 11.8061 & 0.6660 \\
$C=64,\;L_h=2,\;L_e=2$ & 1024 & Infer & Radial & 7.4082 & 0.5723 \\
$C=64,\;L_h=2,\;L_e=2$ & 1024 & Infer & HPX & 1.6142 & 0.5781 \\
$C=128,\;L_h=3,\;L_e=3$ & 256 & Train & ICTC & 809.3826 & 26.5977 \\
$C=128,\;L_h=3,\;L_e=3$ & 256 & Train & Generated & 36.2422 & 1.3027 \\
$C=128,\;L_h=3,\;L_e=3$ & 256 & Train & Half-bond & 30.4498 & 0.7852 \\
$C=128,\;L_h=3,\;L_e=3$ & 256 & Train & Joint & 30.6500 & 0.7852 \\
$C=128,\;L_h=3,\;L_e=3$ & 256 & Train & Bounded & 31.8787 & 0.8047 \\
$C=128,\;L_h=3,\;L_e=3$ & 256 & Train & Direct & 28.9278 & 0.8027 \\
$C=128,\;L_h=3,\;L_e=3$ & 256 & Train & HPX & 24.3426 & 0.7988 \\
$C=128,\;L_h=3,\;L_e=3$ & 256 & Infer & ICTC & 279.4537 & 13.3516 \\
$C=128,\;L_h=3,\;L_e=3$ & 256 & Infer & Generated & 12.6693 & 0.8887 \\
$C=128,\;L_h=3,\;L_e=3$ & 256 & Infer & Half-bond & 12.7485 & 0.6309 \\
$C=128,\;L_h=3,\;L_e=3$ & 256 & Infer & Radial & 8.6455 & 0.6152 \\
$C=128,\;L_h=3,\;L_e=3$ & 256 & Infer & HPX & 2.0779 & 0.8438 \\
\end{longtable}
\begin{longtable}{ll ll rr}
\caption{Complete staged whole-model ablations on $40$\,GB A100 GPUs. Main-text Figure~\ref{fig:hpx-algorithm-ablation}a--d uses the Generated-to-HPX stages at $N=8192$ for C64/L2 and C128/L3. Time is the median grouped-call time. Memory is the timed NVML process peak.}\label{SI-tab:hpx-ablation-whole}\\
\toprule
Configuration & $N$ & Task & Stage & Time (ms) & Memory (GiB)\\
\midrule
\endfirsthead
\toprule
Configuration & $N$ & Task & Stage & Time (ms) & Memory (GiB)\\
\midrule
\endhead
\bottomrule
\endfoot
$C=32,\;L_h=1,\;L_e=1$ & 1024 & Train & ICTC & 25.8155 & 1.6523 \\
$C=32,\;L_h=1,\;L_e=1$ & 1024 & Train & Generated & 25.1999 & 0.9258 \\
$C=32,\;L_h=1,\;L_e=1$ & 1024 & Train & Half-bond & 22.6574 & 0.6074 \\
$C=32,\;L_h=1,\;L_e=1$ & 1024 & Train & Joint & 22.5854 & 0.6074 \\
$C=32,\;L_h=1,\;L_e=1$ & 1024 & Train & Bounded & 22.6934 & 0.6074 \\
$C=32,\;L_h=1,\;L_e=1$ & 1024 & Train & Direct & 22.2163 & 0.5898 \\
$C=32,\;L_h=1,\;L_e=1$ & 1024 & Train & HPX & 18.9531 & 0.5898 \\
$C=32,\;L_h=1,\;L_e=1$ & 1024 & Infer & ICTC & 9.5554 & 1.0762 \\
$C=32,\;L_h=1,\;L_e=1$ & 1024 & Infer & Generated & 8.5416 & 0.7051 \\
$C=32,\;L_h=1,\;L_e=1$ & 1024 & Infer & Half-bond & 8.4214 & 0.6230 \\
$C=32,\;L_h=1,\;L_e=1$ & 1024 & Infer & Radial & 6.2292 & 0.5469 \\
$C=32,\;L_h=1,\;L_e=1$ & 1024 & Infer & HPX & 1.1426 & 0.5371 \\
$C=32,\;L_h=1,\;L_e=1$ & 8192 & Train & ICTC & 199.9189 & 9.5156 \\
$C=32,\;L_h=1,\;L_e=1$ & 8192 & Train & Generated & 37.1279 & 3.6172 \\
$C=32,\;L_h=1,\;L_e=1$ & 8192 & Train & Half-bond & 21.8412 & 0.9062 \\
$C=32,\;L_h=1,\;L_e=1$ & 8192 & Train & Joint & 22.0245 & 0.9062 \\
$C=32,\;L_h=1,\;L_e=1$ & 8192 & Train & Bounded & 22.0321 & 0.9062 \\
$C=32,\;L_h=1,\;L_e=1$ & 8192 & Train & Direct & 21.3510 & 0.8105 \\
$C=32,\;L_h=1,\;L_e=1$ & 8192 & Train & HPX & 18.6124 & 0.7930 \\
$C=32,\;L_h=1,\;L_e=1$ & 8192 & Infer & ICTC & 70.3217 & 4.7207 \\
$C=32,\;L_h=1,\;L_e=1$ & 8192 & Infer & Generated & 11.9025 & 1.6953 \\
$C=32,\;L_h=1,\;L_e=1$ & 8192 & Infer & Half-bond & 17.1009 & 0.8203 \\
$C=32,\;L_h=1,\;L_e=1$ & 8192 & Infer & Radial & 6.1520 & 0.6641 \\
$C=32,\;L_h=1,\;L_e=1$ & 8192 & Infer & HPX & 2.0242 & 0.5742 \\
$C=64,\;L_h=2,\;L_e=2$ & 1024 & Train & ICTC & 295.2777 & 9.0820 \\
$C=64,\;L_h=2,\;L_e=2$ & 1024 & Train & Generated & 29.3040 & 1.4102 \\
$C=64,\;L_h=2,\;L_e=2$ & 1024 & Train & Half-bond & 27.5737 & 0.6953 \\
$C=64,\;L_h=2,\;L_e=2$ & 1024 & Train & Joint & 26.2612 & 0.6953 \\
$C=64,\;L_h=2,\;L_e=2$ & 1024 & Train & Bounded & 27.5140 & 0.6953 \\
$C=64,\;L_h=2,\;L_e=2$ & 1024 & Train & Direct & 25.5821 & 0.6758 \\
$C=64,\;L_h=2,\;L_e=2$ & 1024 & Train & HPX & 21.7049 & 0.6895 \\
$C=64,\;L_h=2,\;L_e=2$ & 1024 & Infer & ICTC & 102.4446 & 5.0859 \\
$C=64,\;L_h=2,\;L_e=2$ & 1024 & Infer & Generated & 9.5961 & 0.9961 \\
$C=64,\;L_h=2,\;L_e=2$ & 1024 & Infer & Half-bond & 11.8061 & 0.6660 \\
$C=64,\;L_h=2,\;L_e=2$ & 1024 & Infer & Radial & 7.4082 & 0.5723 \\
$C=64,\;L_h=2,\;L_e=2$ & 1024 & Infer & HPX & 1.6142 & 0.5781 \\
$C=64,\;L_h=2,\;L_e=2$ & 8192 & Train & ICTC & \textsc{oom} & -- \\
$C=64,\;L_h=2,\;L_e=2$ & 8192 & Train & Generated & 85.1538 & 7.3633 \\
$C=64,\;L_h=2,\;L_e=2$ & 8192 & Train & Half-bond & 34.5862 & 1.4844 \\
$C=64,\;L_h=2,\;L_e=2$ & 8192 & Train & Joint & 32.4557 & 1.4844 \\
$C=64,\;L_h=2,\;L_e=2$ & 8192 & Train & Bounded & 37.5103 & 1.2832 \\
$C=64,\;L_h=2,\;L_e=2$ & 8192 & Train & Direct & 29.0297 & 1.1523 \\
$C=64,\;L_h=2,\;L_e=2$ & 8192 & Train & HPX & 34.5557 & 1.1367 \\
$C=64,\;L_h=2,\;L_e=2$ & 8192 & Infer & ICTC & 887.0405 & 36.5566 \\
$C=64,\;L_h=2,\;L_e=2$ & 8192 & Infer & Generated & 29.8010 & 2.6094 \\
$C=64,\;L_h=2,\;L_e=2$ & 8192 & Infer & Half-bond & 33.1525 & 0.8750 \\
$C=64,\;L_h=2,\;L_e=2$ & 8192 & Infer & Radial & 10.1556 & 0.8223 \\
$C=64,\;L_h=2,\;L_e=2$ & 8192 & Infer & HPX & 7.3858 & 0.7695 \\
$C=96,\;L_h=2,\;L_e=2$ & 1024 & Train & ICTC & 433.3363 & 13.4531 \\
$C=96,\;L_h=2,\;L_e=2$ & 1024 & Train & Generated & 32.1283 & 1.6094 \\
$C=96,\;L_h=2,\;L_e=2$ & 1024 & Train & Half-bond & 26.1355 & 0.7402 \\
$C=96,\;L_h=2,\;L_e=2$ & 1024 & Train & Joint & 26.2423 & 0.7402 \\
$C=96,\;L_h=2,\;L_e=2$ & 1024 & Train & Bounded & 25.9843 & 0.7402 \\
$C=96,\;L_h=2,\;L_e=2$ & 1024 & Train & Direct & 25.6199 & 0.7227 \\
$C=96,\;L_h=2,\;L_e=2$ & 1024 & Train & HPX & 21.1325 & 0.7285 \\
$C=96,\;L_h=2,\;L_e=2$ & 1024 & Infer & ICTC & 148.7208 & 7.3320 \\
$C=96,\;L_h=2,\;L_e=2$ & 1024 & Infer & Generated & 11.1041 & 1.1133 \\
$C=96,\;L_h=2,\;L_e=2$ & 1024 & Infer & Half-bond & 12.7404 & 0.6523 \\
$C=96,\;L_h=2,\;L_e=2$ & 1024 & Infer & Radial & 7.3631 & 0.5957 \\
$C=96,\;L_h=2,\;L_e=2$ & 1024 & Infer & HPX & 2.1576 & 0.7402 \\
$C=96,\;L_h=2,\;L_e=2$ & 8192 & Train & ICTC & \textsc{oom} & -- \\
$C=96,\;L_h=2,\;L_e=2$ & 8192 & Train & Generated & 111.6126 & 9.0273 \\
$C=96,\;L_h=2,\;L_e=2$ & 8192 & Train & Half-bond & 49.8298 & 1.7715 \\
$C=96,\;L_h=2,\;L_e=2$ & 8192 & Train & Joint & 46.4595 & 1.7715 \\
$C=96,\;L_h=2,\;L_e=2$ & 8192 & Train & Bounded & 48.7425 & 1.4297 \\
$C=96,\;L_h=2,\;L_e=2$ & 8192 & Train & Direct & 41.0126 & 1.3594 \\
$C=96,\;L_h=2,\;L_e=2$ & 8192 & Train & HPX & 45.5623 & 1.3574 \\
$C=96,\;L_h=2,\;L_e=2$ & 8192 & Infer & ICTC & \textsc{oom} & -- \\
$C=96,\;L_h=2,\;L_e=2$ & 8192 & Infer & Generated & 36.3137 & 2.5137 \\
$C=96,\;L_h=2,\;L_e=2$ & 8192 & Infer & Half-bond & 44.4238 & 0.9375 \\
$C=96,\;L_h=2,\;L_e=2$ & 8192 & Infer & Radial & 14.1920 & 0.9590 \\
$C=96,\;L_h=2,\;L_e=2$ & 8192 & Infer & HPX & 11.4714 & 1.0098 \\
$C=128,\;L_h=3,\;L_e=3$ & 1024 & Train & ICTC & \textsc{oom} & -- \\
$C=128,\;L_h=3,\;L_e=3$ & 1024 & Train & Generated & 42.0808 & 3.5391 \\
$C=128,\;L_h=3,\;L_e=3$ & 1024 & Train & Half-bond & 34.7613 & 1.0840 \\
$C=128,\;L_h=3,\;L_e=3$ & 1024 & Train & Joint & 34.1408 & 1.0078 \\
$C=128,\;L_h=3,\;L_e=3$ & 1024 & Train & Bounded & 35.0859 & 1.0664 \\
$C=128,\;L_h=3,\;L_e=3$ & 1024 & Train & Direct & 33.4032 & 1.0469 \\
$C=128,\;L_h=3,\;L_e=3$ & 1024 & Train & HPX & 26.9340 & 1.0352 \\
$C=128,\;L_h=3,\;L_e=3$ & 1024 & Infer & ICTC & \textsc{oom} & -- \\
$C=128,\;L_h=3,\;L_e=3$ & 1024 & Infer & Generated & 14.6967 & 1.9434 \\
$C=128,\;L_h=3,\;L_e=3$ & 1024 & Infer & Half-bond & 19.5770 & 0.7168 \\
$C=128,\;L_h=3,\;L_e=3$ & 1024 & Infer & Radial & 9.1435 & 0.7168 \\
$C=128,\;L_h=3,\;L_e=3$ & 1024 & Infer & Explicit & 9.3581 & 0.8828 \\
$C=128,\;L_h=3,\;L_e=3$ & 1024 & Infer & HPX & 5.9815 & 0.8828 \\
$C=128,\;L_h=3,\;L_e=3$ & 8192 & Train & ICTC & \textsc{oom} & -- \\
$C=128,\;L_h=3,\;L_e=3$ & 8192 & Train & Generated & 257.2833 & 24.3398 \\
$C=128,\;L_h=3,\;L_e=3$ & 8192 & Train & Half-bond & 155.1624 & 3.6484 \\
$C=128,\;L_h=3,\;L_e=3$ & 8192 & Train & Joint & 146.3530 & 3.6484 \\
$C=128,\;L_h=3,\;L_e=3$ & 8192 & Train & Bounded & 137.1368 & 2.5645 \\
$C=128,\;L_h=3,\;L_e=3$ & 8192 & Train & Direct & 130.4741 & 2.6133 \\
$C=128,\;L_h=3,\;L_e=3$ & 8192 & Train & HPX & 138.2329 & 2.6035 \\
$C=128,\;L_h=3,\;L_e=3$ & 8192 & Infer & ICTC & \textsc{oom} & -- \\
$C=128,\;L_h=3,\;L_e=3$ & 8192 & Infer & Generated & 88.6309 & 4.3965 \\
$C=128,\;L_h=3,\;L_e=3$ & 8192 & Infer & Half-bond & 160.8957 & 1.2812 \\
$C=128,\;L_h=3,\;L_e=3$ & 8192 & Infer & Radial & 41.0549 & 1.6309 \\
$C=128,\;L_h=3,\;L_e=3$ & 8192 & Infer & Explicit & 34.4092 & 1.5664 \\
$C=128,\;L_h=3,\;L_e=3$ & 8192 & Infer & HPX & 34.1639 & 1.4297 \\
$C=64,\;L_h=2,\;L_e=3$ & 1024 & Train & ICTC & 941.0811 & 28.4785 \\
$C=64,\;L_h=2,\;L_e=3$ & 1024 & Train & Generated & 29.2591 & 1.1797 \\
$C=64,\;L_h=2,\;L_e=3$ & 1024 & Train & Half-bond & 28.7113 & 0.7754 \\
$C=64,\;L_h=2,\;L_e=3$ & 1024 & Train & Joint & 28.6805 & 0.7754 \\
$C=64,\;L_h=2,\;L_e=3$ & 1024 & Train & Bounded & 28.9809 & 0.8145 \\
$C=64,\;L_h=2,\;L_e=3$ & 1024 & Train & Direct & 27.2103 & 0.7969 \\
$C=64,\;L_h=2,\;L_e=3$ & 1024 & Train & HPX & 22.8479 & 0.7812 \\
$C=64,\;L_h=2,\;L_e=3$ & 1024 & Infer & ICTC & 321.3490 & 15.8867 \\
$C=64,\;L_h=2,\;L_e=3$ & 1024 & Infer & Generated & 9.8499 & 0.8223 \\
$C=64,\;L_h=2,\;L_e=3$ & 1024 & Infer & Half-bond & 10.2959 & 0.6270 \\
$C=64,\;L_h=2,\;L_e=3$ & 1024 & Infer & Radial & 7.9852 & 0.5938 \\
$C=64,\;L_h=2,\;L_e=3$ & 1024 & Infer & HPX & 1.7279 & 0.6152 \\
$C=64,\;L_h=2,\;L_e=3$ & 8192 & Train & ICTC & \textsc{oom} & -- \\
$C=64,\;L_h=2,\;L_e=3$ & 8192 & Train & Generated & 67.4702 & 5.2695 \\
$C=64,\;L_h=2,\;L_e=3$ & 8192 & Train & Half-bond & 37.2640 & 2.1367 \\
$C=64,\;L_h=2,\;L_e=3$ & 8192 & Train & Joint & 37.4883 & 2.1367 \\
$C=64,\;L_h=2,\;L_e=3$ & 8192 & Train & Bounded & 34.7222 & 1.8633 \\
$C=64,\;L_h=2,\;L_e=3$ & 8192 & Train & Direct & 31.2251 & 1.2773 \\
$C=64,\;L_h=2,\;L_e=3$ & 8192 & Train & HPX & 40.7882 & 1.3203 \\
$C=64,\;L_h=2,\;L_e=3$ & 8192 & Infer & ICTC & \textsc{oom} & -- \\
$C=64,\;L_h=2,\;L_e=3$ & 8192 & Infer & Generated & 21.3625 & 2.4258 \\
$C=64,\;L_h=2,\;L_e=3$ & 8192 & Infer & Half-bond & 27.7069 & 0.9629 \\
$C=64,\;L_h=2,\;L_e=3$ & 8192 & Infer & Radial & 11.7665 & 0.9844 \\
$C=64,\;L_h=2,\;L_e=3$ & 8192 & Infer & HPX & 6.1638 & 0.8730 \\
\end{longtable}
\begin{longtable}{ll ll rr}
\caption{Generated-operator ablations on $40$\,GB A100 GPUs. Each entry combines two independent processes. The outer-hpx rows and the directed controls use the same fixtures. The gates-materialized and gates-recompute variants materialize or recompute radial message weights.}\label{SI-tab:hpx-ablation-operators}\\
\toprule
Configuration & $N$ & Task & Operator variant & Time (ms) & Memory (GiB)\\
\midrule
\endfirsthead
\toprule
Configuration & $N$ & Task & Operator variant & Time (ms) & Memory (GiB)\\
\midrule
\endhead
\bottomrule
\endfoot
$C=128,\;L_h=3,\;L_e=3$ & 1024 & Infer & atomic & 13.4902 & 1.9434 \\
$C=128,\;L_h=3,\;L_e=3$ & 1024 & Infer & full & 13.1455 & 1.9434 \\
$C=128,\;L_h=3,\;L_e=3$ & 1024 & Infer & message-common & 14.1766 & 2.0215 \\
$C=128,\;L_h=3,\;L_e=3$ & 1024 & Infer & message-generic & 27.5093 & 2.1973 \\
$C=128,\;L_h=3,\;L_e=3$ & 1024 & Infer & native-layout & 13.6619 & 2.0215 \\
$C=128,\;L_h=3,\;L_e=3$ & 1024 & Infer & native-roles & 12.9548 & 1.9434 \\
$C=128,\;L_h=3,\;L_e=3$ & 1024 & Infer & no-sc-fusion & 13.8469 & 1.9414 \\
$C=128,\;L_h=3,\;L_e=3$ & 1024 & Infer & outer-hpx & 5.6101 & 0.9023 \\
$C=128,\;L_h=3,\;L_e=3$ & 1024 & Infer & sc-compact & 26.5443 & 1.9844 \\
$C=128,\;L_h=3,\;L_e=3$ & 1024 & Infer & sc-factorized & 24.8059 & 2.0000 \\
$C=128,\;L_h=3,\;L_e=3$ & 1024 & Infer & sc-grouped & 17.4737 & 1.9609 \\
$C=128,\;L_h=3,\;L_e=3$ & 1024 & Infer & sc-reference & \textsc{oom} & -- \\
$C=128,\;L_h=3,\;L_e=3$ & 1024 & Train & atomic & 38.5142 & 3.0625 \\
$C=128,\;L_h=3,\;L_e=3$ & 1024 & Train & full & 38.2505 & 3.0625 \\
$C=128,\;L_h=3,\;L_e=3$ & 1024 & Train & gates-materialized & 37.6441 & 3.1016 \\
$C=128,\;L_h=3,\;L_e=3$ & 1024 & Train & gates-recompute & 38.7595 & 2.9648 \\
$C=128,\;L_h=3,\;L_e=3$ & 1024 & Train & message-common & 53.9401 & 3.2773 \\
$C=128,\;L_h=3,\;L_e=3$ & 1024 & Train & message-generic & 72.6459 & 3.2773 \\
$C=128,\;L_h=3,\;L_e=3$ & 1024 & Train & native-roles & 39.1188 & 3.0625 \\
$C=128,\;L_h=3,\;L_e=3$ & 1024 & Train & no-radial-checkpoint & 36.9274 & 3.5898 \\
$C=128,\;L_h=3,\;L_e=3$ & 1024 & Train & no-second & 77.2134 & 4.7031 \\
$C=128,\;L_h=3,\;L_e=3$ & 1024 & Train & outer-hpx & 25.1310 & 1.0273 \\
$C=128,\;L_h=3,\;L_e=3$ & 1024 & Train & sc-compact & 77.1131 & 3.6133 \\
$C=128,\;L_h=3,\;L_e=3$ & 1024 & Train & sc-factorized & 85.4176 & 3.2383 \\
$C=128,\;L_h=3,\;L_e=3$ & 1024 & Train & sc-grouped & 45.3835 & 3.5508 \\
$C=128,\;L_h=3,\;L_e=3$ & 1024 & Train & sc-reference & \textsc{oom} & -- \\
$C=128,\;L_h=3,\;L_e=3$ & 8192 & Infer & atomic & 92.4672 & 4.3965 \\
$C=128,\;L_h=3,\;L_e=3$ & 8192 & Infer & full & 88.3891 & 4.3965 \\
$C=128,\;L_h=3,\;L_e=3$ & 8192 & Infer & message-common & 97.9063 & 5.1582 \\
$C=128,\;L_h=3,\;L_e=3$ & 8192 & Infer & message-generic & 202.7154 & 5.1582 \\
$C=128,\;L_h=3,\;L_e=3$ & 8192 & Infer & native-layout & 93.6158 & 5.1582 \\
$C=128,\;L_h=3,\;L_e=3$ & 8192 & Infer & native-roles & 87.1912 & 4.3965 \\
$C=128,\;L_h=3,\;L_e=3$ & 8192 & Infer & no-sc-fusion & 91.1405 & 4.4160 \\
$C=128,\;L_h=3,\;L_e=3$ & 8192 & Infer & outer-hpx & 34.3131 & 1.4297 \\
$C=128,\;L_h=3,\;L_e=3$ & 8192 & Infer & sc-compact & 170.7863 & 4.4824 \\
$C=128,\;L_h=3,\;L_e=3$ & 8192 & Infer & sc-factorized & 168.2284 & 5.0254 \\
$C=128,\;L_h=3,\;L_e=3$ & 8192 & Infer & sc-grouped & 95.9723 & 4.4590 \\
$C=128,\;L_h=3,\;L_e=3$ & 8192 & Infer & sc-reference & \textsc{oom} & -- \\
$C=128,\;L_h=3,\;L_e=3$ & 8192 & Train & atomic & 262.3954 & 24.2578 \\
$C=128,\;L_h=3,\;L_e=3$ & 8192 & Train & full & 256.5783 & 24.2578 \\
$C=128,\;L_h=3,\;L_e=3$ & 8192 & Train & gates-materialized & 253.1806 & 21.2285 \\
$C=128,\;L_h=3,\;L_e=3$ & 8192 & Train & gates-recompute & 262.2162 & 23.4766 \\
$C=128,\;L_h=3,\;L_e=3$ & 8192 & Train & message-common & 385.4818 & 21.2285 \\
$C=128,\;L_h=3,\;L_e=3$ & 8192 & Train & message-generic & 535.6071 & 21.2285 \\
$C=128,\;L_h=3,\;L_e=3$ & 8192 & Train & native-roles & 267.0148 & 24.2578 \\
$C=128,\;L_h=3,\;L_e=3$ & 8192 & Train & no-radial-checkpoint & 252.5101 & 24.7461 \\
$C=128,\;L_h=3,\;L_e=3$ & 8192 & Train & no-second & 558.4694 & 33.7500 \\
$C=128,\;L_h=3,\;L_e=3$ & 8192 & Train & outer-hpx & 138.0014 & 2.5996 \\
$C=128,\;L_h=3,\;L_e=3$ & 8192 & Train & sc-compact & 540.3026 & 20.9121 \\
$C=128,\;L_h=3,\;L_e=3$ & 8192 & Train & sc-factorized & 620.4924 & 25.6504 \\
$C=128,\;L_h=3,\;L_e=3$ & 8192 & Train & sc-grouped & 265.6211 & 24.4766 \\
$C=128,\;L_h=3,\;L_e=3$ & 8192 & Train & sc-reference & \textsc{oom} & -- \\
$C=32,\;L_h=1,\;L_e=1$ & 1024 & Infer & atomic & 7.9152 & 0.7051 \\
$C=32,\;L_h=1,\;L_e=1$ & 1024 & Infer & full & 8.4812 & 0.7051 \\
$C=32,\;L_h=1,\;L_e=1$ & 1024 & Infer & message-common & 7.9177 & 0.7070 \\
$C=32,\;L_h=1,\;L_e=1$ & 1024 & Infer & message-generic & 9.0319 & 0.7266 \\
$C=32,\;L_h=1,\;L_e=1$ & 1024 & Infer & native-layout & 8.2322 & 0.7070 \\
$C=32,\;L_h=1,\;L_e=1$ & 1024 & Infer & native-roles & 8.4971 & 0.7051 \\
$C=32,\;L_h=1,\;L_e=1$ & 1024 & Infer & no-sc-fusion & 9.2822 & 0.7051 \\
$C=32,\;L_h=1,\;L_e=1$ & 1024 & Infer & outer-hpx & 1.1246 & 0.5371 \\
$C=32,\;L_h=1,\;L_e=1$ & 1024 & Infer & sc-compact & 13.4694 & 0.7090 \\
$C=32,\;L_h=1,\;L_e=1$ & 1024 & Infer & sc-factorized & 12.4417 & 0.7090 \\
$C=32,\;L_h=1,\;L_e=1$ & 1024 & Infer & sc-grouped & 11.2570 & 0.7051 \\
$C=32,\;L_h=1,\;L_e=1$ & 1024 & Infer & sc-reference & 9.4533 & 0.7637 \\
$C=32,\;L_h=1,\;L_e=1$ & 1024 & Train & atomic & 24.2786 & 0.9023 \\
$C=32,\;L_h=1,\;L_e=1$ & 1024 & Train & full & 24.5821 & 0.9043 \\
$C=32,\;L_h=1,\;L_e=1$ & 1024 & Train & gates-materialized & 24.5175 & 0.9023 \\
$C=32,\;L_h=1,\;L_e=1$ & 1024 & Train & gates-recompute & 24.7006 & 0.9043 \\
$C=32,\;L_h=1,\;L_e=1$ & 1024 & Train & message-common & 23.4338 & 0.9023 \\
$C=32,\;L_h=1,\;L_e=1$ & 1024 & Train & message-generic & 25.7225 & 0.9023 \\
$C=32,\;L_h=1,\;L_e=1$ & 1024 & Train & native-roles & 24.7735 & 0.9043 \\
$C=32,\;L_h=1,\;L_e=1$ & 1024 & Train & no-radial-checkpoint & 21.6554 & 0.9609 \\
$C=32,\;L_h=1,\;L_e=1$ & 1024 & Train & no-second & 27.9930 & 1.0195 \\
$C=32,\;L_h=1,\;L_e=1$ & 1024 & Train & outer-hpx & 18.6990 & 0.5879 \\
$C=32,\;L_h=1,\;L_e=1$ & 1024 & Train & sc-compact & 36.7760 & 0.9062 \\
$C=32,\;L_h=1,\;L_e=1$ & 1024 & Train & sc-factorized & 33.8392 & 0.9082 \\
$C=32,\;L_h=1,\;L_e=1$ & 1024 & Train & sc-grouped & 29.7055 & 0.9043 \\
$C=32,\;L_h=1,\;L_e=1$ & 1024 & Train & sc-reference & 25.0987 & 0.9648 \\
$C=32,\;L_h=1,\;L_e=1$ & 8192 & Infer & atomic & 11.9016 & 1.6953 \\
$C=32,\;L_h=1,\;L_e=1$ & 8192 & Infer & full & 11.9216 & 1.6953 \\
$C=32,\;L_h=1,\;L_e=1$ & 8192 & Infer & message-common & 12.0409 & 1.6953 \\
$C=32,\;L_h=1,\;L_e=1$ & 8192 & Infer & message-generic & 14.3439 & 1.6953 \\
$C=32,\;L_h=1,\;L_e=1$ & 8192 & Infer & native-layout & 12.0094 & 1.6953 \\
$C=32,\;L_h=1,\;L_e=1$ & 8192 & Infer & native-roles & 11.9243 & 1.6953 \\
$C=32,\;L_h=1,\;L_e=1$ & 8192 & Infer & no-sc-fusion & 12.3874 & 1.6953 \\
$C=32,\;L_h=1,\;L_e=1$ & 8192 & Infer & outer-hpx & 2.0206 & 0.5742 \\
$C=32,\;L_h=1,\;L_e=1$ & 8192 & Infer & sc-compact & 17.8496 & 1.7109 \\
$C=32,\;L_h=1,\;L_e=1$ & 8192 & Infer & sc-factorized & 17.0109 & 1.7070 \\
$C=32,\;L_h=1,\;L_e=1$ & 8192 & Infer & sc-grouped & 15.6317 & 1.7090 \\
$C=32,\;L_h=1,\;L_e=1$ & 8192 & Infer & sc-reference & 26.8809 & 2.0664 \\
$C=32,\;L_h=1,\;L_e=1$ & 8192 & Train & atomic & 36.8368 & 3.5566 \\
$C=32,\;L_h=1,\;L_e=1$ & 8192 & Train & full & 37.0322 & 3.5566 \\
$C=32,\;L_h=1,\;L_e=1$ & 8192 & Train & gates-materialized & 35.8832 & 3.5566 \\
$C=32,\;L_h=1,\;L_e=1$ & 8192 & Train & gates-recompute & 37.9614 & 3.4590 \\
$C=32,\;L_h=1,\;L_e=1$ & 8192 & Train & message-common & 38.1595 & 3.5566 \\
$C=32,\;L_h=1,\;L_e=1$ & 8192 & Train & message-generic & 41.7814 & 3.5566 \\
$C=32,\;L_h=1,\;L_e=1$ & 8192 & Train & native-roles & 37.1278 & 3.5566 \\
$C=32,\;L_h=1,\;L_e=1$ & 8192 & Train & no-radial-checkpoint & 32.7120 & 4.0254 \\
$C=32,\;L_h=1,\;L_e=1$ & 8192 & Train & no-second & 52.1049 & 4.5547 \\
$C=32,\;L_h=1,\;L_e=1$ & 8192 & Train & outer-hpx & 19.0911 & 0.7930 \\
$C=32,\;L_h=1,\;L_e=1$ & 8192 & Train & sc-compact & 54.7502 & 3.5742 \\
$C=32,\;L_h=1,\;L_e=1$ & 8192 & Train & sc-factorized & 45.1836 & 3.5859 \\
$C=32,\;L_h=1,\;L_e=1$ & 8192 & Train & sc-grouped & 41.1178 & 3.5664 \\
$C=32,\;L_h=1,\;L_e=1$ & 8192 & Train & sc-reference & 91.5313 & 4.0664 \\
$C=64,\;L_h=2,\;L_e=2$ & 1024 & Infer & atomic & 8.7665 & 0.9961 \\
$C=64,\;L_h=2,\;L_e=2$ & 1024 & Infer & full & 9.0666 & 0.9961 \\
$C=64,\;L_h=2,\;L_e=2$ & 1024 & Infer & message-common & 8.7346 & 1.0156 \\
$C=64,\;L_h=2,\;L_e=2$ & 1024 & Infer & message-generic & 10.5366 & 1.0566 \\
$C=64,\;L_h=2,\;L_e=2$ & 1024 & Infer & native-layout & 9.2010 & 1.0156 \\
$C=64,\;L_h=2,\;L_e=2$ & 1024 & Infer & native-roles & 9.1249 & 0.9961 \\
$C=64,\;L_h=2,\;L_e=2$ & 1024 & Infer & no-sc-fusion & 10.1216 & 0.9961 \\
$C=64,\;L_h=2,\;L_e=2$ & 1024 & Infer & outer-hpx & 1.6132 & 0.5781 \\
$C=64,\;L_h=2,\;L_e=2$ & 1024 & Infer & sc-compact & 14.2524 & 1.0039 \\
$C=64,\;L_h=2,\;L_e=2$ & 1024 & Infer & sc-factorized & 13.3587 & 1.0254 \\
$C=64,\;L_h=2,\;L_e=2$ & 1024 & Infer & sc-grouped & 12.0657 & 1.0020 \\
$C=64,\;L_h=2,\;L_e=2$ & 1024 & Infer & sc-reference & 61.1113 & 3.4766 \\
$C=64,\;L_h=2,\;L_e=2$ & 1024 & Train & atomic & 27.7233 & 1.3867 \\
$C=64,\;L_h=2,\;L_e=2$ & 1024 & Train & full & 27.3881 & 1.3867 \\
$C=64,\;L_h=2,\;L_e=2$ & 1024 & Train & gates-materialized & 27.2425 & 1.4062 \\
$C=64,\;L_h=2,\;L_e=2$ & 1024 & Train & gates-recompute & 27.3360 & 1.3477 \\
$C=64,\;L_h=2,\;L_e=2$ & 1024 & Train & message-common & 26.9302 & 1.4062 \\
$C=64,\;L_h=2,\;L_e=2$ & 1024 & Train & message-generic & 29.8467 & 1.4062 \\
$C=64,\;L_h=2,\;L_e=2$ & 1024 & Train & native-roles & 27.5101 & 1.3867 \\
$C=64,\;L_h=2,\;L_e=2$ & 1024 & Train & no-radial-checkpoint & 25.1576 & 1.4844 \\
$C=64,\;L_h=2,\;L_e=2$ & 1024 & Train & no-second & 33.0885 & 1.9531 \\
$C=64,\;L_h=2,\;L_e=2$ & 1024 & Train & outer-hpx & 21.6523 & 0.6855 \\
$C=64,\;L_h=2,\;L_e=2$ & 1024 & Train & sc-compact & 39.6109 & 1.4062 \\
$C=64,\;L_h=2,\;L_e=2$ & 1024 & Train & sc-factorized & 36.2407 & 1.4238 \\
$C=64,\;L_h=2,\;L_e=2$ & 1024 & Train & sc-grouped & 33.6340 & 1.3809 \\
$C=64,\;L_h=2,\;L_e=2$ & 1024 & Train & sc-reference & 198.5086 & 6.1328 \\
$C=64,\;L_h=2,\;L_e=2$ & 8192 & Infer & atomic & 30.3725 & 2.6094 \\
$C=64,\;L_h=2,\;L_e=2$ & 8192 & Infer & full & 29.8307 & 2.6094 \\
$C=64,\;L_h=2,\;L_e=2$ & 8192 & Infer & message-common & 31.1595 & 2.6875 \\
$C=64,\;L_h=2,\;L_e=2$ & 8192 & Infer & message-generic & 48.1110 & 2.7266 \\
$C=64,\;L_h=2,\;L_e=2$ & 8192 & Infer & native-layout & 30.8567 & 2.6875 \\
$C=64,\;L_h=2,\;L_e=2$ & 8192 & Infer & native-roles & 29.3598 & 2.6094 \\
$C=64,\;L_h=2,\;L_e=2$ & 8192 & Infer & no-sc-fusion & 30.7359 & 2.5898 \\
$C=64,\;L_h=2,\;L_e=2$ & 8192 & Infer & outer-hpx & 6.8669 & 0.7695 \\
$C=64,\;L_h=2,\;L_e=2$ & 8192 & Infer & sc-compact & 42.2389 & 2.6152 \\
$C=64,\;L_h=2,\;L_e=2$ & 8192 & Infer & sc-factorized & 43.0778 & 2.7285 \\
$C=64,\;L_h=2,\;L_e=2$ & 8192 & Infer & sc-grouped & 33.4916 & 2.6113 \\
$C=64,\;L_h=2,\;L_e=2$ & 8192 & Infer & sc-reference & 530.9138 & 24.1719 \\
$C=64,\;L_h=2,\;L_e=2$ & 8192 & Train & atomic & 85.7728 & 7.3027 \\
$C=64,\;L_h=2,\;L_e=2$ & 8192 & Train & full & 84.7813 & 7.3027 \\
$C=64,\;L_h=2,\;L_e=2$ & 8192 & Train & gates-materialized & 82.8601 & 7.4980 \\
$C=64,\;L_h=2,\;L_e=2$ & 8192 & Train & gates-recompute & 86.9850 & 6.9902 \\
$C=64,\;L_h=2,\;L_e=2$ & 8192 & Train & message-common & 104.4090 & 7.4980 \\
$C=64,\;L_h=2,\;L_e=2$ & 8192 & Train & message-generic & 129.1666 & 7.4980 \\
$C=64,\;L_h=2,\;L_e=2$ & 8192 & Train & native-roles & 85.0655 & 7.3027 \\
$C=64,\;L_h=2,\;L_e=2$ & 8192 & Train & no-radial-checkpoint & 80.8839 & 8.1621 \\
$C=64,\;L_h=2,\;L_e=2$ & 8192 & Train & no-second & 158.2645 & 11.7559 \\
$C=64,\;L_h=2,\;L_e=2$ & 8192 & Train & outer-hpx & 33.6727 & 1.1348 \\
$C=64,\;L_h=2,\;L_e=2$ & 8192 & Train & sc-compact & 127.7227 & 7.3906 \\
$C=64,\;L_h=2,\;L_e=2$ & 8192 & Train & sc-factorized & 131.1103 & 7.5996 \\
$C=64,\;L_h=2,\;L_e=2$ & 8192 & Train & sc-grouped & 89.6509 & 7.3652 \\
$C=64,\;L_h=2,\;L_e=2$ & 8192 & Train & sc-reference & 2125.8635 & 39.3535 \\
$C=65,\;L_h=2,\;L_e=2$ & 1024 & Infer & atomic & 8.7955 & 0.9961 \\
$C=65,\;L_h=2,\;L_e=2$ & 1024 & Infer & full & 9.2672 & 0.9961 \\
$C=65,\;L_h=2,\;L_e=2$ & 1024 & Infer & message-common & 8.8160 & 1.0156 \\
$C=65,\;L_h=2,\;L_e=2$ & 1024 & Infer & message-generic & 10.9576 & 1.0566 \\
$C=65,\;L_h=2,\;L_e=2$ & 1024 & Infer & native-layout & 9.2877 & 1.0156 \\
$C=65,\;L_h=2,\;L_e=2$ & 1024 & Infer & native-roles & 9.3496 & 0.9961 \\
$C=65,\;L_h=2,\;L_e=2$ & 1024 & Infer & no-sc-fusion & 10.1723 & 1.0156 \\
$C=65,\;L_h=2,\;L_e=2$ & 1024 & Infer & outer-hpx & 2.2356 & 0.7969 \\
$C=65,\;L_h=2,\;L_e=2$ & 1024 & Infer & sc-compact & 14.6107 & 1.0234 \\
$C=65,\;L_h=2,\;L_e=2$ & 1024 & Infer & sc-factorized & 13.5021 & 1.0273 \\
$C=65,\;L_h=2,\;L_e=2$ & 1024 & Infer & sc-grouped & 12.1877 & 1.0020 \\
$C=65,\;L_h=2,\;L_e=2$ & 1024 & Infer & sc-reference & 57.3052 & 3.5352 \\
$C=65,\;L_h=2,\;L_e=2$ & 1024 & Train & atomic & 27.1673 & 1.3867 \\
$C=65,\;L_h=2,\;L_e=2$ & 1024 & Train & full & 27.4781 & 1.3867 \\
$C=65,\;L_h=2,\;L_e=2$ & 1024 & Train & gates-materialized & 27.6552 & 1.4258 \\
$C=65,\;L_h=2,\;L_e=2$ & 1024 & Train & gates-recompute & 27.5455 & 1.3477 \\
$C=65,\;L_h=2,\;L_e=2$ & 1024 & Train & message-common & 27.4139 & 1.4062 \\
$C=65,\;L_h=2,\;L_e=2$ & 1024 & Train & message-generic & 30.6249 & 1.4062 \\
$C=65,\;L_h=2,\;L_e=2$ & 1024 & Train & native-roles & 28.0977 & 1.3867 \\
$C=65,\;L_h=2,\;L_e=2$ & 1024 & Train & no-radial-checkpoint & 24.7136 & 1.5039 \\
$C=65,\;L_h=2,\;L_e=2$ & 1024 & Train & no-second & 33.3275 & 1.9727 \\
$C=65,\;L_h=2,\;L_e=2$ & 1024 & Train & outer-hpx & 21.1538 & 0.6855 \\
$C=65,\;L_h=2,\;L_e=2$ & 1024 & Train & sc-compact & 40.6653 & 1.4062 \\
$C=65,\;L_h=2,\;L_e=2$ & 1024 & Train & sc-factorized & 36.4747 & 1.4258 \\
$C=65,\;L_h=2,\;L_e=2$ & 1024 & Train & sc-grouped & 33.0425 & 1.4004 \\
$C=65,\;L_h=2,\;L_e=2$ & 1024 & Train & sc-reference & 194.3473 & 6.2324 \\
$C=65,\;L_h=2,\;L_e=2$ & 8192 & Infer & atomic & 35.7186 & 2.6289 \\
$C=65,\;L_h=2,\;L_e=2$ & 8192 & Infer & full & 33.9184 & 2.6289 \\
$C=65,\;L_h=2,\;L_e=2$ & 8192 & Infer & message-common & 36.5651 & 2.7070 \\
$C=65,\;L_h=2,\;L_e=2$ & 8192 & Infer & message-generic & 67.4781 & 2.7480 \\
$C=65,\;L_h=2,\;L_e=2$ & 8192 & Infer & native-layout & 34.9337 & 2.7070 \\
$C=65,\;L_h=2,\;L_e=2$ & 8192 & Infer & native-roles & 34.0756 & 2.6289 \\
$C=65,\;L_h=2,\;L_e=2$ & 8192 & Infer & no-sc-fusion & 34.9789 & 2.6094 \\
$C=65,\;L_h=2,\;L_e=2$ & 8192 & Infer & outer-hpx & 12.1833 & 0.9883 \\
$C=65,\;L_h=2,\;L_e=2$ & 8192 & Infer & sc-compact & 47.3831 & 2.6543 \\
$C=65,\;L_h=2,\;L_e=2$ & 8192 & Infer & sc-factorized & 49.9857 & 2.7500 \\
$C=65,\;L_h=2,\;L_e=2$ & 8192 & Infer & sc-grouped & 37.6617 & 2.6309 \\
$C=65,\;L_h=2,\;L_e=2$ & 8192 & Infer & sc-reference & 544.3582 & 24.5430 \\
$C=65,\;L_h=2,\;L_e=2$ & 8192 & Train & atomic & 108.9217 & 7.3809 \\
$C=65,\;L_h=2,\;L_e=2$ & 8192 & Train & full & 107.5930 & 7.3809 \\
$C=65,\;L_h=2,\;L_e=2$ & 8192 & Train & gates-materialized & 105.3273 & 7.5762 \\
$C=65,\;L_h=2,\;L_e=2$ & 8192 & Train & gates-recompute & 110.3541 & 7.0684 \\
$C=65,\;L_h=2,\;L_e=2$ & 8192 & Train & message-common & 123.3289 & 7.5762 \\
$C=65,\;L_h=2,\;L_e=2$ & 8192 & Train & message-generic & 164.5545 & 7.5762 \\
$C=65,\;L_h=2,\;L_e=2$ & 8192 & Train & native-roles & 108.4473 & 7.3809 \\
$C=65,\;L_h=2,\;L_e=2$ & 8192 & Train & no-radial-checkpoint & 103.2191 & 8.2598 \\
$C=65,\;L_h=2,\;L_e=2$ & 8192 & Train & no-second & 177.7724 & 12.0098 \\
$C=65,\;L_h=2,\;L_e=2$ & 8192 & Train & outer-hpx & 43.4401 & 1.1367 \\
$C=65,\;L_h=2,\;L_e=2$ & 8192 & Train & sc-compact & 152.4655 & 7.4883 \\
$C=65,\;L_h=2,\;L_e=2$ & 8192 & Train & sc-factorized & 161.9234 & 7.6973 \\
$C=65,\;L_h=2,\;L_e=2$ & 8192 & Train & sc-grouped & 111.5902 & 7.4434 \\
$C=65,\;L_h=2,\;L_e=2$ & 8192 & Train & sc-reference & \textsc{oom} & -- \\
\end{longtable}
\begin{longtable}{ll l rrr}
\caption{Parameter-gradient correspondence for the ordinary-model complete chains in \suppfigref{SI-fig:hpx-ablation-fullchain}a--d. Each row reports the parameter tensor and trial with the largest $e/\tau$.}\label{SI-tab:hpx-ablation-fullchain-gradients}\\
\toprule
Configuration & $N$ & Stage & $e$ & $\tau$ & $e/\tau$\\
\midrule
\endfirsthead
\toprule
Configuration & $N$ & Stage & $e$ & $\tau$ & $e/\tau$\\
\midrule
\endhead
\bottomrule
\endfoot
$C=64,\;L_h=2,\;L_e=2$ & 1024 & ICTC & 1.811e-12 & 5.880e-13 & 3.079 \\
$C=64,\;L_h=2,\;L_e=2$ & 1024 & Generated & 5.408e-20 & 2.390e-20 & 2.263 \\
$C=64,\;L_h=2,\;L_e=2$ & 1024 & Half-bond & 1.701e-10 & 1.287e-10 & 1.322 \\
$C=64,\;L_h=2,\;L_e=2$ & 1024 & Joint & 9.012e-13 & 5.880e-13 & 1.533 \\
$C=64,\;L_h=2,\;L_e=2$ & 1024 & Bounded & 9.012e-13 & 5.880e-13 & 1.533 \\
$C=64,\;L_h=2,\;L_e=2$ & 1024 & Direct & 6.738e-13 & 5.880e-13 & 1.146 \\
$C=64,\;L_h=2,\;L_e=2$ & 1024 & HPX & 9.012e-13 & 5.880e-13 & 1.533 \\
$C=128,\;L_h=3,\;L_e=3$ & 256 & ICTC & 1.758e-10 & 1.118e-10 & 1.572 \\
$C=128,\;L_h=3,\;L_e=3$ & 256 & Generated & 7.702e-14 & 3.319e-14 & 2.321 \\
$C=128,\;L_h=3,\;L_e=3$ & 256 & Half-bond & 3.781e-10 & 3.647e-10 & 1.037 \\
$C=128,\;L_h=3,\;L_e=3$ & 256 & Joint & 4.149e-14 & 3.319e-14 & 1.250 \\
$C=128,\;L_h=3,\;L_e=3$ & 256 & Bounded & 4.149e-14 & 3.319e-14 & 1.250 \\
$C=128,\;L_h=3,\;L_e=3$ & 256 & Direct & 6.281e-14 & 3.319e-14 & 1.892 \\
$C=128,\;L_h=3,\;L_e=3$ & 256 & HPX & 5.570e-14 & 3.319e-14 & 1.678 \\
\end{longtable}
\begin{longtable}{ll l rrr}
\caption{Parameter-gradient correspondence for the staged ablations. Each row reports the tensor and repetition with the largest $e/\tau$. Definitions of $e$ and $\tau$ are given in the text.}\label{SI-tab:hpx-ablation-gradients}\\
\toprule
Configuration & $N$ & Stage & $e$ & $\tau$ & $e/\tau$\\
\midrule
\endfirsthead
\toprule
Configuration & $N$ & Stage & $e$ & $\tau$ & $e/\tau$\\
\midrule
\endhead
\bottomrule
\endfoot
$C=32,\;L_h=1,\;L_e=1$ & 1024 & ICTC & 9.677e-11 & 4.474e-11 & 2.163 \\
$C=32,\;L_h=1,\;L_e=1$ & 1024 & Generated & 5.827e-13 & 4.878e-13 & 1.195 \\
$C=32,\;L_h=1,\;L_e=1$ & 1024 & Half-bond & 3.187e-10 & 2.106e-10 & 1.513 \\
$C=32,\;L_h=1,\;L_e=1$ & 1024 & Joint & 3.187e-10 & 2.106e-10 & 1.513 \\
$C=32,\;L_h=1,\;L_e=1$ & 1024 & Bounded & 3.187e-10 & 2.106e-10 & 1.513 \\
$C=32,\;L_h=1,\;L_e=1$ & 1024 & Direct & 3.187e-10 & 2.106e-10 & 1.513 \\
$C=32,\;L_h=1,\;L_e=1$ & 1024 & HPX & 3.187e-10 & 2.106e-10 & 1.513 \\
$C=32,\;L_h=1,\;L_e=1$ & 8192 & ICTC & 2.604e-14 & 1.196e-14 & 2.177 \\
$C=32,\;L_h=1,\;L_e=1$ & 8192 & Generated & 9.671e-12 & 7.964e-12 & 1.214 \\
$C=32,\;L_h=1,\;L_e=1$ & 8192 & Half-bond & 3.187e-10 & 2.106e-10 & 1.513 \\
$C=32,\;L_h=1,\;L_e=1$ & 8192 & Joint & 3.187e-10 & 2.106e-10 & 1.513 \\
$C=32,\;L_h=1,\;L_e=1$ & 8192 & Bounded & 3.776e-11 & 1.811e-11 & 2.085 \\
$C=32,\;L_h=1,\;L_e=1$ & 8192 & Direct & 3.958e-11 & 1.811e-11 & 2.186 \\
$C=32,\;L_h=1,\;L_e=1$ & 8192 & HPX & 4.049e-11 & 1.811e-11 & 2.236 \\
$C=64,\;L_h=2,\;L_e=2$ & 1024 & ICTC & 1.470e-12 & 5.880e-13 & 2.499 \\
$C=64,\;L_h=2,\;L_e=2$ & 1024 & Generated & 5.408e-20 & 2.390e-20 & 2.263 \\
$C=64,\;L_h=2,\;L_e=2$ & 1024 & Half-bond & 9.012e-13 & 5.880e-13 & 1.533 \\
$C=64,\;L_h=2,\;L_e=2$ & 1024 & Joint & 7.875e-13 & 5.880e-13 & 1.339 \\
$C=64,\;L_h=2,\;L_e=2$ & 1024 & Bounded & 9.012e-13 & 5.880e-13 & 1.533 \\
$C=64,\;L_h=2,\;L_e=2$ & 1024 & Direct & 9.012e-13 & 5.880e-13 & 1.533 \\
$C=64,\;L_h=2,\;L_e=2$ & 1024 & HPX & 7.875e-13 & 5.880e-13 & 1.339 \\
$C=64,\;L_h=2,\;L_e=2$ & 8192 & Generated & 2.624e-14 & 2.508e-14 & 1.046 \\
$C=64,\;L_h=2,\;L_e=2$ & 8192 & Half-bond & 1.823e-13 & 2.156e-13 & 0.845 \\
$C=64,\;L_h=2,\;L_e=2$ & 8192 & Joint & 1.823e-13 & 2.156e-13 & 0.845 \\
$C=64,\;L_h=2,\;L_e=2$ & 8192 & Bounded & 8.436e-12 & 6.774e-12 & 1.245 \\
$C=64,\;L_h=2,\;L_e=2$ & 8192 & Direct & 8.807e-12 & 6.774e-12 & 1.300 \\
$C=64,\;L_h=2,\;L_e=2$ & 8192 & HPX & 1.979e-11 & 1.383e-11 & 1.431 \\
$C=96,\;L_h=2,\;L_e=2$ & 1024 & ICTC & 1.725e-12 & 9.575e-13 & 1.801 \\
$C=96,\;L_h=2,\;L_e=2$ & 1024 & Generated & 2.684e-10 & 2.436e-10 & 1.101 \\
$C=96,\;L_h=2,\;L_e=2$ & 1024 & Half-bond & 9.099e-16 & 6.813e-16 & 1.335 \\
$C=96,\;L_h=2,\;L_e=2$ & 1024 & Joint & 9.099e-16 & 6.813e-16 & 1.335 \\
$C=96,\;L_h=2,\;L_e=2$ & 1024 & Bounded & 1.272e-12 & 9.575e-13 & 1.328 \\
$C=96,\;L_h=2,\;L_e=2$ & 1024 & Direct & 7.989e-16 & 6.813e-16 & 1.173 \\
$C=96,\;L_h=2,\;L_e=2$ & 1024 & HPX & 9.654e-16 & 6.813e-16 & 1.417 \\
$C=96,\;L_h=2,\;L_e=2$ & 8192 & Generated & 1.322e-11 & 7.994e-12 & 1.654 \\
$C=96,\;L_h=2,\;L_e=2$ & 8192 & Half-bond & 3.449e-14 & 2.710e-14 & 1.273 \\
$C=96,\;L_h=2,\;L_e=2$ & 8192 & Joint & 3.449e-14 & 2.710e-14 & 1.273 \\
$C=96,\;L_h=2,\;L_e=2$ & 8192 & Bounded & 4.693e-14 & 2.710e-14 & 1.731 \\
$C=96,\;L_h=2,\;L_e=2$ & 8192 & Direct & 7.546e-10 & 5.205e-10 & 1.450 \\
$C=96,\;L_h=2,\;L_e=2$ & 8192 & HPX & 1.276e-11 & 6.494e-12 & 1.964 \\
$C=128,\;L_h=3,\;L_e=3$ & 1024 & Generated & 2.238e-12 & 1.247e-12 & 1.795 \\
$C=128,\;L_h=3,\;L_e=3$ & 1024 & Half-bond & 5.701e-11 & 5.515e-11 & 1.034 \\
$C=128,\;L_h=3,\;L_e=3$ & 1024 & Joint & 2.880e-15 & 2.693e-15 & 1.069 \\
$C=128,\;L_h=3,\;L_e=3$ & 1024 & Bounded & 5.883e-11 & 5.515e-11 & 1.067 \\
$C=128,\;L_h=3,\;L_e=3$ & 1024 & Direct & 5.746e-12 & 4.218e-12 & 1.362 \\
$C=128,\;L_h=3,\;L_e=3$ & 1024 & HPX & 4.590e-12 & 1.935e-12 & 2.373 \\
$C=128,\;L_h=3,\;L_e=3$ & 8192 & Generated & 1.702e-11 & 4.690e-12 & 3.628 \\
$C=128,\;L_h=3,\;L_e=3$ & 8192 & Half-bond & 5.337e-11 & 5.152e-11 & 1.036 \\
$C=128,\;L_h=3,\;L_e=3$ & 8192 & Joint & 7.523e-12 & 7.106e-12 & 1.059 \\
$C=128,\;L_h=3,\;L_e=3$ & 8192 & Bounded & 7.921e-12 & 7.106e-12 & 1.115 \\
$C=128,\;L_h=3,\;L_e=3$ & 8192 & Direct & 2.128e-16 & 1.479e-16 & 1.439 \\
$C=128,\;L_h=3,\;L_e=3$ & 8192 & HPX & 2.530e-11 & 1.461e-11 & 1.732 \\
$C=64,\;L_h=2,\;L_e=3$ & 1024 & ICTC & 1.601e-11 & 7.104e-12 & 2.253 \\
$C=64,\;L_h=2,\;L_e=3$ & 1024 & Generated & 6.181e-11 & 3.600e-11 & 1.717 \\
$C=64,\;L_h=2,\;L_e=3$ & 1024 & Half-bond & 9.818e-17 & 7.493e-17 & 1.310 \\
$C=64,\;L_h=2,\;L_e=3$ & 1024 & Joint & 9.818e-17 & 7.493e-17 & 1.310 \\
$C=64,\;L_h=2,\;L_e=3$ & 1024 & Bounded & 8.430e-17 & 7.493e-17 & 1.125 \\
$C=64,\;L_h=2,\;L_e=3$ & 1024 & Direct & 1.414e-09 & 1.061e-09 & 1.333 \\
$C=64,\;L_h=2,\;L_e=3$ & 1024 & HPX & 2.557e-10 & 1.373e-10 & 1.862 \\
$C=64,\;L_h=2,\;L_e=3$ & 8192 & Generated & 3.990e-14 & 3.328e-14 & 1.199 \\
$C=64,\;L_h=2,\;L_e=3$ & 8192 & Half-bond & 3.995e-09 & 4.401e-09 & 0.908 \\
$C=64,\;L_h=2,\;L_e=3$ & 8192 & Joint & 3.995e-09 & 4.401e-09 & 0.908 \\
$C=64,\;L_h=2,\;L_e=3$ & 8192 & Bounded & 4.710e-10 & 2.558e-10 & 1.841 \\
$C=64,\;L_h=2,\;L_e=3$ & 8192 & Direct & 3.982e-10 & 2.300e-10 & 1.731 \\
$C=64,\;L_h=2,\;L_e=3$ & 8192 & HPX & 7.822e-10 & 2.413e-10 & 3.241 \\
\end{longtable}
\endgroup

\subsection{Mixed-Adjoint and Half-Bond Controls}\label{SI-sec:hpx-adjoint-pairing-controls}

Two controls on the final HPX schedule isolate the force-loss adjoint and half-bond execution. They keep the default workspaces and direct first-layer messages, and their timing, precision and training objective follow the staged ablations above. For C64/L2 and C128/L3, the synthetic graphs have $50$ directed edges per atom in the adjoint control and $16$ or $50$ in the half-bond control. OMat-0 and MH-1 also run one LiPS-25 training minibatch of $9364$ atoms. In the adjoint control (\supptabref{SI-tab:hpx-adjoint-controls}), three training routes share the same forward messages. Generic AD replaces the local message adjoints with generic PyTorch vector--Jacobian products and obtains the force-loss mixed derivatives by double backpropagation. Separate evaluates the dedicated energy and force-loss adjoints one after the other, and Joint evaluates them in one local pass. Capacity scans double the atom count until the GPU runs out of memory. In the half-bond control (\supptabref{SI-tab:hpx-pairing-controls}), both conditions use the same execution plan, radial tables, operators and adjoints, and differ only in whether the two directions of each edge are evaluated from one shared geometry. Half-bond execution halves the angular evaluations. In the ordinary models it also halves the radial-table lookups, whereas MH-1 keeps separate radial lookups for the two directions.

Independent FP64 references covered the C64/L2 graphs up to $10240$ atoms and the $32768$-atom graph with $16$ edges per atom, the $1024$-atom C128/L3 graphs, and the OMat-0 and MH-1 graphs including the LiPS-25 minibatch. In all of them, every parameter-gradient tensor met $\|g-g_{64}\|_\infty\le2\times10^{-5}(1+\|g_{64}\|_\infty)$ and the relative $L^2$ error of the full gradient stayed below $2.3\times10^{-6}$. For the Joint route, the relative errors were $9.5\times10^{-7}$ for C64/L2 at $10240$ atoms and $7.4\times10^{-7}$ and $1.04\times10^{-6}$ for OMat-0 and MH-1 on the LiPS-25 minibatch. Against the tighter empirical scale $\tau$ of Eq.~\eqref{SI-eq:hpx-ablation-numerical-scale}, the largest ratio was $e/\tau=4.2$.

\begin{table}[!htbp]
\centering\small
\caption{Training-step controls for the force-loss adjoint on one $40$\,GB A100 GPU. Each cell gives the median step time in ms and the timed PyTorch allocated peak in GiB over two trials. Generic AD obtains the mixed derivatives by double backpropagation through generic vector--Jacobian products of the same forward messages. Separate evaluates the dedicated energy and force-loss adjoints one after the other, and Joint evaluates them in one pass. Synthetic graphs have $50$ directed edges per atom, and the LiPS-25 minibatch has $509434$ directed edges. Capacity rows give the largest completed and the first out-of-memory atom count of a doubling scan, identical in two independent scans.}
\label{SI-tab:hpx-adjoint-controls}
\setlength{\tabcolsep}{4pt}\renewcommand{\arraystretch}{1.1}
\begin{tabular}{@{}llrrrrrr@{}}
\toprule
 & & \multicolumn{2}{c}{Generic AD} & \multicolumn{2}{c}{Separate} & \multicolumn{2}{c}{Joint}\\
\cmidrule(lr){3-4}\cmidrule(lr){5-6}\cmidrule(l){7-8}
Model & Atoms & ms & GiB & ms & GiB & ms & GiB\\
\midrule
C64/L2 & 1024 & 187.21 & 4.952 & 31.24 & 0.121 & 31.29 & 0.115 \\
C64/L2 & 8192 & \multicolumn{2}{c}{\textsc{oom}} & 34.77 & 0.703 & 32.16 & 0.720 \\
C64/L2 & 10240 & \multicolumn{2}{c}{\textsc{oom}} & 40.67 & 0.867 & 37.43 & 0.888 \\
C128/L3 & 1024 & 891.35 & 24.412 & 35.63 & 0.424 & 35.63 & 0.386 \\
C128/L3 & 8192 & \multicolumn{2}{c}{\textsc{oom}} & 154.81 & 2.421 & 146.89 & 2.482 \\
C128/L3 & 10240 & \multicolumn{2}{c}{\textsc{oom}} & 207.06 & 3.010 & 182.03 & 3.086 \\
OMat-0 & 256 & 109.59 & 2.739 & 39.77 & 0.406 & 39.78 & 0.399 \\
OMat-0 & 9364 (LiPS-25) & \multicolumn{2}{c}{\textsc{oom}} & 99.26 & 2.369 & 92.53 & 2.369 \\
MH-1 & 256 & 152.04 & 3.646 & 54.30 & 0.439 & 51.05 & 0.438 \\
MH-1 & 9364 (LiPS-25) & \multicolumn{2}{c}{\textsc{oom}} & 367.90 & 10.667 & 351.31 & 10.758 \\
\midrule
C64/L2 & capacity & \multicolumn{2}{c}{4,096 / 8,192} & \multicolumn{2}{c}{262,144 / 524,288} & \multicolumn{2}{c}{262,144 / 524,288} \\
C128/L3 & capacity & \multicolumn{2}{c}{1,024 / 2,048} & \multicolumn{2}{c}{131,072 / 262,144} & \multicolumn{2}{c}{65,536 / 131,072} \\
\bottomrule
\end{tabular}
\end{table}
\begin{table}[!htbp]
\centering\small
\caption{Half-bond controls in the final HPX schedule on one $40$\,GB A100 GPU. Both conditions use the same execution plan, radial tables, operators and adjoints. Directed retains every directed edge, and Half-bond evaluates the two directions of each edge from one shared geometry. Inference uses frozen cubic tables and training uses live quintic tables. Times are medians over two trials, the ratio is Directed over Half-bond, and memory is the timed PyTorch allocated peak.}
\label{SI-tab:hpx-pairing-controls}
\setlength{\tabcolsep}{4pt}\renewcommand{\arraystretch}{1.08}
\begin{tabular}{@{}llrrrrrrr@{}}
\toprule
 & & & & \multicolumn{3}{c}{Time (ms)} & \multicolumn{2}{c}{Memory (GiB)}\\
\cmidrule(lr){5-7}\cmidrule(l){8-9}
Model & Task & Atoms & Edges/atom & Directed & Half-bond & Ratio & Directed & Half-bond\\
\midrule
C64/L2 & Inference & 1024 & 16 & 9.44 & 9.40 & 1.00 & 0.067 & 0.066 \\
C64/L2 & Inference & 1024 & 50 & 9.41 & 9.39 & 1.00 & 0.073 & 0.070 \\
C64/L2 & Inference & 8192 & 16 & 10.05 & 9.47 & 1.06 & 0.316 & 0.309 \\
C64/L2 & Inference & 8192 & 50 & 11.61 & 10.61 & 1.09 & 0.367 & 0.344 \\
C64/L2 & Inference & 10240 & 16 & 10.75 & 10.20 & 1.05 & 0.387 & 0.378 \\
C64/L2 & Inference & 10240 & 50 & 13.38 & 12.39 & 1.08 & 0.451 & 0.423 \\
C64/L2 & Inference & 32768 & 16 & 25.06 & 24.07 & 1.04 & 1.169 & 1.141 \\
C64/L2 & Inference & 32768 & 50 & 38.28 & 34.86 & 1.10 & 1.374 & 1.284 \\
C64/L2 & Training & 1024 & 16 & 31.39 & 31.24 & 1.00 & 0.117 & 0.115 \\
C64/L2 & Training & 1024 & 50 & 31.33 & 31.41 & 1.00 & 0.125 & 0.121 \\
C64/L2 & Training & 8192 & 16 & 30.95 & 31.17 & 0.99 & 0.670 & 0.659 \\
C64/L2 & Training & 8192 & 50 & 40.34 & 34.73 & 1.16 & 0.738 & 0.703 \\
C64/L2 & Training & 10240 & 16 & 32.68 & 31.96 & 1.02 & 0.825 & 0.812 \\
C64/L2 & Training & 10240 & 50 & 47.43 & 40.96 & 1.16 & 0.910 & 0.867 \\
C64/L2 & Training & 32768 & 16 & 78.70 & 71.42 & 1.10 & 2.520 & 2.475 \\
C64/L2 & Training & 32768 & 50 & 135.11 & 111.76 & 1.21 & 2.833 & 2.653 \\
C128/L3 & Inference & 1024 & 16 & 10.85 & 10.81 & 1.00 & 0.234 & 0.233 \\
C128/L3 & Inference & 1024 & 50 & 11.83 & 11.15 & 1.06 & 0.241 & 0.238 \\
C128/L3 & Inference & 8192 & 16 & 29.88 & 28.48 & 1.05 & 1.308 & 1.299 \\
C128/L3 & Inference & 8192 & 50 & 48.79 & 44.30 & 1.10 & 1.366 & 1.339 \\
C128/L3 & Inference & 10240 & 16 & 36.87 & 35.14 & 1.05 & 1.615 & 1.604 \\
C128/L3 & Inference & 10240 & 50 & 60.59 & 54.93 & 1.10 & 1.688 & 1.653 \\
C128/L3 & Training & 1024 & 16 & 35.74 & 35.84 & 1.00 & 0.420 & 0.418 \\
C128/L3 & Training & 1024 & 50 & 35.85 & 35.50 & 1.01 & 0.430 & 0.424 \\
C128/L3 & Training & 8192 & 16 & 94.07 & 90.23 & 1.04 & 2.384 & 2.370 \\
C128/L3 & Training & 8192 & 50 & 167.43 & 155.04 & 1.08 & 2.467 & 2.421 \\
C128/L3 & Training & 10240 & 16 & 115.16 & 110.66 & 1.04 & 2.963 & 2.945 \\
C128/L3 & Training & 10240 & 50 & 207.75 & 207.22 & 1.00 & 3.066 & 3.010 \\
MH-1 & Inference & 8192 & 50 & 108.15 & 107.96 & 1.00 & 3.193 & 3.194 \\
MH-1 & Training & 8192 & 50 & 316.95 & 317.16 & 1.00 & 9.287 & 9.285 \\
\bottomrule
\end{tabular}
\end{table}

\subsection{Radial Numerical Paths and Saved State}\label{SI-sec:hpx-numerical-paths}

Consistent orthogonal conversion transforms angular features, coupling tensors and model parameters together, preserving the checkpoint function algebraically. The radial Hermite interpolant~\cite{supp-refHermite} in main-text Eq.~\eqref{eq:hpx-radial-polynomial} approximates the original radial network. Its analytic first and mixed pullbacks differentiate the current interpolated function, with dependence on every current radial parameter retained. Pullbacks are vector--Jacobian products in the automatic-differentiation convention~\cite{supp-refAD,supp-refPearlmutter}. Direct-network FP64 evaluations provide the reference for the ordinary-model numerical records above. The foundation-model ablations use the native FP32 protocol specified in \suppmethodsref{SI-sec:hpx-pretrained-ablation}.

The radial-table domain is $[r_{\min},r_c]$, where $0<r_{\min}<r_c$ is a user-selected constant, fixed when preparing each execution plan. The ablation and ordinary-model throughput experiments use $r_{\min}=0.5$\,\AA{}. The OMat-0 and MH-1 size scans use the default of $0.05$\,\AA{}. The lower-bound sweep in \suppmethodsref{SI-sec:hpx-rmin-sensitivity} includes both values and the larger bounds $1.0$ and $1.5$\,\AA{}. The constant specifies the radial evaluation domain independently of channel count and the element bank. Python preparation APIs expose it as \texttt{lower} for ordinary plans and OMat-0 inference, and as \texttt{min\_bond\_A} for MH-1 plans and OMat-0 training. The native LAMMPS interface exposes \texttt{radial\_lower}. \supptabref{SI-tab:hpx-radial-settings} gives the actual settings in the reported experiments.

\begin{table}[!htbp]
\centering\small
\caption{Recorded HPX radial paths and lower bounds. The configurable $r_{\min}$ is set when preparing an execution plan. The dash denotes direct evaluation without a radial table.}
\label{SI-tab:hpx-radial-settings}
\setlength{\tabcolsep}{5pt}
\begin{tabularx}{\textwidth}{@{}>{\raggedright\arraybackslash}p{0.47\textwidth}>{\raggedright\arraybackslash}Xr@{}}
\toprule
Experiment & Radial path & $r_{\min}$ (\AA{})\\
\midrule
Ordinary-model ablations and resident throughput/capacity scans & Frozen cubic inference & 0.5\\
Same ordinary-model experiments & Live quintic training & 0.5\\
MH-1: archived LiPS-25 $200$-epoch fine-tuning (T-H) & Live occupied-cell quintic training & 0.5\\
OMat-0: archived LiPS-25 $200$-epoch fine-tuning (T-O) & Direct radial-network training & \textemdash\\
MH-1: SPICE2 $10$-epoch fine-tuning (T-S) & Live full-grid quintic training & 0.5\\
MH-1: LiPS-25/SPICE2 matched-step timing (R-G) & Live occupied-cell quintic training & 0.05\\
OMat-0: LiPS-25 $200$-epoch training and matched-step timing (R-H) & Live projected occupied-cell quintic training & 0.5\\
MH-1: element-count training scan & Live occupied-cell quintic training & 0.05\\
OMat-0: element-count training scan & Live projected occupied-cell quintic training & 0.05\\
OMat-0: algorithmic ablation & Live projected occupied-cell quintic training & 0.5\\
OMat-0 and MH-1: size scans in main Figure~\ref{fig:hp-a100-core-throughput} & Live training / frozen inference tables & 0.05\\
Single-GPU OMat-0 paged-inference endpoints & Frozen inference tables & 0.05\\
Archived LAMMPS scaling and interface ablation & Frozen inference tables & 0.5\\
Large-scale native LAMMPS and fixed-load deployment & Frozen inference tables & 0.05\\
MH-1 and OMat-0: $500$ ps LiPS dynamics & Frozen inference tables & 0.5\\
\bottomrule
\end{tabularx}
\end{table}

The ordinary-model table stages specify $768$ intervals of degree three for frozen inference and $128$ intervals of degree five for training. Frozen ordinary-model and OMat-0 fits share endpoint values and slopes. Degrees above three add interior Chebyshev conditions. These fits are $C^1$ across internal knots in exact arithmetic. Live quintic fits also share endpoint curvatures and are $C^2$. Interval selection is discrete, with analytic radial derivatives inside each piece. Coefficients stored in FP32 follow the numerical protocol above. The last interval includes $r_c$, with endpoint constraints from the source radial function and its cutoff envelope. Evaluation for $r\ge r_c$ gives zero radial contribution. The R-G MH-1 and R-H OMat-0 training adapters evaluate only occupied cells on a $384$-interval quintic grid. Both maintain a $64$\,MiB cache of fixed radial-basis values and derivatives. The T-S MH-1 runs instead evaluated all $384$ intervals. OMat-0 rebuilds and projects the learned coefficients through its element-dependent radial maps on every forward pass, using bounded projection workspaces. Its cache retains fixed basis data. MH-1 frozen inference applies quintic interpolation to endpoint values, slopes and curvatures. OMat-0 frozen inference evaluates the degree-seven pair bank selected at preparation.

For a resident configuration containing any bond with $r<r_{\min}$, the ordinary inference adapter performs direct half-bond evaluation, while ordinary training evaluates the original directed model with FP64 energy accumulation. MH-1 inference selects its direct radial layer plans. MH-1 training selects direct radial features and also follows that route when the radial embedding is trainable. OMat-0 inference and table-enabled training select their direct radial-network route for the call. OMat-0 training also exposes this route through \texttt{tabulate\_radial=False}. It evaluates the original radial embedding and MLP at the current radii, with $65{,}536$-edge chunks and retained live activations. Direct and table routes retain the source cutoff, original model parameter bank and FP64 energy accumulation. For table-enabled calls, the geometric route boundary is $r_*(R)=r_{\min}$, where $r_*(R)=\min_{b\in\mathcal E^+}r_b$. A resident whole-call route change replaces all radial evaluations by the source network. Analytic forces and mixed pullbacks differentiate the selected route's energy within each fixed-route region. The $C^1$ and $C^2$ conditions hold at internal table knots.

\subsection{Tensor Lifetimes and Paged Inference}\label{SI-sec:hpx-paged-inference}

\begin{table}[!htbp]
\centering\small
\caption{HPX tensor lifetimes for resident execution. $D$ is depth, $N$ atom count, $C$ channel count, $Q=\sum_\ell(2\ell+1)$ node angular width, $Q_e$ edge angular width, $K$ retained radial cells, $W_r$ radial-table width, $P$ the allowed angular paths, and $B_e$ the active edge-chunk size. $Q_{P,g}=\sum_{p\in P_g}(2\ell_{\rm out}(p)+1)$ is the path-output width of an active degree group. Storage entries give scalar counts. Topology adds integer indices.}
\label{SI-tab:hpx-tensor-lifetimes}
\setlength{\tabcolsep}{4pt}
\begin{tabularx}{\textwidth}{@{}>{\raggedright\arraybackslash}p{0.23\textwidth}>{\raggedright\arraybackslash}p{0.23\textwidth}>{\raggedright\arraybackslash}X@{}}
\toprule
Object & Storage & Lifetime and reuse\\
\midrule
Half-bond graph and geometry & $O(E)$. Harmonics $O(EQ_e)$ & Retained for the current graph/call. Reverse directions follow degree parity.\\
Layer-boundary node features & $O(DNCQ)$ & Retained through force evaluation and the training mixed backward.\\
Radial coefficients & $O(K(d+1)W_r)$ & Frozen once for deployment. Live rows rebuilt from current parameters for training. Fixed radial-basis values and derivatives can be cached.\\
Message path workspace & $O(NC Q_{P,g})$ & Degree schedules reuse the same buffer across output groups. Receivers for locally owned atoms replace $N$ by the owned atom count in distributed execution.\\
Edge message weights and radial activations & Chunked $O(B_e W_g)$. Cached $O(EW_g)$ & $W_g$ is the relevant width. Chunked routes reconstruct the message weights for the current chunk. The direct OMat-0 training route retains its live activations for the current autograd graph.\\
Node contraction workspace & Active node chunk or compact generated contraction & Generated products reuse common prefixes. Frozen node evaluation recomputes the chunk's update during the adjoint.\\
Mixed-adjoint seeds & Node/pair fields and partial coefficient gradients & First-adjoint cotangents and local tangents feed the joint contraction. Partial coefficient gradients are summed before the live radial pullback.\\
\bottomrule
\end{tabularx}
\end{table}

{\sloppy The public \texttt{prepare\_inference} entry selects resident or paged execution through \texttt{execution\_profile}. For complete-cell two-layer inference, its \texttt{auto} profile partitions owner sets by spatial bisection and retains their complete two-hop receptive fields. Owner and halo-inclusive node bounds are exposed as \texttt{tile\_atoms} and \texttt{max\_tile\_atoms}. Ordinary, OMat-0 and MH-1 pages update owners and one-hop neighbors in layer one, and update owners in layer two. Each atomic readout has one owner. Halo force and stress contributions accumulate across pages in FP64. The short-bond radial check applies to each evaluated page. Eligible deeper ordinary C64/C128 backbones with $L_h=L_e=3$ use layer-wise GPU rolling over one-hop pages, retaining earlier messages and projections and completing each forward boundary before the descending reverse sweep. Their device memory includes global node fields, retained checkpoints and evaluation-local page geometry. The deeper schedule performs its short-bond preflight over the complete rank and selects full-rank direct evaluation when required.\par}

The standalone CUDA planner temporarily uploads the complete half-bond indices during page construction and retires these device tensors before the first neural page. Capacity peaks include this construction window. Capacity records identify the preparation API, requested and selected profile, actual page count, owner and halo bounds, checkpoint placement and radial route. Resident scans through \texttt{prepare\_periodic}, \texttt{prepare\_omat\_inference} or \texttt{prepare\_mh1\_inference} retain their own capacity brackets. Automatic-paging scans are indexed separately, including the transition from one complete page to multiple pages. Timed allocated and reserved peaks, process peaks and setup peaks are recorded with their measurement windows. Allocation outcomes distinguish CUDA memory exhaustion, host memory exhaustion and admission limits. Native distributed execution uses one-hop owner pages with layer-wise feature and adjoint communication. Native LAMMPS records additionally include neighbor-list storage, the selected topology backend and actual page-budget adjustments.

Main-text Algorithm~\ref{alg:hpx-execution} separates persistent graph and layer-boundary tensors from reusable contraction workspaces. The directed Generated stage, Half-bond stage, Joint mixed backward, Bounded workspaces, Direct first layer and final schedule for element-dependent linear maps are controlled separately in the ablation. The recorded numerical comparisons share the same initial weights, geometry and loss in each variant.

\subsection{Foundation-Model Algorithmic Ablations}\label{SI-sec:hpx-pretrained-ablation}

\begin{figure}[!htbp]
\centering
\includegraphics{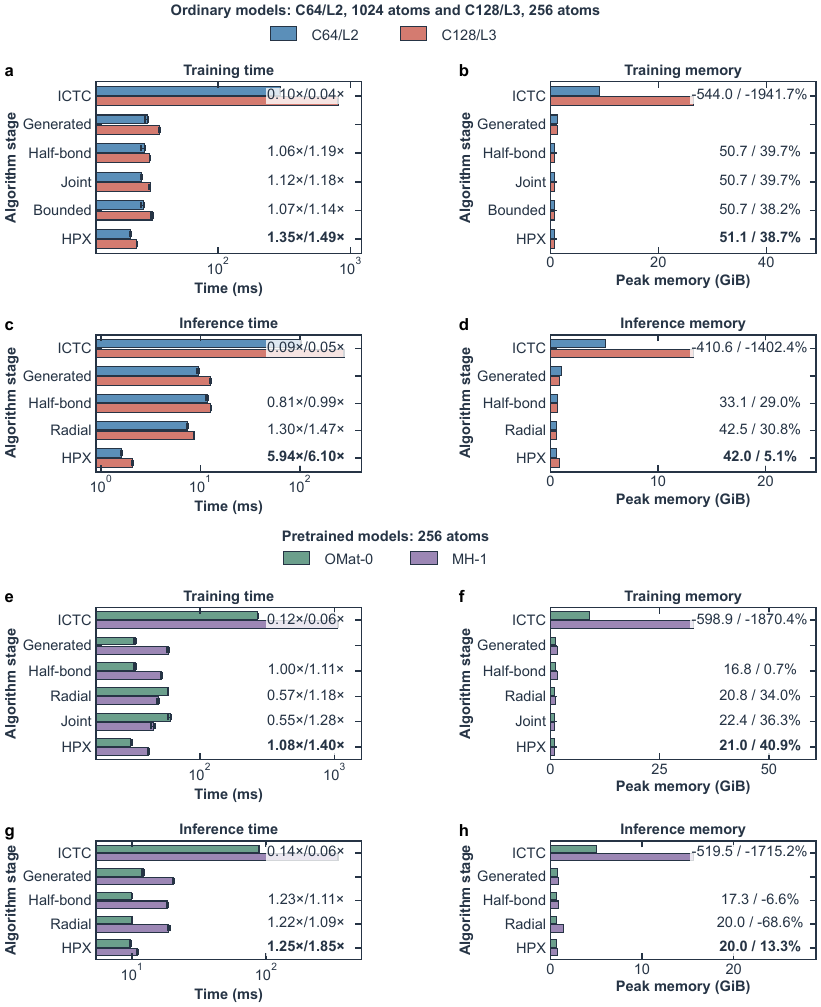}
\caption{Algorithmic ablations from standard ICTC to HPX. \textbf{a}--\textbf{d}, C64/L2 at $1024$ atoms and C128/L3 at $256$ atoms. \supptabref{SI-tab:hpx-ablation-fullchain} also reports the Direct training stage for both models. \textbf{e}--\textbf{h}, Complete OMat-0 and MH-1 foundation models at $256$ atoms. Within each group, rows show training with AdamW and energy-and-force inference, and columns show time and timed NVML process peak. Time axes are logarithmic. Bars show medians and time whiskers show interquartile ranges across two reversed fresh-process trials. Paired annotations follow the legend order and give speedup or percentage memory reduction relative to Generated within the same model and task. \suppmethodsref{SI-sec:hpx-algorithm-ablation} defines the ordinary-model stages, and \suppmethodsref{SI-sec:hpx-pretrained-ablation} defines the foundation-model stages.}
\label{SI-fig:hpx-ablation-fullchain}
\label{SI-fig:hpx-pretrained-ablation-fullchain}
\end{figure}

We repeat the staged comparison with the complete OMat-0 and MH-1 checkpoints. Both models run with live radial tables enabled by default. Each checkpoint retains all $89$ elements and all heads, with Li, P and S active in the measured graphs. The complete reference-ICTC-to-HPX chain uses $256$ atoms, and the Generated-to-HPX chain uses $8192$ atoms. The reciprocal periodic graphs have $50$ directed edges per atom and a $2.5$\,\AA{} lattice spacing with fixed positional perturbations. Within each model and size, all stages share initial canonical weights, positions and edges. Main-text Figure~\ref{fig:hpx-algorithm-ablation}e--h shows the larger graphs, and \suppfigref{SI-fig:hpx-ablation-fullchain} combines the complete chains with the ordinary models. \supptabref{SI-tab:hpx-pretrained-ablation} gives the per-stage records.

For OMat-0 training, ICTC uses reference directed operators and Generated uses specialized directed operators. Half-bond switches to half-bond messages with direct radial evaluation and separate energy/force-loss pullbacks. Radial enables live projected quintic coefficients on a $384$-interval grid, evaluating only occupied cells. Joint combines the energy- and force-loss pullbacks. HPX enables the public default schedule, including bounded coefficient projection, a $64$\,MiB fixed radial-basis cache, message-weight reuse within the training step and batched element-dependent linear maps. The Radial and Joint stages use full coefficient projection, no fixed-basis cache, no message-weight cache and grouped element-dependent linear maps. Learned coefficients are rebuilt from the current parameters on every forward pass. In inference, Half-bond uses the direct radial network with explicit force evaluation, Radial enables the frozen pair-dependent degree-seven tables with $256$ intervals, and HPX enables the default bounded workspace schedule.

For MH-1 training, ICTC uses reference tensor products and symmetric contractions, and Generated uses specialized directed operators. Half-bond shares reciprocal geometry while retaining direct radial evaluation. Radial enables occupied-cell quintic compression with separate mixed pullbacks. Joint combines the energy- and force-loss pullbacks. HPX splits radial jet matrix products and fuses radial-input preparation and density normalization. Training uses $384$ intervals. In inference, Radial uses frozen quintic coefficients with $192$ intervals, and HPX selects the public inference adapter and its workspace schedule. Table-enabled stages use $r_{\min}=0.5$\,\AA{}.

Two fresh-process trials reverse stage order on the same physical A100 within each model and task. Six warmup calls precede nine synchronized groups of two training steps or three inference evaluations per trial. Training uses the energy-per-atom and force SmoothL1 objective above, including mixed derivatives, gradient clearing and AdamW with learning rate $10^{-3}$ and weight decay $0.01$. We restore initial parameters and initialize optimizer state before timing. Loading, conversion, compilation, graph preparation and warmup are excluded. Current-forward radial preparation and parameter updates are included. The displayed time is the median of the $18$ grouped-call means, whiskers span their interquartile range, and memory is the largest timed NVML process peak across both trials. Outputs and canonical gradients are compared against the native FP32 checkpoint on two neighbor graphs, with nine native FP32 edge orders recorded for each graph. The companion Zenodo deposit provides the ablation records under \nolinkurl{02_raw_records/benchmark_refresh/}. Energy and ZBL accumulation remain FP64, while internal preparation follows the package defaults. TF32, BF16 compensation and CUDA graph replay are disabled.

\begingroup
\small
\setlength{\tabcolsep}{3.5pt}
\begin{longtable}{@{}lllp{2.0cm}rrrr@{}}
\caption{Foundation-model algorithmic ablations with complete canonical parameter banks. Time is the complete-call median, memory is the timed NVML process peak, and the last two columns are relative to Generated within the same model, atom count and task. Negative memory reductions denote an increased peak.}\label{SI-tab:hpx-pretrained-ablation}\\
\toprule
Model & $N$ & Task & Stage & ms & GiB & Speedup ($\times$) & Reduction (\%)\\
\midrule
\endfirsthead
\toprule
Model & $N$ & Task & Stage & ms & GiB & Speedup ($\times$) & Reduction (\%)\\
\midrule
\endhead
\bottomrule
\endfoot
OMat-0 & 256 & Training & ICTC & 269 & 9.04 & 0.12 & -598.9 \\
OMat-0 & 256 & Training & Generated & 33.4 & 1.29 & 1.00 & 0.0 \\
OMat-0 & 256 & Training & Half-bond & 33.2 & 1.08 & 1.00 & 16.8 \\
OMat-0 & 256 & Training & Radial & 58.1 & 1.02 & 0.57 & 20.8 \\
OMat-0 & 256 & Training & Joint & 60.4 & 1 & 0.55 & 22.4 \\
OMat-0 & 256 & Training & HPX & 30.8 & 1.02 & 1.08 & 21.0 \\
OMat-0 & 256 & Inference & ICTC & 88.9 & 5.03 & 0.14 & -519.5 \\
OMat-0 & 256 & Inference & Generated & 12.2 & 0.812 & 1.00 & 0.0 \\
OMat-0 & 256 & Inference & Half-bond & 9.95 & 0.672 & 1.23 & 17.3 \\
OMat-0 & 256 & Inference & Radial & 10 & 0.65 & 1.22 & 20.0 \\
OMat-0 & 256 & Inference & HPX & 9.76 & 0.65 & 1.25 & 20.0 \\
OMat-0 & 8192 & Training & Generated & 225 & 11.2 & 1.00 & 0.0 \\
OMat-0 & 8192 & Training & Half-bond & 143 & 5.56 & 1.57 & 50.1 \\
OMat-0 & 8192 & Training & Radial & 108 & 3 & 2.08 & 73.1 \\
OMat-0 & 8192 & Training & Joint & 102 & 3.06 & 2.20 & 72.6 \\
OMat-0 & 8192 & Training & HPX & 92.4 & 3 & 2.43 & 73.1 \\
OMat-0 & 8192 & Inference & Generated & 68 & 5.02 & 1.00 & 0.0 \\
OMat-0 & 8192 & Inference & Half-bond & 31.4 & 3.29 & 2.17 & 34.5 \\
OMat-0 & 8192 & Inference & Radial & 23.6 & 1.29 & 2.88 & 74.4 \\
OMat-0 & 8192 & Inference & HPX & 23.9 & 1.29 & 2.85 & 74.4 \\
MH-1 & 256 & Training & ICTC & 1060 & 32.9 & 0.06 & -1870.4 \\
MH-1 & 256 & Training & Generated & 58.2 & 1.67 & 1.00 & 0.0 \\
MH-1 & 256 & Training & Half-bond & 52.3 & 1.66 & 1.11 & 0.7 \\
MH-1 & 256 & Training & Radial & 49.2 & 1.1 & 1.18 & 34.0 \\
MH-1 & 256 & Training & Joint & 45.5 & 1.06 & 1.28 & 36.3 \\
MH-1 & 256 & Training & HPX & 41.7 & 0.986 & 1.40 & 40.9 \\
MH-1 & 256 & Inference & ICTC & 343 & 15.7 & 0.06 & -1715.2 \\
MH-1 & 256 & Inference & Generated & 20.4 & 0.863 & 1.00 & 0.0 \\
MH-1 & 256 & Inference & Half-bond & 18.3 & 0.92 & 1.11 & -6.6 \\
MH-1 & 256 & Inference & Radial & 18.7 & 1.46 & 1.09 & -68.6 \\
MH-1 & 256 & Inference & HPX & 11 & 0.748 & 1.85 & 13.3 \\
MH-1 & 8192 & Training & Generated & 721 & 33.4 & 1.00 & 0.0 \\
MH-1 & 8192 & Training & Half-bond & 659 & 33 & 1.09 & 1.2 \\
MH-1 & 8192 & Training & Radial & 325 & 10.4 & 2.22 & 68.8 \\
MH-1 & 8192 & Training & Joint & 309 & 10.5 & 2.33 & 68.6 \\
MH-1 & 8192 & Training & HPX & 279 & 8.82 & 2.58 & 73.6 \\
MH-1 & 8192 & Inference & Generated & 227 & 9.95 & 1.00 & 0.0 \\
MH-1 & 8192 & Inference & Half-bond & 203 & 9.94 & 1.12 & 0.2 \\
MH-1 & 8192 & Inference & Radial & 106 & 4.6 & 2.15 & 53.7 \\
MH-1 & 8192 & Inference & HPX & 101 & 2.02 & 2.25 & 79.7 \\
\end{longtable}
\endgroup

\subsection{Sensitivity to the Radial Lower Bound}\label{SI-sec:hpx-rmin-sensitivity}

\paragraph{Fixed-cost local evaluation.}
The lower bound selects the domain covered by the radial representation. The physical cutoff $r_c$ determines the neighbor graph. For $M$ equal intervals and polynomial degree $d$, the interval width, index and local coordinate are
\begin{equation}
\begin{aligned}
\Delta r&=\frac{r_c-r_{\min}}{M},\qquad
q=\left\lfloor\frac{r-r_{\min}}{\Delta r}\right\rfloor,\\
r_q&=r_{\min}+\left(q+\tfrac12\right)\Delta r,\qquad
s=\frac{2(r-r_q)}{\Delta r},\qquad r_{\min}\le r<r_c.
\end{aligned}
\label{SI-eq:hpx-rmin-coordinate}
\end{equation}

The polynomial in main-text Eq.~\eqref{eq:hpx-radial-polynomial} and its radial derivatives have the form
\begin{equation}
\partial_r^m\widehat w_\theta(r)
=\left(\frac{2}{\Delta r}\right)^m
\sum_{k=m}^{d}\frac{k!}{(k-m)!}\,a_{qk}(\theta)s^{k-m},
\qquad m=0,1,2.
\label{SI-eq:hpx-rmin-derivatives}
\end{equation}

Horner evaluation requires a fixed number of operations at each degree. For $E$ directed edges and radial width $W_r$, the radial evaluation work is $O(E(d+1)W_r)$. A complete bank of $S$ radial tables stores $SM(d+1)W_r$ coefficients. Changing $r_{\min}$ at fixed $M$, $d$, $S$ and $W_r$ changes their values, interval addresses and coordinate scale while preserving these counts. It also preserves the fixed graph and cutoff. During training, the coefficient graph is rebuilt from current weights and its mixed pullback reaches the original model parameters, as in main-text Eq.~\eqref{eq:hpx-radial-mixed}. The full radial interpolation grid retains the same number of nodes. MH-1's occupied-cell schedule builds only the pair/interval cells visited by the current graph. Their occupancy can change when the grid moves.

\begin{figure}[!htbp]
\centering
\includegraphics{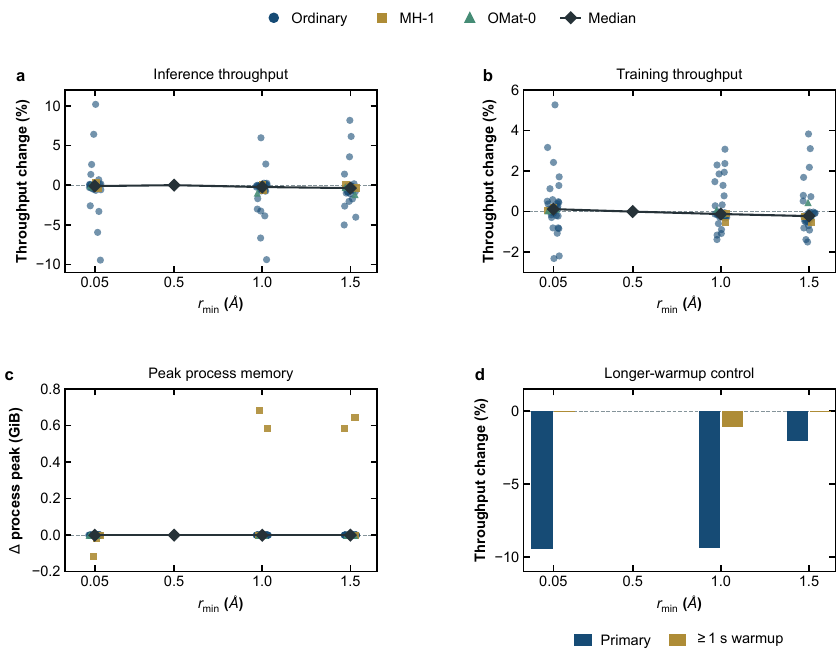}
\caption{Radial lower-bound robustness under execution without fallback. \textbf{a},\textbf{b}, Paired inference and training throughput changes relative to $0.5$\,\AA{}. Points show every configuration. Horizontal jitter separates coincident points. Diamonds and lines show medians. OMat-0 direct-radial training is plotted as an unchanged-route control and excluded from the training median. \textbf{c}, Full-process peak-memory changes for both modes. \textbf{d}, Separate C32/L3 inference measurements at $8192$ atoms, comparing the primary timings with at least one second of warmup and $48$ timed calls per process. Primary and control measurements are plotted separately.}
\label{SI-fig:hpx-rmin-robustness}
\end{figure}

\paragraph{Matched measurements without fallback.}
\suppfigref{SI-fig:hpx-rmin-robustness} compares $r_{\min}=0.05$, $0.5$, $1.0$ and $1.5$\,\AA{}, with $0.5$\,\AA{} as the robustness-test reference. Ordinary models have two interactions, full CG and correlation order three: $C=32,64,96,128$ at $L_h=L_e=1,2,3$, plus $C=65,219$ at $L_h=L_e=2$, at $8192$ and $16{,}384$ atoms. Each comparison of the four lower bounds shares its weights and graph. The common H/C/N/O graph retains $50$ directed edges per atom and a $5$\,\AA{} cutoff. Scaling both coordinates and cell by $1.25$ gives distances of $1.680142$--$4.420453$\,\AA{}. The unchanged foundation-model graphs are evaluated with LiPS-25 fine-tuned MH-1 and OMat-0 at $8788$ and $16{,}384$ atoms, active Li/P/S species and all $89$ parameter banks, with a $6$\,\AA{} cutoff and minimum distances above $3.119$\,\AA{}. All $192$ comparisons across $64$ configurations have zero fallback calls with production range checks enabled.

Pairs are measured in two fresh-process trials on the same physical $40$\,GB A100-SXM4, reversing execution order. Six warmup calls precede $12$ synchronized complete calls per process. Inference returns energy and all forces. Training includes the full energy/force loss, mixed second backward and AdamW with zero learning rate to retain identical weights. Throughput ratios are geometric means of the trial ratios. NVML samples process memory every $5$\,ms. Peaks include preparation and timed execution. Parameters and features are FP32, and energy accumulation including Ziegler--Biersack--Littmark (ZBL) repulsion is performed in FP64. Execution is dynamic without CUDA Graph, TF32, AMP or BF16 compensation.

Relative to $0.5$\,\AA{}, the median throughput changes for table evaluation at $0.05$, $1.0$ and $1.5$\,\AA{} are $-0.11$, $-0.23$ and $-0.36\%$ for inference and $+0.12$, $-0.12$ and $-0.22\%$ for training. Ordinary-model process peaks are identical across bounds. MH-1 training changes by $-0.117$ to $-0.020$\,GiB at $0.05$\,\AA{} and $+0.586$ to $+0.684$\,GiB at the larger bounds. The other foundation paths have unchanged peaks. The figure retains every primary comparison and separately shows the longer-warmup control. The companion Zenodo deposit provides the scan records under \nolinkurl{02_raw_records/radial_lower_bound_sweep/}.

\supplementarysection{Supplementary Methods}{6}{HPX Whole-Model Benchmarks}\label{SI-sec:hp-wholemodel}

Related whole-model MACE inference engines include Symmetrix~\cite{supp-refSymmetrix} and Symmetrix-XL~\cite{supp-refSymmetrixXL}. The paired protocols below take MACE-cuEq as the common reference for energy-and-force inference and complete force-loss training.

\subsection{Ordinary-Model Scans at Correlation Order Three}

\begin{figure}[!htbp]
\centering
\includegraphics[width=0.98\linewidth,height=0.32\textheight,keepaspectratio]{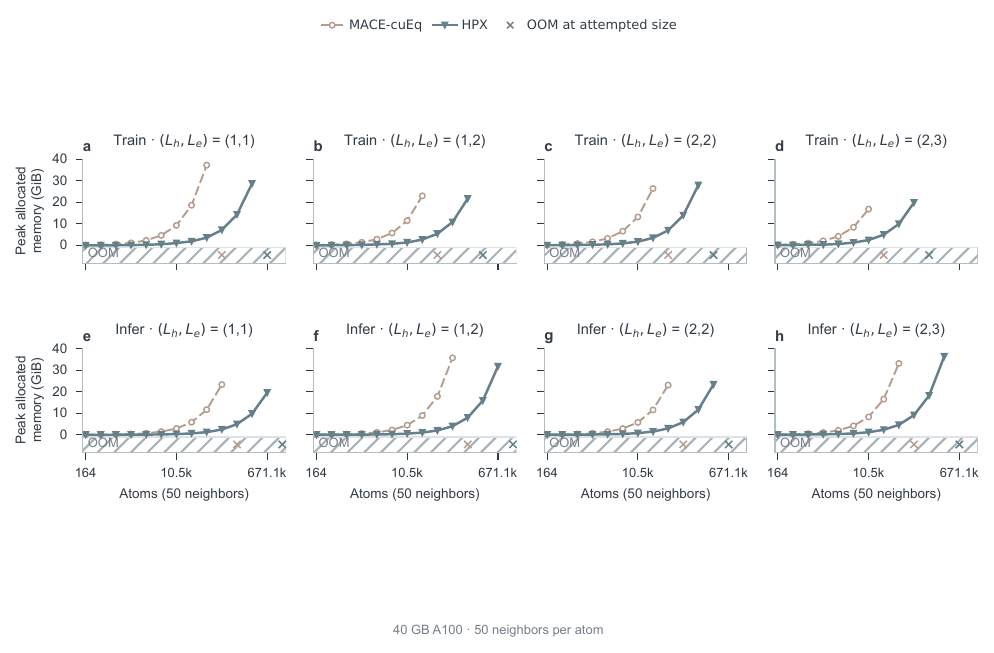}
\caption{Timed peak allocated memory for four angular configurations of the $\nu=3$ C64 scan on $40$\,GB A100 GPUs. Columns show $(L_h,L_e)=(1,1),(1,2),(2,2),(2,3)$. Rows show training and resident energy-and-force inference without HPX paging. Crosses in the OOM strips show first confirmed failures. Axes show atom counts at $50$ neighbors per atom, $E/50=0.32N$.}
\label{SI-fig:hp-a100-memory}
\end{figure}

\paragraph{Models and workloads.}
The ordinary-model scans use correlation order $\nu=3$ for resident energy-and-force inference and training. The C64 scan covers $(L_h,L_e)=(1,1)$, $(1,2)$, $(2,2)$, $(2,3)$ and $(3,3)$, two interaction layers, and $E=16N$ reciprocal directed edges. Graphs repeat a 128-atom periodic motif with 1.5\,\AA\ spacing and fixed small displacements. Main-text Figure~\ref{fig:hp-a100-core-throughput}, \suppfigref{SI-fig:hp-a100-memory} and \suppfigref{SI-fig:hp-a100-throughput-full} report sizes as atom counts at $50$ neighbors per atom, $E/50=0.32N$, and throughput as $E/(50t)$. Graph sizes start at $512$ actual atoms and double until each backend reaches confirmed GPU OOM. The largest successful size and first OOM are independently repeated. Main-text Figure~\ref{fig:hp-a100-core-throughput} uses these training and cuEq inference measurements and the paged HPX inference scans described in \suppmethodsref{SI-sec:fig4-paged-size-scan}.

Each angular configuration has a common newly initialized native-MACE model, converted to HPX and MACE-cuEq. Model configurations specify full CG, four species (H, C, N, O), eight Bessel functions, a degree-six polynomial cutoff at $5$\,\AA, a $64\times64\times64$ radial MLP, and readout width 64. Additional ICTC TP multipliers are fixed at one. Radial, linear, readout, and symmetric-contraction parameters remain trainable. Both backends run with FP32 weights and features, FP64 atomic and graph energy accumulation, and dynamic execution. CUDA Graph, TF32, AMP, and BF16 compensation are disabled. MACE-cuEq executes fused convolution with \texttt{ir\_mul} buffers. HPX inference evaluates frozen radial tables and propagates explicit force adjoints. Training combines differentiable radial-table endpoint values and derivatives in FP64 and joint mixed adjoints. Both table paths use the recorded lower bound in \supptabref{SI-tab:hpx-radial-settings}.

Inference returns energy and all atomic forces. A training call evaluates SmoothL1 energy/force loss ($\beta=0.5$, per-atom energy, force weight 10), every trainable-parameter gradient including force-loss mixed second derivatives, AdamW ($\eta=10^{-3}$, weight decay $0.01$), gradient clearing, and scalar loss extraction. Initial energies, atomic energies, and forces are compared with native FP64 references and native FP32 results from different reduction orders. Absolute differences, reference comparison scales, and individual comparison flags remain in the raw measurement records.

\paragraph{Timing and memory.}
Each model and task has two independent backend-process trials on the same physical A100, reversing HPX/cuEq order in the second trial. Within a trial, graph sizes increase. Initial weights and a fresh optimizer are restored for every size. Five warmup calls precede five synchronized timing groups, each containing five complete training calls or ten inference calls. The reported time is the median of the ten group means from both trials. Model preparation, compilation, warmup, graph construction, transfers, and MD integration are outside timing. PyTorch peak allocated counters are reset after warmup and allocator-cache clearing. Plotted memory is the larger timed allocated peak from the two trials, in GiB ($2^{30}$ bytes), including resident tensors, live temporaries, gradients, and optimizer state as applicable. Reserved counters and NVML process peaks are recorded separately.

\begin{figure}[!htbp]
\centering
\includegraphics[width=0.98\linewidth,height=0.32\textheight,keepaspectratio]{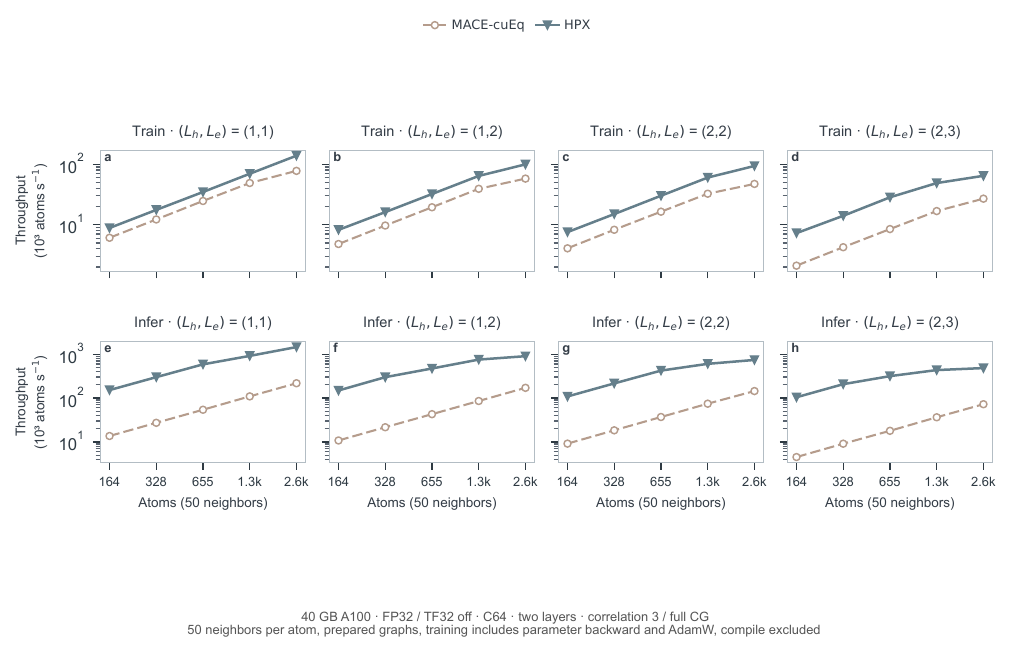}
\caption{Complete-call throughput up to $8{,}192$ actual atoms for the same four C64 angular configurations on $40$\,GB A100 GPUs, with $\nu=3$. Rows separate training and energy-and-force inference. Axes show atom counts at $50$ neighbors per atom, $E/50=0.32N$, which end at $2{,}621$.}
\label{SI-fig:hp-4090d-throughput}
\end{figure}

\begin{figure}[!htbp]
\centering
\includegraphics[width=0.98\linewidth,height=0.32\textheight,keepaspectratio]{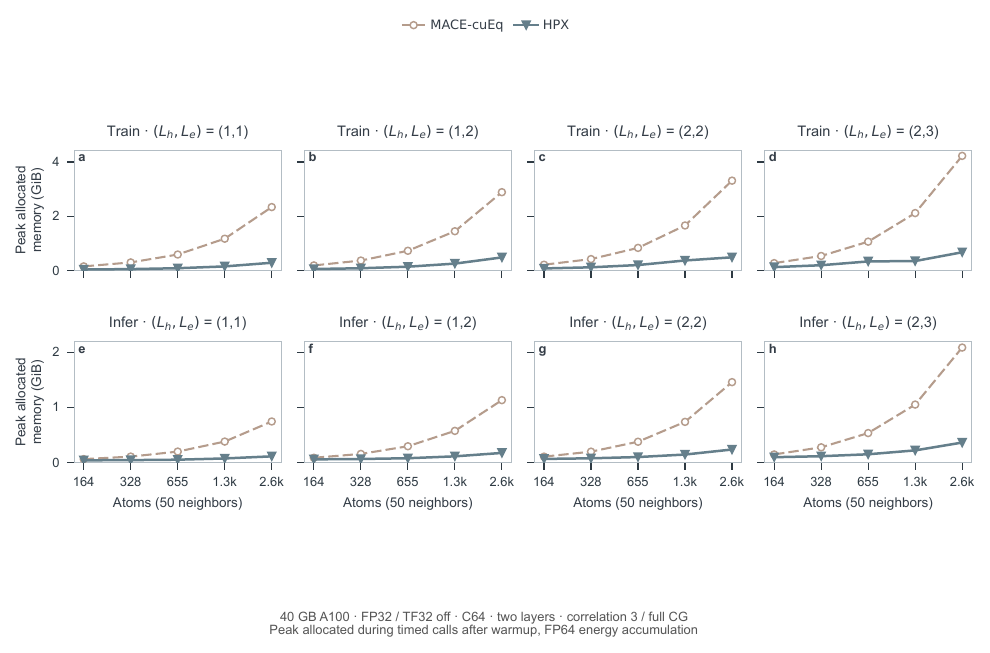}
\caption{Peak allocated memory for the $\nu=3$ A100 calls in \suppfigref{SI-fig:hp-4090d-throughput}, with the same horizontal axis. Training includes gradients and optimizer state.}
\label{SI-fig:hp-4090d-memory}
\end{figure}

\begin{figure}[!htbp]
\centering
\includegraphics[width=0.98\linewidth,height=0.32\textheight,keepaspectratio]{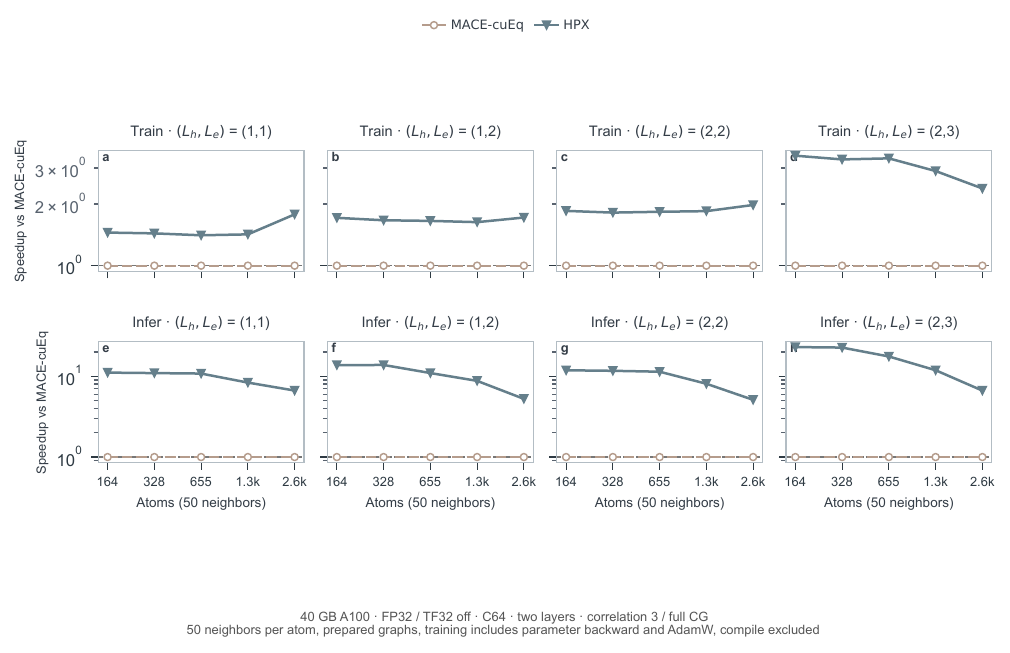}
\caption{HPX speedup ($\times$) relative to MACE-cuEq for the same four-configuration $\nu=3$ scan, with the horizontal axis of \suppfigref{SI-fig:hp-4090d-throughput}. The dashed line denotes parity.}
\label{SI-fig:hp-4090d-speedup}
\label{SI-fig:hp-a100-speedup}
\end{figure}

\begin{figure}[!htbp]
\centering
\includegraphics[width=\textwidth]{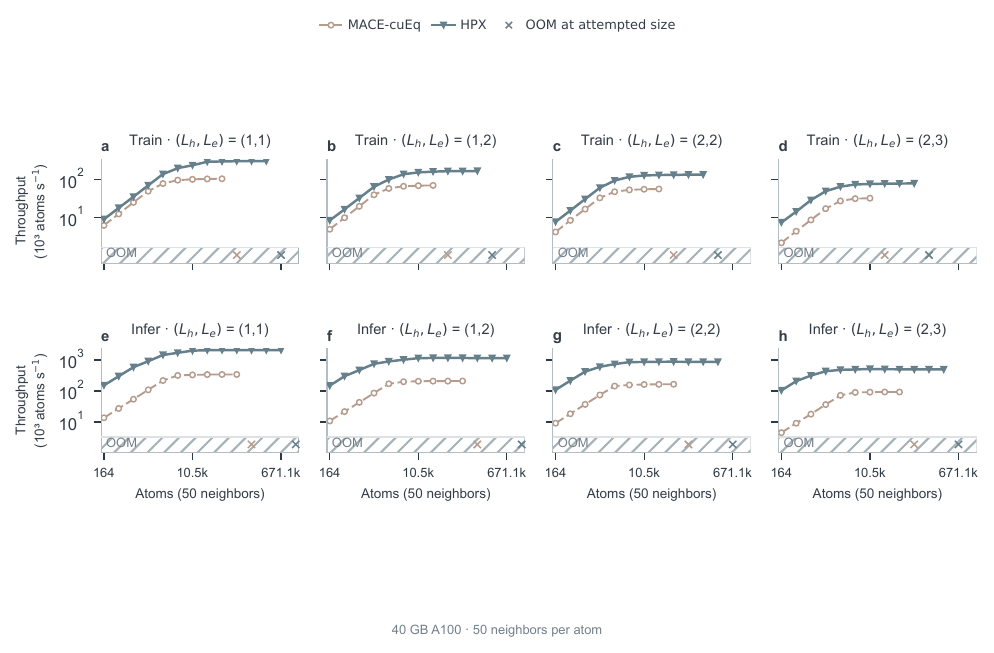}
\caption{A100 throughput for four C64 configurations with matched initialization and $\nu=3$. Columns show $(L_h,L_e)=(1,1),(1,2),(2,2),(2,3)$. Rows show training and resident energy-and-force inference without HPX paging. Crosses identify first confirmed OOM sizes. Axes show atom counts at $50$ neighbors per atom, $E/50=0.32N$.}
\label{SI-fig:hp-a100-throughput-full}
\end{figure}

\begin{figure}[!htbp]
\centering
\includegraphics{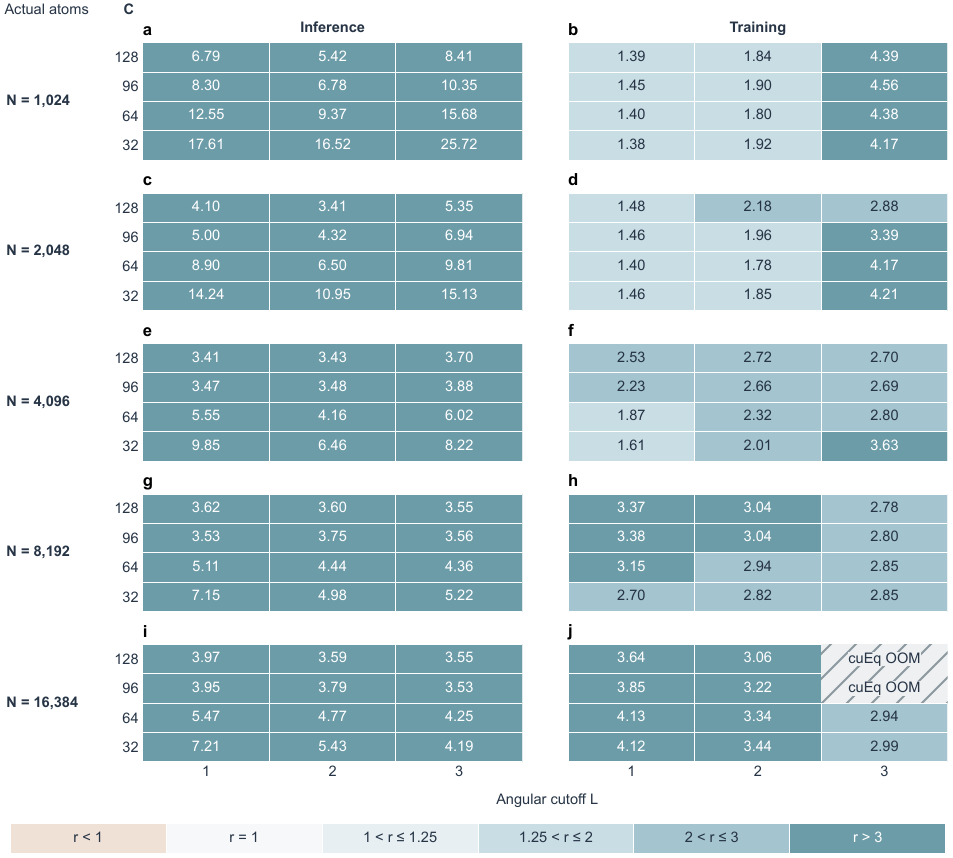}
\caption{Complete dynamic throughput grid on $40$\,GB A100 GPUs. Columns separate energy-and-force inference and training. Rows fix actual atom count, with $50$ directed edges per atom. Values are HPX/cuEq throughput ratios, and ratios above one favor HPX. Each matrix shows $C=128,96,64,32$ against $L_h=L_e=1,2,3$. All models run with $\nu=3$, full CG, two layers, FP32 weights and features, FP64 energy, and TF32 disabled. Hatching denotes cuEq OOM while HPX completes. Panels \textbf{a}--\textbf{j} are arranged by row.}
\label{SI-fig:hp-cueq-grid-throughput}
\end{figure}

\begin{figure}[!htbp]
\centering
\includegraphics{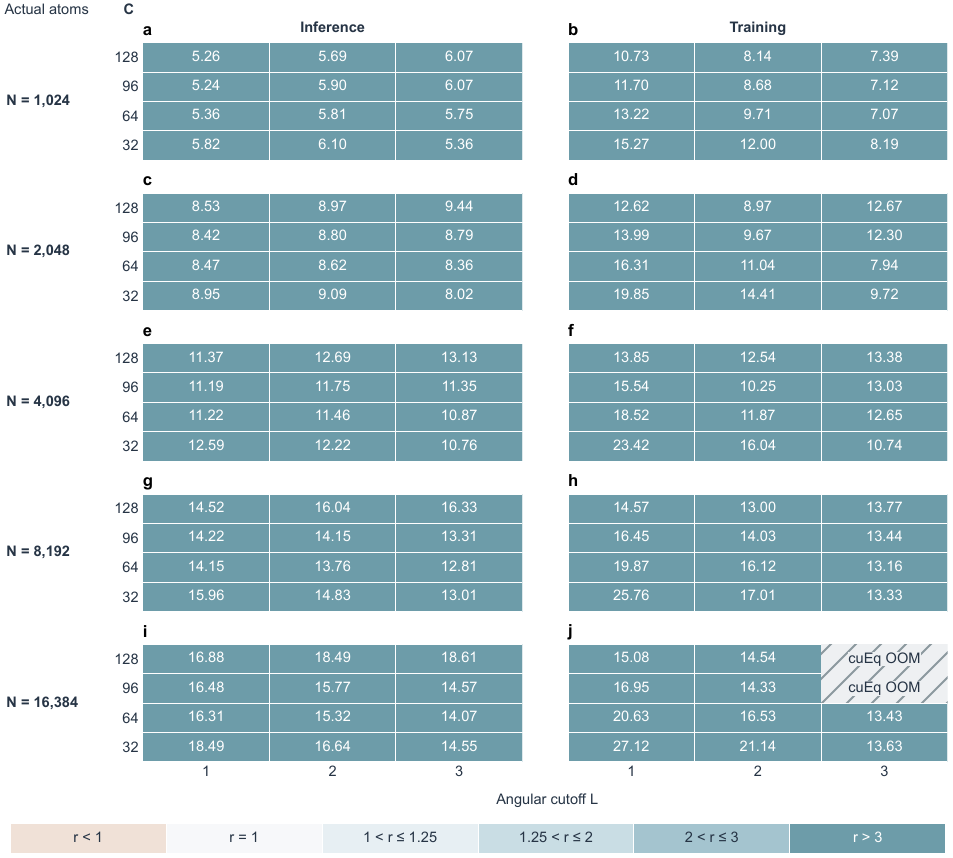}
\caption{Peak allocated memory ratios for \suppfigref{SI-fig:hp-cueq-grid-throughput}. Values are cuEq/HPX, taking the maximum over two independent trials, and ratios above one favor HPX. Training includes gradients and optimizer state. Hatching denotes cuEq OOM. Absolute values are listed in Supplementary Tables~\ref{SI-tab:hpx-grid-c32}--\ref{SI-tab:hpx-grid-c128}. Panels \textbf{a}--\textbf{j} are arranged by row.}
\label{SI-fig:hp-cueq-grid-memory}
\end{figure}

The software stack comprises PyTorch 2.7.1+cu128, e3nn 0.5.9, MACE 0.3.16, cuEquivariance 0.10.0, and Triton 3.3.1. CUDA extension builds are compiled with CUDA 12.4. Main-text Figure~\ref{fig:hp-a100-core-throughput} shows $(1,1)$, $(2,3)$ and $(3,3)$. \suppfigref{SI-fig:hp-a100-memory} and~\suppfigref{SI-fig:hp-a100-throughput-full} show the resident scans of $(1,1)$, $(1,2)$, $(2,2)$ and $(2,3)$, without HPX paging. The $(3,3)$ cuEq inference controls use the same initial checkpoint as the $(3,3)$ training scan. \suppfigref{SI-fig:hp-4090d-throughput}--\suppfigref{SI-fig:hp-4090d-speedup} and \supptabref{SI-tab:hp-wholemodel-8192} give the complete calls up to $8{,}192$ actual atoms. \supptabref{SI-tab:hp-cor3-capacity} gives the training capacity brackets, and \supptabref{SI-tab:hp-inference-capacity-a100} gives the resident inference brackets. \supptabref{SI-tab:hp-core-pair-summary} summarizes every size completed by both backends, which gives the medians quoted with main-text Figure~\ref{fig:hp-a100-core-throughput}.

\begin{table}[H]
\centering
\caption{HPX/MACE-cuEq pairs in the $\nu=3$ C64 scan. A pair is an actual atom count completed by both backends. The throughput ratio is HPX/cuEq, and the memory reduction is $1-M_{\mathrm{HPX}}/M_{\mathrm{cuEq}}$ for peak allocated memory, in percent. Graphs have $16$ directed edges per atom. Training includes $(L_h,L_e)=(1,2)$ and $(2,2)$ (Supplementary Figs.~\ref{SI-fig:hp-a100-memory}--\ref{SI-fig:hp-a100-throughput-full}). Inference covers the three configurations plotted in main-text Figure~\ref{fig:hp-a100-core-throughput}, with the paged HPX scans of \supptabref{SI-tab:fig4-paged-ordinary} and cuEq holding the full graph on the GPU.}
\label{SI-tab:hp-core-pair-summary}
\small\setlength{\tabcolsep}{4pt}
\begin{tabular*}{\textwidth}{@{\extracolsep{\fill}}llrrrrr@{}}
\toprule
Task & $(L_h,L_e)$ & Pairs & Atoms & Median ratio & Ratio range & Median memory reduction (\%) \\
\midrule
Training & (1,1) & 9 & 512--131,072 & 1.78 & 1.41--2.87 & 87.3 \\
Training & (1,2) & 8 & 512--65,536 & 1.72 & 1.63--2.31 & 82.4 \\
Training & (2,2) & 8 & 512--65,536 & 1.92 & 1.82--2.34 & 81.1 \\
Training & (2,3) & 7 & 512--32,768 & 2.90 & 2.37--3.45 & 83.1 \\
Training & (3,3) & 7 & 512--32,768 & 3.50 & 2.50--4.53 & 82.6 \\
\textit{Training, all} & & 39 & & 2.31 & 1.41--4.53 & 83.3 \\
\midrule
Inference & (1,1) & 10 & 512--262,144 & 5.12 & 4.24--13.79 & 86.0 \\
Inference & (2,3) & 9 & 512--131,072 & 5.39 & 4.32--17.17 & 82.6 \\
Inference & (3,3) & 8 & 512--65,536 & 7.51 & 4.66--21.98 & 80.2 \\
\textit{Inference, all} & & 27 & & 5.44 & 4.24--21.98 & 82.6 \\
\bottomrule
\end{tabular*}
\end{table}

\begin{table}[!htbp]
\centering\small
\caption{Resident-reference C64 calls at $8192$ actual atoms on $40$\,GB A100 GPUs, with $\nu=3$ and $E=16N$. Times are ms, memory is peak allocated GiB, and speedup is HPX/cuEq throughput.}
\label{SI-tab:hp-wholemodel-8192}
\setlength{\tabcolsep}{3pt}
\begin{tabular*}{\textwidth}{@{\extracolsep{\fill}}llrrrrr@{}}
\toprule
$(L_h,L_e)$ & Task & HPX ms & cuEq ms & Speedup ($\times$) & HPX GiB & cuEq GiB \\
\midrule
$(1,1)$ & Training & 18.942 & 33.757 & 1.78 & 0.297 & 2.344 \\
$(1,2)$ & Training & 26.346 & 45.307 & 1.72 & 0.493 & 2.892 \\
$(2,2)$ & Training & 28.017 & 55.492 & 1.98 & 0.497 & 3.316 \\
$(2,3)$ & Training & 40.747 & 97.227 & 2.39 & 0.682 & 4.227 \\
$(1,1)$ & Inference & 1.809 & 12.050 & 6.66 & 0.112 & 0.745 \\
$(1,2)$ & Inference & 2.917 & 15.331 & 5.26 & 0.174 & 1.132 \\
$(2,2)$ & Inference & 3.551 & 18.155 & 5.11 & 0.236 & 1.458 \\
$(2,3)$ & Inference & 5.438 & 36.166 & 6.65 & 0.362 & 2.085 \\
\bottomrule
\end{tabular*}
\end{table}

\begin{table}[!htbp]
\centering\small
\caption{Largest successful size / first confirmed GPU OOM in the C64 training scans, with $\nu=3$ and $E=16N$. Counts are actual atoms.}
\label{SI-tab:hp-cor3-capacity}
\setlength{\tabcolsep}{3pt}
\begin{tabular*}{\textwidth}{@{\extracolsep{\fill}}llrr@{}}
\toprule
Task & $(L_h,L_e)$ & MACE-cuEq & HPX \\
\midrule
Training & $(1,1)$ & 131,072 / 262,144 & 1,048,576 / 2,097,152 \\
Training & $(1,2)$ & 65,536 / 131,072 & 524,288 / 1,048,576 \\
Training & $(2,2)$ & 65,536 / 131,072 & 524,288 / 1,048,576 \\
Training & $(2,3)$ & 32,768 / 65,536 & 262,144 / 524,288 \\
Training & $(3,3)$ & 32,768 / 65,536 & 262,144 / 524,288 \\
\bottomrule
\end{tabular*}
\end{table}



\subsection{Paged Energy-and-Force Size Scans}\label{SI-sec:fig4-paged-size-scan}

The five HPX inference size scans in main-text Figure~\ref{fig:hp-a100-core-throughput} were measured through the public \texttt{prepare\_inference} defaults. The three ordinary configurations are C64 with $(L_h,L_e)=(1,1),(2,3),(3,3)$. Their saved weights, species and reciprocal edge sets match the cuEq controls. The graph constructors are checked against the $512$- and $8192$-atom fixtures of the resident scans before the paged scans. Larger graphs lift the same $512$-atom block along one periodic axis, preserving its local displacements, element sequence and reciprocal edge pattern. For the ordinary models, this block holds four copies of the $128$-atom motif. Ordinary graphs contain $16N$ directed edges and foundation-model graphs contain $50N$. Coordinates and cells are FP64, preserving the local displacements of the block at large supercell lengths. Neural weights and features remain FP32, with FP64 scalar-energy accumulation.

Each graph size runs in a fresh process on one $40$\,GB A100 GPU. Two live coordinate and cell states include a small affine strain and atom displacements. Every force component is checked against the corresponding same-checkpoint full-graph result at the periodic block. At sizes up to one million actual atoms, both checked evaluations precede three synchronized timing samples. Above one million actual atoms, the first checked evaluation warms the pages and the second supplies a synchronized timing sample. The two endpoint processes record $3+3$ timing samples for C64 $(1,1)$, $1+3$ for C64 $(2,3)$, C64 $(3,3)$ and OMat-0, and $1+1$ for MH-1. The timed interval covers the public energy-and-force evaluation, including page movement, force assembly and scalar-energy return. Graph construction, input updates, compilation and initial plan preparation are outside timing. The allocated-memory peak is captured before validation creates its temporary buffers.

The size search starts at $512$ atoms, doubles to a CUDA allocation failure and refines its bracket to within $5\%$. Each reported maximum is completed in two independent single-GPU processes, with both live states checked in each process. All timing samples from the selected endpoint processes are pooled, and their median determines the endpoint throughput. The plotted allocated peak is the larger peak from those processes. The next tested CUDA OOM is reproduced in a fresh process. The capacity search includes graph and plan preparation, while the plotted allocated-memory metric covers timed evaluations after warmup. Full-process NVML peaks and host-memory peaks are recorded separately. Actual page counts identify single-page and multiple-page segments of the same HPX curve. \supptabref{SI-tab:fig4-paged-ordinary} gives the three ordinary-model curves.

The cuEq control evaluates the full graph resident on the GPU. Its capacity refinement starts from the doubling-scan brackets and tests the same checkpoint and graph constructor in $512$-atom increments until its successful-size/OOM bracket is within $5\%$. Five warmup evaluations precede five groups of ten energy-and-force evaluations for C64 and three groups of five for the foundation models. Two fresh endpoint processes supply pooled timing-group means and the larger timed allocated peak. The next CUDA OOM is reproduced in a fresh process. The refined boundary points and OOM markers are added to the cuEq curves.

\supptabref{SI-tab:fig4-capacity-comparison} lists the largest completed size and first confirmed CUDA OOM of each backend, and \supptabref{SI-tab:fig4-endpoint-resources} reports the memory peaks at the HPX endpoints. Same-size memory reductions use the jointly completed sizes in the throughput scans.

\begin{table}[!htbp]
\centering\small
\caption{Standalone PyTorch inference capacity on synthetic graphs for the five columns of main-text Figure~\ref{fig:hp-a100-core-throughput}. HPX uses host-assisted paging and cuEq evaluates the full graph resident on the GPU. Counts are actual atoms on one $40$\,GB A100 GPU. Both backends refine successful-size/CUDA-OOM brackets to within $5\%$ and confirm endpoint evaluations in two fresh processes. The completed-size and first-OOM ratios are calculated separately. Main-text Figure~\ref{fig:hp-a100-core-throughput} plots C64 sizes at $50$ neighbors per atom, $0.32\times$ these counts. C64 labels specify $(L_h,L_e)$.}
\label{SI-tab:fig4-capacity-comparison}
\setlength{\tabcolsep}{3pt}
\begin{tabular*}{\textwidth}{@{\extracolsep{\fill}}lrrrrrr@{}}
\toprule
Model & \multicolumn{3}{c}{Largest completed system} & \multicolumn{3}{c}{First CUDA OOM} \\
 & HPX & cuEq & Ratio & HPX & cuEq & Ratio \\
\midrule
C64 $(1,1)$ & 138,412,032 & 425,984 & 324.92 & 142,606,336 & 442,368 & 322.37 \\
C64 $(2,3)$ & 138,412,032 & 151,552 & 913.30 & 142,606,336 & 155,648 & 916.21 \\
C64 $(3,3)$ & 138,412,032 & 122,880 & 1,126.40 & 142,606,336 & 126,976 & 1,123.10 \\
OMat-0 & 52,428,800 & 41,984 & 1,248.78 & 54,525,952 & 43,008 & 1,267.81 \\
MH-1 & 52,428,800 & 24,576 & 2,133.33 & 54,525,952 & 25,600 & 2,129.92 \\
\bottomrule
\end{tabular*}
\end{table}
\begin{table}[!htbp]
\centering\small
\caption{Memory footprints at the largest completed HPX inference sizes in main-text Figure~\ref{fig:hp-a100-core-throughput}. Atoms are actual atom counts, and $E/50$ is the atom count at $50$ neighbors per atom used on the figure axes. Timed allocated memory follows the plotted metric. Full-process GPU peaks are sampled by NVML from preparation through final validation. Host peaks are process high-water resident-set sizes. Each value is the maximum over the two independent endpoint processes. All memory values are GiB.}
\label{SI-tab:fig4-endpoint-resources}
\setlength{\tabcolsep}{3pt}
\begin{tabular*}{\textwidth}{@{\extracolsep{\fill}}lrrrrrr@{}}
\toprule
Model & Atoms & $E/50$ & Pages & Timed allocated & Full-process GPU & Host RSS \\
\midrule
C64 $(1,1)$ & 138,412,032 & 44,291,850 & 1,024 & 8.861 & 39.029 & 118.2 \\
C64 $(2,3)$ & 138,412,032 & 44,291,850 & 1,024 & 11.831 & 38.766 & 118.2 \\
C64 $(3,3)$ & 138,412,032 & 44,291,850 & 1,024 & 13.197 & 38.785 & 118.2 \\
OMat-0 & 52,428,800 & 52,428,800 & 128 & 21.056 & 39.254 & 134.8 \\
MH-1 & 52,428,800 & 52,428,800 & 256 & 23.338 & 39.279 & 134.8 \\
\bottomrule
\end{tabular*}
\end{table}

\begingroup
\setlength{\tabcolsep}{3pt}
\small
\begin{longtable}{lrrrrrr}
\caption{Complete HPX paged inference scans underlying the three ordinary-model columns of main-text Figure~\ref{fig:hp-a100-core-throughput}. Atoms are actual atom counts with $16$ directed edges per atom, and $E/50$ is the atom count at $50$ neighbors per atom used on the figure axes. Throughput is $E/(50t)$. Times are synchronized energy-and-force evaluation times. Memory is timed peak allocated GiB.}\label{SI-tab:fig4-paged-ordinary}\\
\toprule
$(L_h,L_e)$ & Atoms & $E/50$ & ms & $10^3$ atoms/s & GiB & Pages \\
\midrule
\endfirsthead
\toprule
$(L_h,L_e)$ & Atoms & $E/50$ & ms & $10^3$ atoms/s & GiB & Pages \\
\midrule
\endhead
$(1,1)$ & 512 & 163.84 & 0.869 & 188.612 & 0.040 & 1 \\
$(1,1)$ & 1,024 & 327.68 & 1.024 & 319.936 & 0.044 & 1 \\
$(1,1)$ & 2,048 & 655.36 & 1.240 & 528.699 & 0.052 & 1 \\
$(1,1)$ & 4,096 & 1,310.72 & 1.929 & 679.645 & 0.074 & 1 \\
$(1,1)$ & 8,192 & 2,621.44 & 2.423 & 1082.047 & 0.112 & 1 \\
$(1,1)$ & 16,384 & 5,242.88 & 3.883 & 1350.339 & 0.189 & 1 \\
$(1,1)$ & 32,768 & 10,485.76 & 6.871 & 1526.097 & 0.341 & 1 \\
$(1,1)$ & 65,536 & 20,971.52 & 12.624 & 1661.295 & 0.647 & 1 \\
$(1,1)$ & 131,072 & 41,943.04 & 24.270 & 1728.195 & 1.258 & 1 \\
$(1,1)$ & 262,144 & 83,886.08 & 47.201 & 1777.202 & 2.479 & 1 \\
$(1,1)$ & 524,288 & 167,772.16 & 107.597 & 1559.260 & 2.111 & 2 \\
$(1,1)$ & 1,048,576 & 335,544.32 & 246.505 & 1361.205 & 2.139 & 4 \\
$(1,1)$ & 2,097,152 & 671,088.64 & 458.509 & 1463.631 & 2.193 & 8 \\
$(1,1)$ & 4,194,304 & 1,342,177.28 & 860.288 & 1560.149 & 2.303 & 16 \\
$(1,1)$ & 8,388,608 & 2,684,354.56 & 1715.799 & 1564.492 & 2.522 & 32 \\
$(1,1)$ & 16,777,216 & 5,368,709.12 & 3349.733 & 1602.728 & 2.959 & 64 \\
$(1,1)$ & 33,554,432 & 10,737,418.24 & 6670.795 & 1609.616 & 3.834 & 128 \\
$(1,1)$ & 67,108,864 & 21,474,836.48 & 13401.212 & 1602.455 & 5.584 & 256 \\
$(1,1)$ & 134,217,728 & 42,949,672.96 & 26797.296 & 1602.761 & 9.084 & 512 \\
$(1,1)$ & 138,412,032 & 44,291,850.24 & 28155.162 & 1573.134 & 8.861 & 1024 \\
$(1,1)$ & 142,606,336 & 45,634,027.52 & \multicolumn{4}{c}{CUDA OOM}\\
$(2,3)$ & 512 & 163.84 & 2.234 & 73.350 & 0.097 & 1 \\
$(2,3)$ & 1,024 & 327.68 & 2.088 & 156.924 & 0.115 & 1 \\
$(2,3)$ & 2,048 & 655.36 & 2.758 & 237.655 & 0.150 & 1 \\
$(2,3)$ & 4,096 & 1,310.72 & 4.361 & 300.589 & 0.221 & 1 \\
$(2,3)$ & 8,192 & 2,621.44 & 7.265 & 360.832 & 0.362 & 1 \\
$(2,3)$ & 16,384 & 5,242.88 & 13.489 & 388.668 & 0.646 & 1 \\
$(2,3)$ & 32,768 & 10,485.76 & 25.360 & 413.478 & 1.213 & 1 \\
$(2,3)$ & 65,536 & 20,971.52 & 44.927 & 466.794 & 2.346 & 1 \\
$(2,3)$ & 131,072 & 41,943.04 & 84.034 & 499.119 & 4.613 & 1 \\
$(2,3)$ & 262,144 & 83,886.08 & 169.369 & 495.287 & 9.147 & 1 \\
$(2,3)$ & 524,288 & 167,772.16 & 368.666 & 455.079 & 8.897 & 2 \\
$(2,3)$ & 1,048,576 & 335,544.32 & 919.592 & 364.884 & 8.925 & 4 \\
$(2,3)$ & 2,097,152 & 671,088.64 & 1647.942 & 407.228 & 8.979 & 8 \\
$(2,3)$ & 4,194,304 & 1,342,177.28 & 3106.264 & 432.087 & 9.089 & 16 \\
$(2,3)$ & 8,388,608 & 2,684,354.56 & 6029.152 & 445.229 & 9.307 & 32 \\
$(2,3)$ & 16,777,216 & 5,368,709.12 & 11889.170 & 451.563 & 9.745 & 64 \\
$(2,3)$ & 33,554,432 & 10,737,418.24 & 23499.131 & 456.928 & 10.620 & 128 \\
$(2,3)$ & 67,108,864 & 21,474,836.48 & 47120.625 & 455.742 & 12.370 & 256 \\
$(2,3)$ & 134,217,728 & 42,949,672.96 & 94061.413 & 456.613 & 15.870 & 512 \\
$(2,3)$ & 138,412,032 & 44,291,850.24 & 96472.351 & 459.114 & 11.831 & 1024 \\
$(2,3)$ & 142,606,336 & 45,634,027.52 & \multicolumn{4}{c}{CUDA OOM}\\
$(3,3)$ & 512 & 163.84 & 2.335 & 70.171 & 0.115 & 1 \\
$(3,3)$ & 1,024 & 327.68 & 2.384 & 137.450 & 0.138 & 1 \\
$(3,3)$ & 2,048 & 655.36 & 3.395 & 193.064 & 0.185 & 1 \\
$(3,3)$ & 4,096 & 1,310.72 & 5.433 & 241.245 & 0.280 & 1 \\
$(3,3)$ & 8,192 & 2,621.44 & 9.554 & 274.387 & 0.468 & 1 \\
$(3,3)$ & 16,384 & 5,242.88 & 17.377 & 301.711 & 0.845 & 1 \\
$(3,3)$ & 32,768 & 10,485.76 & 33.396 & 313.987 & 1.599 & 1 \\
$(3,3)$ & 65,536 & 20,971.52 & 55.905 & 375.126 & 3.108 & 1 \\
$(3,3)$ & 131,072 & 41,943.04 & 115.104 & 364.391 & 6.125 & 1 \\
$(3,3)$ & 262,144 & 83,886.08 & 225.803 & 371.501 & 12.159 & 1 \\
$(3,3)$ & 524,288 & 167,772.16 & 481.655 & 348.324 & 11.535 & 2 \\
$(3,3)$ & 1,048,576 & 335,544.32 & 1254.756 & 267.418 & 11.562 & 4 \\
$(3,3)$ & 2,097,152 & 671,088.64 & 2159.793 & 310.719 & 11.617 & 8 \\
$(3,3)$ & 4,194,304 & 1,342,177.28 & 4064.738 & 330.200 & 11.726 & 16 \\
$(3,3)$ & 8,388,608 & 2,684,354.56 & 7892.527 & 340.113 & 11.945 & 32 \\
$(3,3)$ & 16,777,216 & 5,368,709.12 & 15583.493 & 344.513 & 12.382 & 64 \\
$(3,3)$ & 33,554,432 & 10,737,418.24 & 30986.990 & 346.514 & 13.257 & 128 \\
$(3,3)$ & 67,108,864 & 21,474,836.48 & 62040.577 & 346.142 & 15.007 & 256 \\
$(3,3)$ & 134,217,728 & 42,949,672.96 & 124903.868 & 343.862 & 18.507 & 512 \\
$(3,3)$ & 138,412,032 & 44,291,850.24 & 127458.551 & 347.500 & 13.197 & 1024 \\
$(3,3)$ & 142,606,336 & 45,634,027.52 & \multicolumn{4}{c}{CUDA OOM}\\
\bottomrule
\end{longtable}
\endgroup

\subsection{Foundation-Model Size Scans}\label{SI-sec:pretrained-current-size-scan}

Each complete official OMat-0 medium or MH-1 checkpoint supplies both HPX and cuEq for the last two columns of main-text Figure~\ref{fig:hp-a100-core-throughput}. All $89$ element banks and the heads of each checkpoint are kept, with Li, P and S active and the \texttt{omat\_pbe} head selected for MH-1. Reciprocal periodic graphs repeat the fixed perturbed motif used in the foundation-model ablation, at $2.5$\,\AA{} spacing and $50$ directed edges per atom.

The public \texttt{OMatTrainHP} and \texttt{FoundationTrainHP} adapters run with their default configurations. Both rebuild differentiable radial coefficients on every forward pass, evaluate only occupied cells on a $384$-interval grid and cache up to $64$\,MiB of fixed radial basis values and derivatives. OMat-0 uses the projected radial-message schedule. Inference uses the public paged entry described above, with $256$ radial intervals for OMat-0 and $192$ for MH-1. All four plans use $r_{\min}=0.05$\,\AA{}. The complete configuration and the selected internal schedules are recorded for each point. cuEq uses the checkpoint's stored CG banks with its native kernels and \texttt{ir\_mul} buffers. Its force calculation differentiates edge vectors directly, without stress derivatives. ZBL is evaluated once and promoted before receiver reduction. Both backends use the FP32 neural and FP64 energy policy of the common protocol.

HPX inference follows the paged size-scan protocol above. The training and cuEq inference controls each use two independent processes on the same physical A100, with reversed backend order. Within each process, the converted checkpoint is reused as graph sizes grow. The pretrained parameters and a fresh AdamW optimizer are restored for every size, and graph plans and learned radial coefficients are prepared anew. Five warmup calls precede three synchronized groups of three complete training steps or five cuEq energy-and-force evaluations. These controls report the median of the six group means and the larger timed allocated peak across the two trials. Preparation, conversion, compilation and warmup are outside timing. Sizes double from $512$ atoms until an explicit CUDA allocation failure, and successful endpoints and OOMs are repeated. \supptabref{SI-tab:fig4-current-omat} and~\supptabref{SI-tab:fig4-current-mh1} give all measured points and confirmed brackets. Fine-tuning timings including host minibatch assembly and device transfers are given in \suppdiscussionref{SI-sec:lips-finetuning}.

\begingroup
\setlength{\tabcolsep}{6pt}
\begin{longtable}{llrrrr}
\caption{OMat-0 size scan for main-text Figure~\ref{fig:hp-a100-core-throughput}. Throughput is in $10^3$ atoms/s and memory is timed peak allocated GiB. The reciprocal graphs have $50$ directed edges per atom. HPX inference follows the paged evaluation protocol. Training and cuEq follow the repeated-process protocol. Refined cuEq boundary points are included.}
\label{SI-tab:fig4-current-omat}\\
\toprule
Task & Backend & Atoms & ms & $10^3$ atoms/s & GiB \\
\midrule
\endfirsthead
\toprule
Task & Backend & Atoms & ms & $10^3$ atoms/s & GiB \\
\midrule
\endhead
Training & cuEq & 512 & 53.444 & 9.580 & 1.055 \\
Training & cuEq & 1,024 & 55.014 & 18.614 & 1.977 \\
Training & cuEq & 2,048 & 71.162 & 28.779 & 3.825 \\
Training & cuEq & 4,096 & 123.694 & 33.114 & 7.523 \\
Training & cuEq & 8,192 & 238.132 & 34.401 & 14.919 \\
Training & cuEq & 16,384 & 467.783 & 35.025 & 29.712 \\
Training & cuEq & 32,768 & \multicolumn{3}{c}{CUDA OOM}\\
Training & HPX & 512 & 32.550 & 15.730 & 0.472 \\
Training & HPX & 1,024 & 31.955 & 32.045 & 0.581 \\
Training & HPX & 2,048 & 37.554 & 54.534 & 0.797 \\
Training & HPX & 4,096 & 54.415 & 75.274 & 1.235 \\
Training & HPX & 8,192 & 94.155 & 87.006 & 2.097 \\
Training & HPX & 16,384 & 176.476 & 92.840 & 3.830 \\
Training & HPX & 32,768 & 345.897 & 94.733 & 7.295 \\
Training & HPX & 65,536 & 689.909 & 94.992 & 14.226 \\
Training & HPX & 131,072 & 1380.127 & 94.971 & 28.088 \\
Training & HPX & 262,144 & \multicolumn{3}{c}{CUDA OOM}\\
Inference & cuEq & 512 & 24.408 & 20.977 & 0.512 \\
Inference & cuEq & 1,024 & 24.537 & 41.733 & 0.973 \\
Inference & cuEq & 2,048 & 24.796 & 82.595 & 1.894 \\
Inference & cuEq & 4,096 & 41.979 & 97.572 & 3.736 \\
Inference & cuEq & 8,192 & 81.211 & 100.873 & 7.420 \\
Inference & cuEq & 16,384 & 159.376 & 102.801 & 14.789 \\
Inference & cuEq & 32,768 & 315.949 & 103.713 & 29.527 \\
Inference & cuEq & 40,960 & 394.998 & 103.697 & 36.895 \\
Inference & cuEq & 41,984 & 406.313 & 103.329 & 37.817 \\
Inference & cuEq & 43,008 & \multicolumn{3}{c}{CUDA OOM} \\
Inference & HPX & 512 & 10.611 & 48.250 & 0.149 \\
Inference & HPX & 1,024 & 10.688 & 95.807 & 0.183 \\
Inference & HPX & 2,048 & 11.149 & 183.699 & 0.251 \\
Inference & HPX & 4,096 & 16.590 & 246.899 & 0.388 \\
Inference & HPX & 8,192 & 29.009 & 282.391 & 0.662 \\
Inference & HPX & 16,384 & 52.248 & 313.581 & 0.967 \\
Inference & HPX & 32,768 & 94.963 & 345.059 & 1.546 \\
Inference & HPX & 65,536 & 186.852 & 350.737 & 2.853 \\
Inference & HPX & 131,072 & 371.919 & 352.421 & 5.593 \\
Inference & HPX & 262,144 & 738.934 & 354.760 & 11.071 \\
Inference & HPX & 524,288 & 1481.680 & 353.847 & 22.029 \\
Inference & HPX & 1,048,576 & 3727.208 & 281.330 & 23.472 \\
Inference & HPX & 2,097,152 & 7023.343 & 298.597 & 23.527 \\
Inference & HPX & 4,194,304 & 13606.203 & 308.264 & 23.637 \\
Inference & HPX & 8,388,608 & 26851.841 & 312.403 & 23.855 \\
Inference & HPX & 16,777,216 & 53472.542 & 313.754 & 24.293 \\
Inference & HPX & 33,554,432 & 107100.178 & 313.299 & 25.168 \\
Inference & HPX & 50,331,648 & 161037.386 & 312.546 & 20.218 \\
Inference & HPX & 52,428,800 & 166899.184 & 314.135 & 21.056 \\
Inference & HPX & 54,525,952 & \multicolumn{3}{c}{CUDA OOM} \\
\bottomrule
\end{longtable}

\begin{longtable}{llrrrr}
\caption{MH-1 size scan for main-text Figure~\ref{fig:hp-a100-core-throughput}. Throughput is in $10^3$ atoms/s and memory is timed peak allocated GiB. The reciprocal graphs have $50$ directed edges per atom. HPX inference follows the paged evaluation protocol. Training and cuEq follow the repeated-process protocol. Refined cuEq boundary points are included.}
\label{SI-tab:fig4-current-mh1}\\
\toprule
Task & Backend & Atoms & ms & $10^3$ atoms/s & GiB \\
\midrule
\endfirsthead
\toprule
Task & Backend & Atoms & ms & $10^3$ atoms/s & GiB \\
\midrule
\endhead
Training & cuEq & 512 & 71.856 & 7.125 & 2.433 \\
Training & cuEq & 1,024 & 105.849 & 9.674 & 4.777 \\
Training & cuEq & 2,048 & 190.052 & 10.776 & 9.466 \\
Training & cuEq & 4,096 & 356.468 & 11.491 & 18.844 \\
Training & cuEq & 8,192 & 690.862 & 11.858 & 37.601 \\
Training & cuEq & 16,384 & \multicolumn{3}{c}{CUDA OOM}\\
Training & HPX & 512 & 45.762 & 11.188 & 0.618 \\
Training & HPX & 1,024 & 52.757 & 19.410 & 1.052 \\
Training & HPX & 2,048 & 83.409 & 24.554 & 1.871 \\
Training & HPX & 4,096 & 147.534 & 27.763 & 3.563 \\
Training & HPX & 8,192 & 275.958 & 29.686 & 6.948 \\
Training & HPX & 16,384 & 534.454 & 30.656 & 13.717 \\
Training & HPX & 32,768 & 1054.416 & 31.077 & 27.256 \\
Training & HPX & 65,536 & \multicolumn{3}{c}{CUDA OOM}\\
Inference & cuEq & 512 & 29.388 & 17.422 & 0.832 \\
Inference & cuEq & 1,024 & 33.186 & 30.857 & 1.624 \\
Inference & cuEq & 2,048 & 58.735 & 34.868 & 3.209 \\
Inference & cuEq & 4,096 & 110.510 & 37.065 & 6.377 \\
Inference & cuEq & 8,192 & 212.714 & 38.512 & 12.714 \\
Inference & cuEq & 16,384 & 419.441 & 39.062 & 25.389 \\
Inference & cuEq & 24,576 & 912.220 & 26.941 & 38.063 \\
Inference & cuEq & 25,600 & \multicolumn{3}{c}{CUDA OOM} \\
Inference & HPX & 512 & 14.618 & 35.026 & 0.383 \\
Inference & HPX & 1,024 & 23.964 & 42.731 & 0.523 \\
Inference & HPX & 2,048 & 31.221 & 65.596 & 0.759 \\
Inference & HPX & 4,096 & 51.447 & 79.616 & 0.935 \\
Inference & HPX & 8,192 & 103.081 & 79.471 & 1.288 \\
Inference & HPX & 16,384 & 201.905 & 81.147 & 1.994 \\
Inference & HPX & 32,768 & 404.732 & 80.962 & 3.405 \\
Inference & HPX & 65,536 & 750.643 & 87.306 & 7.634 \\
Inference & HPX & 131,072 & 1500.004 & 87.381 & 13.279 \\
Inference & HPX & 262,144 & 3015.286 & 86.938 & 24.568 \\
Inference & HPX & 524,288 & 6214.670 & 84.363 & 25.839 \\
Inference & HPX & 1,048,576 & 12886.600 & 81.369 & 25.866 \\
Inference & HPX & 2,097,152 & 25401.506 & 82.560 & 25.921 \\
Inference & HPX & 4,194,304 & 50722.345 & 82.691 & 26.030 \\
Inference & HPX & 8,388,608 & 100918.534 & 83.123 & 26.249 \\
Inference & HPX & 16,777,216 & 203985.759 & 82.247 & 26.686 \\
Inference & HPX & 33,554,432 & 404319.306 & 82.990 & 27.561 \\
Inference & HPX & 50,331,648 & 607033.596 & 82.914 & 22.484 \\
Inference & HPX & 52,428,800 & 630187.874 & 83.196 & 23.338 \\
Inference & HPX & 54,525,952 & \multicolumn{3}{c}{CUDA OOM} \\
\bottomrule
\end{longtable}
\endgroup

\subsection{Scan over Graph Size, Channel Width, and Angular Degree}\label{SI-sec:hp-cueq-grid}

The separate full-CG grid covers $N=1{,}024$, $2{,}048$, $4{,}096$, $8{,}192$, and $16{,}384$, $C=32,64,96,128$, and $L_h=L_e\in\{1,2,3\}$. Models have two interaction layers and $\nu=3$. Graphs contain $50$ reciprocal directed edges per atom, so equivalent and actual atom counts coincide. Each of the 60 model/size configurations is measured for energy-and-force inference and complete training. The arithmetic, optimizer, and peak allocated memory definitions match the C64 scan.

Inference uses the public \texttt{prepare\_inference} defaults. Each backend, graph size and trial runs in a fresh process, with the backend order reversed in the second trial. Five warmup evaluations precede nine synchronized groups of five energy-and-force evaluations. The training scan reverses backend and graph-size order across two independent trials, restores the initial weights and optimizer at every size, and retains the converted cuEq model and compiled operators within each trial. Its five warmup steps precede nine groups of three training steps. Both tasks report the median of the 18 group means and the larger timed allocated peak across the two trials. The grid has $\HPXGridInferCount{}$ completed inference pairs and $\HPXGridTrainCount{}$ completed training pairs. The median throughput ratio is $\HPXGridInferMedian{}$ for inference and $\HPXGridTrainMedian{}$ for training. The median allocated-memory reduction is $\HPXGridInferSaved{}\%$ for inference and $\HPXGridTrainSaved{}\%$ for training.

\begin{table}[!htbp]
\centering\small
\caption{Complete $\nu=3$ HPX/cuEq grid for $C=32$ on $40$\,GB A100 GPUs. Times are ms and peak allocated memory is GiB. Speedup is HPX/cuEq throughput. The memory ratio is cuEq/HPX.}
\label{SI-tab:hpx-grid-c32}
\label{SI-tab:appendix-wholemodel-throughput}

\setlength{\tabcolsep}{3pt}
\begin{tabular*}{\textwidth}{@{\extracolsep{\fill}}rrlrrrrrr@{}}
\toprule
$L$ & $N$ & Task & \multicolumn{2}{c}{HPX} & \multicolumn{2}{c}{cuEq} & Speedup & Memory \\
 & & & ms & GiB & ms & GiB & ($\times$) & ratio \\
\midrule
1 & 1,024 & Infer & 0.681 & 0.029 & 11.995 & 0.171 & 17.61 & 5.82 \\
1 & 1,024 & Train & 20.222 & 0.048 & 27.981 & 0.735 & 1.38 & 15.27 \\
1 & 2,048 & Infer & 0.862 & 0.036 & 12.272 & 0.325 & 14.24 & 8.95 \\
1 & 2,048 & Train & 19.535 & 0.073 & 28.434 & 1.454 & 1.46 & 19.85 \\
1 & 4,096 & Infer & 1.263 & 0.050 & 12.444 & 0.634 & 9.85 & 12.59 \\
1 & 4,096 & Train & 20.251 & 0.123 & 32.558 & 2.890 & 1.61 & 23.42 \\
1 & 8,192 & Infer & 2.161 & 0.078 & 15.440 & 1.252 & 7.15 & 15.96 \\
1 & 8,192 & Train & 21.014 & 0.224 & 56.807 & 5.764 & 2.70 & 25.76 \\
1 & 16,384 & Infer & 3.976 & 0.135 & 28.661 & 2.488 & 7.21 & 18.49 \\
1 & 16,384 & Train & 25.907 & 0.424 & 106.698 & 11.512 & 4.12 & 27.12 \\
2 & 1,024 & Infer & 1.052 & 0.045 & 17.377 & 0.276 & 16.52 & 6.10 \\
2 & 1,024 & Train & 21.993 & 0.072 & 42.137 & 0.861 & 1.92 & 12.00 \\
2 & 2,048 & Infer & 1.585 & 0.059 & 17.348 & 0.536 & 10.95 & 9.09 \\
2 & 2,048 & Train & 22.518 & 0.118 & 41.600 & 1.705 & 1.85 & 14.41 \\
2 & 4,096 & Infer & 2.724 & 0.086 & 17.590 & 1.056 & 6.46 & 12.22 \\
2 & 4,096 & Train & 22.236 & 0.212 & 44.775 & 3.392 & 2.01 & 16.04 \\
2 & 8,192 & Infer & 4.513 & 0.141 & 22.491 & 2.096 & 4.98 & 14.83 \\
2 & 8,192 & Train & 27.373 & 0.398 & 77.131 & 6.768 & 2.82 & 17.01 \\
2 & 16,384 & Infer & 7.916 & 0.251 & 42.953 & 4.176 & 5.43 & 16.64 \\
2 & 16,384 & Train & 42.707 & 0.639 & 147.098 & 13.518 & 3.44 & 21.14 \\
3 & 1,024 & Infer & 2.008 & 0.084 & 51.655 & 0.451 & 25.72 & 5.36 \\
3 & 1,024 & Train & 26.046 & 0.130 & 108.675 & 1.068 & 4.17 & 8.19 \\
3 & 2,048 & Infer & 3.384 & 0.110 & 51.204 & 0.884 & 15.13 & 8.02 \\
3 & 2,048 & Train & 25.965 & 0.218 & 109.279 & 2.117 & 4.21 & 9.72 \\
3 & 4,096 & Infer & 6.188 & 0.163 & 50.858 & 1.752 & 8.22 & 10.76 \\
3 & 4,096 & Train & 30.218 & 0.393 & 109.662 & 4.216 & 3.63 & 10.74 \\
3 & 8,192 & Infer & 9.879 & 0.268 & 51.595 & 3.487 & 5.22 & 13.01 \\
3 & 8,192 & Train & 47.646 & 0.631 & 135.685 & 8.414 & 2.85 & 13.33 \\
3 & 16,384 & Infer & 19.309 & 0.478 & 80.841 & 6.958 & 4.19 & 14.55 \\
3 & 16,384 & Train & 86.664 & 1.233 & 258.979 & 16.810 & 2.99 & 13.63 \\
\bottomrule
\end{tabular*}
\end{table}

\begin{table}[!htbp]
\centering\small
\caption{Complete $\nu=3$ HPX/cuEq grid for $C=64$ on $40$\,GB A100 GPUs. Times are ms and peak allocated memory is GiB. Speedup is HPX/cuEq throughput. The memory ratio is cuEq/HPX.}
\label{SI-tab:hpx-grid-c64}

\setlength{\tabcolsep}{3pt}
\begin{tabular*}{\textwidth}{@{\extracolsep{\fill}}rrlrrrrrr@{}}
\toprule
$L$ & $N$ & Task & \multicolumn{2}{c}{HPX} & \multicolumn{2}{c}{cuEq} & Speedup & Memory \\
 & & & ms & GiB & ms & GiB & ($\times$) & ratio \\
\midrule
1 & 1,024 & Infer & 0.952 & 0.046 & 11.953 & 0.248 & 12.55 & 5.36 \\
1 & 1,024 & Train & 19.540 & 0.063 & 27.379 & 0.834 & 1.40 & 13.22 \\
1 & 2,048 & Infer & 1.335 & 0.057 & 11.881 & 0.480 & 8.90 & 8.47 \\
1 & 2,048 & Train & 19.673 & 0.101 & 27.466 & 1.650 & 1.40 & 16.31 \\
1 & 4,096 & Infer & 2.229 & 0.084 & 12.380 & 0.944 & 5.55 & 11.22 \\
1 & 4,096 & Train & 19.698 & 0.177 & 36.867 & 3.283 & 1.87 & 18.52 \\
1 & 8,192 & Infer & 3.615 & 0.132 & 18.484 & 1.871 & 5.11 & 14.15 \\
1 & 8,192 & Train & 20.860 & 0.330 & 65.675 & 6.549 & 3.15 & 19.87 \\
1 & 16,384 & Infer & 6.479 & 0.228 & 35.444 & 3.725 & 5.47 & 16.31 \\
1 & 16,384 & Train & 30.665 & 0.634 & 126.574 & 13.079 & 4.13 & 20.63 \\
2 & 1,024 & Infer & 1.867 & 0.080 & 17.482 & 0.465 & 9.37 & 5.81 \\
2 & 1,024 & Train & 23.533 & 0.112 & 42.427 & 1.091 & 1.80 & 9.71 \\
2 & 2,048 & Infer & 2.684 & 0.106 & 17.443 & 0.912 & 6.50 & 8.62 \\
2 & 2,048 & Train & 23.334 & 0.196 & 41.425 & 2.163 & 1.78 & 11.04 \\
2 & 4,096 & Infer & 4.367 & 0.158 & 18.179 & 1.807 & 4.16 & 11.46 \\
2 & 4,096 & Train & 24.363 & 0.363 & 56.532 & 4.306 & 2.32 & 11.87 \\
2 & 8,192 & Infer & 7.228 & 0.261 & 32.117 & 3.597 & 4.44 & 13.76 \\
2 & 8,192 & Train & 35.314 & 0.533 & 103.675 & 8.594 & 2.94 & 16.12 \\
2 & 16,384 & Infer & 13.065 & 0.469 & 62.380 & 7.177 & 4.77 & 15.32 \\
2 & 16,384 & Train & 60.702 & 1.038 & 202.791 & 17.169 & 3.34 & 16.53 \\
3 & 1,024 & Infer & 3.334 & 0.142 & 52.272 & 0.817 & 15.68 & 5.75 \\
3 & 1,024 & Train & 25.825 & 0.213 & 113.220 & 1.508 & 4.38 & 7.07 \\
3 & 2,048 & Infer & 5.257 & 0.193 & 51.569 & 1.615 & 9.81 & 8.36 \\
3 & 2,048 & Train & 27.056 & 0.377 & 112.945 & 2.995 & 4.17 & 7.94 \\
3 & 4,096 & Infer & 8.622 & 0.296 & 51.884 & 3.212 & 6.02 & 10.87 \\
3 & 4,096 & Train & 42.557 & 0.472 & 119.349 & 5.968 & 2.80 & 12.65 \\
3 & 8,192 & Infer & 16.081 & 0.500 & 70.150 & 6.406 & 4.36 & 12.81 \\
3 & 8,192 & Train & 76.167 & 0.906 & 217.206 & 11.914 & 2.85 & 13.16 \\
3 & 16,384 & Infer & 31.231 & 0.910 & 132.834 & 12.795 & 4.25 & 14.07 \\
3 & 16,384 & Train & 143.659 & 1.773 & 421.951 & 23.807 & 2.94 & 13.43 \\
\bottomrule
\end{tabular*}
\end{table}

\begin{table}[!htbp]
\centering\small
\caption{Complete $\nu=3$ HPX/cuEq grid for $C=96$ on $40$\,GB A100 GPUs. Times are ms and peak allocated memory is GiB. Speedup is HPX/cuEq throughput. The memory ratio is cuEq/HPX.}
\label{SI-tab:hpx-grid-c96}

\setlength{\tabcolsep}{3pt}
\begin{tabular*}{\textwidth}{@{\extracolsep{\fill}}rrlrrrrrr@{}}
\toprule
$L$ & $N$ & Task & \multicolumn{2}{c}{HPX} & \multicolumn{2}{c}{cuEq} & Speedup & Memory \\
 & & & ms & GiB & ms & GiB & ($\times$) & ratio \\
\midrule
1 & 1,024 & Infer & 1.461 & 0.064 & 12.121 & 0.334 & 8.30 & 5.24 \\
1 & 1,024 & Train & 19.241 & 0.080 & 27.850 & 0.941 & 1.45 & 11.70 \\
1 & 2,048 & Infer & 2.409 & 0.077 & 12.035 & 0.651 & 5.00 & 8.42 \\
1 & 2,048 & Train & 19.316 & 0.133 & 28.239 & 1.864 & 1.46 & 13.99 \\
1 & 4,096 & Infer & 3.756 & 0.115 & 13.028 & 1.285 & 3.47 & 11.19 \\
1 & 4,096 & Train & 19.497 & 0.239 & 43.565 & 3.708 & 2.23 & 15.54 \\
1 & 8,192 & Infer & 6.598 & 0.179 & 23.273 & 2.552 & 3.53 & 14.22 \\
1 & 8,192 & Train & 23.520 & 0.450 & 79.426 & 7.396 & 3.38 & 16.45 \\
1 & 16,384 & Infer & 11.481 & 0.309 & 45.327 & 5.087 & 3.95 & 16.48 \\
1 & 16,384 & Train & 40.389 & 0.871 & 155.377 & 14.772 & 3.85 & 16.95 \\
2 & 1,024 & Infer & 2.583 & 0.113 & 17.523 & 0.669 & 6.78 & 5.90 \\
2 & 1,024 & Train & 21.637 & 0.154 & 41.203 & 1.337 & 1.90 & 8.68 \\
2 & 2,048 & Infer & 4.068 & 0.150 & 17.558 & 1.319 & 4.32 & 8.80 \\
2 & 2,048 & Train & 21.856 & 0.274 & 42.903 & 2.653 & 1.96 & 9.67 \\
2 & 4,096 & Infer & 6.752 & 0.223 & 23.473 & 2.621 & 3.48 & 11.75 \\
2 & 4,096 & Train & 27.503 & 0.515 & 73.258 & 5.284 & 2.66 & 10.25 \\
2 & 8,192 & Infer & 11.892 & 0.369 & 44.615 & 5.223 & 3.75 & 14.15 \\
2 & 8,192 & Train & 46.017 & 0.751 & 139.977 & 10.546 & 3.04 & 14.03 \\
2 & 16,384 & Infer & 23.159 & 0.661 & 87.800 & 10.428 & 3.79 & 15.77 \\
2 & 16,384 & Train & 85.422 & 1.471 & 274.689 & 21.070 & 3.22 & 14.33 \\
3 & 1,024 & Infer & 4.958 & 0.199 & 51.323 & 1.207 & 10.35 & 6.07 \\
3 & 1,024 & Train & 25.349 & 0.298 & 115.555 & 2.120 & 4.56 & 7.12 \\
3 & 2,048 & Infer & 7.391 & 0.272 & 51.283 & 2.393 & 6.94 & 8.79 \\
3 & 2,048 & Train & 34.756 & 0.343 & 117.681 & 4.213 & 3.39 & 12.30 \\
3 & 4,096 & Infer & 13.888 & 0.420 & 53.890 & 4.767 & 3.88 & 11.35 \\
3 & 4,096 & Train & 59.060 & 0.644 & 158.872 & 8.398 & 2.69 & 13.03 \\
3 & 8,192 & Infer & 27.200 & 0.715 & 96.698 & 9.514 & 3.56 & 13.31 \\
3 & 8,192 & Train & 108.339 & 1.248 & 303.768 & 16.770 & 2.80 & 13.44 \\
3 & 16,384 & Infer & 53.738 & 1.305 & 189.539 & 19.007 & 3.53 & 14.57 \\
3 & 16,384 & Train & 212.179 & 2.252 & oom & -- & -- & -- \\
\bottomrule
\end{tabular*}
\end{table}

\begin{table}[!htbp]
\centering\small
\caption{Complete $\nu=3$ HPX/cuEq grid for $C=128$ on $40$\,GB A100 GPUs. Times are ms and peak allocated memory is GiB. Speedup is HPX/cuEq throughput. The memory ratio is cuEq/HPX.}
\label{SI-tab:hpx-grid-c128}

\setlength{\tabcolsep}{3pt}
\begin{tabular*}{\textwidth}{@{\extracolsep{\fill}}rrlrrrrrr@{}}
\toprule
$L$ & $N$ & Task & \multicolumn{2}{c}{HPX} & \multicolumn{2}{c}{cuEq} & Speedup & Memory \\
 & & & ms & GiB & ms & GiB & ($\times$) & ratio \\
\midrule
1 & 1,024 & Infer & 1.779 & 0.081 & 12.081 & 0.428 & 6.79 & 5.26 \\
1 & 1,024 & Train & 19.448 & 0.098 & 26.985 & 1.057 & 1.39 & 10.73 \\
1 & 2,048 & Infer & 3.036 & 0.098 & 12.460 & 0.837 & 4.10 & 8.53 \\
1 & 2,048 & Train & 19.300 & 0.166 & 28.545 & 2.093 & 1.48 & 12.62 \\
1 & 4,096 & Infer & 4.365 & 0.146 & 14.877 & 1.657 & 3.41 & 11.37 \\
1 & 4,096 & Train & 19.265 & 0.301 & 48.732 & 4.164 & 2.53 & 13.85 \\
1 & 8,192 & Infer & 7.583 & 0.227 & 27.420 & 3.296 & 3.62 & 14.52 \\
1 & 8,192 & Train & 27.007 & 0.570 & 90.965 & 8.306 & 3.37 & 14.57 \\
1 & 16,384 & Infer & 13.584 & 0.389 & 53.947 & 6.574 & 3.97 & 16.88 \\
1 & 16,384 & Train & 48.998 & 1.101 & 178.410 & 16.591 & 3.64 & 15.08 \\
2 & 1,024 & Infer & 3.220 & 0.156 & 17.453 & 0.889 & 5.42 & 5.69 \\
2 & 1,024 & Train & 21.941 & 0.197 & 40.313 & 1.602 & 1.84 & 8.14 \\
2 & 2,048 & Infer & 5.248 & 0.196 & 17.881 & 1.758 & 3.41 & 8.97 \\
2 & 2,048 & Train & 22.115 & 0.354 & 48.247 & 3.176 & 2.18 & 8.97 \\
2 & 4,096 & Infer & 8.489 & 0.276 & 29.101 & 3.497 & 3.43 & 12.69 \\
2 & 4,096 & Train & 32.607 & 0.504 & 88.744 & 6.325 & 2.72 & 12.54 \\
2 & 8,192 & Infer & 15.525 & 0.435 & 55.902 & 6.974 & 3.60 & 16.04 \\
2 & 8,192 & Train & 56.304 & 0.971 & 171.100 & 12.624 & 3.04 & 13.00 \\
2 & 16,384 & Infer & 30.501 & 0.753 & 109.519 & 13.929 & 3.59 & 18.49 \\
2 & 16,384 & Train & 109.877 & 1.734 & 336.509 & 25.222 & 3.06 & 14.54 \\
3 & 1,024 & Infer & 6.044 & 0.267 & 50.848 & 1.620 & 8.41 & 6.07 \\
3 & 1,024 & Train & 25.983 & 0.384 & 114.189 & 2.836 & 4.39 & 7.39 \\
3 & 2,048 & Infer & 9.714 & 0.341 & 52.016 & 3.219 & 5.35 & 9.44 \\
3 & 2,048 & Train & 41.939 & 0.445 & 120.843 & 5.638 & 2.88 & 12.67 \\
3 & 4,096 & Infer & 17.544 & 0.489 & 64.876 & 6.415 & 3.70 & 13.13 \\
3 & 4,096 & Train & 74.286 & 0.840 & 200.689 & 11.241 & 2.70 & 13.38 \\
3 & 8,192 & Infer & 34.611 & 0.784 & 122.741 & 12.809 & 3.55 & 16.33 \\
3 & 8,192 & Train & 138.667 & 1.630 & 385.863 & 22.449 & 2.78 & 13.77 \\
3 & 16,384 & Infer & 68.347 & 1.375 & 242.421 & 25.595 & 3.55 & 18.61 \\
3 & 16,384 & Train & 273.446 & 2.930 & oom & -- & -- & -- \\
\bottomrule
\end{tabular*}
\end{table}

\subsection{Comparison with FlashCart}\label{SI-sec:flashcart-comparison}
\newcommand{\FCInferPairs}{41}
\newcommand{\FCInferMin}{2.8}
\newcommand{\FCInferMax}{9.6}
\newcommand{\FCInferMedian}{3.49}
\newcommand{\FCInferSavedMin}{92}
\newcommand{\FCInferSavedMax}{94}
\newcommand{\FCTrainPairs}{31}
\newcommand{\FCTrainMin}{2.0}
\newcommand{\FCTrainMax}{4.2}
\newcommand{\FCTrainMedian}{2.86}
\newcommand{\FCTrainSavedMin}{92}
\newcommand{\FCTrainSavedMax}{95}

FlashCart~\cite{supp-refFlashCart} was evaluated at public commit \texttt{0252528} on the grid $C\in\{32,64,96,128\}$, $L_h=L_e\in\{1,2,3\}$ and $N$ from $1{,}024$ to $65{,}536$ atoms, with two interaction layers, correlation order three, four species, $E=50N$ and a $5$\,\AA{} cutoff. HPX and MACE-cuEq use the full-CG models of the grid in \suppmethodsref{SI-sec:hp-cueq-grid}. FlashCart uses its official model configuration, changing only the species, channels, angular degrees, depth, correlation order, cutoff, average neighbor count and energy offsets. Its radial network, readout, gates, normalization and element-agnostic interactions therefore differ from MACE, and the comparison measures the cost of each framework at matched feature sizes. At $C=32$ and $L_h=L_e=1$, the FlashCart model has $76{,}320$ parameters and the HPX model $59{,}680$.

Within each configuration, all three backends run on the same A100 with PyTorch 2.9.1, in fresh processes, with the backend order reversed between two trials. All use FP32 features, FP64 energy accumulation and dynamic execution. Five untimed warmups precede nine timed groups of five energy-and-force evaluations or three training steps. Training uses the same energy and force loss, force-loss second derivatives and AdamW update for every backend. FlashCart runs its generated Triton kernels without \texttt{torch.compile}. Before measurement, each backend is checked against its own reference formulas, and every completed point satisfies these checks.

\supptabref{SI-tab:flashcart-capacity} lists the largest completed graph of each backend. HPX completed every configuration up to $65{,}536$ atoms. \supptabref{SI-tab:flashcart-paired} gives the paired results on graphs of at least $8{,}192$ atoms. HPX was faster at all $\FCInferPairs{}$ inference and $\FCTrainPairs{}$ training pairs, with median throughput ratios of $\FCInferMedian{}$ and $\FCTrainMedian{}$.

\begin{table}[!htbp]
\centering\small
\caption{Largest completed graph, in atoms, for HPX, FlashCart and MACE-cuEq on $40$\,GB A100 GPUs. The scan ends at $65{,}536$ atoms. A smaller value means that the next size in the doubling sequence ran out of memory in both trials.}
\label{SI-tab:flashcart-capacity}
\begin{tabular}{@{}rrrrrrrr@{}}
\toprule
& & \multicolumn{3}{c}{Inference} & \multicolumn{3}{c}{Training}\\
\cmidrule(lr){3-5}\cmidrule(l){6-8}
$C$ & $L$ & HPX & FlashCart & cuEq & HPX & FlashCart & cuEq\\
\midrule
32 & 1 & $65{,}536$ & $65{,}536$ & $65{,}536$ & $65{,}536$ & $65{,}536$ & $32{,}768$ \\
32 & 2 & $65{,}536$ & $65{,}536$ & $65{,}536$ & $65{,}536$ & $32{,}768$ & $32{,}768$ \\
32 & 3 & $65{,}536$ & $65{,}536$ & $65{,}536$ & $65{,}536$ & $32{,}768$ & $16{,}384$ \\
64 & 1 & $65{,}536$ & $65{,}536$ & $65{,}536$ & $65{,}536$ & $32{,}768$ & $32{,}768$ \\
64 & 2 & $65{,}536$ & $65{,}536$ & $65{,}536$ & $65{,}536$ & $32{,}768$ & $32{,}768$ \\
64 & 3 & $65{,}536$ & $32{,}768$ & $32{,}768$ & $65{,}536$ & $16{,}384$ & $16{,}384$ \\
96 & 1 & $65{,}536$ & $65{,}536$ & $65{,}536$ & $65{,}536$ & $32{,}768$ & $32{,}768$ \\
96 & 2 & $65{,}536$ & $32{,}768$ & $32{,}768$ & $65{,}536$ & $16{,}384$ & $16{,}384$ \\
96 & 3 & $65{,}536$ & $16{,}384$ & $32{,}768$ & $65{,}536$ & $16{,}384$ & $8{,}192$ \\
128 & 1 & $65{,}536$ & $65{,}536$ & $65{,}536$ & $65{,}536$ & $32{,}768$ & $32{,}768$ \\
128 & 2 & $65{,}536$ & $32{,}768$ & $32{,}768$ & $65{,}536$ & $16{,}384$ & $16{,}384$ \\
128 & 3 & $65{,}536$ & $16{,}384$ & $16{,}384$ & $65{,}536$ & $8{,}192$ & $8{,}192$ \\
\bottomrule
\end{tabular}
\end{table}

\begin{table}[!htbp]
\centering\footnotesize
\captionsetup{font=small,skip=4pt}
\renewcommand{\arraystretch}{0.87}
\caption{Paired HPX and FlashCart results on graphs of at least $8{,}192$ atoms. $R$ is the HPX/FlashCart throughput ratio, and $M$ is the timed peak allocated memory in GiB, taking the maximum over two trials. OOM marks sizes at which FlashCart ran out of memory in both trials. $L$ denotes $L_h=L_e$.}
\label{SI-tab:flashcart-paired}
\begin{tabular}{@{}rrrrrrrrr@{}}
\toprule
& & & \multicolumn{3}{c}{Inference} & \multicolumn{3}{c}{Training}\\
\cmidrule(lr){4-6}\cmidrule(l){7-9}
$C$ & $L$ & $N$ & $R$ & $M_{\mathrm{HPX}}$ & $M_{\mathrm{FlashCart}}$ & $R$ & $M_{\mathrm{HPX}}$ & $M_{\mathrm{FlashCart}}$\\
\midrule
32 & 1 & $8{,}192$ & 9.60 & 0.08 & 1.06 & 2.85 & 0.22 & 4.36 \\
 &  & $16{,}384$ & 5.71 & 0.13 & 2.11 & 3.34 & 0.42 & 8.70 \\
 &  & $32{,}768$ & 5.62 & 0.25 & 4.19 & 3.77 & 0.83 & 17.38 \\
 &  & $65{,}536$ & 6.90 & 0.47 & 8.37 & 4.17 & 1.63 & 34.74 \\
\addlinespace[2pt]
32 & 2 & $8{,}192$ & 4.43 & 0.14 & 1.95 & 2.31 & 0.40 & 5.58 \\
 &  & $16{,}384$ & 4.01 & 0.25 & 3.89 & 2.78 & 0.64 & 11.15 \\
 &  & $32{,}768$ & 4.10 & 0.47 & 7.76 & 2.98 & 1.25 & 22.28 \\
 &  & $65{,}536$ & 4.16 & 0.91 & 15.51 & -- & 2.41 & OOM \\
\addlinespace[2pt]
32 & 3 & $8{,}192$ & 2.86 & 0.27 & 3.48 & 2.03 & 0.63 & 7.68 \\
 &  & $16{,}384$ & 2.85 & 0.48 & 6.93 & 2.12 & 1.23 & 15.33 \\
 &  & $32{,}768$ & 2.87 & 0.90 & 13.85 & 2.18 & 2.44 & 30.64 \\
 &  & $65{,}536$ & 2.87 & 1.74 & 27.67 & -- & 4.72 & OOM \\
\addlinespace[2pt]
64 & 1 & $8{,}192$ & 6.34 & 0.13 & 1.63 & 2.71 & 0.33 & 5.21 \\
 &  & $16{,}384$ & 4.66 & 0.23 & 3.25 & 3.41 & 0.63 & 10.40 \\
 &  & $32{,}768$ & 5.56 & 0.42 & 6.47 & 3.63 & 1.23 & 20.78 \\
 &  & $65{,}536$ & 5.72 & 0.80 & 12.93 & -- & 2.18 & OOM \\
\addlinespace[2pt]
64 & 2 & $8{,}192$ & 3.46 & 0.26 & 3.40 & 2.61 & 0.53 & 7.65 \\
 &  & $16{,}384$ & 4.08 & 0.47 & 6.78 & 2.86 & 1.04 & 15.27 \\
 &  & $32{,}768$ & 4.12 & 0.88 & 13.55 & 2.93 & 1.90 & 30.52 \\
 &  & $65{,}536$ & 4.17 & 1.71 & 27.08 & -- & 3.77 & OOM \\
\addlinespace[2pt]
64 & 3 & $8{,}192$ & 3.15 & 0.50 & 6.42 & 2.16 & 0.91 & 12.09 \\
 &  & $16{,}384$ & 3.15 & 0.91 & 12.82 & 2.25 & 1.77 & 24.15 \\
 &  & $32{,}768$ & 3.17 & 1.73 & 25.63 & -- & 3.38 & OOM \\
 &  & $65{,}536$ & -- & 3.36 & OOM & -- & 6.73 & OOM \\
\addlinespace[2pt]
96 & 1 & $8{,}192$ & 3.67 & 0.18 & 2.20 & 2.93 & 0.45 & 6.06 \\
 &  & $16{,}384$ & 3.30 & 0.31 & 4.39 & 3.26 & 0.87 & 12.10 \\
 &  & $32{,}768$ & 3.35 & 0.57 & 8.75 & 3.66 & 1.50 & 24.17 \\
 &  & $65{,}536$ & 3.49 & 1.08 & 17.48 & -- & 2.73 & OOM \\
\addlinespace[2pt]
96 & 2 & $8{,}192$ & 3.40 & 0.37 & 4.85 & 2.73 & 0.75 & 9.71 \\
 &  & $16{,}384$ & 3.30 & 0.66 & 9.68 & 2.91 & 1.47 & 19.39 \\
 &  & $32{,}768$ & 3.36 & 1.25 & 19.34 & -- & 2.66 & OOM \\
 &  & $65{,}536$ & -- & 2.41 & OOM & -- & 5.29 & OOM \\
\addlinespace[2pt]
96 & 3 & $8{,}192$ & 2.87 & 0.71 & 9.37 & 2.29 & 1.25 & 17.44 \\
 &  & $16{,}384$ & 2.84 & 1.30 & 18.72 & 3.37 & 2.25 & 34.84 \\
 &  & $32{,}768$ & -- & 2.48 & OOM & -- & 4.46 & OOM \\
 &  & $65{,}536$ & -- & 4.84 & OOM & -- & 8.89 & OOM \\
\addlinespace[2pt]
128 & 1 & $8{,}192$ & 3.60 & 0.23 & 2.77 & 3.01 & 0.57 & 6.91 \\
 &  & $16{,}384$ & 3.94 & 0.39 & 5.53 & 3.13 & 1.10 & 13.80 \\
 &  & $32{,}768$ & 4.15 & 0.71 & 11.03 & 3.67 & 1.90 & 27.57 \\
 &  & $65{,}536$ & 4.12 & 1.36 & 22.04 & -- & 3.43 & OOM \\
\addlinespace[2pt]
128 & 2 & $8{,}192$ & 3.48 & 0.43 & 6.30 & 2.83 & 0.97 & 11.88 \\
 &  & $16{,}384$ & 3.39 & 0.75 & 12.57 & 2.85 & 1.73 & 23.73 \\
 &  & $32{,}768$ & 3.42 & 1.39 & 25.13 & -- & 3.43 & OOM \\
 &  & $65{,}536$ & -- & 2.66 & OOM & -- & 6.82 & OOM \\
\addlinespace[2pt]
128 & 3 & $8{,}192$ & 3.08 & 0.78 & 12.32 & 2.35 & 1.63 & 22.80 \\
 &  & $16{,}384$ & 3.06 & 1.37 & 24.61 & -- & 2.93 & OOM \\
 &  & $32{,}768$ & -- & 2.56 & OOM & -- & 5.81 & OOM \\
 &  & $65{,}536$ & -- & 4.92 & OOM & -- & 11.57 & OOM \\
\bottomrule
\end{tabular}
\end{table}

\subsection{Resident Energy-and-Force Inference Capacity}\label{SI-sec:hp-inference-capacity}

The resident-reference capacity comparison fixes $C=64$, two layers, $\nu=3$, full CG, and $E=16N$. It covers $(1,1),(1,2),(2,2),(2,3),(3,3)$. Both backends execute dynamically with FP32 weights and features, FP64 energy accumulation, and TF32 disabled. \supptabref{SI-tab:hp-inference-capacity-a100} reports the largest tested successful and first confirmed OOM sizes from two trials.

\begin{table}[!htbp]
\centering\small
\caption{Resident energy-and-force inference capacity for all five angular configurations, with $\nu=3$ on $40$\,GB A100 GPUs. Entries are largest successful size / first confirmed OOM, in actual atoms.}
\label{SI-tab:hp-inference-capacity-a100}
\begin{tabular*}{\textwidth}{@{\extracolsep{\fill}}lrr@{}}
\toprule
$(L_h,L_e)$ & MACE-cuEq & HPX \\
\midrule
$(1,1)$ & 262,144 / 524,288 & 2,097,152 / 4,194,304 \\
$(1,2)$ & 262,144 / 524,288 & 2,097,152 / 4,194,304 \\
$(2,2)$ & 131,072 / 262,144 & 1,048,576 / 2,097,152 \\
$(2,3)$ & 131,072 / 262,144 & 1,048,576 / 2,097,152 \\
$(3,3)$ & 65,536 / 131,072 & 524,288 / 1,048,576 \\
\bottomrule
\end{tabular*}
\end{table}

\subsection{Single-GPU Paged Inference with OMat-0}\label{SI-sec:hpx-unified-capacity}

We use the complete official MACE-OMat-0 medium checkpoint through the public HPX inference interface on one $40$\,GB A100 GPU. The synthetic test extends the reciprocal $512$-atom block along a periodic axis, preserving the local displacements and $50$ directed edges per atom. The physical test replicates a perturbed periodic $672$-atom Li$_7$P$_3$S$_{11}$ motif in three dimensions. It uses a $6$\,\AA{} physical cutoff, a $6.5$\,\AA{} candidate cutoff, and 64-bit atom and edge indices. The successful physical size has replication shape $42\times40\times40$. Both tests use FP64 geometry and energy accumulation, FP32 neural operations and host-assisted paging.

For each graph family, two fresh successful processes check the energy and every force component for two live coordinate and cell states against the corresponding same-checkpoint periodic reference. Each process then measures three synchronized energy-and-force calls. The rate is the atom count divided by the median of all six call times. Two fresh processes reproduce the CUDA allocation failure at the next tested size. Graph construction and state updates precede timing. \supptabref{SI-tab:hpx-unified-capacity} reports the repeated endpoints, and \suppmethodsref{SI-sec:hpx-four-gpu-capacity-current} describes the separate native LAMMPS test with complete timesteps.

\begin{table}[!htbp]
\centering\small
\caption{OMat-0 paged-inference endpoints on one $40$\,GB A100 GPU. Atom counts are actual atoms. Rate is in $10^3$ atoms/s. Allocated denotes the timed PyTorch peak. GPU process NVML and host RSS peaks cover each successful process from startup through exit. Memory is in GiB. Both successful endpoints use $128$ pages.}
\label{SI-tab:hpx-unified-capacity}
\setlength{\tabcolsep}{3pt}
\begin{tabular*}{\textwidth}{@{\extracolsep{\fill}}lrrrrrr@{}}
\toprule
Graph & Success $N$ & Next CUDA OOM $N$ & Rate & Allocated & GPU process & Host RSS \\
\midrule
Synthetic & 52,428,800 & 54,525,952 & 315.9 & 21.056 & 39.254 & 134.8 \\
Physical & 45,158,400 & 46,663,680 & 274.6 & 37.745 & 38.631 & 133.0 \\
\bottomrule
\end{tabular*}
\end{table}
\FloatBarrier

\subsection{Inference Comparison with Symmetrix-XL}\label{SI-sec:hpx-xl-inference}

Symmetrix-XL~\cite{supp-refSymmetrixXL} version 0.2.0 is evaluated through its CUDA backend for \texttt{sm\_80}, using the same checkpoints as HPX. XL exposes two public profiles. The \texttt{speed} profile uses direct streamed-edge execution with its default workspace policy. The \texttt{capacity} profile lowers the workspace, and the same profile with the documented \texttt{allow\_fixed\_workspace} option enables tiled execution, which partitions receivers and their incident edges into tiles and reuses a fixed device workspace. For MH-1, XL also provides a separate minimum-node-state configuration with node recomputation. HPX uses its public automatic scheduling, which keeps small graphs resident and pages larger graphs through host memory.

Two comparisons follow. The size scans in \supptabref{SI-tab:hpx-xl-peak} and~\supptabref{SI-tab:hpx-xl-capacity} compare the highest throughput and the largest confirmed system of each engine over all its public configurations. The matched loads in \supptabref{SI-tab:hpx-xl-host} and~\supptabref{SI-tab:hpx-xl-lammps} compare HPX with the XL \texttt{speed} profile at identical physical loads.

\paragraph{Size scans.}
Both engines replicate the same physical motifs described below at fixed density, with a $6$\,\AA{} cutoff, a $0.3$\,\AA{} skin for MgO and a $0.5$\,\AA{} skin for Li$_7$P$_3$S$_{11}$. Host-to-host calls use the timing of the matched-load protocol below, with one initial evaluation followed by three timed calls in each of two fresh processes. Formal LAMMPS points run $20$ warmup timesteps and three $10$-step NVE blocks in each of two fresh processes, and the throughput uses the median of the six block times. An HPX peak is the fastest size in a single-process size scan, remeasured with this protocol in two fresh processes. XL peaks come from its size scans over all public profiles, in which each of two fresh processes times one host-to-host call or one LAMMPS timestep after warmup. A capacity endpoint is the largest size whose complete dynamic energy-and-force evaluation succeeds in two fresh processes, with the next tested size failing. HPX endpoints are bounded by a reproduced CUDA allocation failure. XL endpoints are bounded by the first failure of its configuration, which is classified separately as an illegal memory access or a planner refusal. Capacity endpoints of both engines pass force and energy checks against a small-cell reference of the same model, each under its own engine's precision gate. NVML process peaks cover each process from startup to exit, and host memory is the resident-set peak.

At their peaks, the host-to-host throughput of HPX is $1.47\times$ and $1.44\times$ that of XL for C64/L3 and C128/L3, and $1.10\times$ and $1.06\times$ for OMat-0 and MH-1. In LAMMPS the ratio is $1.30$ for C128/L3 and $0.99$ for OMat-0. The two engines reach their peaks at different sizes. At the capacity endpoints, the HPX systems are $14.1\times$, $28.5\times$, $10.8\times$ and $134\times$ as large as those of XL for C64/L3, C128/L3, OMat-0 and MH-1, and HPX runs $1.96\times$, $1.94\times$, $1.47\times$ and $9.04\times$ faster at its own endpoint. The HPX endpoints use $133$--$139$\,GiB of host memory for paging. XL keeps its tiled workspace in device memory.

\begin{table}[!htbp]
\centering\small
\caption{Peak throughput of HPX and Symmetrix-XL 0.2.0 over size scans on one $40$\,GB A100 GPU. Each XL row gives its fastest public profile. Throughput is in $10^3$ actual atoms/s for host-to-host calls and $10^3$ atom-steps/s for LAMMPS. Memory is the full-process NVML peak at the listed size in GiB.}
\label{SI-tab:hpx-xl-peak}
\setlength{\tabcolsep}{4pt}
\begin{tabular*}{\textwidth}{@{\extracolsep{\fill}}lllrrrr@{}}
\toprule
Interface & Model & Backend & Atoms & Throughput & GiB & HPX/XL \\
\midrule
Host & C64/L3 & HPX & 200,704 & 315.5 & 11.85 & 1.47 \\
 & & XL capacity & 55,296 & 215.0 & 4.16 & \\
\addlinespace[2pt]
 & C128/L3 & HPX & 110,592 & 153.9 & 9.41 & 1.44 \\
 & & XL capacity & 27,648 & 107.1 & 4.20 & \\
\addlinespace[2pt]
 & OMat-0 & HPX & 508,032 & 336.8 & 25.45 & 1.10 \\
 & & XL capacity & 635,040 & 305.8 & 38.25 & \\
\addlinespace[2pt]
 & MH-1 & HPX & 94,080 & 85.7 & 11.18 & 1.06 \\
 & & XL speed & 21,504 & 80.9 & 6.62 & \\
\midrule
LAMMPS & C128/L3 & HPX & 57,344 & 142.9 & 5.39 & 1.30 \\
 & & XL capacity & 13,824 & 109.9 & 2.73 & \\
\addlinespace[2pt]
 & OMat-0 & HPX & 64,512 & 329.6 & 3.94 & 0.99 \\
 & & XL capacity & 625,632 & 333.8 & 38.55 & \\
\bottomrule
\end{tabular*}
\end{table}

\begin{table}[!htbp]
\centering\small
\caption{Largest confirmed single-GPU systems for host-to-host energy-and-force evaluation on one $40$\,GB A100 GPU. HPX uses automatic scheduling with host-assisted paging. XL tiled denotes the \texttt{capacity} profile with \texttt{allow\_fixed\_workspace}, and XL node recompute is the separate MH-1 minimum-node-state configuration. XL 0.2.0 does not support \texttt{allow\_fixed\_workspace} for MH-1. Throughput is in $10^3$ actual atoms/s at the listed size. GPU is the full-process NVML peak and host the resident-set peak, both in GiB.}
\label{SI-tab:hpx-xl-capacity}
\setlength{\tabcolsep}{3pt}
\begin{tabular*}{\textwidth}{@{\extracolsep{\fill}}llrlrrr@{}}
\toprule
Model & Backend & Atoms & Next failure & Throughput & GPU & Host \\
\midrule
C64/L3 & HPX & 28,672,000 & 30,105,600, OOM & 241.1 & 38.55 & 135.5 \\
 & XL tiled & 2,036,736 & 2,115,072, illegal access & 123.0 & 23.23 & -- \\
\addlinespace[2pt]
C128/L3 & HPX & 29,503,488 & 30,272,512, OOM & 118.4 & 39.35 & 139.4 \\
 & XL tiled & 1,036,800 & 1,053,696, illegal access & 61.1 & 22.74 & 0.87 \\
\addlinespace[2pt]
OMat-0 & HPX & 45,158,400 & 47,416,320, OOM & 268.8 & 38.63 & 133.0 \\
 & XL tiled & 4,191,264 & 4,245,696, illegal access & 182.7 & 29.49 & 2.15 \\
\addlinespace[2pt]
MH-1 & HPX & 45,158,400 & 47,416,320, OOM & 71.8 & 38.68 & 133.0 \\
 & XL node recompute & 336,000 & 344,064, planner & 7.94 & 37.64 & 1.18 \\
 & XL capacity & 241,920 & 252,000, planner & 59.4 & 37.65 & 1.18 \\
\bottomrule
\end{tabular*}
\tablenote{The XL C64/L3 tiled endpoint reuses an earlier two-process validation with the same XL version and exported model, whose host memory was not recorded. HPX rows come from a separate retest with host-to-host timing, so the OMat-0 rate and next tested size differ from \supptabref{SI-tab:hpx-unified-capacity}.}
\end{table}
\FloatBarrier

\paragraph{Matched loads against the speed profile.}
The C64/L3 and C128/L3 models have matched initializations across backends, two interaction layers, $(L_h,L_e)=(3,3)$, correlation order three and full CG. The foundation models use the complete official OMat-0 medium and MH-1 source checkpoints, including their element banks and prediction heads. MH-1 selects \texttt{omat\_pbe}, and XL models are converted with its stock compact exporter. Periodic replication of a saved $512$-atom perturbed rocksalt MgO cell gives $27{,}648$ atoms for C64/L3 and $13{,}824$ for C128/L3. MgO has a $4.22$\,\AA{} lattice constant. Replication of the same equilibrated $672$-atom Li$_7$P$_3$S$_{11}$ cell gives $688{,}128$ atoms for OMat-0 and $151{,}200$ for MH-1. All atom counts are physical counts, and the physical cutoff is $6$\,\AA{}.

For retained-neighbor evaluations, the candidate graphs include the same neighbor skin in both implementations. HPX receives the exact half-bond form of the reciprocal graph used by XL. Each call accepts host FP64 coordinates and returns total energy and all forces to the host. After one initial evaluation, three timed calls alternate two nearby coordinate states without rebuilding the graph. Each backend runs in two fresh processes on the same physical GPU, and the reported time is the median of the six call times. The ordinary-model trials reverse backend order. Model preparation, graph construction and compilation are outside timing. HPX uses the public inference adapters shared with its native LAMMPS interface.

The LAMMPS measurements time complete NVE timesteps in short blocks. MgO uses a $0.3$\,\AA{} skin, $300$\,K and a $0.5$\,fs timestep. Li$_7$P$_3$S$_{11}$ uses a $0.5$\,\AA{} skin, $800$\,K and a $1$\,fs timestep. Both backends start from the same coordinates and velocity seed $91119$, with neighbor checking at every step. An initial force evaluation, one warmup timestep and a neighbor rebuild precede three timed blocks of two timesteps in each of two fresh processes. Reported time per step is the median of the six block means. Initialization and the preceding rebuild are outside timing. HPX uses its dedicated native interface with a full neighbor list and Newton pair accumulation disabled. XL uses its stock Kokkos pair with a half neighbor list and Newton pair accumulation enabled. Stress is not requested. The stock XL 0.2.0 pair accepts the ordinary and OMat-0 architectures but rejects \texttt{MACE\_Nonlinear}, so MH-1 is evaluated through the Python interface.

All comparisons use one $40$\,GB A100 GPU and dynamic execution. Neural features are FP32 and scalar-energy accumulation is FP64. HPX retains its default radial preparation and $r_{\min}=0.05$\,\AA{}. CUDA Graph, TF32, AMP and BF16 compensation are disabled. NVML samples the GPU memory attributed to each process throughout preparation, warmup and timing. The reported full-process peak is the maximum over the two processes. These memory values have the same definition for HPX and XL and are separate from the allocated-tensor peaks in main-text Figure~\ref{fig:hp-a100-core-throughput}.

At the listed matched loads, HPX gives $1.08$--$3.86\times$ the host-to-host energy-and-force throughput of XL's speed profile, with $47.1$--$95.3\%$ lower peak process memory. The throughput ratio is $1.09$ for OMat-0 and $1.08$ for MH-1. Complete LAMMPS timesteps are $3.44\times$ and $3.09\times$ faster for C64/L3 and C128/L3, while OMat-0 has comparable throughput. Their peak process-memory reductions range from $48.4\%$ to $95.3\%$.

\begingroup
\small
\setlength{\tabcolsep}{5pt}
\begin{longtable}{llrrrr}
\caption{Host-coordinate to host-energy-and-force evaluations against the speed profile of Symmetrix-XL 0.2.0 on $40$\,GB A100 GPUs. Throughput is in $10^3$ actual atoms/s. Memory is the full-process NVML peak in GiB, including initialization. Each value combines two fresh processes at the same physical load.}\label{SI-tab:hpx-xl-host} \\
\toprule Model & Backend & Atoms & ms & $10^3$ atoms/s & GiB \\
\midrule
\endfirsthead
\toprule Model & Backend & Atoms & ms & $10^3$ atoms/s & GiB \\
\midrule
\endhead
C64/L3 & HPX & 27,648 & 92.7 & 298 & 2.14 \\
C64/L3 & XL speed & 27,648 & 357 & 77.3 & 37.6 \\
\addlinespace[2pt]
C128/L3 & HPX & 13,824 & 90.6 & 153 & 1.75 \\
C128/L3 & XL speed & 13,824 & 308 & 44.9 & 37.3 \\
\addlinespace[2pt]
OMat-0 & HPX & 688,128 & $2.41\times10^{3}$ & 286 & 19.1 \\
OMat-0 & XL speed & 688,128 & $2.62\times10^{3}$ & 263 & 36 \\
\addlinespace[2pt]
MH-1 & HPX & 151,200 & $1.77\times10^{3}$ & 85.6 & 16.4 \\
MH-1 & XL speed & 151,200 & $1.90\times10^{3}$ & 79.5 & 37.9 \\
\addlinespace[2pt]
\bottomrule
\end{longtable}
\endgroup
\begingroup
\small
\setlength{\tabcolsep}{5pt}
\begin{longtable}{llrrrr}
\caption{Complete single-GPU LAMMPS timesteps against the speed profile of Symmetrix-XL 0.2.0 on $40$\,GB A100 GPUs. Throughput is in $10^3$ actual atoms/s. Memory is the full-process NVML peak in GiB, including initialization. Each value combines two fresh processes at the same physical load.}\label{SI-tab:hpx-xl-lammps} \\
\toprule Model & Backend & Atoms & ms & $10^3$ atoms/s & GiB \\
\midrule
\endfirsthead
\toprule Model & Backend & Atoms & ms & $10^3$ atoms/s & GiB \\
\midrule
\endhead
C64/L3 & HPX & 27,648 & 87.4 & 316 & 2.17 \\
C64/L3 & XL speed & 27,648 & 301 & 91.8 & 37.6 \\
\addlinespace[2pt]
C128/L3 & HPX & 13,824 & 90.1 & 153 & 1.77 \\
C128/L3 & XL speed & 13,824 & 278 & 49.7 & 37.3 \\
\addlinespace[2pt]
OMat-0 & HPX & 688,128 & $2.41\times10^{3}$ & 285 & 19.1 \\
OMat-0 & XL speed & 688,128 & $2.42\times10^{3}$ & 284 & 37 \\
\addlinespace[2pt]
\bottomrule
\end{longtable}
\endgroup

\supplementarypart{C}{Training Accuracy and Foundation-Model Fine-Tuning}

\supplementarysection{Supplementary Discussion}{1}{Training Accuracy and Optimization Results}\label{SI-sec:appendix-numerical-result-tables}

\subsection{Nine-Task Training and Test Protocol}\label{SI-sec:accuracy-protocol}

Main-text Tables~\ref{tab:accuracy-test} and~\ref{tab:lr-pair} compare MACE-cuEq and HPX trained from scratch on nine tasks with seeds 20260921, 20260922 and 20260923. Ethanol, benzene and aspirin come from revised MD17~\cite{supp-refrMD17} and liquid water from Cheng et al.~\cite{supp-refChengWater}. The other sources are xxMD~\cite{supp-refxxMD} malonaldehyde (MAL) and stilbene (STI), the MD22~\cite{supp-ref40} buckyball catcher, and the MgO and high-entropy alloy (HEA) tasks from MS25~\cite{supp-refMS25}. HEA has embedded-atom method (EAM) labels, and the other tasks have density functional theory (DFT) labels. \supptabref{SI-tab:accuracy-protocol} lists splits, model sizes and budgets. The companion Zenodo deposit provides the mapping to source structures and the minibatch order for each seed.

For each task and seed, one FP64 MACE model defines the initial function. MACE-cuEq trains it directly. HPX converts it once into ICTC coordinates and then trains its own stored parameters. Both models use full CG, two interaction layers and the same number of trainable parameters, and HPX keeps the additional TP multipliers fixed at one. They share atomic reference energies, graph files and stored minibatch plans, which cover every epoch without filtering or dropped batches. The loss is the per-atom energy mean-squared error plus $100\times$ the force-component mean-squared error. AdamW with AMSGrad~\cite{supp-refAMSGrad} uses $\beta=(0.9,0.999)$, $\epsilon=10^{-8}$, zero weight decay and gradient-norm clipping at $10$. Neural operations run in FP32 with TF32 and AMP disabled, and energies accumulate in FP64.

Two learning-rate schedules index the rate by the optimizer update $s=0,\ldots,S-1$. The first starts at $10^{-3}$ and decays as $\eta_s=10^{-3}\,(10^{-3})^{s/(S-1)}$. The second holds $10^{-2}$ for the first $75\%$ of updates and then decays exponentially to $10^{-5}$. The schedules differ in both peak rate and shape, but use the same splits, optimizer hyperparameters and epoch budgets. The first schedule also trains standard ICTC, which uses full CG and runs MACE layers on the standard ICTC operators with trainable additional TP multipliers (\supptabref{SI-tab:lr1e3-test}).

Of the 162 runs, 22 used an RTX 4090D. These comprised all MACE-cuEq and HPX runs on benzene, the standard ICTC runs on benzene, the HPX and standard ICTC runs on stilbene at $10^{-3}$, and the standard ICTC run on the buckyball catcher with seed 20260923 at $10^{-3}$. The other 140 runs, including all ICTP runs, used 40\,GB A100 GPUs.

\clearpage
\begin{table}[H]
\centering
\caption{Data splits, model sizes and training budgets for the nine-task comparison. Steps denote total optimizer updates. $C$ is the channel count, $(L_h,L_e)$ the hidden and edge angular degrees and $\nu$ the correlation order. All settings are shared by both models within each task.}
\label{SI-tab:accuracy-protocol}
\small\setlength{\tabcolsep}{3pt}
\begin{tabular*}{\textwidth}{@{\extracolsep{\fill}}lrrrrrrrrcr@{}}
\toprule
Dataset & Train & Validation & Test & Batch & Epochs & Steps & $r_c$ (\AA) & $C$ & $(L_h,L_e)$ & $\nu$ \\
\midrule
Ethanol & 1,000 & 1,000 & 3,000 & 16 & 300 & 18,900 & 4.5 & 64 & (1,2) & 2 \\
Benzene & 1,000 & 1,000 & 3,000 & 16 & 300 & 18,900 & 4.5 & 64 & (1,2) & 2 \\
Aspirin & 1,000 & 1,000 & 3,000 & 16 & 300 & 18,900 & 4.5 & 64 & (1,2) & 2 \\
Water & 1,000 & 300 & 293 & 16 & 300 & 18,900 & 4.5 & 64 & (1,2) & 2 \\
MAL & 14,000 & 6,963 & 7,000 & 16 & 52 & 45,500 & 5.0 & 128 & (2,2) & 3 \\
STI & 12,800 & 6,364 & 6,396 & 8 & 29 & 46,400 & 5.0 & 128 & (2,2) & 3 \\
Buckyball & 600 & 600 & 4,902 & 4 & 300 & 45,000 & 5.0 & 128 & (2,2) & 3 \\
MgO & 1,000 & 80 & 8,920 & 4 & 180 & 45,000 & 6.0 & 128 & (2,2) & 3 \\
HEA & 1,000 & 80 & 8,920 & 4 & 180 & 45,000 & 5.5 & 128 & (2,2) & 3 \\
\bottomrule
\end{tabular*}
\end{table}

MAL and STI retain the original temporal splits with ground-state M06 labels. Buckyball follows the MD22 buckyball-catcher split. MgO and HEA follow MS25 Set1 splits. No exact geometry overlap was found between the test and training/validation sets. The original MgO test set contains 8,920 entries but 8,919 unique geometries. Its internal duplicate is retained to preserve the predefined split. HEA tests potential fitting to EAM labels.

Each run selects the checkpoint with the lowest force RMSE on the complete validation set, and test data never enter checkpoint selection. All four test metrics come from that checkpoint. Both models are evaluated on identical test structures, reference labels, and stored neighbor graphs. Sixteen test graphs per dataset were independently checked against ASE~\cite{supp-refASE} neighbor lists. Errors are accumulated in double precision over the full test set. For structure $s$ with $N_s$ atoms, the energy error is $(E_s^{\mathrm{pred}}-E_s^{\mathrm{ref}})/N_s$. Energy MAE and RMSE average these errors over structures. Force MAE and RMSE aggregate all Cartesian components over the full test set. The reported standard deviations are calculated across three seeds with the sample denominator $n-1$. Saved per-component test errors reproduce the reported metrics and give the pooled distributions in \supptabref{SI-tab:force-quantiles}.

\subsection{Training with HPX}\label{SI-sec:hp-training-validation}

\paragraph{Test errors at the $10^{-3}$ schedule.}
\supptabref{SI-tab:lr1e3-test} gives all four test metrics at the $10^{-3}$ schedule for MACE-cuEq, standard ICTC and HPX. The force MAEs of HPX and standard ICTC differ by at most $6.2\%$, on benzene, and by less than $1\%$ on seven tasks. HPX and standard ICTC both have lower force MAEs than MACE-cuEq on every task except STI, where only HPX does.

\begin{table}[H]
\centering
\caption{Independent test errors at the $10^{-3}$ schedule.}
\label{SI-tab:lr1e3-test}
\footnotesize\setlength{\tabcolsep}{3pt}
\begin{tabular*}{\textwidth}{@{\extracolsep{\fill}}llrrrrr@{}}
\toprule
& & & \multicolumn{2}{c}{Energy} & \multicolumn{2}{c}{Force} \\
\cmidrule(lr){4-5}\cmidrule(l){6-7}
Dataset & Model & $N_\theta$ & MAE & RMSE & MAE & RMSE \\
\midrule
Ethanol & MACE-cuEq & 155,392 & 34.13 {\footnotesize(36.19)} & 34.50 {\footnotesize(35.81)} & 41.40 {\footnotesize(2.59)} & 57.48 {\footnotesize(3.93)} \\
 & Standard ICTC & 156,032 & \textbf{0.657} {\footnotesize(0.131)} & \textbf{0.831} {\footnotesize(0.131)} & \textbf{17.37} {\footnotesize(0.50)} & \textbf{25.25} {\footnotesize(0.42)} \\
 & HPX & 155,392 & 0.733 {\footnotesize(0.097)} & 0.901 {\footnotesize(0.100)} & 17.49 {\footnotesize(0.50)} & 25.47 {\footnotesize(0.39)} \\
\addlinespace[3pt]
Benzene & MACE-cuEq & 146,304 & 23.84 {\footnotesize(0.47)} & 23.84 {\footnotesize(0.47)} & 15.62 {\footnotesize(2.44)} & 22.16 {\footnotesize(2.91)} \\
 & Standard ICTC & 146,944 & \textbf{0.146} {\footnotesize(0.065)} & \textbf{0.170} {\footnotesize(0.061)} & \textbf{6.06} {\footnotesize(0.40)} & \textbf{8.79} {\footnotesize(0.57)} \\
 & HPX & 146,304 & 0.430 {\footnotesize(0.271)} & 0.446 {\footnotesize(0.263)} & 6.44 {\footnotesize(0.79)} & 9.36 {\footnotesize(1.20)} \\
\addlinespace[3pt]
Aspirin & MACE-cuEq & 155,392 & 106.65 {\footnotesize(19.10)} & 106.67 {\footnotesize(19.10)} & 60.82 {\footnotesize(3.79)} & 84.90 {\footnotesize(4.88)} \\
 & Standard ICTC & 156,032 & \textbf{1.31} {\footnotesize(0.39)} & \textbf{1.55} {\footnotesize(0.36)} & \textbf{27.84} {\footnotesize(0.17)} & \textbf{39.87} {\footnotesize(0.18)} \\
 & HPX & 155,392 & 1.61 {\footnotesize(0.66)} & 1.82 {\footnotesize(0.61)} & 27.95 {\footnotesize(0.22)} & 40.04 {\footnotesize(0.27)} \\
\addlinespace[3pt]
Water & MACE-cuEq & 146,304 & 9.52 {\footnotesize(1.92)} & 10.94 {\footnotesize(1.78)} & 58.41 {\footnotesize(2.58)} & 108.30 {\footnotesize(7.27)} \\
 & Standard ICTC & 146,944 & \textbf{1.41} {\footnotesize(0.11)} & \textbf{2.19} {\footnotesize(0.05)} & \textbf{35.00} {\footnotesize(0.59)} & 67.33 {\footnotesize(4.26)} \\
 & HPX & 146,304 & 1.43 {\footnotesize(0.13)} & 2.25 {\footnotesize(0.02)} & 35.31 {\footnotesize(0.59)} & \textbf{66.75} {\footnotesize(2.68)} \\
\addlinespace[3pt]
MAL & MACE-cuEq & 631,872 & 17.79 {\footnotesize(2.67)} & \textbf{29.97} {\footnotesize(4.29)} & 217.21 {\footnotesize(8.06)} & 538.11 {\footnotesize(50.93)} \\
 & Standard ICTC & 633,664 & \textbf{16.91} {\footnotesize(0.79)} & 30.60 {\footnotesize(2.76)} & 179.84 {\footnotesize(3.28)} & \textbf{520.01} {\footnotesize(16.03)} \\
 & HPX & 631,872 & 17.57 {\footnotesize(1.64)} & 31.70 {\footnotesize(4.40)} & \textbf{179.20} {\footnotesize(2.49)} & 522.09 {\footnotesize(16.07)} \\
\addlinespace[3pt]
STI & MACE-cuEq & 588,224 & \textbf{15.82} {\footnotesize(0.66)} & \textbf{40.07} {\footnotesize(1.30)} & 166.81 {\footnotesize(7.02)} & \textbf{478.39} {\footnotesize(19.12)} \\
 & Standard ICTC & 590,016 & 35.71 {\footnotesize(28.53)} & 50.90 {\footnotesize(16.03)} & 167.76 {\footnotesize(16.77)} & 488.39 {\footnotesize(9.70)} \\
 & HPX & 588,224 & 20.44 {\footnotesize(3.87)} & 44.25 {\footnotesize(3.32)} & \textbf{161.34} {\footnotesize(4.78)} & 491.42 {\footnotesize(13.39)} \\
\addlinespace[3pt]
Buckyball & MACE-cuEq & 588,224 & 1.24 {\footnotesize(1.50)} & 1.28 {\footnotesize(1.47)} & 20.84 {\footnotesize(0.91)} & 28.16 {\footnotesize(1.19)} \\
 & Standard ICTC & 590,016 & \textbf{0.221} {\footnotesize(0.023)} & \textbf{0.277} {\footnotesize(0.027)} & \textbf{10.69} {\footnotesize(0.10)} & \textbf{14.44} {\footnotesize(0.15)} \\
 & HPX & 588,224 & 0.230 {\footnotesize(0.023)} & 0.285 {\footnotesize(0.030)} & 10.73 {\footnotesize(0.08)} & 14.46 {\footnotesize(0.12)} \\
\addlinespace[3pt]
MgO & MACE-cuEq & 588,224 & 0.289 {\footnotesize(0.172)} & 0.322 {\footnotesize(0.159)} & 9.29 {\footnotesize(0.33)} & 14.58 {\footnotesize(0.67)} \\
 & Standard ICTC & 590,016 & 0.054 {\footnotesize(0.013)} & 0.077 {\footnotesize(0.015)} & \textbf{4.91} {\footnotesize(0.07)} & \textbf{6.83} {\footnotesize(0.13)} \\
 & HPX & 588,224 & \textbf{0.052} {\footnotesize(0.012)} & \textbf{0.075} {\footnotesize(0.014)} & 4.94 {\footnotesize(0.07)} & 6.89 {\footnotesize(0.13)} \\
\addlinespace[3pt]
HEA & MACE-cuEq & 719,168 & 16.46 {\footnotesize(0.58)} & 20.41 {\footnotesize(0.65)} & 21.47 {\footnotesize(0.43)} & 28.07 {\footnotesize(0.57)} \\
 & Standard ICTC & 720,960 & 11.18 {\footnotesize(0.26)} & 14.00 {\footnotesize(0.38)} & \textbf{9.53} {\footnotesize(0.33)} & \textbf{12.68} {\footnotesize(0.57)} \\
 & HPX & 719,168 & \textbf{10.83} {\footnotesize(0.48)} & \textbf{13.59} {\footnotesize(0.53)} & 9.54 {\footnotesize(0.41)} & 12.72 {\footnotesize(0.64)} \\
\bottomrule
\end{tabular*}
\tablenote{
Energies are in meV\,atom$^{-1}$ and forces in meV\,\AA$^{-1}$. Values are three-seed means with sample standard deviations in parentheses. Bold marks the lowest mean for each dataset and metric.
}
\end{table}

\paragraph{Comparison with ICTP.}
The official ICTP implementation~\cite{supp-ref23} was trained on the same nine tasks with the $10^{-2}$ schedule (\supptabref{SI-tab:ictp-test}). ICTP runs its CartesianMACE architecture, which stores rank-$\ell$ features as $3^\ell$-component Cartesian tensors, with the channels, angular degrees, correlation order, radial network and readout of each task. The loss, minibatch order, update budget, optimizer settings and validation-based checkpoint selection are shared with MACE-cuEq and HPX. ICTP generates its initial weights natively from the same three seeds, so it does not start from the shared initial function of the other two backends. Its parameter counts match on the four tasks with $64$ channels and are $0.6$--$1.2\%$ lower on the other five. All ICTP runs used $40$\,GB A100 GPUs. HPX had the lowest force MAE of the three implementations on six tasks, ICTP on MAL and STI, and MACE-cuEq on water. Against MACE-cuEq, ICTP had lower force MAEs on ethanol, benzene, MAL, STI and HEA and higher ones on the other four tasks.

\begin{table}[H]
\centering
\caption{Independent test errors of MACE-cuEq, HPX and ICTP at the $10^{-2}$ schedule.}
\label{SI-tab:ictp-test}
\footnotesize\setlength{\tabcolsep}{3pt}
\begin{tabular*}{\textwidth}{@{\extracolsep{\fill}}llrrrrr@{}}
\toprule
& & & \multicolumn{2}{c}{Energy} & \multicolumn{2}{c}{Force} \\
\cmidrule(lr){4-5}\cmidrule(l){6-7}
Dataset & Model & $N_\theta$ & MAE & RMSE & MAE & RMSE \\
\midrule
Ethanol & MACE-cuEq & 155,392 & 0.238 {\footnotesize(0.039)} & 0.336 {\footnotesize(0.035)} & 9.87 {\footnotesize(0.13)} & 15.25 {\footnotesize(0.33)} \\
 & HPX & 155,392 & \textbf{0.167} {\footnotesize(0.009)} & \textbf{0.251} {\footnotesize(0.010)} & \textbf{8.54} {\footnotesize(0.24)} & \textbf{13.71} {\footnotesize(0.36)} \\
 & ICTP & 155,392 & 0.276 {\footnotesize(0.022)} & 0.359 {\footnotesize(0.018)} & 9.76 {\footnotesize(0.26)} & 14.74 {\footnotesize(0.42)} \\
\addlinespace[3pt]
Benzene & MACE-cuEq & 146,304 & 0.076 {\footnotesize(0.062)} & 0.084 {\footnotesize(0.060)} & 2.56 {\footnotesize(0.38)} & 3.74 {\footnotesize(0.56)} \\
 & HPX & 146,304 & \textbf{0.023} {\footnotesize(0.016)} & \textbf{0.028} {\footnotesize(0.013)} & \textbf{1.14} {\footnotesize(0.08)} & \textbf{2.08} {\footnotesize(0.22)} \\
 & ICTP & 146,304 & 0.049 {\footnotesize(0.019)} & 0.057 {\footnotesize(0.018)} & 2.31 {\footnotesize(0.12)} & 3.48 {\footnotesize(0.11)} \\
\addlinespace[3pt]
Aspirin & MACE-cuEq & 155,392 & 0.542 {\footnotesize(0.123)} & 0.677 {\footnotesize(0.122)} & 17.77 {\footnotesize(0.29)} & 26.06 {\footnotesize(0.60)} \\
 & HPX & 155,392 & \textbf{0.324} {\footnotesize(0.009)} & \textbf{0.436} {\footnotesize(0.009)} & \textbf{16.75} {\footnotesize(0.60)} & \textbf{25.39} {\footnotesize(1.15)} \\
 & ICTP & 155,392 & 0.445 {\footnotesize(0.058)} & 0.589 {\footnotesize(0.056)} & 18.28 {\footnotesize(0.10)} & 26.57 {\footnotesize(0.12)} \\
\addlinespace[3pt]
Water & MACE-cuEq & 146,304 & 1.45 {\footnotesize(0.11)} & \textbf{2.02} {\footnotesize(0.13)} & \textbf{26.66} {\footnotesize(0.17)} & \textbf{57.18} {\footnotesize(3.92)} \\
 & HPX & 146,304 & 1.48 {\footnotesize(0.13)} & 2.06 {\footnotesize(0.15)} & 27.25 {\footnotesize(0.49)} & 62.24 {\footnotesize(1.15)} \\
 & ICTP & 146,304 & \textbf{1.39} {\footnotesize(0.15)} & 2.05 {\footnotesize(0.27)} & 26.70 {\footnotesize(0.28)} & 58.92 {\footnotesize(3.35)} \\
\addlinespace[3pt]
MAL & MACE-cuEq & 631,872 & 16.75 {\footnotesize(4.80)} & 29.64 {\footnotesize(5.62)} & 167.60 {\footnotesize(11.81)} & \textbf{488.31} {\footnotesize(11.32)} \\
 & HPX & 631,872 & 21.62 {\footnotesize(0.71)} & 36.63 {\footnotesize(1.25)} & 210.30 {\footnotesize(3.93)} & 506.80 {\footnotesize(1.42)} \\
 & ICTP & 626,496 & \textbf{13.93} {\footnotesize(1.15)} & \textbf{25.90} {\footnotesize(2.09)} & \textbf{166.20} {\footnotesize(4.19)} & 498.15 {\footnotesize(18.36)} \\
\addlinespace[3pt]
STI & MACE-cuEq & 588,224 & 24.66 {\footnotesize(6.85)} & 39.63 {\footnotesize(0.79)} & 166.49 {\footnotesize(14.50)} & \textbf{477.84} {\footnotesize(9.48)} \\
 & HPX & 588,224 & \textbf{17.13} {\footnotesize(2.65)} & \textbf{32.83} {\footnotesize(3.06)} & 172.64 {\footnotesize(9.63)} & 499.85 {\footnotesize(10.34)} \\
 & ICTP & 584,640 & 23.28 {\footnotesize(8.89)} & 40.38 {\footnotesize(1.64)} & \textbf{151.32} {\footnotesize(6.18)} & 479.94 {\footnotesize(14.03)} \\
\addlinespace[3pt]
Buckyball & MACE-cuEq & 588,224 & 0.175 {\footnotesize(0.002)} & 0.219 {\footnotesize(0.002)} & 6.74 {\footnotesize(0.16)} & 9.16 {\footnotesize(0.22)} \\
 & HPX & 588,224 & \textbf{0.146} {\footnotesize(0.001)} & \textbf{0.184} {\footnotesize($<$0.001)} & \textbf{4.58} {\footnotesize(0.10)} & \textbf{6.39} {\footnotesize(0.14)} \\
 & ICTP & 584,640 & 0.170 {\footnotesize(0.004)} & 0.213 {\footnotesize(0.004)} & 6.99 {\footnotesize(0.10)} & 9.46 {\footnotesize(0.13)} \\
\addlinespace[3pt]
MgO & MACE-cuEq & 588,224 & \textbf{0.038} {\footnotesize(0.002)} & \textbf{0.052} {\footnotesize(0.003)} & 3.64 {\footnotesize(0.04)} & 4.73 {\footnotesize(0.07)} \\
 & HPX & 588,224 & 0.047 {\footnotesize(0.007)} & 0.057 {\footnotesize(0.006)} & \textbf{3.11} {\footnotesize(0.02)} & \textbf{4.33} {\footnotesize(0.07)} \\
 & ICTP & 584,640 & 0.041 {\footnotesize(0.002)} & 0.055 {\footnotesize(0.002)} & 3.72 {\footnotesize(0.03)} & 4.87 {\footnotesize(0.04)} \\
\addlinespace[3pt]
HEA & MACE-cuEq & 719,168 & 11.00 {\footnotesize(0.11)} & 13.71 {\footnotesize(0.12)} & 6.59 {\footnotesize(0.14)} & 8.93 {\footnotesize(0.29)} \\
 & HPX & 719,168 & \textbf{9.76} {\footnotesize(0.44)} & \textbf{12.67} {\footnotesize(0.44)} & \textbf{5.92} {\footnotesize(0.31)} & \textbf{8.11} {\footnotesize(0.37)} \\
 & ICTP & 710,208 & 9.98 {\footnotesize(0.27)} & 12.68 {\footnotesize(0.24)} & 6.37 {\footnotesize(0.14)} & 8.60 {\footnotesize(0.18)} \\
\bottomrule
\end{tabular*}
\tablenote{
Energies are in meV\,atom$^{-1}$ and forces in meV\,\AA$^{-1}$. Values are three-seed means with sample standard deviations in parentheses. Bold marks the lowest mean for each dataset and metric.
}
\end{table}

\paragraph{Update scale.}
For malonaldehyde, we evaluated the change in predicted forces after one AdamW step at $10^{-2}$ using the same initial function and first minibatch for both backends. Across the three seeds, the ratio of the $\ell_2$ norms of the force changes in HPX and MACE-cuEq ranged from $9.23$ to $14.96$ (\supptabref{SI-tab:onestep}). The HPX results with direct radial networks and radial tables agreed to five significant figures.

\begin{table}[H]
\centering
\caption{Ratio of the $\ell_2$ norms of the force changes in HPX and MACE-cuEq after one AdamW step at $10^{-2}$ on malonaldehyde. Each column gives the result for one seed.}
\label{SI-tab:onestep}
\small\setlength{\tabcolsep}{6pt}
\begin{tabular}{lrrr}
\toprule
Dataset & 20260921 & 20260922 & 20260923 \\
\midrule
MAL & 11.96 & 9.23 & 14.96 \\
\bottomrule
\end{tabular}
\end{table}

\clearpage
\paragraph{Training histories on malonaldehyde.}
Both backends trained stably on malonaldehyde under the $10^{-2}$ schedule (\supptabref{SI-tab:mal-curves}). Across the three seeds, the final epoch-averaged training loss of HPX was $12$--$30\%$ higher than that of MACE-cuEq.

\begin{table}[H]
\centering
\caption{Training histories at the $10^{-2}$ schedule. Losses are epoch-averaged training losses. The selected epoch has the lowest validation force RMSE, and the test force MAE is in meV\,\AA$^{-1}$.}
\label{SI-tab:mal-curves}
\small\setlength{\tabcolsep}{4pt}
\begin{tabular*}{\textwidth}{@{\extracolsep{\fill}}lllrrrrr@{}}
\toprule
Dataset & Model & Seed & Largest loss & Epoch & Final loss & Selected & Test force MAE \\
\midrule
MAL & MACE-cuEq & 20260921 & 25.2 & 1 & 0.0099 & 37 & 165.5 \\
 & MACE-cuEq & 20260922 & 27.1 & 1 & 0.0104 & 7 & 180.3 \\
 & MACE-cuEq & 20260923 & 25.2 & 1 & 0.0098 & 37 & 157.0 \\
 & HPX & 20260921 & 35.5 & 1 & 0.0118 & 44 & 213.8 \\
 & HPX & 20260922 & 36.1 & 1 & 0.0117 & 43 & 206.1 \\
 & HPX & 20260923 & 40.6 & 1 & 0.0127 & 45 & 211.0 \\
\bottomrule
\end{tabular*}
\end{table}

\paragraph{Error distributions.}
\supptabref{SI-tab:force-quantiles} gives quantiles of absolute force-component test errors pooled over the three seeds under the $10^{-2}$ schedule. On water, the median and 90th percentile differed by less than $2\%$ between backends. On malonaldehyde, HPX had larger errors at the median and the 90th and 99th percentiles and smaller errors at the 99.9th percentile. Its force RMSE was within $4\%$ of that of MACE-cuEq.

\begin{table}[H]
\centering
\caption{Absolute force-component test errors at $10^{-2}$ in meV\,\AA$^{-1}$. Quantiles, MAE and RMSE are calculated after pooling all Cartesian components across the three seeds.}
\label{SI-tab:force-quantiles}
\small\setlength{\tabcolsep}{4pt}
\begin{tabular*}{\textwidth}{@{\extracolsep{\fill}}llrrrrrr@{}}
\toprule
Dataset & Model & Median & 90th & 99th & 99.9th & MAE & RMSE \\
\midrule
Water & MACE-cuEq & 16.3 & 59.6 & 153.8 & 425.1 & 26.7 & 57.3 \\
 & HPX & 16.4 & 60.7 & 161.6 & 454.0 & 27.3 & 62.2 \\
\addlinespace[3pt]
MAL & MACE-cuEq & 66.7 & 356.2 & 1408.4 & 7454.9 & 167.6 & 488.4 \\
 & HPX & 82.2 & 492.9 & 1783.7 & 6324.7 & 210.3 & 506.8 \\
\bottomrule
\end{tabular*}
\end{table}

\paragraph{Stilbene validation histories.}
The minimum validation force RMSE per run was \mbox{$401$--$442$\,meV\,\AA$^{-1}$}. In $17$ of the $18$ runs, the minimum occurred within the first $15$ of $29$ epochs. Under the $10^{-2}$ schedule, final validation force RMSEs ranged from $441$ to $532$\,meV\,\AA$^{-1}$ for MACE-cuEq and HPX and from $417$ to $504$\,meV\,\AA$^{-1}$ for ICTP. Under the $10^{-3}$ schedule, final values ranged from $471$ to $2539$\,meV\,\AA$^{-1}$ for HPX and standard ICTC, whereas MACE-cuEq remained close to its minimum. The STI differences in main-text Table~\ref{tab:lr-pair} lie within the spread between seeds.

\paragraph{Learning-rate and contraction controls.}
The archived learning-rate grid covers the three rMD17 molecules, three seeds (20260922--20260924), five learning rates, 40 epochs, batch size 16, and the paired experiment's sample-order rule. Its 45 HPX runs retain full CG and fixed TP multipliers. Nine further ICTC runs evaluate native MACE symmetric contraction at $\eta=10^{-3}$. Validation selects the HPX rates in \supptabref{SI-tab:hp-mechanism-grid}. \supptabref{SI-tab:hp-mechanism-test} gives independent tests of the validation-selected and final checkpoints.

\begin{table}[H]
\centering
\caption{HPX validation force RMSE on the five-point learning-rate grid.}
\label{SI-tab:hp-mechanism-grid}
\footnotesize\setlength{\tabcolsep}{3pt}
\begin{tabular*}{\textwidth}{@{\extracolsep{\fill}}lrrrrr@{}}
\toprule
Dataset & $10^{-4}$ & $3\!\times\!10^{-4}$ & $10^{-3}$ & $3\!\times\!10^{-3}$ & $10^{-2}$ \\
\midrule
Ethanol & 73.14 {\scriptsize(6.59)} & 52.72 {\scriptsize(5.09)} & 41.69 {\scriptsize(1.33)} & 43.01 {\scriptsize(5.25)} & 60.73 {\scriptsize(2.26)} \\
Benzene & 30.40 {\scriptsize(3.93)} & 26.62 {\scriptsize(7.83)} & 13.41 {\scriptsize(0.82)} & 9.42 {\scriptsize(2.08)} & 9.44 {\scriptsize(0.54)} \\
Aspirin & 117.67 {\scriptsize(8.51)} & 84.06 {\scriptsize(5.83)} & 65.06 {\scriptsize(2.38)} & 61.43 {\scriptsize(7.07)} & 75.32 {\scriptsize(9.14)} \\
\bottomrule
\end{tabular*}
\tablenote{
Means (sample standard deviations) over three seeds, in meV\,\AA$^{-1}$. All 45 runs complete 40 epochs. The minimum three-seed validation mean selects one learning rate per molecule. Test errors do not enter this selection.
}
\end{table}

\begin{table}[H]
\centering
\caption{HPX learning-rate and native-contraction controls: independent test errors.}
\label{SI-tab:hp-mechanism-test}
\scriptsize\setlength{\tabcolsep}{3pt}
\begin{tabular*}{\textwidth}{@{\extracolsep{\fill}}llrrrrrr@{}}
\toprule
Dataset & Path & $\eta$ & $E$ MAE & $E$ RMSE & $F$ MAE & $F$ RMSE & $F_{\rm last}$ RMSE \\
\midrule
Ethanol & HPX & $10^{-3}$ & 3.35 {\scriptsize(2.08)} & 3.60 {\scriptsize(2.02)} & 30.12 {\scriptsize(1.17)} & 41.61 {\scriptsize(1.76)} & 46.91 {\scriptsize(0.41)} \\
Ethanol & Native SC & $10^{-3}$ & 8.02 {\scriptsize(4.74)} & 8.15 {\scriptsize(4.67)} & 29.43 {\scriptsize(1.79)} & 41.38 {\scriptsize(2.30)} & 44.89 {\scriptsize(3.35)} \\
Benzene & HPX & $10^{-3}$ & 2.61 {\scriptsize(2.25)} & 2.62 {\scriptsize(2.25)} & 9.49 {\scriptsize(0.63)} & 13.43 {\scriptsize(0.77)} & 15.93 {\scriptsize(3.04)} \\
Benzene & HPX & $3\!\times\!10^{-3}$ & 1.34 {\scriptsize(0.10)} & 1.34 {\scriptsize(0.10)} & 6.51 {\scriptsize(1.88)} & 9.10 {\scriptsize(2.58)} & 12.39 {\scriptsize(2.53)} \\
Benzene & Native SC & $10^{-3}$ & 1.22 {\scriptsize(1.16)} & 1.24 {\scriptsize(1.15)} & 10.13 {\scriptsize(0.76)} & 14.17 {\scriptsize(0.51)} & 15.26 {\scriptsize(1.27)} \\
Aspirin & HPX & $10^{-3}$ & 7.59 {\scriptsize(1.16)} & 7.73 {\scriptsize(1.14)} & 47.11 {\scriptsize(2.74)} & 65.23 {\scriptsize(2.46)} & 65.80 {\scriptsize(2.89)} \\
Aspirin & HPX & $3\!\times\!10^{-3}$ & 8.23 {\scriptsize(4.41)} & 8.33 {\scriptsize(4.37)} & 44.77 {\scriptsize(5.36)} & 61.53 {\scriptsize(7.67)} & 76.27 {\scriptsize(9.37)} \\
Aspirin & Native SC & $10^{-3}$ & 4.59 {\scriptsize(4.19)} & 4.87 {\scriptsize(4.04)} & 48.88 {\scriptsize(4.85)} & 67.22 {\scriptsize(6.04)} & 70.01 {\scriptsize(5.92)} \\
\bottomrule
\end{tabular*}
\tablenote{
Means (sample standard deviations) over three seeds. Energy and force units are meV\,atom$^{-1}$ and meV\,\AA$^{-1}$. HPX rows report the common learning rate and, when different, the rate selected by \supptabref{SI-tab:hp-mechanism-grid}. Native SC replaces the symmetric contraction within ICTC while retaining the full-CG/fixed-TP parameterization, at $\eta=10^{-3}$. The first four errors are evaluated from the validation-selected checkpoint. The last column reports epoch 40.
}
\end{table}

Selected HPX rates are $10^{-3}$ for ethanol and $3\times10^{-3}$ for benzene and aspirin, giving test force RMSE $41.61\,(1.76)$, $9.10\,(2.58)$, and $61.53\,(7.67)$ meV\,\AA$^{-1}$. These controls establish learning-rate dependence for the full-CG/fixed-TP HPX parameterization.

\subsection{Trainable Parameter Counts}\label{SI-sec:training-parameter-counts}

\supptabref{SI-tab:training-parameter-counts} counts stored trainable parameters, excluding fixed CG tensors and fixed TP multipliers. Here full CG denotes the unreduced generalized Clebsch--Gordan coupling bank, and reduced CG denotes the reduced symmetric-tensor-product basis implemented by MACE~\cite{supp-refMACESoftware}. The implementation selects the full bank with \texttt{use\_reduced\_cg=False} and the reduced bank with \texttt{use\_reduced\_cg=True}.

In the nine-task comparison, MACE-cuEq, standard ICTC and HPX use full CG. MACE-cuEq and HPX have identical parameter counts. Standard ICTC also trains the additional TP multipliers, which HPX fixes at one. In the 300-epoch reference comparison and the 40-epoch mechanism grid, native MACE and standard ICTC use reduced CG. The HPX column gives full-CG counts for comparison. The 300-epoch reference comparison reports no HPX test results. Native MACE uses cuEq for the accuracy comparisons and e3nn for the mechanism grid. Eager and compiled standard ICTC have identical parameter counts.

The additional TP multipliers contribute 640 parameters in each of the three revised MD17 models and the water model and 1792 in each of the other five models in the nine-task comparison. The full-CG basis also changes the number of learned symmetric-contraction weights. Counts are checked against the archived model and checkpoint parameter shapes.

\begin{table}[H]
\centering
\caption{Trainable parameter counts for the training comparisons.}
\label{SI-tab:training-parameter-counts}
\small\setlength{\tabcolsep}{5pt}
\begin{tabular*}{\textwidth}{@{\extracolsep{\fill}}lrrr@{}}
\toprule
Dataset & Native MACE & Standard ICTC & HPX \\
\midrule
\multicolumn{4}{@{}l}{\textit{\supptabref{SI-tab:rmd17-main}: 300 epochs}} \\
Benzene & 146,048 & 146,688 & 146,304 \\
Ethanol & 155,008 & 155,648 & 155,392 \\
Aspirin & 155,008 & 155,648 & 155,392 \\
Water & 146,048 & 146,688 & 146,304 \\
\addlinespace[4pt]
\multicolumn{4}{@{}l}{\textit{Main-text Tables~\ref{tab:accuracy-test} and~\ref{tab:lr-pair}: nine tasks, full CG}} \\
Ethanol & 155,392 & 156,032 & 155,392 \\
Benzene & 146,304 & 146,944 & 146,304 \\
Aspirin & 155,392 & 156,032 & 155,392 \\
Water & 146,304 & 146,944 & 146,304 \\
MAL & 631,872 & 633,664 & 631,872 \\
STI & 588,224 & 590,016 & 588,224 \\
Buckyball & 588,224 & 590,016 & 588,224 \\
MgO & 588,224 & 590,016 & 588,224 \\
HEA & 719,168 & 720,960 & 719,168 \\
\addlinespace[4pt]
\multicolumn{4}{@{}l}{\textit{\supptabref{SI-tab:mechanism-lr-test}: 40-epoch grids}} \\
Ethanol & 155,008 & 155,648 & 155,392 \\
Benzene & 146,048 & 146,688 & 146,304 \\
Aspirin & 155,008 & 155,648 & 155,392 \\
\bottomrule
\end{tabular*}
\end{table}

\subsection{Independent-Test Accuracy and Optimization Controls}\label{SI-sec:relocated-training-results}

\label{SI-sec:relocated-results}

We compare native MACE, standard MACE-ICTC, and HPX on rMD17 and liquid water, assessing independent test accuracy and training convergence. Paired-initialization controls examine how parameterization affects optimization. In the 300-epoch reference comparison and the 40-epoch mechanism grid, standard MACE-ICTC retains reduced-CG couplings with trainable additional TP multipliers. In the mechanism grid, HPX retains full-CG couplings with these multipliers fixed at one. Parameter counts are given in \suppdiscussionref{SI-sec:training-parameter-counts}.

We first benchmark the models on rMD17 benzene, ethanol, and aspirin and a split drawn from the public Cheng liquid-water dataset. The runs use matched species handling, atomic reference energies, energy and force loss weights, channel scale, interaction depth, optimizer, gradient clipping, and three seeds. The 300-epoch budget is shared by all implementations. The training configuration, data splits, and table statistics are given in \suppdiscussionref{SI-sec:rmd17-water-protocol}.

\begin{table}[H]
\centering
\caption{Independent test force RMSE (meV\,\AA$^{-1}$) on rMD17 and liquid water.}
\label{SI-tab:rmd17-main}
\small\setlength{\tabcolsep}{3pt}
\begin{tabular*}{\textwidth}{@{\extracolsep{\fill}}llrrrr@{}}
\toprule
& & \multicolumn{3}{c}{rMD17} & Liquid water \\\cmidrule(lr){3-5}\cmidrule(l){6-6}
Comparison & Model & Benzene & Ethanol & Aspirin & Cheng split \\
\midrule
Reference & MACE-cuEq & 12.86 (1.18) & 30.53 (1.31) & 48.05 (1.11) & 68.84 (3.26) \\
 & MACE-ICTC & \textbf{3.43} (0.44) & \textbf{15.40} (0.91) & \textbf{26.98} (0.59) & \textbf{62.16} (0.68) \\
\bottomrule
\end{tabular*}
\tablenote{
Values are three-seed means with sample standard deviations in parentheses. Lower means are bold.
}
\end{table}

Standard MACE-ICTC has lower test force mean absolute error (MAE) and root-mean-square error (RMSE) than native MACE-cuEq on all four systems, averaged over three seeds. Energy errors are also lower on the three molecules. Force RMSEs are shown in \supptabref{SI-tab:rmd17-main}, and complete test metrics are given in \suppdiscussionref{SI-sec:rmd17-water-protocol}. For water, force RMSE falls from 68.84 to 62.16 meV\,\AA$^{-1}$, while energy RMSE rises from 3.39 to 6.67 meV\,atom$^{-1}$.

\begin{figure}[!htbp]
\centering
\includegraphics[width=0.98\textwidth]{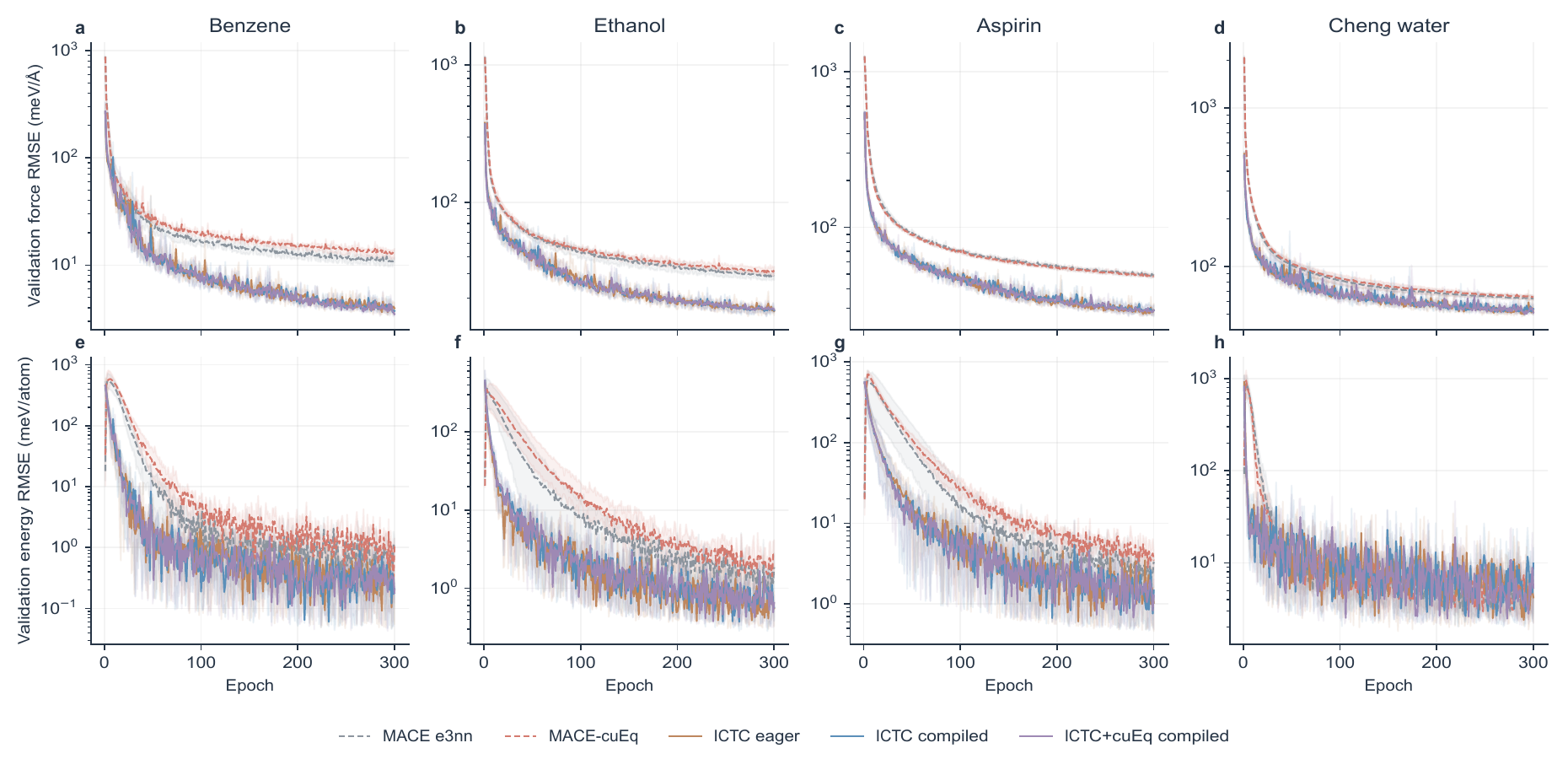}
\caption{Validation force and energy RMSE over 300 epochs. Curves are three-seed means. Bands span the minimum and maximum across seeds. Dashed curves denote native MACE and solid curves denote ICTC variants. All modes process all 1000 training structures per epoch. Panels \textbf{a}--\textbf{h} are arranged by row.}
\label{SI-fig:md17-training-convergence}
\end{figure}

To compare training convergence, we monitor validation force RMSE across the 300 training epochs (\suppfigref{SI-fig:md17-training-convergence}). Compiled bridge-U ICTC reaches the same-seed native MACE e3nn minimum validation force RMSE in 52--94 epochs on average, compared with 296--298 epochs for native MACE, giving a native-to-ICTC epoch ratio of $3.16$--$5.73$ (\supptabref{SI-tab:appendix-training-speedup}).

To examine the source of the convergence difference, we compare paired native-MACE/standard-ICTC initial functions on revised MD17 ethanol, benzene, and aspirin, together with the archived full-CG HPX grid. Both grids cover three seeds, 40 epochs, and learning rates $\{10^{-4},3\times10^{-4},10^{-3},3\times10^{-3},10^{-2}\}$, with the same training data, sampling rule, loss, and AdamW optimizer. One learning rate per implementation and dataset is selected by the three-seed mean best validation force RMSE, followed by testing on 3000 separate test structures. Initialization protocols and parameter counts are given in \suppdiscussionref{SI-sec:mechanism-controls} and~\suppdiscussionref{SI-sec:training-parameter-counts}. The HPX grid is given in \suppdiscussionref{SI-sec:hp-training-validation}.

\begin{table}[H]
\centering
\caption{Common learning-rate grid: three-seed test force RMSE.}
\label{SI-tab:mechanism-lr-test}
\small\setlength{\tabcolsep}{4pt}
\begin{tabular*}{\textwidth}{@{\extracolsep{\fill}}llrrr@{}}
\toprule
Dataset & Model & $\eta=10^{-3}$ & $\eta_\star$ & $\eta=\eta_\star$ \\
\midrule
Ethanol & MACE & 64.37 {\footnotesize(5.89)} & $10^{-2}$ & 34.29 {\footnotesize(2.39)} \\
 & MACE-ICTC & 39.48 {\footnotesize(2.28)} & $10^{-3}$ & 39.48 {\footnotesize(2.28)} \\
 & HPX & 41.61 {\footnotesize(1.76)} & $10^{-3}$ & 41.61 {\footnotesize(1.76)} \\
\addlinespace[3pt]
Benzene & MACE & 26.76 {\footnotesize(2.80)} & $10^{-2}$ & 11.70 {\footnotesize(1.97)} \\
 & MACE-ICTC & 13.96 {\footnotesize(1.56)} & $3\!\times\!10^{-3}$ & 8.27 {\footnotesize(0.56)} \\
 & HPX & 13.43 {\footnotesize(0.77)} & $3\!\times\!10^{-3}$ & 9.10 {\footnotesize(2.58)} \\
\addlinespace[3pt]
Aspirin & MACE & 97.86 {\footnotesize(7.14)} & $10^{-2}$ & 54.07 {\footnotesize(0.35)} \\
 & MACE-ICTC & 64.05 {\footnotesize(0.81)} & $10^{-3}$ & 64.05 {\footnotesize(0.81)} \\
 & HPX & 65.23 {\footnotesize(2.46)} & $3\!\times\!10^{-3}$ & 61.53 {\footnotesize(7.67)} \\
\addlinespace[3pt]
\bottomrule
\end{tabular*}
\tablenote{
Values are means (sample standard deviations) in meV\,\AA$^{-1}$ over three seeds and 40 epochs, with 1000/1000/3000 training/validation/test structures per dataset. $\eta_\star$ minimizes the three-seed mean best validation force RMSE on the common five-point grid. Checkpoints are selected by validation force RMSE.
}
\end{table}

At the common learning rate $10^{-3}$, both ICTC implementations give lower test force RMSE on all three systems (\supptabref{SI-tab:mechanism-lr-test}). Selecting learning rates from the common grid changes the ordering: MACE reaches lower force error on ethanol and aspirin, while both ICTC implementations retain lower error on benzene. Learning-rate sensitivity therefore accounts for a substantial part of the fixed-recipe advantage, with the remaining accuracy trend depending on the system. The full HPX grid and nine native-contraction controls are reported in \supptabref{SI-tab:hp-mechanism-grid} and~\supptabref{SI-tab:hp-mechanism-test}.

To examine the local update of standard ICTC with bridge-U contraction (ICTC-B), we computed the Jacobian $J=\partial f_\theta(X)/\partial\theta$ of weighted energy and sampled force outputs at paired initialization. The empirical neural tangent kernel (NTK)~\cite{supp-ref51} is
\begin{equation}
K=JJ^\top.
\label{SI-eq:empirical-ntk-gram}
\end{equation}

The ICTC-B/MACE trace ratios range from $43.85$ to $46.45$ for ethanol, benzene and aspirin. After fitting a scalar multiplier, relative kernel residuals are $0.038$--$0.096$, while positive-spectrum condition-number ratios at a relative threshold of $10^{-8}$ are $1.05$--$1.11$. The dominant difference is thus the kernel scale. After one AdamW step at $10^{-3}$, weighted outputs change about $7\times$ as much in ICTC-B as in MACE, while parameter-step norms differ by only about $1$--$3\%$ (\supptabref{SI-tab:mechanism-ntk} and~\supptabref{SI-tab:mechanism-conditioning}).

The parameter-block decomposition locates this rescaling in the interaction and readout layers. Both readout blocks contribute $64\times$ the native trace, whereas the two product-contraction blocks retain the same trace. This agrees with the conversion of normalized MACE weights into effective channel matrices in ICTC: it preserves the initial function while changing derivatives with respect to stored parameters. Replacing bridge-U by native MACE contraction inside ICTC preserves the initialization kernels and first-step updates to numerical precision. At $10^{-3}$, the native-contraction control also retains lower test force errors than native MACE on all three systems (\supptabref{SI-tab:mechanism-all-test}). These measurements link the choice of parameterization to the initial output change under a shared training schedule.

\subsection{Complete Execution-Mode Comparison on rMD17 and Water}\label{SI-sec:rmd17-water-protocol}

\supptabref{SI-tab:rmd17-main} reports three-seed mean test force RMSE in meV\,\AA$^{-1}$, with sample standard deviations in parentheses. The checkpoint is selected by the lowest full-validation force RMSE within 300 epochs. The reference block compares MACE-cuEq with standard MACE-ICTC through compiled bridge-U contraction. Bold marks the lower mean for each system. Complete test metrics are given in \supptabref{SI-tab:legacy-rerun-test}. HPX results on the same four systems under the nine-task protocol are given in \supptabref{SI-tab:lr1e3-test} and main-text Table~\ref{tab:accuracy-test}.

These experiments cover benzene, ethanol, and aspirin from revised MD17~\cite{supp-refrMD17}, and the Cheng liquid-water dataset~\cite{supp-refChengWater}.

The water split contains 1000 training, 300 validation, and 293 test structures from the 1593-frame source. The Cheng water folder in the companion Zenodo deposit contains the split indices in \texttt{split\_indices.npz} and unit-conversion metadata in \texttt{metadata.json}. Eager and compiled results are separate training runs. At their force-selected checkpoints, the compiled water runs give test energy RMSEs of $3.15$, $1.71$, and $15.16$ meV\,atom$^{-1}$ for seeds 20260616--20260618. The last seed accounts for most of the reported energy-error spread.

\begin{figure}[!htbp]
\centering
\includegraphics[width=0.98\textwidth]{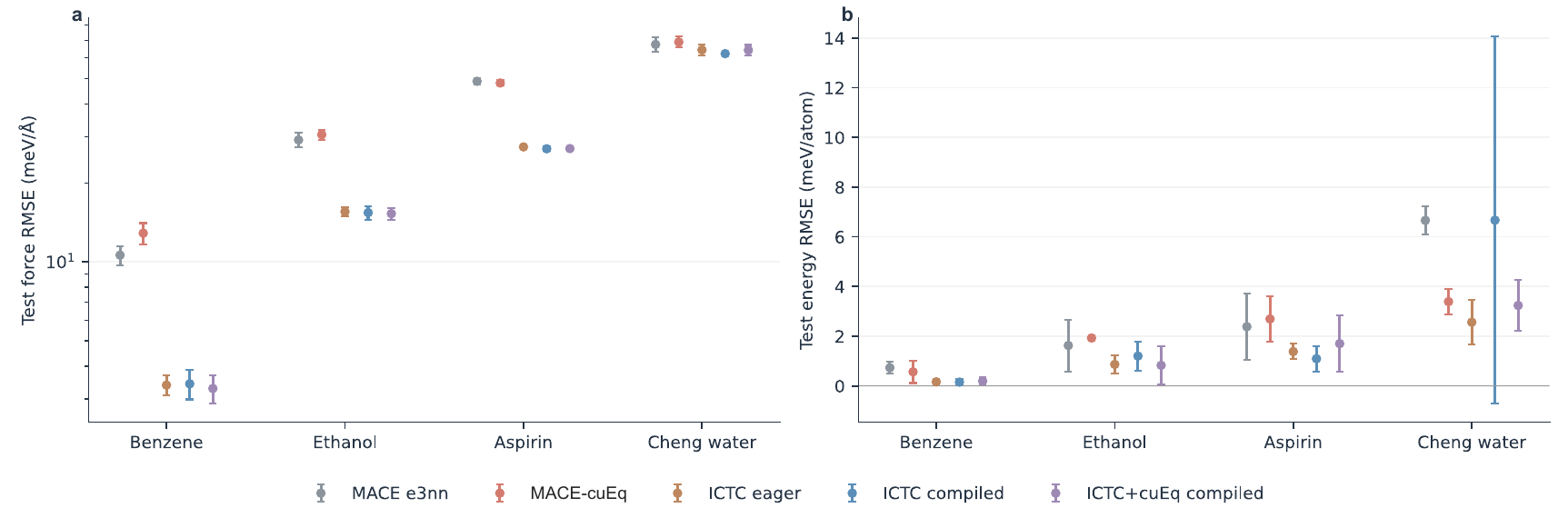}
\caption{Independent test force and energy RMSE for the five execution modes. Both metrics are evaluated from the same checkpoint selected by validation force RMSE within 300 training epochs. Points and error bars show three-seed means and sample standard deviations.}
\label{SI-fig:md17-training-best-rmse}
\end{figure}

The following test-accuracy summary and convergence-rate table report the 300-epoch rMD17/water experiment. MACE e3nn and MACE-cuEq are the native-MACE baselines. ICTC eager and compiled share bridge-U contraction. The latter runs in compiled mode. ICTC+cuEq compiled evaluates cuEq contraction within ICTC. The 40-epoch paired-initialization mechanism controls are reported separately below.

\begin{table}[H]
\centering
\scriptsize
\setlength{\tabcolsep}{3pt}

\caption{Independent test RMSE for the five execution modes after 300-epoch training. $F_{\mathrm{test}}$ and $E_{\mathrm{test}}$ denote force RMSE in meV\,\AA$^{-1}$ and energy RMSE in meV\,atom$^{-1}$. Both metrics are evaluated from the checkpoint selected by validation force RMSE.}
\label{SI-tab:appendix-md17-training-summary}
\begin{tabularx}{\textwidth}{@{}>{\raggedright\arraybackslash}p{0.20\textwidth}C{0.10\textwidth}C{0.155\textwidth}C{0.155\textwidth}C{0.155\textwidth}C{0.155\textwidth}@{}}
\toprule
\multicolumn{1}{c}{Mode} & Metric & Benzene & Ethanol & Aspirin & Water \\
\midrule
MACE e3nn & $F_{\mathrm{test}}$ & 10.61 (0.89) & 29.15 (1.86) & 48.79 (1.21) & 67.42 (4.39) \\
 & $E_{\mathrm{test}}$ & 0.733 (0.245) & 1.627 (1.038) & 2.385 (1.324) & 6.663 (0.575) \\
\addlinespace[0.2em]
MACE-cuEq & $F_{\mathrm{test}}$ & 12.86 (1.18) & 30.53 (1.31) & 48.05 (1.11) & 68.84 (3.26) \\
 & $E_{\mathrm{test}}$ & 0.567 (0.450) & 1.929 (0.093) & 2.695 (0.928) & 3.393 (0.499) \\
\addlinespace[0.2em]
ICTC eager & $F_{\mathrm{test}}$ & 3.39 (0.30) & 15.53 (0.64) & 27.42 (0.48) & 64.24 (2.94) \\
 & $E_{\mathrm{test}}$ & 0.163 (0.100) & 0.869 (0.378) & 1.384 (0.314) & 2.564 (0.897) \\
\addlinespace[0.2em]
ICTC compiled & $F_{\mathrm{test}}$ & 3.43 (0.44) & 15.40 (0.91) & 26.98 (0.59) & 62.16 (0.68) \\
 & $E_{\mathrm{test}}$ & 0.154 (0.120) & 1.203 (0.586) & 1.096 (0.514) & 6.670 (7.384) \\
\addlinespace[0.2em]
ICTC+cuEq compiled & $F_{\mathrm{test}}$ & 3.29 (0.41) & 15.26 (0.79) & 27.02 (0.35) & 64.11 (2.98) \\
 & $E_{\mathrm{test}}$ & 0.196 (0.139) & 0.830 (0.785) & 1.701 (1.140) & 3.239 (1.026) \\
\addlinespace[0.2em]
\bottomrule
\end{tabularx}
\tablenote{
Entries are means (sample standard deviations) over three seeds.
}
\end{table}

\supptabref{SI-tab:appendix-training-speedup} compares compiled bridge-U ICTC with native MACE e3nn. For each seed, the ICTC epoch is its first completed epoch reaching that seed's minimum native-MACE validation force RMSE over 300 epochs. The native epoch is the first epoch attaining that minimum. The table reports three-seed means and their ratio.

\begin{table}[H]
\centering
\scriptsize
\setlength{\tabcolsep}{5pt}

\caption{Validation-set convergence under the fixed training recipe. ICTC runs compiled bridge-U. MACE runs on e3nn. Epochs count completed training passes, starting at one. The ratio divides the mean native best epoch by the mean ICTC threshold-reaching epoch.}
\label{SI-tab:appendix-training-speedup}
\begin{tabular}{lccc}
\toprule
Dataset & ICTC epoch to threshold & MACE reference epoch & Epoch ratio \\
\midrule
Benzene & $52.0$ & $298.0$ & $5.73\times$ \\
Ethanol & $76.3$ & $296.3$ & $3.88\times$ \\
Aspirin & $73.3$ & $297.3$ & $4.05\times$ \\
Cheng water & $94.3$ & $298.0$ & $3.16\times$ \\
\bottomrule
\end{tabular}
\end{table}

\begin{table}[H]
\centering
\scriptsize
\setlength{\tabcolsep}{6pt}

\caption{Basis-equivalence controls on RTX 4090D: energy and force correspondence before and after conversion.}
\label{SI-tab:appendix-basis-equivalence-controls}
\begin{tabularx}{\textwidth}{@{}>{\raggedright\arraybackslash}p{0.34\textwidth}Y@{}}
\toprule
Control & Result \\
\midrule
angular\_basis=ictc versus e3nn & Energy bit-identical. Force residuals at $10^{-8}$--$10^{-17}$ scale in the recorded comparison. \\
Random MACE $\rightarrow$ ICTC bridge-U & $\Delta E=1.8\times10^{-12}$ eV. $\Delta F=1.1\times10^{-16}$ eV~\AA$^{-1}$. \\
Random MACE $\rightarrow$ ICTC native-MACE & $\Delta E=1.8\times10^{-12}$ eV. $\Delta F=1.1\times10^{-16}$ eV~\AA$^{-1}$. \\
\bottomrule
\end{tabularx}
\end{table}

The 300-epoch models have 64 channels, hidden angular degree 1, edge angular degree 2, two interaction layers, correlation order 2, and a 64-channel readout. The radial basis has eight Bessel functions, a sixth-order cutoff polynomial, and a 4.5\,\AA{} cutoff. Training runs in FP32 with batch size 16, energy/force MSE weights of $1:100$, and AdamW with AMSGrad, weight decay $5\times10^{-7}$, and gradient clipping at norm 10. The initial learning rate is $10^{-3}$ and is multiplied by $0.9993$ after each epoch. Run-specific commands and model logs are retained in the data archive.

\begin{figure}[!htbp]\centering\includegraphics[width=0.98\textwidth]{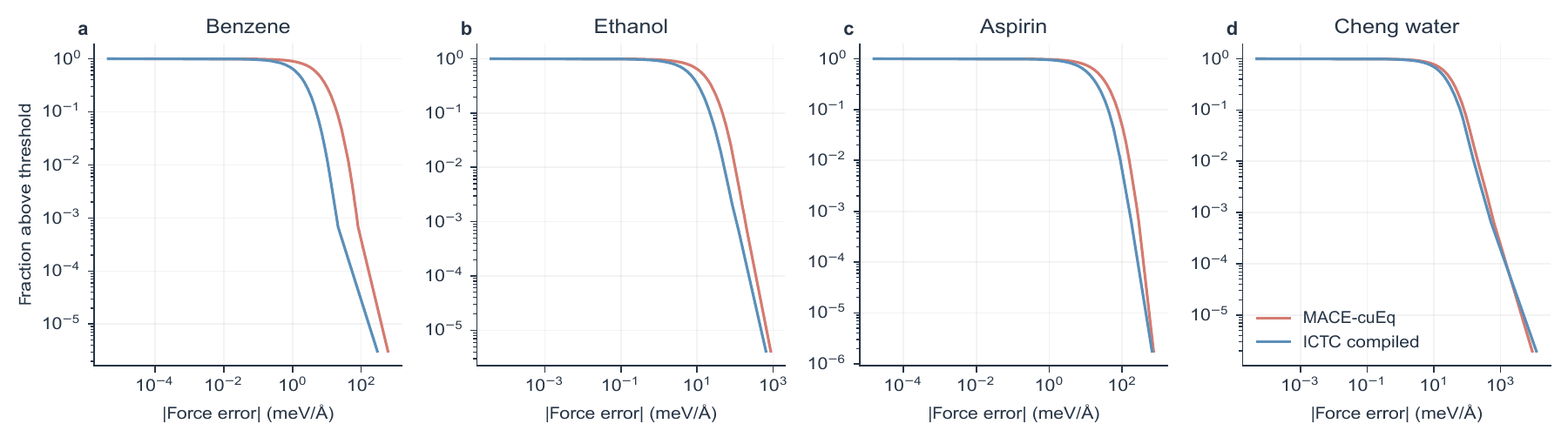}\caption{Test force-error tails for native MACE-cuEq and compiled bridge-U ICTC. Curves pool three seeds. Each seed model predicts forces for every test structure. Lower curves indicate fewer force components above the error threshold. Panels \textbf{a}--\textbf{d} are arranged by row.}\label{SI-fig:legacy-rerun-tail}\end{figure}

The 300-epoch comparison covers seeds 20260616--20260618. Each molecular dataset contains 1000/1000/3000 training/validation/test structures. Water contains 1000/300/293. All execution modes process the full training set, including the final partial batch. Average-neighbor normalization is fixed to 8 for the molecules and 34 for water in both implementations. Native MACE is configured with \texttt{compute\_avg\_num\_neighbors=False}. Benzene and aspirin run on A100. Ethanol and water run on RTX 4090D. The checkpoint minimizing validation force RMSE is evaluated on the full validation set before independent testing. Energy MAE and RMSE are computed from per-atom errors over structures. Force MAE and RMSE pool all Cartesian components. \supptabref{SI-tab:legacy-rerun-test} reports all five modes. Raw predictions are retained for the error distributions in \suppfigref{SI-fig:legacy-rerun-tail}.

\begin{table}[H]
\centering\small
\setlength{\tabcolsep}{3pt}
\caption{Independent test errors for all five execution modes. Each run is evaluated at its minimum-validation-force-RMSE checkpoint.}
\label{SI-tab:legacy-rerun-test}
\begin{tabular*}{\textwidth}{@{\extracolsep{\fill}}llrrrr@{}}
\toprule
& & \multicolumn{2}{c}{Energy (meV\,atom$^{-1}$)} & \multicolumn{2}{c}{Force (meV\,\AA$^{-1}$)} \\
\cmidrule(lr){3-4}\cmidrule(l){5-6}
Dataset & Mode & MAE & RMSE & MAE & RMSE \\
\midrule
Benzene & MACE e3nn & 0.72 (0.25) & 0.73 (0.25) & 7.32 (0.64) & 10.61 (0.89) \\
 & MACE-cuEq & 0.55 (0.46) & 0.57 (0.45) & 8.65 (0.68) & 12.86 (1.18) \\
 & ICTC eager & 0.16 (0.10) & 0.16 (0.10) & 2.22 (0.14) & 3.39 (0.30) \\
 & ICTC compiled & 0.15 (0.13) & 0.15 (0.12) & 2.23 (0.22) & 3.43 (0.44) \\
 & ICTC+cuEq compiled & 0.19 (0.14) & 0.20 (0.14) & 2.16 (0.22) & 3.29 (0.41) \\
\addlinespace[3pt]
Ethanol & MACE e3nn & 1.44 (1.08) & 1.63 (1.04) & 20.44 (1.24) & 29.15 (1.86) \\
 & MACE-cuEq & 1.73 (0.08) & 1.93 (0.09) & 21.23 (0.83) & 30.53 (1.31) \\
 & ICTC eager & 0.81 (0.39) & 0.87 (0.38) & 10.11 (0.33) & 15.53 (0.64) \\
 & ICTC compiled & 1.16 (0.60) & 1.20 (0.59) & 10.03 (0.45) & 15.40 (0.91) \\
 & ICTC+cuEq compiled & 0.76 (0.82) & 0.83 (0.78) & 9.98 (0.36) & 15.26 (0.79) \\
\addlinespace[3pt]
Aspirin & MACE e3nn & 2.13 (1.37) & 2.38 (1.32) & 34.26 (0.84) & 48.79 (1.21) \\
 & MACE-cuEq & 2.47 (1.00) & 2.70 (0.93) & 33.73 (0.91) & 48.05 (1.11) \\
 & ICTC eager & 1.30 (0.33) & 1.38 (0.31) & 18.65 (0.30) & 27.42 (0.48) \\
 & ICTC compiled & 1.00 (0.54) & 1.10 (0.51) & 18.42 (0.41) & 26.98 (0.59) \\
 & ICTC+cuEq compiled & 1.62 (1.18) & 1.70 (1.14) & 18.46 (0.39) & 27.02 (0.35) \\
\addlinespace[3pt]
Cheng water & MACE e3nn & 6.26 (0.63) & 6.66 (0.58) & 37.51 (0.97) & 67.42 (4.39) \\
 & MACE-cuEq & 2.80 (0.71) & 3.39 (0.50) & 37.97 (0.80) & 68.84 (3.26) \\
 & ICTC eager & 2.00 (0.96) & 2.56 (0.90) & 28.23 (0.51) & 64.24 (2.94) \\
 & ICTC compiled & 6.26 (7.66) & 6.67 (7.38) & 28.37 (0.45) & 62.16 (0.68) \\
 & ICTC+cuEq compiled & 2.70 (1.11) & 3.24 (1.03) & 28.13 (0.43) & 64.11 (2.98) \\
\addlinespace[3pt]
\bottomrule\end{tabular*}\tablenote{
Values are three-seed means (sample standard deviations). Energy errors are per atom and force errors pool Cartesian components.
}
\end{table}

\subsection{Paired-Initialization Mechanism Controls}\label{SI-sec:mechanism-controls}

\paragraph{Training and model selection.}
Each revised MD17 system has 1000 training, 1000 validation, and 3000 disjoint test structures. The seeds are 20260922, 20260923, and 20260924. The models have 64 channels, hidden angular degree 1, edge angular degree 2, two interactions, correlation order 2, a 64-channel readout, eight Bessel functions, a sixth-order cutoff polynomial, and a 4.5\,\AA{} cutoff. Atomic reference energies, residual-energy scaling, and average neighbor counts are obtained from the training set. Both models predict residual energies, with the same train-derived atomic reference contribution subtracted from labels in float64 before casting. Each native model is initialized in float64 and converted to ICTC before both are cast to float32. The largest paired initialization discrepancies across the 27 diagnostic batches are $5.6\times10^{-17}$ eV in residual energy and $1.4\times10^{-17}$ eV\,\AA$^{-1}$ in force.

All runs are eager, with batch size 16, AdamW with AMSGrad, zero weight decay, gradient clipping at norm 10, and energy/force mean-squared-error loss weights of $1:100$. The learning rate is multiplied by $0.9993$ after each epoch. The two models follow the same sample order within each seed and epoch. Training lasts 40 epochs with no EMA or SWA. The five learning rates yield 90 runs. Native-MACE contraction inside ICTC adds nine runs at $10^{-3}$. All 99 runs completed. Ethanol ran on RTX 4090D. Benzene and aspirin ran on A100.

\supptabref{SI-tab:mechanism-grid} reports the full validation grid. For each dataset and model, the learning rate minimizes the three-seed mean of the best validation force RMSE. The same validation metric selects each checkpoint. \supptabref{SI-tab:mechanism-all-test} reports energy and force errors from that checkpoint, together with the final-checkpoint force RMSE. Energy errors are per atom. Force errors average Cartesian components over the test set.

\begin{table}[H]
\centering
\caption{Validation force RMSE across the common learning-rate grid.}
\label{SI-tab:mechanism-grid}
\small\setlength{\tabcolsep}{4pt}
\begin{tabular*}{\textwidth}{@{\extracolsep{\fill}}lrrr@{}}
\toprule
Dataset & Learning rate & MACE & MACE-ICTC \\
\midrule
Ethanol & $10^{-4}$ & 244.26 {\footnotesize(17.98)} & 69.96 {\footnotesize(5.22)} \\
 & $3\!\times\!10^{-4}$ & 110.77 {\footnotesize(10.89)} & 50.05 {\footnotesize(4.06)} \\
 & $10^{-3}$ & 64.04 {\footnotesize(5.84)} & 39.16 {\footnotesize(1.93)} \\
 & $3\!\times\!10^{-3}$ & 44.20 {\footnotesize(2.40)} & 45.66 {\footnotesize(3.51)} \\
 & $10^{-2}$ & 34.47 {\footnotesize(2.60)} & 60.33 {\footnotesize(8.73)} \\
\addlinespace[3pt]
Benzene & $10^{-4}$ & 127.06 {\footnotesize(12.39)} & 40.37 {\footnotesize(2.58)} \\
 & $3\!\times\!10^{-4}$ & 58.06 {\footnotesize(3.62)} & 28.79 {\footnotesize(4.44)} \\
 & $10^{-3}$ & 26.58 {\footnotesize(3.17)} & 13.97 {\footnotesize(1.56)} \\
 & $3\!\times\!10^{-3}$ & 17.65 {\footnotesize(2.08)} & 8.51 {\footnotesize(0.66)} \\
 & $10^{-2}$ & 11.83 {\footnotesize(1.92)} & 11.05 {\footnotesize(1.91)} \\
\addlinespace[3pt]
Aspirin & $10^{-4}$ & 391.36 {\footnotesize(38.06)} & 114.05 {\footnotesize(8.15)} \\
 & $3\!\times\!10^{-4}$ & 161.89 {\footnotesize(14.74)} & 80.71 {\footnotesize(4.56)} \\
 & $10^{-3}$ & 97.47 {\footnotesize(7.66)} & 64.02 {\footnotesize(1.14)} \\
 & $3\!\times\!10^{-3}$ & 71.23 {\footnotesize(6.32)} & 65.22 {\footnotesize(4.34)} \\
 & $10^{-2}$ & 54.21 {\footnotesize(0.99)} & 79.19 {\footnotesize(4.12)} \\
\addlinespace[3pt]
\bottomrule
\end{tabular*}
\tablenote{
Mean (sample standard deviation) of the best validation force RMSE from each seed, in meV\,\AA$^{-1}$. All 90 grid runs completed 40 epochs.
}
\end{table}

\begin{table}[H]
\centering
\caption{Independent test metrics and last-checkpoint force errors for the mechanism controls.}
\label{SI-tab:mechanism-all-test}
\footnotesize\setlength{\tabcolsep}{3pt}
\begin{tabular*}{\textwidth}{@{\extracolsep{\fill}}lrrrrrr@{}}
\toprule
Model & $\eta$ & $E$ MAE & $E$ RMSE & $F$ MAE & $F$ RMSE & $F_{\rm last}$ RMSE \\
\midrule
\multicolumn{7}{l}{\textit{Ethanol}} \\
ICTC-B & $10^{-3}$ & 8.56 {\footnotesize(2.28)} & 8.65 {\footnotesize(2.26)} & 28.35 {\footnotesize(1.54)} & 39.48 {\footnotesize(2.28)} & 42.72 {\footnotesize(7.40)} \\
ICTC-N & $10^{-3}$ & 9.77 {\footnotesize(2.11)} & 9.85 {\footnotesize(2.12)} & 31.34 {\footnotesize(3.09)} & 42.64 {\footnotesize(3.02)} & 44.88 {\footnotesize(3.77)} \\
MACE & $10^{-3}$ & 65.14 {\footnotesize(32.85)} & 65.22 {\footnotesize(32.82)} & 46.71 {\footnotesize(4.07)} & 64.37 {\footnotesize(5.89)} & 64.37 {\footnotesize(5.89)} \\
MACE & $10^{-2}$ & 11.42 {\footnotesize(4.46)} & 11.47 {\footnotesize(4.44)} & 24.56 {\footnotesize(1.42)} & 34.29 {\footnotesize(2.39)} & 37.21 {\footnotesize(3.26)} \\
\multicolumn{7}{l}{\textit{Benzene}} \\
ICTC-B & $10^{-3}$ & 1.95 {\footnotesize(0.69)} & 1.96 {\footnotesize(0.68)} & 9.74 {\footnotesize(0.92)} & 13.96 {\footnotesize(1.56)} & 14.12 {\footnotesize(1.51)} \\
ICTC-B & $3\!\times\!10^{-3}$ & 0.75 {\footnotesize(0.59)} & 0.76 {\footnotesize(0.58)} & 5.89 {\footnotesize(0.40)} & 8.27 {\footnotesize(0.56)} & 9.56 {\footnotesize(0.61)} \\
ICTC-N & $10^{-3}$ & 1.89 {\footnotesize(0.80)} & 1.90 {\footnotesize(0.80)} & 9.72 {\footnotesize(0.85)} & 14.01 {\footnotesize(1.16)} & 14.01 {\footnotesize(1.16)} \\
MACE & $10^{-3}$ & 22.56 {\footnotesize(15.87)} & 22.57 {\footnotesize(15.86)} & 18.83 {\footnotesize(2.29)} & 26.76 {\footnotesize(2.80)} & 27.09 {\footnotesize(2.98)} \\
MACE & $10^{-2}$ & 2.86 {\footnotesize(1.38)} & 2.87 {\footnotesize(1.38)} & 8.45 {\footnotesize(1.60)} & 11.70 {\footnotesize(1.97)} & 15.46 {\footnotesize(5.64)} \\
\multicolumn{7}{l}{\textit{Aspirin}} \\
ICTC-B & $10^{-3}$ & 9.45 {\footnotesize(3.36)} & 9.57 {\footnotesize(3.31)} & 46.31 {\footnotesize(0.74)} & 64.05 {\footnotesize(0.81)} & 68.03 {\footnotesize(6.19)} \\
ICTC-N & $10^{-3}$ & 8.69 {\footnotesize(3.70)} & 8.83 {\footnotesize(3.65)} & 45.60 {\footnotesize(2.12)} & 64.21 {\footnotesize(2.43)} & 69.10 {\footnotesize(5.17)} \\
MACE & $10^{-3}$ & 114.32 {\footnotesize(34.21)} & 114.35 {\footnotesize(34.20)} & 70.53 {\footnotesize(5.20)} & 97.86 {\footnotesize(7.14)} & 98.12 {\footnotesize(7.50)} \\
MACE & $10^{-2}$ & 10.43 {\footnotesize(4.46)} & 10.52 {\footnotesize(4.42)} & 38.31 {\footnotesize(0.24)} & 54.07 {\footnotesize(0.35)} & 54.07 {\footnotesize(0.35)} \\
\bottomrule
\end{tabular*}
\tablenote{
ICTC-B performs bridge-U contraction. ICTC-N evaluates native MACE contraction within ICTC. The first four error columns report validation-selected checkpoint results. The last column reports epoch-40 checkpoint results. Energies are in meV\,atom$^{-1}$ and forces in meV\,\AA$^{-1}$. Values are means (sample standard deviations) over three seeds.
}
\end{table}

\paragraph{Kernel and actual-update measurements.}
For each seed, three fixed batches of two training structures supply two per-atom energies and 24 sampled force components. The diagnostic output vector is
\[
f_\theta=\left(\left\{\sqrt{w_E/2}\,E_s/N_s\right\}_{s=1}^{2},
\left\{\sqrt{w_F/24}\,F_k\right\}_{k=1}^{24}\right),\qquad w_E=1,\quad w_F=100.
\]

Here $E_s$ is the total residual energy of structure $s$, after subtracting the common atomic reference contribution. The Jacobian of the diagnostic vector gives the $26\times26$ Gram matrix in \suppeqref{SI-eq:empirical-ntk-gram}. Each batch compares native MACE, converted ICTC with bridge-U, converted ICTC with native MACE contraction, and default-initialized ICTC, giving 108 spectra in float64. Kernel ratios and residuals are first averaged within each seed. The tables report three-seed means and sample standard deviations.

The trace $\mathrm{tr}(K)=\|J\|_F^2$ measures the aggregate squared sensitivity of the diagnostic outputs to the stored parameters. For a small parameter update $\Delta\theta$, the first-order change is $\Delta f\simeq J\Delta\theta$. Its magnitude depends on the direction and size of the update. We measured $f_{\theta+\Delta\theta}-f_\theta$ directly after the first AdamW step at $10^{-4}$, $10^{-3}$ and $10^{-2}$, starting from the same initial state at each learning rate. The optimizer used the full energy-and-force loss on the two structures. We report the norm of the change in the sampled diagnostic vector at $10^{-3}$ in \supptabref{SI-tab:mechanism-ntk}. The experiment records contain the full spectra, results at all three learning rates and the linearized changes $J\Delta\theta$.

\begin{table}[H]
\centering
\caption{Initialization kernels and actual first-step updates.}
\label{SI-tab:mechanism-ntk}
\small\setlength{\tabcolsep}{4pt}
\begin{tabular*}{\textwidth}{@{\extracolsep{\fill}}llrrrr@{}}
\toprule
Dataset & Model & $\mathrm{tr}(K)$ ratio & $r_K$ & $\|\Delta f\|$ ratio & $\|\Delta\theta\|$ ratio \\
\midrule
Ethanol & ICTC-B & 43.85 {\footnotesize(0.74)} & 0.056 {\footnotesize(0.018)} & 7.15 {\footnotesize(0.18)} & 1.0117 {\footnotesize(0.0005)} \\
 & ICTC-N & 43.85 {\footnotesize(0.74)} & 0.056 {\footnotesize(0.018)} & 7.15 {\footnotesize(0.18)} & 1.0117 {\footnotesize(0.0005)} \\
 & ICTC-D & 24.42 {\footnotesize(5.27)} & 0.341 {\footnotesize(0.051)} & 5.29 {\footnotesize(0.68)} & 1.0076 {\footnotesize(0.0018)} \\
\addlinespace[3pt]
Benzene & ICTC-B & 46.45 {\footnotesize(0.56)} & 0.038 {\footnotesize(0.006)} & 7.04 {\footnotesize(0.11)} & 1.0290 {\footnotesize(0.0045)} \\
 & ICTC-N & 46.45 {\footnotesize(0.56)} & 0.038 {\footnotesize(0.006)} & 7.04 {\footnotesize(0.11)} & 1.0290 {\footnotesize(0.0045)} \\
 & ICTC-D & 24.04 {\footnotesize(6.59)} & 0.187 {\footnotesize(0.095)} & 4.94 {\footnotesize(0.80)} & 1.0160 {\footnotesize(0.0091)} \\
\addlinespace[3pt]
Aspirin & ICTC-B & 44.87 {\footnotesize(0.70)} & 0.096 {\footnotesize(0.022)} & 7.35 {\footnotesize(0.10)} & 1.0314 {\footnotesize(0.0015)} \\
 & ICTC-N & 44.87 {\footnotesize(0.70)} & 0.096 {\footnotesize(0.022)} & 7.35 {\footnotesize(0.10)} & 1.0314 {\footnotesize(0.0015)} \\
 & ICTC-D & 23.63 {\footnotesize(7.85)} & 0.370 {\footnotesize(0.054)} & 5.38 {\footnotesize(1.15)} & 1.0170 {\footnotesize(0.0064)} \\
\addlinespace[3pt]
\bottomrule
\end{tabular*}
\tablenote{
Each quantity is averaged over three batches within each seed, then reported as the mean (sample standard deviation) across three seeds. Trace and step sizes are ratios to native MACE. $r_K=\min_a\|K_I-aK_M\|_F/\|K_I\|_F$. $\Delta f$ is the actual weighted-output change after the first AdamW step at $10^{-3}$. $\Delta\theta$ is the parameter change. ICTC-D starts from default initialization. B/N start from paired initial functions.
}
\end{table}

\begin{table}[H]
\centering
\caption{Positive-spectrum condition-number ratios at paired initialization.}
\label{SI-tab:mechanism-conditioning}
\small\setlength{\tabcolsep}{4pt}
\begin{tabular*}{\textwidth}{@{\extracolsep{\fill}}lrrrr@{}}
\toprule
Dataset & $10^{-6}$ & $10^{-8}$ & $10^{-10}$ & $10^{-12}$ \\
\midrule
Ethanol & 1.08 {\footnotesize(0.07)} & 1.08 {\footnotesize(0.09)} & 1.08 {\footnotesize(0.09)} & 1.08 {\footnotesize(0.09)} \\
Benzene & 1.10 {\footnotesize(0.03)} & 1.11 {\footnotesize(0.04)} & 1.12 {\footnotesize(0.04)} & 1.12 {\footnotesize(0.04)} \\
Aspirin & 1.05 {\footnotesize(0.03)} & 1.05 {\footnotesize(0.04)} & 1.05 {\footnotesize(0.04)} & 1.05 {\footnotesize(0.04)} \\
\bottomrule
\end{tabular*}
\tablenote{
Column headings give the relative threshold $\tau$. Retain eigenvalues $\lambda>\max(\tau\lambda_{\max},10^{-14})$. Values are ICTC-B/MACE ratios, averaged over three batches per seed and reported as three-seed means (sample standard deviations).
}
\end{table}

\paragraph{Parameter-block origin of the scale change.}
Writing $J=[J_1,\ldots,J_B]$ over disjoint parameter blocks gives $\mathrm{tr}(K)=\sum_b\|J_b\|_F^2$. The ICTC/MACE trace ratios for the first interaction block are $55.37$, $57.92$, and $57.53$ on ethanol, benzene, and aspirin. The second-block ratios are $86.49$, $79.25$, and $92.93$. Both readout ratios are $64$, both product-block ratios are $1$, and embedding ratios are $3$, $2$, and $3$ on ethanol, benzene, and aspirin. These blockwise values follow the converter's weight conventions. For example, replacing a normalized stored matrix $W$ by the effective matrix $A=W/\sqrt{m}$ preserves the layer function while giving $J_A=\sqrt{m}J_W$ and $K_A=mK_W$. The readout has $m=64$. Interaction blocks also include radial-network rescaling and additional ICTC path weights and biases initialized during conversion.

The bridge-U and native-contraction variants have the same initialization kernels and actual first-step responses to numerical precision. Their 40-epoch force errors are close on benzene and aspirin, with a larger separation on ethanol (\supptabref{SI-tab:mechanism-all-test}). On ethanol, benzene, and aspirin, default ICTC initialization gives trace ratios of $24.42$, $24.04$, and $23.63$ and scalar-fit residuals of $0.341$, $0.187$, and $0.370$. Initialization therefore changes both the starting function and kernel shape, while the paired-function controls isolate the update-scale change associated with the parameterization.

\supplementarysection{Supplementary Discussion}{2}{Foundation-Model Fine-Tuning}

\subsection{Fine-Tuning on LiPS-25}\label{SI-sec:lips-finetuning}

\paragraph{LiPS-25 models and data.}
We fine-tune the official MACE-OMat-0 medium~\cite{supp-refOMat24,supp-refMACESoftware} and MACE-MH-1 checkpoints on LiPS-25~\cite{supp-refLiPS25}, with the authors' complete training/validation/test split with $10{,}018/1{,}251/1{,}256$ configurations. The data are available at \url{https://github.com/nfragapane/lips-25}. Models retain all $89$ pretrained species, with Li, P, and S active in this dataset. MH-1~\cite{supp-refMaceMH} selects its \texttt{omat\_pbe} head. OMat-0 has $9{,}063{,}204$ parameters and MH-1 has $6{,}439{,}878$. Both have a $6$\,\AA{} cutoff, two interactions, and correlation order three. Reciprocal periodic graphs include every neighbor inside the physical cutoff and retain integer image shifts. The source splits are retained without structure filtering.

Atomic reference energies start from the pretrained checkpoint. A fixed minimum-norm residual correction for Li, P, and S is fitted to $512$ training configurations selected with seed $20261118$, from the composition fractions and per-atom pretrained energy residuals. Each model's correction is shared by HPX and cuEq and held fixed throughout training. The same seed determines the saved epoch permutations. Each epoch visits the complete training split. Minibatches obey a $32{,}768$-atom budget and directed-edge budgets of $512{,}000$ for OMat-0 and $256{,}000$ for MH-1. Both backends follow the identical saved plans.

\paragraph{Optimization and final tests.}
All active radial, linear, contraction, and readout parameters remain trainable. The objective is mean-squared per-atom energy error plus $10\times$ mean-squared force-component error. AdamW is configured with zero weight decay, with fused and foreach updates disabled. The learning rate is $3\times10^{-5}$ for the first eleven epochs. The recorded epoch-based cosine schedule then reaches $3\times10^{-7}$ at epoch $200$. All four runs complete $200$ epochs. Full-validation weighted energy/force MSE selects the checkpoint, which is tested on all $1{,}256$ held-out configurations. The HPX and cuEq OMat-0 runs select epoch $200$. The HPX and cuEq MH-1 runs select epoch $116$. Model, optimizer, random-generator state, and the saved minibatch plans are preserved across restarts. \supptabref{SI-tab:lips-test} reports the selected-checkpoint results.

\begin{table}[!htbp]
\centering\small
\caption{Complete LiPS-25 tests after $200$ fine-tuning epochs. Energies are in meV\,atom$^{-1}$ and forces in meV\,\AA$^{-1}$. The best epoch is selected by the full validation set. OMat-0 HPX uses the live radial-table implementation R-H. The cuEq control and MH-1 runs retain their recorded implementations in \supptabref{SI-tab:lips-runtime-map}.}
\label{SI-tab:lips-test}
\setlength{\tabcolsep}{3pt}
\begin{tabular*}{\textwidth}{@{\extracolsep{\fill}}llrrrrr@{}}
\toprule
Model & Backend & Best epoch & E MAE & E RMSE & F MAE & F RMSE \\
\midrule
OMat-0 & HPX & 200 & 19.657382 & 47.451968 & 72.127081 & 132.095043 \\
 & cuEq & 200 & 19.657349 & 47.451961 & 72.127083 & 132.095049 \\
MH-1 & HPX & 116 & 12.754711 & 20.077933 & 59.394497 & 114.073191 \\
 & cuEq & 116 & 13.082505 & 20.574055 & 60.180876 & 117.262254 \\
\bottomrule
\end{tabular*}
\end{table}

\paragraph{Training, timing and export versions.}
\supptabref{SI-tab:lips-runtime-map} identifies the training runs, timing measurements and numerical checks. For LiPS-25, the OMat-0 test errors come from R-H (HPX) and T-O (cuEq). The MH-1 test errors come from T-H (HPX) and T-C (cuEq). MH-1 training and timing used different HPX development builds. The radial tables start at $0.5$\,\AA{} for training on LiPS-25 (T-H) and SPICE2 (T-S) and at $0.05$\,\AA{} for timing and gradient checks (R-G). The Zenodo deposit includes the public release, MACE-ICTC-HPX v0.1.0, and scripts that specify these settings. The R-G and R-H environments use PyTorch 2.7.1+cu128, e3nn 0.5.9, MACE 0.3.16 and cuEquivariance/\texttt{cuequivariance\_torch} 0.10.0.

\begin{table}[!htbp]
\centering\small
\caption{Sources of the fine-tuning results. Archive keys identify the runs used for test errors, throughput measurements and numerical checks. The Zenodo archive lists the development builds for these runs.}
\label{SI-tab:lips-runtime-map}
\setlength{\tabcolsep}{3pt}
\begin{tabularx}{\textwidth}{@{}>{\raggedright\arraybackslash}p{4.2cm}>{\raggedright\arraybackslash}p{1.5cm}>{\raggedright\arraybackslash}X@{}}
\toprule
Result & Archive key & Runtime / radial evaluation \\
\midrule
Archived OMat-0 HPX training and MD equilibration & T-O & Half-bond forward. Direct radial network \\
OMat-0 HPX training, final test and $500$ ps MD checkpoint & R-H & Public \texttt{OMatTrainHP}. Live occupied quintic table \\
OMat-0 cuEq training & T-O & Native full-CG conversion. Direct radial network \\
LiPS-25 MH-1 HPX training & T-H & Live occupied quintic table \\
LiPS-25 MH-1 cuEq training & T-C & Native full-CG conversion. Direct radial network \\
SPICE2 MH-1 training and test & T-S & Full HPX radial tables and direct cuEq radial network \\
Short MH-1 validation runs and earlier replay & R-F & Public training adapters and native cuEq \\
MH-1 timing and SPICE2 derivative checks & R-G & Live radial tables and native cuEq \\
OMat-0 paired timing run & R-H & Live radial tables and native cuEq \\
\bottomrule
\end{tabularx}
\end{table}

The validation-selected R-H OMat-0 and T-H MH-1 models were exported as native MACE checkpoints. For each model, HPX and cuEq used the same export for the $500$ ps production trajectories.

\begin{figure}[!htbp]
\centering
\includegraphics{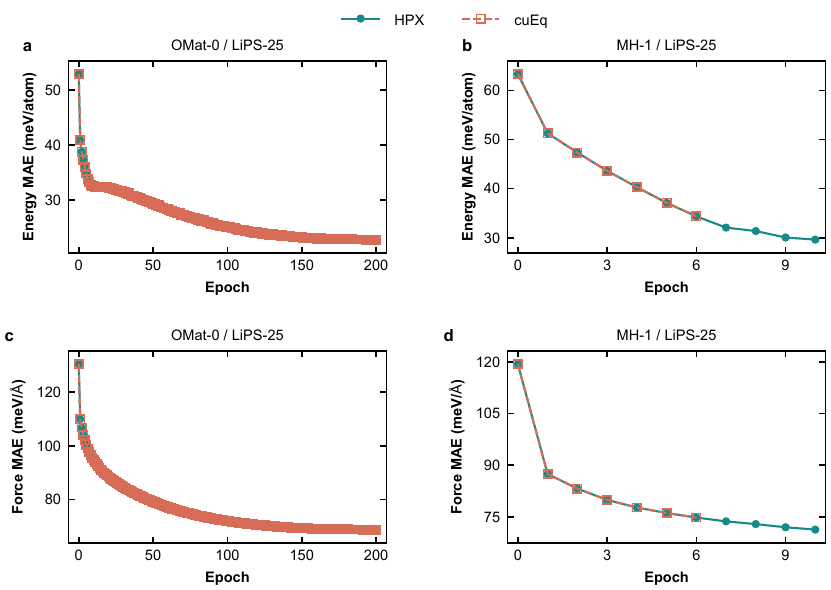}
\caption{Paired LiPS-25 validation curves. \textbf{a},\textbf{b}, Energy MAE. \textbf{c},\textbf{d}, Force MAE. Columns show OMat-0 and MH-1, and every point covers all $1{,}251$ validation configurations. OMat-0 compares $200$ HPX radial-table epochs at R-H with the $200$-epoch cuEq control T-O. The short MH-1 runs use R-F, with HPX reaching epoch $10$ and cuEq epoch $6$. Within each pair, both backends share pretrained starting weights, atomic reference energies, minibatch plans and optimization settings. Solid circles and dashed open squares identify HPX and cuEq. Epoch $0$ is the pretrained starting model. Across all $201$ OMat-0 evaluations, the HPX and cuEq energy and force MAEs differ by at most $3.7\times10^{-6}$ and $1.3\times10^{-6}$ relative to cuEq. The selected-checkpoint tests are reported in \supptabref{SI-tab:lips-test}.}
\label{SI-fig:lips-latest-training}
\end{figure}

\paragraph{Paired training curves.}
\suppfigref{SI-fig:lips-latest-training} compares the complete $200$-epoch OMat-0 HPX radial-table run R-H with its retained T-O cuEq control. It also includes the recorded short MH-1 runs at R-F. Each model pair starts from the same official pretrained weights with shared epoch plans, fixed atomic reference energies and optimization settings, retaining all $89$ element banks and original heads. Every point evaluates all $1{,}251$ validation configurations. Both OMat-0 runs select epoch $200$.

\paragraph{Matched complete-step throughput.}

Timing runs start from the same official pretrained weights and each task's fixed training-derived reference energies. Within each case, both backends run on the same physical A100 and receive identical host-resident samples. Timing includes fresh host batching, GPU transfer, current device topology, energies and forces, the mixed second backward and AdamW. Dataset preloading, model setup, compilation, prewarming, state restoration, validation and checkpoint writing are outside the timed region. Throughput divides the total measured configurations by the total training-step time. Mean step time divides that same duration by the number of measured steps. Allocated peaks are read from PyTorch counters. Process peaks are measured by $10$ ms NVML sampling, taking the maximum timed peak across trials.

For OMat-0, the common host cache contains all $10{,}018$ training configurations, and each pass follows all $42$ minibatches of the saved first-epoch plan. One pass contains $425{,}581$ atoms and $21{,}231{,}212$ directed edges. Both backends execute all $42$ minibatches, including AdamW updates, during prewarming. Before each measured pass, the initial weights are restored and the allocated AdamW moments and step counters are zeroed. The warmed CUDA caching allocator is retained throughout measurement. Each fresh process measures three complete passes in seven synchronized groups of six steps per pass. The order HPX-A, cuEq-A, cuEq-B, HPX-B gives two fresh processes and six measured passes per backend, totaling $252$ steps and $60{,}108$ configurations. Fresh host copies, collation and graph preparation follow the same pipeline inside each timed step.

The retained MH-1 comparisons each take the first $30$ consecutive minibatches of their saved epoch-one plans. All $30$ are executed during prewarming. Initial weights are restored, prepared model/graph state is rebuilt, and AdamW is reinitialized before six synchronized groups of five complete steps. Two fresh processes per backend reverse execution order in the second trial, giving $60$ timed steps per backend.

The OMat-0 training and timing runs follow the public \texttt{OMatTrainHP} schedule with live radial tables, projected radial messages, bounded packed element-dependent linear maps and joint mixed adjoints. They process $65{,}536$ half bonds per edge chunk and cache message weights during each forward pass. Periodic displacements are computed in FP64 before conversion to FP32 for feature evaluation. Immutable per-structure host half-bond topology is validated during preparation and collated inside each timed step, which builds the current device CSR. The MH-1 timing runs follow \texttt{FoundationTrainHP} defaults, which fuse the first and mixed pullbacks for density normalization. Radial linear layers apply the same FP64 weights separately to values, slopes and curvatures. Both adapters rebuild differentiable radial coefficients on each forward pass and evaluate occupied cells on a $384$-interval grid. OMat-0 explicitly sets $r_{\min}=0.5$\,\AA{}, and the retained MH-1 timing runs use $0.05$\,\AA{}. The complete OMat-0 training and measured steps follow the table path. A $64$\,MiB cache retains fixed radial-basis values and derivatives. Full configuration dictionaries are saved with the measurements.

\begin{table}[!htbp]
\centering\small
\caption{Matched complete training steps on one $40$\,GB A100 GPU per case. OMat-0 uses R-H and MH-1 uses R-G. Step times are means over all measured steps. Allocated peaks are read from PyTorch counters, and process peaks are sampled through NVML over timed calls. Memory is GiB.}
\label{SI-tab:lips-performance}
\setlength{\tabcolsep}{3pt}
\begin{tabular*}{\textwidth}{@{\extracolsep{\fill}}lllrrrr@{}}
\toprule
Dataset & Model & Backend & Mean ms/step & Frames/s & Allocated peak & Process peak \\
\midrule
LiPS-25 & OMat-0 & HPX & \HPXFineOMatLiPSHPXMeanMS & \HPXFineOMatLiPSHPXRate & \HPXFineOMatLiPSHPXAllocated & \HPXFineOMatLiPSHPXProcess \\
 &  & cuEq & \HPXFineOMatLiPSCuEqMeanMS & \HPXFineOMatLiPSCuEqRate & \HPXFineOMatLiPSCuEqAllocated & \HPXFineOMatLiPSCuEqProcess \\
LiPS-25 & MH-1 & HPX & \HPXFineMHOneLiPSHPXMeanMS & \HPXFineMHOneLiPSHPXRate & \HPXFineMHOneLiPSHPXAllocated & \HPXFineMHOneLiPSHPXProcess \\
 &  & cuEq & \HPXFineMHOneLiPSCuEqMeanMS & \HPXFineMHOneLiPSCuEqRate & \HPXFineMHOneLiPSCuEqAllocated & \HPXFineMHOneLiPSCuEqProcess \\
SPICE2 & MH-1 & HPX & \HPXFineMHOneSPICEHPXMeanMS & \HPXFineMHOneSPICEHPXRate & \HPXFineMHOneSPICEHPXAllocated & \HPXFineMHOneSPICEHPXProcess \\
 &  & cuEq & \HPXFineMHOneSPICECuEqMeanMS & \HPXFineMHOneSPICECuEqRate & \HPXFineMHOneSPICECuEqAllocated & \HPXFineMHOneSPICECuEqProcess \\
\bottomrule
\end{tabular*}
\end{table}

The LiPS-25 OMat-0 and MH-1 configuration-throughput ratios are $\HPXFineOMatLiPSSpeedup$ and $\HPXFineMHOneLiPSSpeedup$, with $\HPXFineOMatLiPSSaved\%$ and $\HPXFineMHOneLiPSSaved\%$ lower timed process memory. SPICE2/MH-1 gives $\HPXFineMHOneSPICESpeedup\times$ the configuration throughput and $\HPXFineMHOneSPICESaved\%$ lower process memory. All run with native FP32 weights and features, FP64 energy accumulation including ZBL, and dynamic execution without CUDA Graph, TF32, AMP or BF16 compensation. cuEq retains the checkpoint's actual full CG banks, unchanged optimized kernels, native batched force evaluation without strain/stress, and FP64 receiver accumulation of ZBL edge energies. Raw records also retain reserved and full-process lifetime peaks, per-trial times, atom throughput, imported module paths and same-weight output differences. \supptabref{SI-tab:finetune-replay-precision} records the numerical comparisons for the retained R-G MH-1 timing runs.

\paragraph{OMat-0 numerical checks.}
At the original pretrained weights, forces, total energy and both parameter-gradient comparisons are within the native-order empirical scales in both timed HPX processes. The maximum interaction-energy errors are $4.39\times10^{-5}$ and $4.77\times10^{-5}$ eV per configuration, above the recorded scale of $3.43\times10^{-5}$ eV. At the selected epoch-$200$ checkpoint, force and parameter-gradient errors are within their scales, while the maximum total and interaction-energy errors of $7.13\times10^{-5}$ eV exceed their respective scales of $5.20\times10^{-5}$ and $3.66\times10^{-5}$ eV.

\begin{table}[!htbp]
\centering\footnotesize
\caption{HPX errors at the initial MH-1 weights used for the R-G timing runs. Errors $e$ are maximum absolute component differences from native FP64 on identical stored weights and coordinates. Each comparison scale $\tau$ is fixed from nine native FP32 edge orders as their largest reference discrepancy plus $2^{-24}\times$ the FP64 reference maximum. Force-only and full-loss parameter gradients are denoted $g_F$ and $g_{E,F}$.}
\label{SI-tab:finetune-replay-precision}
\setlength{\tabcolsep}{3pt}\renewcommand{\arraystretch}{1.12}
\begin{tabular*}{\textwidth}{@{\extracolsep{\fill}}llrrrrl@{}}
\toprule
Case & Quantity & $e$ & $\tau$ & $e/\tau$ & Relative $L^2$ & Within scale \\
\midrule
LiPS-25/MH-1 & $E$ & 1.788030e-04 & 9.718515e-05 & 1.840 & 3.301727e-07 & no \\
LiPS-25/MH-1 & $F$ & 1.544425e-05 & 1.606305e-05 & 0.961 & 1.001430e-06 & yes \\
LiPS-25/MH-1 & $g_{E,F}$ & 1.202743e-04 & 6.438737e-05 & 1.868 & 1.718304e-06 & no \\
LiPS-25/MH-1 & $E_{\rm int}$ & 1.788030e-04 & 8.228669e-05 & 2.173 & 5.875161e-07 & no \\
LiPS-25/MH-1 & $g_F$ & 1.077219e-04 & 6.552758e-05 & 1.644 & 1.590042e-06 & no \\
SPICE2/MH-1 & $E$ & 1.061280e-05 & 1.200725e-02 & 0.001 & 6.761091e-11 & yes \\
SPICE2/MH-1 & $F$ & 1.537939e-05 & 2.133832e-05 & 0.721 & 2.864265e-06 & yes \\
SPICE2/MH-1 & $g_{E,F}$ & 8.649208e-05 & 1.086879e-05 & 7.958 & 2.101831e-04 & no \\
SPICE2/MH-1 & $E_{\rm int}$ & 1.061280e-05 & 4.734929e-05 & 0.224 & 2.470872e-08 & yes \\
SPICE2/MH-1 & $g_F$ & 8.608454e-05 & 1.100296e-05 & 7.824 & 4.984704e-04 & no \\
\bottomrule
\end{tabular*}
\par\smallskip\begin{minipage}{\textwidth}\footnotesize
LiPS-25/MH-1 uses four configurations and $248$ atoms. SPICE2/MH-1 uses twelve configurations and $449$ atoms. Energy errors are in eV and force errors in eV/\AA{}. Here $E_{\rm int}=E-\sum_i E_0^{(Z_i,h)}$, where $E_0^{(Z_i,h)}$ is the fixed atomic reference for species $Z_i$ and selected head $h$ after the training-data adjustment. Scale--shift and ZBL contributions remain included. Gradient errors follow the stated per-atom energy/force objective and include all original checkpoint parameters. The relative residual is $\|u_{\rm HPX}-u_{64}\|_2/\max(\|u_{64}\|_2,10^{-30})$. In the companion Zenodo archive, \nolinkurl{rf-current-default/records/} contains the native FP64 and HPX vectors. The corresponding \nolinkurl{results/} files report the maximum errors for each native FP32 edge order.
\end{minipage}
\end{table}
\FloatBarrier

\subsection{MH-1 Continuation on SPICE2}\label{SI-sec:spice-finetuning}

\paragraph{Data and optimization.}
The molecular continuation experiment is carried out on SPICE 2.0.1~\cite{supp-refSPICE2}, available at \href{https://doi.org/10.5281/zenodo.10975225}{\nolinkurl{10.5281/zenodo.10975225}}. The companion Zenodo deposit provides the ordered molecule list, shard preparation scripts and preprocessing manifest. A molecule-group split with seed $20260815$ assigns $90/5/5\%$ of groups to training, validation and test. The fixed data preparation removes $11$ training configurations and one test configuration with a distinct-atom separation below $0.5$\,\AA{} in either source FP64 or model-input FP32 coordinates. The resulting splits contain $1{,}816{,}691$, $95{,}809$ and $95{,}614$ configurations. All remaining neighbors inside the physical $6$\,\AA{} cutoff are retained in reciprocal directed graphs. The recorded structure indices are shared by both backends.

The complete MH-1 checkpoint retains all $89$ element banks, all original heads and $6{,}439{,}878$ original model parameters. \texttt{spice\_wB97M} is active. Fixed atomic energy references for the $17$ training elements are fitted on $8192$ training configurations and shared by both runs. Total-energy targets and their reference offsets are kept in the same convention. The loss is mean-squared per-atom energy error plus $10\times$ mean-squared force-component error. AdamW is configured with a constant learning rate $3\times10^{-5}$ and weight decay $0.01$, with fused and foreach updates disabled. Shared saved plans limit each minibatch to $220{,}000$ directed edges and $12{,}222$ atoms. Each complete epoch contains $7010$ optimizer steps and visits every training configuration once.

\begin{figure}[!htbp]
\centering
\includegraphics{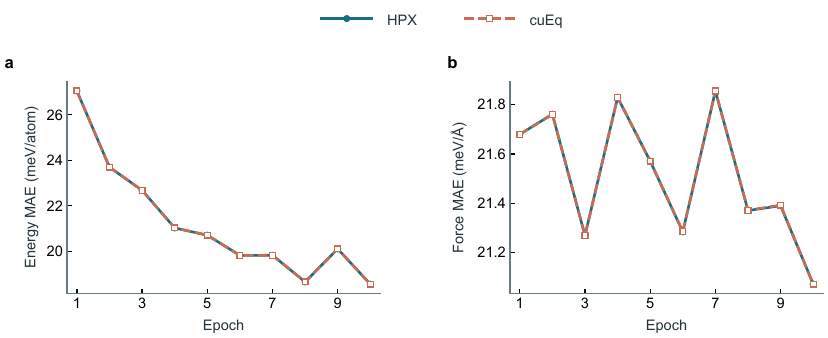}
\caption{Validation trajectories of the completed ten-epoch MH-1/SPICE2 continuations. \textbf{a}, Per-atom energy MAE. \textbf{b}, Force-component MAE. Every point covers all $95{,}809$ validation configurations. Both runs select epoch $9$ by their weighted validation energy/force MSE. The package timing measurement is specified separately in \supptabref{SI-tab:lips-performance}.}
\label{SI-fig:spice2-finetuning}
\end{figure}

Both runs complete ten epochs and $70{,}100$ updates. The first-epoch checkpoints are continued through epochs $2$--$10$ with their AdamW states and shared saved batch plans preserved. Every epoch evaluates all $95{,}809$ validation configurations. The weighted validation energy/force MSE selects epoch $9$ for both backends. \supptabref{SI-tab:spice2-test} gives the complete selected-checkpoint test results. \suppfigref{SI-fig:spice2-finetuning} shows the recorded validation trajectories.

\begin{table}[H]
\centering\small
\caption{MH-1 continuation on SPICE2 after ten epochs. Both validation-selected checkpoints are from epoch $9$. All $95{,}614$ test configurations are evaluated. Energy errors are in meV\,atom$^{-1}$ and force errors in meV\,\AA$^{-1}$.}
\label{SI-tab:spice2-test}
\setlength{\tabcolsep}{4pt}
\begin{tabular*}{\textwidth}{@{\extracolsep{\fill}}lrrrrr@{}}
\toprule
Backend & Selected epoch & E MAE & E RMSE & F MAE & F RMSE \\
\midrule
HPX & 9 & 20.455880 & 40.745640 & 21.386636 & 56.020471 \\
cuEq & 9 & 20.458832 & 40.746544 & 21.389306 & 56.020398 \\
\bottomrule
\end{tabular*}
\end{table}

\paragraph{Sources for training and timing.}
The T-S runs supply the validation curves and test errors in \suppfigref{SI-fig:spice2-finetuning} and \supptabref{SI-tab:spice2-test}. Across all $70{,}100$ updates, training took $7.14$ h for HPX and $16.58$ h for cuEq, including data loading, GPU transfer, differentiation and AdamW updates. These totals exclude setup, validation and checkpoint writing. The throughput ratio varied across epochs, reaching $1.57$ in epoch $10$.

The R-G timing runs used the same pretrained weights, atomic energy offsets and first $30$ minibatches of the saved SPICE2 epoch-$1$ plan. These batches comprise $7{,}490$ configurations, $268{,}330$ atoms and $6{,}580{,}738$ directed edges. After warming up all $30$ batches, we restored the initial weights and AdamW state. The two trials reversed the backend order on the same A100 (\supptabref{SI-tab:lips-performance}).

The R-G MH-1 adapter uses fused differentiable interpolation over occupied cells of a $384$-interval radial grid. It evaluates the radial network directly below $0.05$\,\AA{}. Separate FP64 linear maps propagate radial values, slopes and curvatures. Mixed pullbacks through density normalization are fused. Both backends differentiate with respect to the original MACE parameters.

\paragraph{Gradient differences at the pretrained weights.}
On the $12$-configuration SPICE2 probe, the maximum absolute error in the R-G full-loss gradient was $7.958\times$ the empirical FP32 scale, with a relative $L^2$ error of $2.10\times10^{-4}$. For the force-loss gradient, the maximum absolute error was $7.824\times$ its scale and the relative $L^2$ error was $4.98\times10^{-4}$ (\supptabref{SI-tab:finetune-replay-precision}).

To separate the effect of prediction errors from that of differentiation, let $y$ collect the predicted energies and forces and let $J$ be their Jacobian with respect to the original MACE parameters. We evaluated the loss derivative at the stored HPX predictions and applied the native FP64 Jacobian transpose, giving $g_* = J_{64}^{\mathsf T}\nabla_y L(y_{\rm HPX})$. With $g_{64}=J_{64}^{\mathsf T}\nabla_y L(y_{64})$, the gradient difference is
\[
g_{\rm HPX}-g_{64}=(g_*-g_{64})+(g_{\rm HPX}-g_*).
\]
For the full and force-only losses, the first term had maximum absolute components of $8.66\times10^{-5}$ and $8.65\times10^{-5}$. The corresponding maxima for the second term were $3.43\times10^{-7}$ and $5.17\times10^{-7}$. Thus, on this probe, the gradient differences arose predominantly from evaluating the loss derivative at slightly different predictions.

\paragraph{Trained-checkpoint derivatives and update replay.}\label{SI-sec:spice-trained-replay}
We evaluated the R-G timing implementation at the T-S checkpoints from epochs $1$, $5$ and $9$. Each checkpoint was tested on three groups of configurations. The first covered $14$ elements ($12$ configurations, $449$ atoms and $11{,}464$ directed edges). The other groups contained four large molecules ($408$ atoms and $13{,}712$ edges) and four molecules with high edge density ($348$ atoms and $14{,}330$ edges). Both backends retained all $89$ element banks and the original heads.

For both backends, total energies, interaction energies and forces fell within the empirical scales on all nine probes (\supptabref{SI-tab:spice-trained-replay}). For HPX, full-loss and force-loss gradients each exceeded their scale in six of nine comparisons. The maximum relative $L^2$ error was $5.835\times10^{-4}$ for the full-loss gradient and $1.69\times10^{-3}$ for the force-loss gradient. For cuEq, one full-loss gradient exceeded its scale by $0.1\%$. Applying the same decomposition to all nine HPX comparisons gave maximum ratios $\|g_{\rm HPX}-g_*\|_\infty/\tau$ of $0.00733$ for the full loss and $0.0209$ for the force-only loss. The Zenodo deposit includes the earlier R-F replay on the same states.

We then restored the T-S epoch-$9$ weights and AdamW moments for both backends. For cuEq, we applied the same concatenation and reshape operations to the parameter banks and their moments. The first eight minibatches of the saved epoch-$10$ plan comprised $2{,}093$ configurations, $72{,}556$ atoms and $1{,}756{,}716$ directed edges. Across the eight updates, the maximum relative loss difference was $1.084\times10^{-5}$. The largest absolute parameter difference was $1.878\times10^{-6}$, and the maximum relative $L^2$ difference between cumulative parameter updates was $5.748\times10^{-4}$.

\begin{table}[!htbp]
\centering\small
\caption{SPICE2 checks with the MH-1 implementation used for timing (R-G). Both backends start from the same T-S weights at epochs $1$, $5$ and $9$. Three probes per checkpoint give nine comparisons with native FP64 for each quantity. The three maxima are taken independently. The last column counts comparisons within the empirical scale $\tau$ defined in \supptabref{SI-tab:finetune-replay-precision}. Energies are in eV and forces in eV\,\AA$^{-1}$. Gradients cover all original model parameters.}
\label{SI-tab:spice-trained-replay}
\setlength{\tabcolsep}{4pt}\renewcommand{\arraystretch}{1.12}
\begin{tabular*}{\textwidth}{@{\extracolsep{\fill}}llrrrr@{}}
\toprule
Quantity & Backend & Max. abs. error & Max. rel. $L^2$ & Max. $e/\tau$ & Within scale (of 9) \\
\midrule
Total energy & HPX & $1.655\times10^{-5}$ & $2.267\times10^{-10}$ & 0.003615 & 9 \\
Total energy & cuEq & $8.050\times10^{-5}$ & $9.448\times10^{-10}$ & 0.01687 & 9 \\
Interaction energy & HPX & $1.655\times10^{-5}$ & $4.356\times10^{-8}$ & 0.3742 & 9 \\
Interaction energy & cuEq & $8.050\times10^{-5}$ & $1.921\times10^{-7}$ & 0.7953 & 9 \\
Forces & HPX & $1.600\times10^{-5}$ & $2.894\times10^{-6}$ & 0.9258 & 9 \\
Forces & cuEq & $2.299\times10^{-5}$ & $3.827\times10^{-6}$ & 0.9795 & 9 \\
Force-loss gradients & HPX & $8.881\times10^{-5}$ & $1.690\times10^{-3}$ & 2.686 & 3 \\
Force-loss gradients & cuEq & $1.275\times10^{-4}$ & $1.181\times10^{-3}$ & 0.9974 & 9 \\
Full-loss gradients & HPX & $8.888\times10^{-5}$ & $5.835\times10^{-4}$ & 2.7 & 3 \\
Full-loss gradients & cuEq & $1.280\times10^{-4}$ & $1.150\times10^{-3}$ & 1.001 & 8 \\
\bottomrule
\end{tabular*}
\end{table}

\subsection{Element-Count Dependence of Foundation-Model Training}\label{SI-sec:mh1-elements-8788}

The fixed-size element-count comparison starts from the official pretrained MACE-OMat-0 medium and MACE-MH-1 checkpoints with their original atomic reference energies. OMat-0 uses its \texttt{default} head and MH-1 its \texttt{omat\_pbe} head. The complete $89$-element parameter banks, all heads, and all $9{,}063{,}204$ OMat-0 and $6{,}439{,}878$ MH-1 original model parameters are retained. Active element counts are $K\in\{1,2,4,8,16,32,64,89\}$. Each checkpoint parameter bank is unchanged when $K$ changes. The two backends receive identical balanced assignments of the active elements to the same $8{,}788$-atom synthetic structure. The geometry is a jittered $13\times13\times13$ face-centered-cubic supercell with a $4.5$\,\AA{} conventional lattice constant and a $6$\,\AA{} physical cutoff. Two coordinate frames yield different reciprocal directed neighbor graphs and alternate between training steps.

Both models run through the public HPX training adapters with their default configurations. MH-1 fuses density normalization, residual addition and their first and mixed pullbacks. Its radial network applies separate FP64 value, slope and curvature linear maps with a shared promoted live weight. OMat-0 uses \texttt{OMatTrainHP} with $65{,}536$-edge chunks, cached message weights, joint mixed adjoints, batched species-dependent linear maps and projected radial messages. Both adapters rebuild live radial coefficients from the original trainable weights on each forward pass. They evaluate occupied cells on a $384$-interval grid with $r_{\min}=0.05$\,\AA{} and a $64$\,MiB cache for fixed radial-basis values and derivatives. cuEq evaluates each original checkpoint's CG banks through the official converter and unchanged cuEq kernels. Both backends form forces from edge-vector derivatives. Stored neural parameters and node features are FP32. Radial coefficient construction and scalar-energy accumulation, including ZBL, use FP64. Execution follows the common dynamic benchmark protocol.

The complete-step objective is squared per-atom energy plus $10\times$ mean squared force-component error against zero synthetic targets. AdamW is configured with learning rate $3\times10^{-5}$, zero weight decay, and disabled foreach/fused updates. For each model and $K$, two fresh-process trials run on the same physical A100 and reverse the HPX/cuEq execution order. Eight optimizer warmup steps precede restoring the original initial weights and constructing a fresh optimizer. Twenty synchronized steps per trial include host-to-device inputs, current device topology preparation, energy and force evaluation, force-loss mixed backward, and AdamW. Throughput is $N/t$, where $t$ is the median of all $40$ measured step times. NVML samples the process every $10$\,ms. The reported process peak is the maximum over setup, warmup, and measured calls in both trials. \supptabref{SI-tab:mh1-elements-8788} and~\supptabref{SI-tab:omat-elements-8788} report the complete fixed-size results. The maximum throughput ratio and maximum memory reduction are selected separately over $K$. For MH-1, the throughput maximum is at $K=2$ and the memory maximum at $K=4$. For OMat-0, they are at $K=1$ and $K=2$.

For each model and active element count, two $256$-atom configurations check energies, forces, force-only and full-loss gradients with respect to the original checkpoint parameters against native FP64 evaluation. The fixed comparison scale is the largest observed native-FP32 error over nine directed-edge orders, plus $2^{-24}\times$ the maximum absolute FP64 reference value. All OMat-0 observables are within this scale. MH-1 has two force-loss parameter-gradient observables above it, at $K=16$ and $K=89$. Their maximum absolute errors are $7.87\times10^{-6}$ and $6.07\times10^{-6}$, compared with scales of $5.53\times10^{-6}$ and $4.43\times10^{-6}$. Relative-$L^2$ residuals are $8.25\times10^{-7}$ and $1.06\times10^{-6}$. \supptabref{SI-tab:omat-elements-precision-detail} retains the complete numerical records.

\begin{table}[!htbp]
\centering\small
\caption{Complete energy-and-force training steps of the pretrained MACE-MH-1 checkpoint at $N=8{,}788$ atoms on one $40$\,GB A100 GPU. $K$ is the number of active elements, with all $89$ pretrained element banks and original heads retained. Process peaks include setup, warmup and measured steps.}
\label{SI-tab:mh1-elements-8788}
\setlength{\tabcolsep}{3pt}\renewcommand{\arraystretch}{1.12}
\begin{tabular*}{\textwidth}{@{\extracolsep{\fill}}rrrrrrrr@{}}
\toprule
$K$ & \multicolumn{2}{c}{Throughput (atoms/s)} & Throughput & \multicolumn{2}{c}{Process peak (GiB)} & Saved & Flags \\
 & HPX & cuEq & ratio & HPX & cuEq & (\%) & \\
\midrule
1 & 30,177.1 & 12,858.8 & 2.347 & 9.184 & 38.512 & 76.15 & 0 \\
2 & 30,098.7 & 12,776.8 & 2.356 & 9.148 & 38.512 & 76.25 & 0 \\
4 & 30,072.2 & 12,876.6 & 2.335 & 9.141 & 38.514 & 76.27 & 0 \\
8 & 29,180.3 & 12,875.5 & 2.266 & 9.188 & 38.512 & 76.14 & 0 \\
16 & 26,915.2 & 12,872.0 & 2.091 & 9.768 & 38.512 & 74.64 & 1 \\
32 & 24,721.8 & 12,841.0 & 1.925 & 11.822 & 38.512 & 69.30 & 0 \\
64 & 22,164.2 & 12,894.6 & 1.719 & 17.533 & 38.512 & 54.47 & 0 \\
89 & 20,615.0 & 12,908.1 & 1.597 & 21.652 & 38.514 & 43.78 & 1 \\
\bottomrule
\end{tabular*}
\par\smallskip
\begin{minipage}{\textwidth}\footnotesize
Flags count HPX observables in the two $256$-atom configurations above the fixed native-FP32-order comparison scale. The complete force-only and energy--force-loss parameter gradients are included.
\end{minipage}
\end{table}
\begin{table}[!htbp]
\centering\small
\caption{Complete energy-and-force training steps of the pretrained MACE-OMat-0 medium checkpoint at $N=8{,}788$ atoms on one $40$\,GB A100 GPU. $K$ is the number of active elements, with all $89$ pretrained element banks and original heads retained. Process peaks include setup, warmup and measured steps.}
\label{SI-tab:omat-elements-8788}
\setlength{\tabcolsep}{3pt}\renewcommand{\arraystretch}{1.12}
\begin{tabular*}{\textwidth}{@{\extracolsep{\fill}}rrrrrrrr@{}}
\toprule
$K$ & \multicolumn{2}{c}{Throughput (atoms/s)} & Throughput & \multicolumn{2}{c}{Process peak (GiB)} & Saved & Flags \\
 & HPX & cuEq & ratio & HPX & cuEq & (\%) & \\
\midrule
1 & 86,628.4 & 36,950.1 & 2.344 & 2.896 & 18.871 & 84.65 & 0 \\
2 & 66,437.2 & 36,642.8 & 1.813 & 2.859 & 18.871 & 84.85 & 0 \\
4 & 76,040.1 & 36,304.5 & 2.095 & 2.887 & 18.871 & 84.70 & 0 \\
8 & 76,766.0 & 36,916.1 & 2.079 & 2.971 & 18.869 & 84.26 & 0 \\
16 & 73,017.3 & 36,130.2 & 2.021 & 3.371 & 18.871 & 82.14 & 0 \\
32 & 66,402.7 & 36,439.6 & 1.822 & 4.049 & 18.871 & 78.54 & 0 \\
64 & 64,330.2 & 37,015.4 & 1.738 & 4.400 & 18.871 & 76.68 & 0 \\
89 & 62,647.8 & 36,716.1 & 1.706 & 4.654 & 18.871 & 75.34 & 0 \\
\bottomrule
\end{tabular*}
\par\smallskip
\begin{minipage}{\textwidth}\footnotesize
Flags count HPX observables in the two $256$-atom configurations above the fixed native-FP32-order comparison scale. The complete force-only and energy--force-loss parameter gradients are included.
\end{minipage}
\end{table}
\begin{table}[!htbp]
\centering\small
\caption{Pretrained-model training observables with default settings above the recorded native-order comparison scale in the element scan. Each configuration contains $256$ atoms. $g_F$ and $g_{E,F}$ are original-parameter gradients of force-only and combined losses. Errors $e$, scales $\tau$ and relative-$L^2$ residuals follow the native-FP64 reference and nine-order native-FP32 protocol.}
\label{SI-tab:omat-elements-precision-detail}
\setlength{\tabcolsep}{3pt}
\begin{tabular*}{\textwidth}{@{\extracolsep{\fill}}lrrlrrrr@{}}
\toprule
Model & $K$ & Configuration & Observable & $e$ & $\tau$ & $e/\tau$ & Relative $L^2$ \\
\midrule
mh1 & 16 & 1 & $g_F$ & 7.870416e-06 & 5.531437e-06 & 1.422852 & 8.251535e-07 \\
mh1 & 89 & 1 & $g_F$ & 6.072785e-06 & 4.433053e-06 & 1.369888 & 1.060858e-06 \\
\bottomrule
\end{tabular*}
\end{table}

\supplementarypart{D}{Distributed Execution and Molecular Dynamics}

\supplementarysection{Supplementary Methods}{7}{Distributed HPX Execution and LAMMPS Benchmarks}

\subsection{Distributed HPX Execution and Adjoint Communication}\label{SI-sec:distributed-hpx-algorithm}

\paragraph{Ownership and half-bond force assembly.}
For frozen distributed inference, the owned atom sets $\mathcal O_p$ form a disjoint partition of the physical atoms. Each rank imports a one-hop halo covering the model's physical cutoff and the neighbor-list skin, including the required periodic images. Node updates and atomic-energy readouts act on owned centers. Repeated exchanges between message layers carry dependencies across spatial domains. The global energy and force assembly are
\begin{equation}
E=\sum_p E_p,\qquad E_p=\sum_{i\in\mathcal O_p}E_i,\qquad
\mathbf F_i=-\sum_p\frac{\partial E_p}{\partial\mathbf R_i}.
\label{SI-eq:distributed-owned-energy}
\end{equation}

The half-bond kernels share local pair geometry between reciprocal directions and retain the derivatives at both endpoints. Ghost endpoint contributions return to the corresponding physical owner through the complete force topology.

\paragraph{Projection before boundary exchange.}
At layer $k$, stack all owner features in $\mathbf h_k$. The linear part $P_k$ of the node-wise projection is block diagonal over atoms and may depend on their species. A bias $\mathbf b_k$ includes any folded species-dependent constant. Let $\mathcal C^{\mathrm{in}}_{p,k}$ copy the input feature field to the local and ghost rows of rank $p$, and let $\mathcal C^{\mathrm{out}}_{p,k}$ perform the same row copy at the projected width. The local projection $P_{p,k}$ applies the same checkpoint matrix to every owner and ghost copy of an atom, and its local bias is $\mathcal C^{\mathrm{out}}_{p,k}\mathbf b_k$. Hence
\begin{equation}
P_{p,k}\mathcal C^{\mathrm{in}}_{p,k}
=\mathcal C^{\mathrm{out}}_{p,k}P_k,
\qquad
\widetilde{\mathbf z}_{p,k}
=\mathcal C^{\mathrm{out}}_{p,k}(P_k\mathbf h_k+\mathbf b_k).
\label{SI-eq:distributed-projection-commutation}
\end{equation}

The implementation computes $P_k\mathbf h_k+\mathbf b_k$ on owners and communicates this projected field. The local residual path retains the unprojected owner features. For an adjoint $\overline{\widetilde{\mathbf z}}_{p,k}$, the chain rule gives
\begin{equation}
\overline{\mathbf h}_k
=P_k^T\sum_p\left(\mathcal C^{\mathrm{out}}_{p,k}\right)^T
\overline{\widetilde{\mathbf z}}_{p,k}
+\overline{\mathbf h}^{\mathrm{local}}_k.
\label{SI-eq:distributed-communication-adjoint}
\end{equation}

The transpose copy sums the contributions of all ghost copies into their owners. This determines the execution order: projected forward exchange, local message evaluation, reverse adjoint exchange, and the owner's linear transpose. Layers are traversed in reverse order during force propagation.

\paragraph{Receiver arrays for owned atoms and complete force topology.}
Ordinary-model first messages, node states, and projected-message path workspaces store only owned receiver rows. The imported feature fields and their edge adjoints retain the ghost entries required by cross-domain messages. The receiver-storage contribution therefore scales with $|\mathcal O_p|$ rather than $|\mathcal O_p|+|\mathcal G_p|$, where $\mathcal G_p$ denotes the ghost rows. OMat evaluates moment contractions in chunks containing owned centers and retains outputs for the owned atoms. The final active chunk keeps its original GEMM dimensions and addition order. The full edge topology and ghost endpoint derivatives supply force assembly for both layouts.

\paragraph{Ordered sparse FP64 reverse communication.}
Each forward send list records the row sequence for the corresponding reverse packet. Reverse contributions are grouped by destination row while retaining the positions within that sequence. GPU work is parallel over distinct destination rows and feature components. For one scalar, its local value $g_0$ and packet contributions $a_1,\ldots,a_m$ follow
\begin{equation}
s_0=\operatorname{FP64}(g_0),\qquad
s_{j+1}=\operatorname{fl}_{64}(s_j+a_{j+1}),\qquad
g_{\mathrm{owner}}=\operatorname{fl}_{32}(s_m).
\label{SI-eq:distributed-ordered-sum}
\end{equation}

Here $\operatorname{fl}_b$ denotes rounding in the indicated precision, and the additions follow the original host packet order, including repeated periodic images and relay packets. An owner touched by one packet can complete the sum in FP64 registers and write its final FP32 value. Persistent FP64 partials are allocated only for ghost rows that relay packets onward and owners touched by several packets. If $S_p$ rows need these partials and the feature width is $q_k$, their logical storage is $8S_pq_k$ bytes. Integer index plans and packet staging buffers are stored separately. Completed communication scratch returns to the allocator for reuse between model stages while reusable index plans remain cached.

\paragraph{Lossless forward packet format.}
Two original FP32 bit patterns occupy each 64-bit MPI carrier word. For odd $q_k$, only the unused second slot of the final word is padded. Packing, transport, and unpacking perform no floating-point arithmetic on the carrier. For $n_{p,k}^{\mathrm{send}}$ transmitted rows, counting repeated relay entries, the forward feature payload is
\begin{equation}
B_{p,k}^{\mathrm{packed}}
=8n_{p,k}^{\mathrm{send}}\left\lceil\frac{q_k}{2}\right\rceil,
\qquad
B_{p,k}^{\mathrm{widened}}=8n_{p,k}^{\mathrm{send}}q_k
\quad\text{bytes}.
\label{SI-eq:distributed-forward-payload}
\end{equation}

These expressions count feature payloads, excluding MPI headers and index plans. Reverse packets and their partial sums remain FP64. The Kokkos interface packs and imports fields on the GPU and communicates through the LAMMPS host-staged MPI transport.

\paragraph{Dynamic execution and measured scope.}
Communication plans are checked against current send lists and ownership. Atom migration and topology changes invalidate stale plans, while compatible immutable model coefficients can be reused. Coordinates and cells remain live inputs. Energy reductions include ZBL in FP64. Neural fields remain FP32, with TF32, BF16 compensation, and CUDA Graph replay disabled. \suppmethodsref{SI-sec:distributed-lammps} reports the complete-step scaling and capacity measurements for this distributed execution algorithm.
\paragraph{Matched distributed-algorithm ablations.}
The C128 and OMat-0 systems each contain $512{,}000$ MgO atoms, and the MH-1 system contains $262{,}144$. The weights, initial positions and velocities, physical cutoff, skin, integration settings, half-bond kernels, and radial schedules are held fixed within each model. A0 constructs a depth-expanded halo. A1 adds owner-node evaluation, projection before exchange, and one-hop layer communication as a joint execution group, while retaining full receiver arrays and host packet processing. A2 compacts the receiver arrays. A3 adds GPU forward packet processing and ordered sparse FP64 reverse accumulation with the widened forward format. A4 enables lossless forward packing. MH-1 already processes chunks of owned atoms with full-node feature arrays and has no independently selectable A2 receiver compaction. Its measured stages are A0, A1, A3, and A4. An additional OMat-0 full-receiver control retains evaluation of chunks of owned atoms but pads receiver messages and states to the full local-plus-ghost row count. Runtime records identify the selected controls and actual receiver dimensions.

These interface ablations use the \texttt{speed} profile and $r_{\min}=0.5$\,\AA{}. Every eight-GPU stage is measured in two fresh processes with reversed stage order, full trajectory prewarming, exact restoration of initial positions, velocities and image counters, and three contiguous $10$-step timed blocks. Supplementary two-GPU controls compare A0 and A4 with two fresh processes and three $5$-step blocks with the same restore procedure. Times are medians of the two process-mean times. Full-process NVML monitoring includes initialization, prewarming, restoration, timing, and the final profiling block. Tables take the maximum for each card across both trials. Neural tensors are FP32, energy including ZBL accumulates in FP64, and execution is dynamic with TF32, AMP, BF16 compensation and CUDA Graph disabled.

A separate three-step block after timing records communication. PMPI wrappers count actual point-to-point send payloads and tag forward and reverse feature exchanges. The payload counts exclude collectives and protocol headers. GPU synchronization around feature-exchange callbacks is enabled only in this final block. The reported callback time is the largest rank-wise accumulated callback wall time per step, including packing, transport, imports, and associated preparation. For each model and GPU count, the first A4 trial supplies the common same-state force reference for both trials, with the per-component tolerance $32\epsilon_{32}\max(1,\lVert F_{\mathrm{A4}}\rVert_\infty)$. Supplementary Tables~\ref{SI-tab:interface-ablation-stages}--\ref{SI-tab:interface-ablation-precision} retain staged timings, peaks, payloads and force errors.

\begin{table}[H]
\centering\small
\setlength{\tabcolsep}{3pt}
\caption{Complete distributed-interface ablations at fixed system sizes: C128 and OMat-0 are each measured at 512,000 atoms. MH-1 is measured at 262,144. A1 adds owner/projection/layer-exchange scheduling, A2 compact receivers, A3 GPU packet scheduling and ordered FP64 reverse communication, and A4 lossless forward packing. MH-1 has no separately selectable A2 receiver layout. The completed two-GPU supplementary experiment compares A0 and A4.}
\label{SI-tab:interface-ablation-stages}
\label{SI-tab:interface-ablation-main}
\begin{tabular*}{\textwidth}{@{\extracolsep{\fill}}lrlrrrr@{}}
\toprule
Model & GPUs & Stage & ms/step & $10^6$ atom-steps/s & Max-card GiB & Rate/A0 \\
\midrule
C128 & 8 & A0 & 310.102 & 1.6511 & 8.066 & 1.000 \\
C128 & 8 & A1 & 601.435 & 0.8513 & 5.736 & 0.516 \\
C128 & 8 & A2 & 597.770 & 0.8565 & 4.604 & 0.519 \\
C128 & 8 & A3 & 300.099 & 1.7061 & 4.604 & 1.033 \\
C128 & 8 & A4 & 275.297 & 1.8598 & 4.604 & 1.126 \\
C128 & 2 & A0 & 1051.056 & 0.4871 & 24.436 & 1.000 \\
C128 & 2 & A4 & 925.510 & 0.5532 & 16.207 & 1.136 \\
OMat-0 & 8 & A0 & 440.714 & 1.1618 & 7.953 & 1.000 \\
OMat-0 & 8 & A1 & 663.762 & 0.7714 & 5.926 & 0.664 \\
OMat-0 & 8 & A2 & 656.514 & 0.7799 & 4.830 & 0.671 \\
OMat-0 & 8 & A3 & 370.179 & 1.3831 & 4.832 & 1.191 \\
OMat-0 & 8 & A4 & 345.356 & 1.4825 & 4.832 & 1.276 \\
OMat-0 & 2 & A0 & 1470.417 & 0.3482 & 23.867 & 1.000 \\
OMat-0 & 2 & A4 & 1167.372 & 0.4386 & 16.145 & 1.260 \\
MH-1 & 8 & A0 & 969.769 & 0.2703 & 10.555 & 1.000 \\
MH-1 & 8 & A1 & 711.579 & 0.3684 & 4.973 & 1.363 \\
MH-1 & 8 & A3 & 536.081 & 0.4890 & 4.973 & 1.809 \\
MH-1 & 8 & A4 & 521.050 & 0.5031 & 4.973 & 1.861 \\
MH-1 & 2 & A0 & 3027.730 & 0.0866 & 26.119 & 1.000 \\
MH-1 & 2 & A4 & 1845.002 & 0.1421 & 17.209 & 1.641 \\
\bottomrule
\end{tabular*}
\par\smallskip
\begin{minipage}{\textwidth}\footnotesize
For the eight-GPU A4 results, the largest per-GPU full-process NVML peak is reduced relative to A0 by $\HPXInterfaceCOneTwoEightSaved\%$ for C128, $\HPXInterfaceOMatSaved\%$ for OMat-0 and $\HPXInterfaceMHOneSaved\%$ for MH-1.
\end{minipage}
\end{table}

\begin{table}[H]
\centering\small
\setlength{\tabcolsep}{3pt}
\caption{Per-rank device NVML process peaks in GiB for the eight-GPU interface ablations. Each entry takes the larger lifetime peak over the two fresh processes.}
\label{SI-tab:interface-ablation-device-peaks}
\begin{tabular*}{\textwidth}{@{\extracolsep{\fill}}llrrrrrrrr@{}}
\toprule
Model & Stage & GPU 0 & GPU 1 & GPU 2 & GPU 3 & GPU 4 & GPU 5 & GPU 6 & GPU 7 \\
\midrule
C128 & A0 & 8.062 & 8.066 & 8.066 & 8.059 & 8.057 & 8.059 & 8.066 & 8.059 \\
C128 & A1 & 5.734 & 5.736 & 5.736 & 5.736 & 5.736 & 5.736 & 5.736 & 5.736 \\
C128 & A2 & 4.582 & 4.584 & 4.584 & 4.584 & 4.604 & 4.584 & 4.584 & 4.584 \\
C128 & A3 & 4.582 & 4.584 & 4.584 & 4.584 & 4.604 & 4.584 & 4.584 & 4.584 \\
C128 & A4 & 4.582 & 4.584 & 4.584 & 4.584 & 4.604 & 4.584 & 4.584 & 4.584 \\
OMat-0 & A0 & 7.770 & 7.777 & 7.777 & 7.777 & 7.762 & 7.953 & 7.770 & 7.777 \\
OMat-0 & A1 & 5.752 & 5.730 & 5.715 & 5.730 & 5.711 & 5.926 & 5.730 & 5.730 \\
OMat-0 & A2 & 4.637 & 4.830 & 4.791 & 4.824 & 4.707 & 4.803 & 4.824 & 4.822 \\
OMat-0 & A3 & 4.637 & 4.832 & 4.793 & 4.822 & 4.707 & 4.803 & 4.824 & 4.822 \\
OMat-0 & A4 & 4.639 & 4.832 & 4.791 & 4.822 & 4.707 & 4.803 & 4.824 & 4.822 \\
MH-1 & A0 & 10.455 & 10.555 & 10.338 & 10.455 & 10.514 & 10.459 & 10.457 & 10.338 \\
MH-1 & A1 & 4.971 & 4.891 & 4.949 & 4.969 & 4.971 & 4.953 & 4.953 & 4.973 \\
MH-1 & A3 & 4.971 & 4.891 & 4.949 & 4.969 & 4.971 & 4.953 & 4.953 & 4.973 \\
MH-1 & A4 & 4.971 & 4.891 & 4.949 & 4.969 & 4.971 & 4.953 & 4.953 & 4.973 \\
\bottomrule
\end{tabular*}
\end{table}

\begin{table}[H]
\centering\small
\setlength{\tabcolsep}{3pt}
\caption{Separate three-step communication profiles after formal timing. Payloads are summed actual point-to-point send bytes across ranks per step, excluding collectives and protocol headers. The exchange time is the maximum rank-wise sum of feature-exchange callback wall times per step, including GPU preparation and imports.}
\label{SI-tab:interface-ablation-communication}
\begin{tabular*}{\textwidth}{@{\extracolsep{\fill}}llrrrr@{}}
\toprule
Model & Stage & All sends (MiB) & Forward (MiB) & Reverse (MiB) & Exchange (ms) \\
\midrule
C128 & A0 & 25.921 & 0.000 & 0.000 & 0.000 \\
C128 & A1 & 1929.545 & 959.152 & 959.152 & 422.334 \\
C128 & A2 & 1929.545 & 959.152 & 959.152 & 423.202 \\
C128 & A3 & 1929.545 & 959.152 & 959.152 & 114.160 \\
C128 & A4 & 1449.969 & 479.576 & 959.152 & 87.741 \\
OMat-0 & A0 & 29.995 & 0.000 & 0.000 & 0.000 \\
OMat-0 & A1 & 1880.327 & 933.702 & 933.702 & 457.699 \\
OMat-0 & A2 & 1880.327 & 933.702 & 933.702 & 418.847 \\
OMat-0 & A3 & 1880.327 & 933.702 & 933.702 & 112.794 \\
OMat-0 & A4 & 1413.476 & 466.851 & 933.702 & 88.719 \\
MH-1 & A0 & 17.179 & 0.000 & 0.000 & 0.000 \\
MH-1 & A1 & 1199.134 & 596.074 & 596.074 & 252.240 \\
MH-1 & A3 & 1199.134 & 596.074 & 596.074 & 74.827 \\
MH-1 & A4 & 901.097 & 298.037 & 596.074 & 58.488 \\
\bottomrule
\end{tabular*}
\end{table}

\begin{table}[H]
\centering\small
\setlength{\tabcolsep}{3pt}
\caption{Same-state force comparisons of each eight-GPU ablation stage against the first A4 trial. The maximum absolute difference is in eV\,\AA$^{-1}$. The error-to-tolerance ratio is the largest component error divided by its comparison tolerance across the two fresh processes.}
\label{SI-tab:interface-ablation-precision}
\begin{tabular*}{\textwidth}{@{\extracolsep{\fill}}llrr@{}}
\toprule
Model & Stage & Maximum force error & Maximum error/tolerance \\
\midrule
C128 & A0 & $1.11\times10^{-8}$ & 0.003 \\
C128 & A1 & $4.02\times10^{-9}$ & 0.001 \\
C128 & A2 & $4.63\times10^{-9}$ & 0.001 \\
C128 & A3 & $3.84\times10^{-9}$ & 0.001 \\
C128 & A4 & $4.01\times10^{-9}$ & 0.001 \\
OMat-0 & A0 & $2.15\times10^{-6}$ & 0.565 \\
OMat-0 & A1 & $1.83\times10^{-6}$ & 0.479 \\
OMat-0 & A2 & $1.87\times10^{-6}$ & 0.491 \\
OMat-0 & A3 & $2.30\times10^{-6}$ & 0.602 \\
OMat-0 & A4 & $1.89\times10^{-6}$ & 0.496 \\
MH-1 & A0 & $1.94\times10^{-6}$ & 0.510 \\
MH-1 & A1 & $1.13\times10^{-6}$ & 0.297 \\
MH-1 & A3 & $1.12\times10^{-6}$ & 0.293 \\
MH-1 & A4 & $9.76\times10^{-7}$ & 0.256 \\
\bottomrule
\end{tabular*}
\end{table}

\subsection{Distributed LAMMPS Benchmark}\label{SI-sec:distributed-lammps}

\paragraph{Models and material geometry.}
The distributed execution benchmark evaluates two newly initialized ordinary MACE models with $C=64$ and $128$, two interaction layers, $(L_h,L_e)=(1,3)$, full CG, and correlation order three. The radial MLP has three width-$64$ layers and the cutoff is $6$\,\AA. The same native model supplies the HPX and cuEq versions. The periodic geometry is rocksalt MgO with lattice constant $4.22$\,\AA, independent Gaussian displacements of standard deviation $0.01$\,\AA, and seed $91119$. The simulation is configured with $300$\,K initial velocities and a $0.5$\,fs NVE timestep, with neighbor skin $0.3$\,\AA\ and \texttt{every 1 delay 0 check yes}. Stress is not requested.

\paragraph{Interfaces and execution.}
HPX runs through its own \texttt{mff/torch/kk native\_periodic} interface with layer-wise feature exchange, compact receivers, lossless forward packing, and ordered FP64 reverse communication. The control runs native cuEq $0.10.0$ kernels through MACE ML-IAP. The tested MACE ML-IAP interface provides no official host--device paging mode, and each cuEq MPI rank evaluates its local graph in GPU memory. Both LAMMPS builds are based on version 30 September 2026 Update 1 with Kokkos $5.2.1$. Intel MPI is not CUDA-aware on the benchmark node. For the ML-IAP build, two automatic fallback guards are narrowed to enable the existing Kokkos host-staged device Pair callbacks. Native cuEq kernels are unchanged. The companion Zenodo deposit includes the patch script \nolinkurl{mliap_host_staging.py} under \nolinkurl{02_raw_records/distributed_and_lips_replays/scaling/originals/figure6/scripts/}. The matched C64/C128 scaling curves use the HPX \texttt{auto} profile. Both backends run with one rank per GPU, GPU-local CPU affinity, FP32 neural weights and features, FP64 energy accumulation including ZBL, and the same expandable-segment allocator. The HPX plans retain the recorded $r_{\min}$ in \supptabref{SI-tab:hpx-radial-settings}. CUDA Graph, TF32, AMP, and BF16 compensation are disabled.

\paragraph{Size selection and repeated timing.}
The largest confirmed single-GPU cuEq load selects the strong-scaling size: $46{,}656$ atoms for C64 and $21{,}952$ for C128. In the eight-step tests, the first sizes that fail with GPU OOM are $54{,}872$ atoms for C64 and $27{,}000$ for C128. The successful sizes complete two independent full-trajectory timing trials. They also fit as the per-card weak-scaling loads after completing the eight-GPU trajectory with its halos. Thus the weak-scaling totals are $N_1$, $2N_1$, $4N_1$, and $8N_1$. Processor grids are $1\times1\times1$, $2\times1\times1$, $2\times2\times1$, and $2\times2\times2$. Each fresh process first warms and executes the complete test trajectory, restores the original positions, velocities, and periodic image counters exactly, and warms for ten further steps. Three contiguous $40$-step blocks are then timed. A second fresh-process trial reverses backend and card-count order. Reported step times are medians of the two process means. Identical single-GPU strong/weak cases are reused explicitly.

For these matched loads, strong-scaling efficiency is $T_1/(P T_P)$ and weak-scaling efficiency is $T_1/T_P$, with the single-GPU reference $T_1$ from the same backend. Both backends run these loads on one GPU without paging. Throughput is the actual atom count divided by full-step wall time. Process memory is sampled through NVML every $20$\,ms and filtered by executable PID. Tables report the maximum across cards and across the two process trials, including initialization and prewarming. Timed-only and concurrent aggregate peaks remain in the raw records. These NVML process peaks are distinct from the PyTorch allocated peaks in the isolated and whole-model graphs.

\begin{table}[!htbp]
\centering\footnotesize
\setlength{\tabcolsep}{2pt}
\caption{C64 full-step strong and weak scaling. $T$ is ms/step, $M$ is the maximum single-GPU process peak in GiB, $R=T_{\rm cuEq}/T_{\rm HPX}$, and $\eta$ is scaling efficiency (\%).}
\label{SI-tab:distributed-c64}
\begin{tabular*}{\textwidth}{@{\extracolsep{\fill}}llrrrrrrrrr@{}}
\toprule
Scaling & GPUs & Atoms & $T_{\rm HPX}$ & $T_{\rm cuEq}$ & $R$ & $M_{\rm HPX}$ & $M_{\rm cuEq}$ & Saved (\%) & $\eta_{\rm HPX}$ & $\eta_{\rm cuEq}$ \\
\midrule
Strong & 1 & 46,656 & 72.579 & 321.877 & 4.435 & 2.230 & 37.914 & 94.12 & 100.0 & 100.0 \\
Strong & 2 & 46,656 & 50.474 & 176.245 & 3.492 & 1.510 & 19.275 & 92.17 & 71.9 & 91.3 \\
Strong & 4 & 46,656 & 29.909 & 102.989 & 3.443 & 1.047 & 9.938 & 89.47 & 60.7 & 78.1 \\
Strong & 8 & 46,656 & 18.219 & 61.333 & 3.366 & 0.812 & 5.299 & 84.67 & 49.8 & 65.6 \\
Weak & 1 & 46,656 & 72.579 & 321.877 & 4.435 & 2.230 & 37.914 & 94.12 & 100.0 & 100.0 \\
Weak & 2 & 93,312 & 90.879 & 337.617 & 3.715 & 2.412 & 37.920 & 93.64 & 79.9 & 95.3 \\
Weak & 4 & 186,624 & 96.659 & 356.436 & 3.688 & 2.395 & 37.973 & 93.69 & 75.1 & 90.3 \\
Weak & 8 & 373,248 & 101.960 & 374.205 & 3.670 & 2.393 & 37.955 & 93.70 & 71.2 & 86.0 \\
\bottomrule
\end{tabular*}
\end{table}

\begin{table}[!htbp]
\centering\footnotesize
\setlength{\tabcolsep}{2pt}
\caption{C128 full-step strong and weak scaling. $T$ is ms/step, $M$ is the maximum single-GPU process peak in GiB, $R=T_{\rm cuEq}/T_{\rm HPX}$, and $\eta$ is scaling efficiency (\%).}
\label{SI-tab:distributed-c128}
\begin{tabular*}{\textwidth}{@{\extracolsep{\fill}}llrrrrrrrrr@{}}
\toprule
Scaling & GPUs & Atoms & $T_{\rm HPX}$ & $T_{\rm cuEq}$ & $R$ & $M_{\rm HPX}$ & $M_{\rm cuEq}$ & Saved (\%) & $\eta_{\rm HPX}$ & $\eta_{\rm cuEq}$ \\
\midrule
Strong & 1 & 21,952 & 67.156 & 256.656 & 3.822 & 1.865 & 33.623 & 94.45 & 100.0 & 100.0 \\
Strong & 2 & 21,952 & 50.855 & 146.030 & 2.872 & 1.326 & 17.389 & 92.37 & 66.0 & 87.9 \\
Strong & 4 & 21,952 & 32.680 & 91.722 & 2.807 & 0.977 & 9.014 & 89.17 & 51.4 & 70.0 \\
Strong & 8 & 21,952 & 22.644 & 59.890 & 2.645 & 0.775 & 4.840 & 83.98 & 37.1 & 53.6 \\
Weak & 1 & 21,952 & 67.156 & 256.656 & 3.822 & 1.865 & 33.623 & 94.45 & 100.0 & 100.0 \\
Weak & 2 & 43,904 & 89.061 & 272.729 & 3.062 & 2.010 & 33.641 & 94.03 & 75.4 & 94.1 \\
Weak & 4 & 87,808 & 96.426 & 296.149 & 3.071 & 2.012 & 33.662 & 94.02 & 69.6 & 86.7 \\
Weak & 8 & 175,616 & 102.714 & 318.245 & 3.098 & 2.012 & 33.736 & 94.04 & 65.4 & 80.6 \\
\bottomrule
\end{tabular*}
\end{table}

\begin{figure}[!htbp]
\centering
\includegraphics{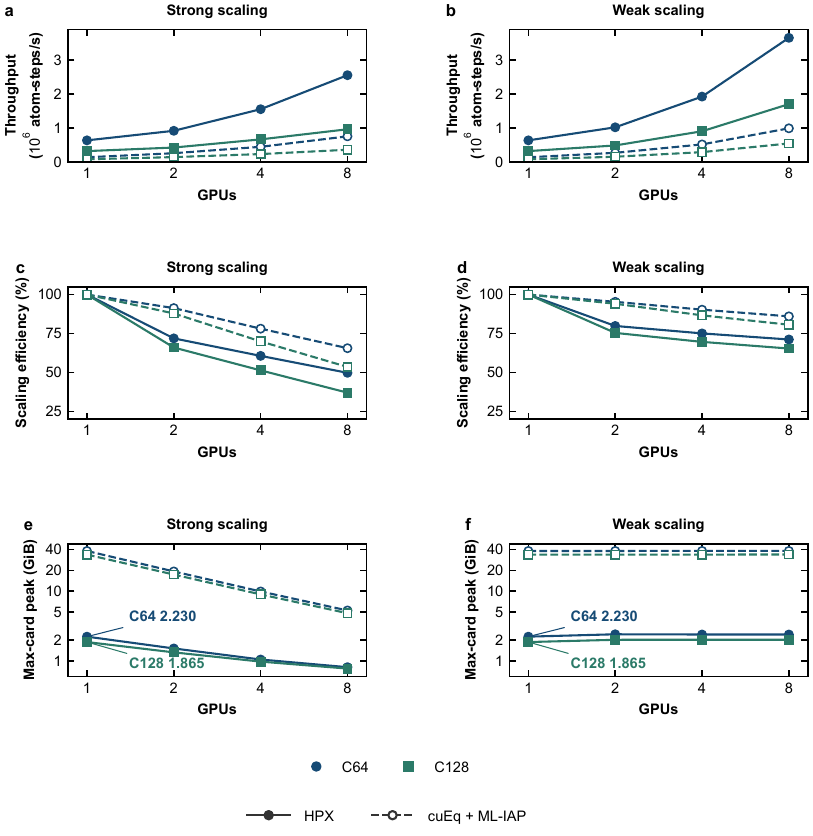}
\caption{Complete matched-size C64/C128 scaling controls on $40$\,GB A100 GPUs. Columns show strong and weak scaling. Rows show throughput, scaling efficiency and largest per-GPU full-process NVML peak. Strong scaling fixes $N=46{,}656$ for C64 and $21{,}952$ for C128. Weak scaling fixes those counts per GPU. Memory axes are logarithmic. Direct labels give HPX's single-GPU peaks in GiB. Solid filled curves denote HPX through its dedicated LAMMPS interface and dashed open curves denote cuEq through ML-IAP. Points report medians of two fresh-process means, each from three $40$-step blocks after full trajectory prewarming and state restoration. Efficiencies are computed from each backend's own single-GPU time. Memory includes initialization and prewarming. Execution is dynamic with FP32 neural operations and FP64 energy, without CUDA Graph or TF32. Main-text Figure~\ref{fig:distributed-scaling}e--h shows all four models at their selected reference loads. \supptabref{SI-tab:distributed-c64} and~\supptabref{SI-tab:distributed-c128} retain the exact matched-size values.}
\label{SI-fig:distributed-matched-scaling}
\end{figure}

\paragraph{Retained matched-load correspondence.}
In the retained C64/C128 initial-state correspondence measurements, the largest force-component difference between HPX and cuEq is $8.36\times10^{-8}$\,eV\,\AA$^{-1}$, below the $32\epsilon_{32}\max(1,\lVert F_{\rm ref}\rVert_\infty)$ diagnostic tolerance. The largest same-state HPX force difference between a multiple-GPU run and its own single-GPU run is $7.88\times10^{-9}$\,eV\,\AA$^{-1}$. All exact-state restore checks pass.

\paragraph{Reference models and state-restoration checks.}
The independent foundation-model reference is native MACE/e3nn evaluated on CPU in FP64 on the recorded $512$-atom MgO state, with the exact stored FP32 checkpoint tensors cast to FP64 and the complete $6$\,\AA{} periodic graph. HPX gives maximum force errors of $2.7322\times10^{-6}$ and $9.1744\times10^{-7}$\,eV\,\AA$^{-1}${} for the single-GPU HPX OMat-0 and MH-1 deployments. The corresponding cuEq errors are $8.1368\times10^{-6}$ and $7.7089\times10^{-6}$\,eV\,\AA$^{-1}${}. Native FP32 evaluation has errors of $1.4018\times10^{-5}$\,eV\,\AA$^{-1}${} for OMat-0 and $1.1973\times10^{-5}$\,eV\,\AA$^{-1}${} for MH-1.

Each large-load trajectory also records its own forces before prewarming. After restoring that run's original coordinates, velocities and periodic images, the state-restoration check compares the restored forces with those initial forces from the same backend and rank count. For each Cartesian component $\alpha$, the tolerance is $32\epsilon_{32}\max(1,\lVert F_{\alpha,\mathrm{initial}}\rVert_\infty)$. The energy check uses the corresponding initial scalar-energy scale. The interface ablation takes the first A4 trial as its common same-state reference (\supptabref{SI-tab:interface-ablation-precision}), and the C64/C128 matched-load records additionally compare the two backends and HPX rank counts. These tests have separate references for checkpoint arithmetic, communication correspondence and exact-state restoration.

\paragraph{Single-GPU capacity for ordinary and foundation models.}
The four-model scaling series uses fixed loads selected by the HPX resident-execution capacity scan. The current single-device schedule evaluates these loads in pages, whereas two or more ranks use the owner-based layer schedule. \supptabref{SI-tab:distributed-single-capacity} records that single-card scan on the same MgO geometry family. The ordinary C64/C128 weights are unchanged. The two further models are the original official MACE-OMat-0 medium and MACE-MH-1 checkpoints, with all $89$ pretrained species retained and Mg/O active in the test geometry. MH-1 selects the \texttt{omat\_pbe} head. Each successful size completes full dynamic trajectory prewarming and state restoration and three contiguous $10$-step NVE timing blocks. The original HPX and MH-1 cuEq searches use coarse growth with at most one midpoint after an OOM. The cuEq C64/C128/OMat brackets retain the preceding capacity search with reconfirmed successful sizes. The selected counts fix the scaling workloads, and \supptabref{SI-tab:distributed-c64} and~\supptabref{SI-tab:distributed-c128} give same-size throughput and memory comparisons. \suppmethodsref{SI-sec:hpx-four-gpu-capacity-current} describes the large-scale fixed-load test with host-assisted paging.

\begin{table}[!htbp]
\centering\small
\caption{Resident-execution capacity brackets that select the four-model scaling workloads on $40$\,GB A100 GPUs. Each pair gives the largest confirmed size completing the full dynamic trajectory and first tested GPU OOM in atoms. The original search is coarse. The ratio compares successful sizes from this scan.}
\label{SI-tab:distributed-single-capacity}
\setlength{\tabcolsep}{3pt}
\begin{tabular*}{\textwidth}{@{\extracolsep{\fill}}lrrr@{}}
\toprule
Model & HPX success / OOM & cuEq success / OOM & Capacity ratio \\
\midrule
C64 & 1,124,864 / 1,404,928 & 46,656 / 54,872 & 24.11 \\
C128 & 512,000 / 681,472 & 21,952 / 27,000 & 23.32 \\
OMat-0 & 681,472 / 884,736 & 21,952 / 27,000 & 31.04 \\
MH-1 & 262,144 / 373,248 & 13,824 / 21,952 & 18.96 \\
\bottomrule
\end{tabular*}
\end{table}

\paragraph{Strong scaling at the selected single-GPU loads.}
For the four-model strong-scaling experiment, each backend retains its selected atom count from \supptabref{SI-tab:distributed-single-capacity} at $1$, $2$, $4$ and $8$ GPUs. HPX configurations run with the requested GPU count and GPU-local CPU affinity. Eight-GPU measurements assign twelve CPU cores to each rank. Each configuration is measured in one fresh process after complete trajectory prewarming and exact initial-state restoration, over three contiguous $10$-step NVE timing blocks. The reported time is the mean of those blocks, with all raw blocks retained. Efficiencies are $2T_2/(P T_P)$ with the same backend's two-GPU time $T_2$. One HPX rank uses the single-device schedule, in which large loads are evaluated in pages that recompute overlapping dependencies. Two or more ranks use the owner-based layer schedule, which exchanges projected features and, within the memory budget, caches first-layer messages for the ordinary models and OMat-0 and node states for OMat-0. The one-to-two-GPU speedups of $2.78\times$, $2.34\times$, $2.32\times$ and $1.96\times$ for C64, C128, OMat-0 and MH-1 therefore include reduced recomputation. Every efficiency point therefore uses the distributed schedule. Maximum-card NVML process peaks include initialization and prewarming. Supplementary Tables~\ref{SI-tab:distributed-own-strong-c64}--\ref{SI-tab:distributed-own-strong-mh1} report the full curves. Same-size comparisons are given in \supptabref{SI-tab:distributed-c64} and~\supptabref{SI-tab:distributed-c128}.

Single-GPU paged inference recomputes the dependencies needed by each page. Distributed inference retains projected features on their owning ranks and exchanges them between layers. Within each energy-and-force evaluation, distributed plans cache eligible first-layer messages and node features within a GPU-memory budget. Geometry is recomputed at the current coordinates, and neural caches are retired before the next evaluation.

\begin{table}[!htbp]
\centering\small
\setlength{\tabcolsep}{3pt}
\caption{C64 strong scaling at each backend\textquotesingle s selected single-GPU load. Complete-step rates are calculated from actual atom counts and $\eta=2T_2/(P T_P)$. Process memory is the maximum across cards in GiB.}
\label{SI-tab:distributed-own-strong-c64}
\begin{tabular*}{\textwidth}{@{\extracolsep{\fill}}llrrrrr@{}}
\toprule
GPUs & Backend & Atoms & ms/step & $10^6$ atom-steps/s & Max-card GiB & $\eta$ (\%) \\
\midrule
1 & HPX & 1,124,864 & 3109.727 & 0.3617 & 7.457 & -- \\
1 & cuEq & 46,656 & 320.750 & 0.1455 & 37.891 & -- \\
2 & HPX & 1,124,864 & 1116.863 & 1.0072 & 10.539 & 100.0 \\
2 & cuEq & 46,656 & 175.222 & 0.2663 & 19.244 & 100.0 \\
4 & HPX & 1,124,864 & 593.141 & 1.8965 & 7.707 & 94.1 \\
4 & cuEq & 46,656 & 100.716 & 0.4632 & 9.938 & 87.0 \\
8 & HPX & 1,124,864 & 274.980 & 4.0907 & 5.779 & 101.5 \\
8 & cuEq & 46,656 & 60.612 & 0.7697 & 5.291 & 72.3 \\
\bottomrule
\end{tabular*}
\end{table}

\begin{table}[!htbp]
\centering\small
\setlength{\tabcolsep}{3pt}
\caption{C128 strong scaling at each backend\textquotesingle s selected single-GPU load. Complete-step rates are calculated from actual atom counts and $\eta=2T_2/(P T_P)$. Process memory is the maximum across cards in GiB.}
\label{SI-tab:distributed-own-strong-c128}
\begin{tabular*}{\textwidth}{@{\extracolsep{\fill}}llrrrrr@{}}
\toprule
GPUs & Backend & Atoms & ms/step & $10^6$ atom-steps/s & Max-card GiB & $\eta$ (\%) \\
\midrule
1 & HPX & 512,000 & 2255.510 & 0.2270 & 9.637 & -- \\
1 & cuEq & 21,952 & 255.423 & 0.0859 & 33.584 & -- \\
2 & HPX & 512,000 & 962.551 & 0.5319 & 11.512 & 100.0 \\
2 & cuEq & 21,952 & 144.949 & 0.1514 & 17.389 & 100.0 \\
4 & HPX & 512,000 & 484.469 & 1.0568 & 8.400 & 99.3 \\
4 & cuEq & 21,952 & 88.812 & 0.2472 & 9.014 & 81.6 \\
8 & HPX & 512,000 & 258.375 & 1.9816 & 4.545 & 93.1 \\
8 & cuEq & 21,952 & 58.580 & 0.3747 & 4.840 & 61.9 \\
\bottomrule
\end{tabular*}
\end{table}

\begin{table}[!htbp]
\centering\small
\setlength{\tabcolsep}{3pt}
\caption{OMat-0 strong scaling at each backend\textquotesingle s selected single-GPU load. Complete-step rates are calculated from actual atom counts and $\eta=2T_2/(P T_P)$. Process memory is the maximum across cards in GiB.}
\label{SI-tab:distributed-own-strong-omat}
\begin{tabular*}{\textwidth}{@{\extracolsep{\fill}}llrrrrr@{}}
\toprule
GPUs & Backend & Atoms & ms/step & $10^6$ atom-steps/s & Max-card GiB & $\eta$ (\%) \\
\midrule
1 & HPX & 681,472 & 3541.640 & 0.1924 & 22.607 & -- \\
1 & cuEq & 21,952 & 298.915 & 0.0734 & 34.303 & -- \\
2 & HPX & 681,472 & 1528.763 & 0.4458 & 20.836 & 100.0 \\
2 & cuEq & 21,952 & 164.289 & 0.1336 & 17.525 & 100.0 \\
4 & HPX & 681,472 & 813.265 & 0.8379 & 10.982 & 94.0 \\
4 & cuEq & 21,952 & 98.366 & 0.2232 & 9.109 & 83.5 \\
8 & HPX & 681,472 & 435.736 & 1.5640 & 6.090 & 87.7 \\
8 & cuEq & 21,952 & 63.776 & 0.3442 & 4.916 & 64.4 \\
\bottomrule
\end{tabular*}
\end{table}

\begin{table}[!htbp]
\centering\small
\setlength{\tabcolsep}{3pt}
\caption{MH-1 strong scaling at each backend\textquotesingle s selected single-GPU load. Complete-step rates are calculated from actual atom counts and $\eta=2T_2/(P T_P)$. Process memory is the maximum across cards in GiB.}
\label{SI-tab:distributed-own-strong-mh1}
\begin{tabular*}{\textwidth}{@{\extracolsep{\fill}}llrrrrr@{}}
\toprule
GPUs & Backend & Atoms & ms/step & $10^6$ atom-steps/s & Max-card GiB & $\eta$ (\%) \\
\midrule
1 & HPX & 262,144 & 3543.963 & 0.0740 & 29.164 & -- \\
1 & cuEq & 13,824 & 528.045 & 0.0262 & 39.289 & -- \\
2 & HPX & 262,144 & 1809.310 & 0.1449 & 16.926 & 100.0 \\
2 & cuEq & 13,824 & 277.444 & 0.0498 & 23.535 & 100.0 \\
4 & HPX & 262,144 & 941.585 & 0.2784 & 9.986 & 96.1 \\
4 & cuEq & 13,824 & 158.986 & 0.0870 & 12.133 & 87.3 \\
8 & HPX & 262,144 & 507.705 & 0.5163 & 4.854 & 89.1 \\
8 & cuEq & 13,824 & 96.722 & 0.1429 & 6.473 & 71.7 \\
\bottomrule
\end{tabular*}
\end{table}

\paragraph{Weak scaling at fixed backend-specific per-card loads.}
The resident-execution scan first requested its largest confirmed standalone single-GPU load from \supptabref{SI-tab:distributed-single-capacity} on every GPU. That implementation recorded CUDA allocation failures for HPX C64 at two, four and eight GPUs, HPX OMat-0 at eight GPUs, and cuEq MH-1 at eight GPUs (\supptabref{SI-tab:distributed-weak-original-failures}). The workload-selection procedure reduced the per-rank cubic-cell side by one for these three model/backend pairs and verified an entire eight-GPU trajectory. The resulting per-card loads are $1{,}061{,}208$ atoms for HPX C64, $636{,}056$ for HPX OMat-0, and $10{,}648$ for cuEq MH-1, compared with standalone loads of $1{,}124{,}864$, $681{,}472$, and $13{,}824$. All other pairs use the standalone load. These counts are used for every weak-scaling measurement.

Each selected per-card load is fixed across the $1/2/4/8$-GPU curve. The processor grids, physical geometry, cutoff, weights, numerical precision and integration settings are unchanged. Each HPX configuration uses its requested GPU allocation and one fresh process. After full trajectory prewarming and exact restoration, three contiguous $10$-step NVE blocks are timed. Each curve uses its own two-GPU time, with $\eta_{\rm weak}=T_2/T_P$. The state-restoration and $32\epsilon_{32}$ force diagnostics pass for all reported configurations. Supplementary Tables~\ref{SI-tab:distributed-weak-c64}--\ref{SI-tab:distributed-weak-mh1} report total atoms, full-step rates and efficiencies. \supptabref{SI-tab:distributed-weak-device-peaks} lists the full-process NVML peak on every card. The same-size comparisons are given in \supptabref{SI-tab:distributed-c64} and~\supptabref{SI-tab:distributed-c128}.

From two to eight GPUs, strong-scaling efficiencies $T_2/(4T_8)$ at fixed total atom count are $101.5\%$ for C64, $93.1\%$ for C128, $87.7\%$ for OMat-0 and $89.1\%$ for MH-1. Weak-scaling efficiencies $T_2/T_8$ at fixed per-GPU load are $91.0\%$, $95.4\%$, $93.1\%$ and $97.9\%$ in the same model order. Here $T_P$ denotes the complete LAMMPS timestep time on $P$ GPUs. Main-text Figure~\ref{fig:distributed-scaling}g,h and Supplementary Tables~\ref{SI-tab:distributed-own-strong-c64}--\ref{SI-tab:distributed-weak-mh1} use the same reference. In the C64 strong-scaling case, the per-rank workload at eight GPUs fits resident execution.

\begin{table}[!htbp]
\centering\small
\setlength{\tabcolsep}{3pt}
\caption{C64 weak scaling. Atoms per GPU are 1,061,208 for HPX and 46,656 for cuEq. Full-step rates are calculated from actual atom counts. $\eta=T_2/T_P$. Memory is the maximum NVML process peak across cards, including initialization and prewarming.}
\label{SI-tab:distributed-weak-c64}
\begin{tabular*}{\textwidth}{@{\extracolsep{\fill}}llrrrrr@{}}
\toprule
GPUs & Backend & Atoms & ms/step & $10^6$ atom-steps/s & Max-card GiB & $\eta$ (\%) \\
\midrule
1 & HPX & 1,061,208 & 2916.863 & 0.3638 & 7.084 & -- \\
1 & cuEq & 46,656 & 320.750 & 0.1455 & 37.891 & -- \\
2 & HPX & 2,122,416 & 2092.453 & 1.0143 & 15.295 & 100.0 \\
2 & cuEq & 93,312 & 333.269 & 0.2800 & 37.891 & 100.0 \\
4 & HPX & 4,244,832 & 2108.257 & 2.0134 & 15.580 & 99.3 \\
4 & cuEq & 186,624 & 349.159 & 0.5345 & 37.945 & 95.4 \\
8 & HPX & 8,489,664 & 2298.553 & 3.6935 & 15.527 & 91.0 \\
8 & cuEq & 373,248 & 370.527 & 1.0073 & 37.928 & 89.9 \\
\bottomrule
\end{tabular*}
\end{table}

\begin{table}[!htbp]
\centering\small
\setlength{\tabcolsep}{3pt}
\caption{C128 weak scaling. Atoms per GPU are 512,000 for HPX and 21,952 for cuEq. Full-step rates are calculated from actual atom counts. $\eta=T_2/T_P$. Memory is the maximum NVML process peak across cards, including initialization and prewarming.}
\label{SI-tab:distributed-weak-c128}
\begin{tabular*}{\textwidth}{@{\extracolsep{\fill}}llrrrrr@{}}
\toprule
GPUs & Backend & Atoms & ms/step & $10^6$ atom-steps/s & Max-card GiB & $\eta$ (\%) \\
\midrule
1 & HPX & 512,000 & 2255.510 & 0.2270 & 9.637 & -- \\
1 & cuEq & 21,952 & 255.423 & 0.0859 & 33.584 & -- \\
2 & HPX & 1,024,000 & 1894.470 & 0.5405 & 15.512 & 100.0 \\
2 & cuEq & 43,904 & 270.367 & 0.1624 & 33.613 & 100.0 \\
4 & HPX & 2,048,000 & 1934.997 & 1.0584 & 15.576 & 97.9 \\
4 & cuEq & 87,808 & 287.639 & 0.3053 & 33.660 & 94.0 \\
8 & HPX & 4,096,000 & 1985.480 & 2.0630 & 15.715 & 95.4 \\
8 & cuEq & 175,616 & 314.266 & 0.5588 & 33.643 & 86.0 \\
\bottomrule
\end{tabular*}
\end{table}

\begin{table}[!htbp]
\centering\small
\setlength{\tabcolsep}{3pt}
\caption{OMat-0 weak scaling. Atoms per GPU are 636,056 for HPX and 21,952 for cuEq. Full-step rates are calculated from actual atom counts. $\eta=T_2/T_P$. Memory is the maximum NVML process peak across cards, including initialization and prewarming.}
\label{SI-tab:distributed-weak-omat}
\begin{tabular*}{\textwidth}{@{\extracolsep{\fill}}llrrrrr@{}}
\toprule
GPUs & Backend & Atoms & ms/step & $10^6$ atom-steps/s & Max-card GiB & $\eta$ (\%) \\
\midrule
1 & HPX & 636,056 & 3252.030 & 0.1956 & 21.129 & -- \\
1 & cuEq & 21,952 & 298.915 & 0.0734 & 34.303 & -- \\
2 & HPX & 1,272,112 & 3062.673 & 0.4154 & 25.879 & 100.0 \\
2 & cuEq & 43,904 & 311.687 & 0.1409 & 34.336 & 100.0 \\
4 & HPX & 2,544,224 & 3170.180 & 0.8025 & 25.752 & 96.6 \\
4 & cuEq & 87,808 & 330.205 & 0.2659 & 34.400 & 94.4 \\
8 & HPX & 5,088,448 & 3287.900 & 1.5476 & 26.227 & 93.1 \\
8 & cuEq & 175,616 & 354.825 & 0.4949 & 34.363 & 87.8 \\
\bottomrule
\end{tabular*}
\end{table}

\begin{table}[!htbp]
\centering\small
\setlength{\tabcolsep}{3pt}
\caption{MH-1 weak scaling. Atoms per GPU are 262,144 for HPX and 10,648 for cuEq. Full-step rates are calculated from actual atom counts. $\eta=T_2/T_P$. Memory is the maximum NVML process peak across cards, including initialization and prewarming.}
\label{SI-tab:distributed-weak-mh1}
\begin{tabular*}{\textwidth}{@{\extracolsep{\fill}}llrrrrr@{}}
\toprule
GPUs & Backend & Atoms & ms/step & $10^6$ atom-steps/s & Max-card GiB & $\eta$ (\%) \\
\midrule
1 & HPX & 262,144 & 3543.963 & 0.0740 & 29.164 & -- \\
1 & cuEq & 10,648 & 403.781 & 0.0264 & 37.418 & -- \\
2 & HPX & 524,288 & 3639.190 & 0.1441 & 30.711 & 100.0 \\
2 & cuEq & 21,296 & 415.755 & 0.0512 & 37.457 & 100.0 \\
4 & HPX & 1,048,576 & 3685.487 & 0.2845 & 31.195 & 98.7 \\
4 & cuEq & 42,592 & 430.074 & 0.0990 & 37.537 & 96.7 \\
8 & HPX & 2,097,152 & 3715.617 & 0.5644 & 30.725 & 97.9 \\
8 & cuEq & 85,184 & 451.304 & 0.1888 & 37.498 & 92.1 \\
\bottomrule
\end{tabular*}
\end{table}

\begin{table}[!htbp]
\centering\small
\setlength{\tabcolsep}{3pt}
\caption{Per-device NVML process peaks in GiB for the eight-GPU weak-scaling trajectories. Devices are physical GPU indices 0--7. Each entry is the full-process lifetime peak for that device. These peaks can occur at different times.}
\label{SI-tab:distributed-weak-device-peaks}
\begin{tabular*}{\textwidth}{@{\extracolsep{\fill}}llrrrrrrrr@{}}
\toprule
Model & Backend & GPU 0 & GPU 1 & GPU 2 & GPU 3 & GPU 4 & GPU 5 & GPU 6 & GPU 7 \\
\midrule
C64 & HPX & 15.527 & 15.375 & 15.391 & 15.430 & 15.373 & 15.396 & 15.326 & 15.510 \\
C64 & cuEq & 37.914 & 37.828 & 37.828 & 37.928 & 37.910 & 37.895 & 37.891 & 37.908 \\
C128 & HPX & 15.447 & 15.514 & 15.523 & 15.545 & 15.609 & 15.715 & 15.527 & 15.486 \\
C128 & cuEq & 33.545 & 33.584 & 33.605 & 33.543 & 33.621 & 33.584 & 33.643 & 33.605 \\
OMat-0 & HPX & 25.912 & 26.061 & 26.061 & 26.000 & 26.227 & 25.795 & 25.852 & 25.650 \\
OMat-0 & cuEq & 34.266 & 34.307 & 34.346 & 34.285 & 34.344 & 34.305 & 34.363 & 34.344 \\
MH-1 & HPX & 30.719 & 30.701 & 30.701 & 30.701 & 30.707 & 30.707 & 30.725 & 30.703 \\
MH-1 & cuEq & 37.479 & 37.342 & 37.439 & 37.400 & 37.361 & 37.479 & 37.498 & 37.361 \\
\bottomrule
\end{tabular*}
\end{table}

\begin{table}[!htbp]
\centering\small
\setlength{\tabcolsep}{3pt}
\caption{Resident-execution allocation failures used to select the weak-scaling reference loads. The weak-scaling curves use those selected counts in Supplementary Tables~\ref{SI-tab:distributed-weak-c64}--\ref{SI-tab:distributed-weak-mh1}.}
\label{SI-tab:distributed-weak-original-failures}
\begin{tabular*}{\textwidth}{@{\extracolsep{\fill}}llrrrr@{}}
\toprule
Model & Backend & GPUs & Original atoms/GPU & Total atoms & Outcome \\
\midrule
C64 & HPX & 2 & 1,124,864 & 2,249,728 & OOM \\
C64 & HPX & 4 & 1,124,864 & 4,499,456 & OOM \\
C64 & HPX & 8 & 1,124,864 & 8,998,912 & OOM \\
OMat-0 & HPX & 8 & 681,472 & 5,451,776 & OOM \\
MH-1 & cuEq & 8 & 13,824 & 110,592 & OOM \\
\bottomrule
\end{tabular*}
\end{table}

\subsection{Four-GPU LAMMPS Benchmark at Fixed Load}\label{SI-sec:hpx-four-gpu-capacity-current}

The fixed-load benchmark uses the complete official MACE-OMat-0 medium checkpoint with all element banks and the default head on Li$_7$P$_3$S$_{11}$. For each of two initial states, LAMMPS constructs a $104\times82\times48$ supercell from a $672$-atom periodic motif, giving $275{,}079{,}168$ actual atoms. The run uses native LAMMPS with HPX and enables the host pair channel for paging. Four MPI ranks use a $2\times2\times1$ domain decomposition, with one $40$\,GB A100 per rank and $720$\,GiB of reserved host memory. The physical cutoff is $6$\,\AA{}, the neighbor skin is $0.5$\,\AA{} and the radial lower bound is $0.05$\,\AA{}. Neural operations use FP32, with FP64 energy accumulation including the reference atomic energies and ZBL terms.

At each initial state, two zero-step evaluations check all force components and the total energy against the same-checkpoint periodic motif reference. All four evaluations pass the FP32 agreement criteria. For each state, velocities are initialized at $800$ K and the timestep is $1$ fs. One NVE priming step and two warmup steps precede three timed two-step NVE blocks, with ordinary neighbor rebuilding enabled. A separately timed step forces a neighbor rebuild, followed by a final zero-step evaluation. Each throughput in \supptabref{SI-tab:hpx-four-gpu-capacity-current} divides the atom count by the median of the two state-specific step times, using the mean over six steps per state for the NVE rate. NVML samples each native rank by process ID at $20$ ms intervals from initialization through the final evaluation.

\begin{table}[!htbp]
\centering\footnotesize
\caption{Fixed-load OMat-0 benchmark using native LAMMPS and four $40$\,GB A100 GPUs. Rates are in $10^3$ atom-steps/s. GPU peaks are rank-local full-process NVML measurements in GiB, taking the higher peak across the two states. Host RSS is the largest simultaneously sampled sum of native-rank resident-set sizes, in GiB.}
\label{SI-tab:hpx-four-gpu-capacity-current}
\setlength{\tabcolsep}{3pt}
\begin{tabular*}{\textwidth}{@{\extracolsep{\fill}}lrrrrrrrr@{}}
\toprule
Model & Atoms & NVE rate & Rebuild rate & GPU 0 & GPU 1 & GPU 2 & GPU 3 & Host RSS \\
\midrule
OMat-0 & 275,079,168 & 693.8 & 510.0 & 37.07 & 37.07 & 37.07 & 37.05 & 571.9 \\
\bottomrule
\end{tabular*}
\end{table}

\paragraph{MH-1 at the same fixed load.}
Using the same HPX build, GPU configuration and atom count, the complete official MACE-MH-1 checkpoint with the \texttt{omat\_pbe} head passed both all-atom force and energy checks for the first initial state and completed six timed NVE steps and the forced neighbor rebuild. For this state, the throughput was $0.245$ million atom-steps\,s$^{-1}$, with a largest per-GPU process peak of $37.14$\,GiB and a peak summed host RSS of $575.5$\,GiB.

\subsection{Fixed-Load OMat-0 Deployment on LiPS}\label{SI-sec:omat-lips-fixed-load-current}

The fixed-load electrolyte benchmark uses the epoch-200 OMat-0 checkpoint selected by the HPX LiPS-25 fine-tuning run. The complete model retains $9{,}063{,}204$ parameters, all $89$ element banks and its default head, with Li, P and S active. HPX uses its default inference schedule through the dedicated LAMMPS interface. The cuEq controls run through ML-IAP. Their export maps the checkpoint's stored CG tensors into the cuEq basis and keeps the learned parameters and native generated kernels. Atomic-energy terms are promoted before graph reductions. The cuEq ZBL wrapper evaluates the original pointwise formula once and promotes edge energies to FP64 before receiver summation.

An equilibrated $672$-atom Li$_7$P$_3$S$_{11}$ cell supplies the positions for periodic replications of $2\times2\times2$, $4\times4\times2$, $8\times4\times4$ and $8\times8\times8$. The backends share these coordinates and $800$ K initial velocities generated with seed $91119$. The physical cutoff is $6$\,\AA, the neighbor skin is $0.5$\,\AA, and NVE integration uses a $1$ fs timestep with \texttt{every 1 delay 0 check yes}. Stress is not requested. One MPI rank runs on each GPU with GPU-local CPU affinity. Processor grids are $1\times1\times1$ and $2\times2\times1$ for one and four GPUs. The HPX radial lower bound is the package default, $r_{\min}=0.05$\,\AA. Neural tensors remain FP32, energy accumulation includes ZBL in FP64, and execution follows the common dynamic protocol without CUDA Graph, TF32, AMP or BF16 compensation.

Each HPX load uses two fresh-process trials. The cuEq controls use the two trials from the preceding paired measurement, with the same checkpoint, coordinates and integration settings. Each invocation first executes ten warmup steps and three trajectory blocks, then restores the common initial state and warms for ten further steps. Three contiguous $20$-step blocks are timed, with $10$-step blocks at $344{,}064$ atoms. Times are the medians of the two process means. Coordinate restoration is checked within $32\epsilon_{64}\times$ the coordinate scale in the triclinic cell. Atom IDs, types, velocities and image counters are checked exactly, and forces and energies are checked against the replay criteria. Timing includes neighbor updates, communication, force evaluation and integration. NVML samples each deployment process every $20$ ms. Full-process peaks include initialization and trajectory prewarming, while timed peaks cover the formal blocks. \supptabref{SI-tab:omat-lips-fixed-load-current} reports both metrics, and \supptabref{SI-tab:omat-lips-fixed-load-device-peaks} gives each GPU's full-process peak.

Numerical controls use native FP32 evaluations with FP64 energy accumulation and nine edge orders on two $672$-atom neighbor graphs. For the replicated timing inputs, species, atom IDs, cell replication and saved coordinates are checked for periodic equivalence within FP64 rounding before tiling the native force and energy controls. All $16$ successful fresh-process invocations pass the native-reference energy and all-force criteria. Four cuEq invocations record the two CUDA-OOM cases. A separate audit checks every initial force and energy against the native arrays. In one timing run, six components of the direct HPX/cuEq comparison exceeded its scale. The largest difference is $1.92\times10^{-5}$ eV\,\AA$^{-1}$ against the direct $1.34\times10^{-5}$ eV\,\AA$^{-1}$ comparison scale.

\begin{table}[!htbp]
\centering\small
\setlength{\tabcolsep}{3pt}\renewcommand{\arraystretch}{1.12}
\caption{Fixed-load Li$_7$P$_3$S$_{11}$ deployment of the complete LiPS-25-fine-tuned OMat-0 checkpoint on $40$\,GB A100 GPUs. $T$ is complete LAMMPS timestep time. Throughput uses actual atoms. $M_{\rm full}$ and $M_{\rm timed}$ are the largest per-GPU NVML process peaks over the full invocation and timed blocks. Every entry combines two fresh-process trials. OOM is a CUDA allocation failure in both trials.}
\label{SI-tab:omat-lips-fixed-load-current}
\begin{tabular*}{\textwidth}{@{\extracolsep{\fill}}rrlrrrr@{}}
\toprule
GPUs & Atoms & Backend & $T$ (ms) & $10^6$ atom-steps/s & $M_{\rm full}$ (GiB) & $M_{\rm timed}$ (GiB) \\
\midrule
1 & 5,376 & HPX & 18.465 & 0.2912 & 1.127 & 1.127 \\
1 & 5,376 & cuEq & 58.627 & 0.0917 & 5.531 & 5.498 \\
1 & 21,504 & HPX & 66.396 & 0.3239 & 1.881 & 1.881 \\
1 & 21,504 & cuEq & 209.575 & 0.1026 & 19.861 & 19.861 \\
1 & 86,016 & HPX & 266.057 & 0.3233 & 4.949 & 4.947 \\
1 & 86,016 & cuEq & OOM & --- & --- & --- \\
4 & 86,016 & HPX & 96.417 & 0.8921 & 2.006 & 2.006 \\
4 & 86,016 & cuEq & 249.965 & 0.3441 & 19.969 & 19.904 \\
4 & 344,064 & HPX & 332.479 & 1.0348 & 5.492 & 5.492 \\
4 & 344,064 & cuEq & OOM & --- & --- & --- \\
\bottomrule
\end{tabular*}
\end{table}
\begin{table}[!htbp]
\centering\small
\setlength{\tabcolsep}{4pt}\renewcommand{\arraystretch}{1.12}
\caption{Individual GPU full-process NVML peaks in GiB for the four-GPU fixed-load OMat-0 tests. Each entry is the maximum across two fresh-process trials.}
\label{SI-tab:omat-lips-fixed-load-device-peaks}
\begin{tabular*}{\textwidth}{@{\extracolsep{\fill}}lrrrrr@{}}
\toprule
Backend & Atoms & GPU 0 & GPU 1 & GPU 2 & GPU 3 \\
\midrule
HPX & 86,016 & 2.006 & 2.006 & 2.006 & 2.006 \\
cuEq & 86,016 & 19.930 & 19.969 & 19.949 & 19.949 \\
HPX & 344,064 & 5.492 & 5.492 & 5.492 & 5.492 \\
\bottomrule
\end{tabular*}
\end{table}

\paragraph{Finite replay of the application states.}
The same HPX build replays the saved $672$-atom MH-1 and OMat-0 states on one and four GPUs, and the final $1{,}161{,}216$-atom MH-1 state on four GPUs. Each configuration uses two fresh processes and three twenty-step NVT timing blocks after prewarming and exact restoration. Thermodynamic and trajectory diagnostics are excluded from these blocks. \supptabref{SI-tab:lips-current-finite-replay} reports the resulting times and full-process memory peaks.

\begin{table}[!htbp]
\centering\small
\caption{Finite native NVT replay of saved LiPS states. Each entry combines two fresh-process trials, with three twenty-step timed blocks after trajectory prewarming and exact state restoration. These block timings exclude trajectory diagnostics. Full-process NVML peaks include preparation and warmup.}
\label{SI-tab:lips-current-finite-replay}
\begin{tabular*}{\textwidth}{@{\extracolsep{\fill}}lrrrrr@{}}
\toprule
Model & GPUs & Atoms & ms/step & $10^6$ atom-steps/s & Max-card GiB \\
\midrule
MH-1 & 1 & 672 & 15.440 & 0.0435 & 1.062 \\
OMat-0 & 1 & 672 & 10.743 & 0.0625 & 1.023 \\
MH-1 & 4 & 672 & 17.427 & 0.0386 & 1.006 \\
OMat-0 & 4 & 672 & 15.674 & 0.0429 & 1.025 \\
MH-1 & 4 & 1,161,216 & 3673.663 & 0.3161 & 31.035 \\
\bottomrule
\end{tabular*}
\end{table}

\supplementarysection{Supplementary Methods}{8}{LiPS Molecular Dynamics with Fine-Tuned Models}\label{SI-sec:lips-md}

\subsection{Model, System, and Continuous Production}\label{SI-sec:lips-md-protocol}

We deploy the LiPS-25 fine-tuned MH-1 model described in \suppdiscussionref{SI-sec:lips-finetuning}. The checkpoint is selected at epoch $116$ by the full validation objective after completing the prescribed $200$ epochs. All $89$ pretrained elements and the six original heads remain present. \texttt{omat\_pbe} is active. HPX and cuEq share stored FP32 weights and atomic reference energies, with no further training, species pruning, or head pruning.

The physical system is the $672$-atom Li$_7$P$_3$S$_{11}$ cell from the LiPS-25 transport benchmark~\cite{supp-refLiPS25}, containing $224$ Li, $96$ P, and $352$ S atoms. The original coordinates are available in \url{https://github.com/nfragapane/lips-25/tree/main/benchmarking/task_3}. Both deployments share the $6$\,\AA{} model cutoff, a $0.5$\,\AA{} neighbor skin, periodic boundary conditions, and dynamically updated neighbor lists. HPX runs through the native \texttt{mff/torch/kk} interface with its half-bond force engine. The cuEq backend runs through ML-IAP~\cite{supp-refMLIAP} with Kokkos~\cite{supp-refKokkos} with its required neighbor and Newton settings.

HPX first equilibrates for $10$ ps at $800$ K. Its production-time-zero coordinates, velocities, and integer periodic images are saved with $17$ significant digits and reused as the cuEq initial state. The imported positions and velocities pass the recorded FP64 initialization checks. Both production trajectories initialize the same fresh Nos\'e--Hoover NVT thermostat~\cite{supp-refNose,supp-refHoover} at $800$ K with damping time $0.1$ ps. The source velocity seed is $91122$. Each backend then integrates $500{,}000$ continuous steps without velocity reassignment, giving $500$ ps. LAMMPS is configured with \texttt{units metal} and \texttt{timestep 0.001}, so the integration step is $1$ fs. Unwrapped coordinates and thermodynamic quantities are sampled every $0.1$ ps. Complete force states are saved every $50$ ps, including the initial state. Periodic binary restarts preserve the thermostat and dynamical state.

The HPX radial plan sets $r_{\min}=0.5$\,\AA{} (\supptabref{SI-tab:hpx-radial-settings}). Production features and learned parameters are native FP32. Energy accumulation, including ZBL~\cite{supp-refZBL} and atomic reference contributions, is performed in FP64. Positions, velocities, integration, and stored coordinates remain in FP64. Execution is dynamic, without CUDA Graph, TF32, AMP, or BF16 compensation. Deployment inputs and runtime settings accompany the records.

\subsection{Complete-Step Performance and Li Diffusion}\label{SI-sec:lips-md-transport}

The two long trajectories each run on one $40$\,GB A100 GPU of the same hardware type. Step costs are obtained from the complete $500{,}000$-step LAMMPS loop, including neighbor handling, force evaluation, integration, and periodic trajectory and restart output. Model loading, conversion, initial compilation and preparation, and post-production FP64 checks are outside this loop. NVML samples the deployed LAMMPS process at $50$ ms intervals throughout its invocation. \supptabref{SI-tab:lips-md-performance} reports the observed deployment-process peak, including persistent runtime allocations. The separate FP64 reference evaluation is excluded from this memory observation. HPX gives a throughput ratio of $2.371988$ and a process-memory reduction of $53.095238\%$.

\begin{table}[H]
\centering\small
\setlength{\tabcolsep}{4pt}
\caption{Complete $500$ ps MD on one $40$\,GB A100 GPU per backend. Both simulations contain $672$ atoms and integrate with $1$ fs steps. Memory is the NVML deployment-process peak, in GiB.}
\label{SI-tab:lips-md-performance}
\begin{tabular*}{\textwidth}{@{\extracolsep{\fill}}lrrrr@{}}
\toprule
Backend & ms/step & atom-steps/s & Process peak & Mean temperature (K) \\
\midrule
HPX & 15.407920 & 43,613.934 & 1.154297 & 800.2033 \\
cuEq & 36.547400 & 18,387.081 & 2.460938 & 800.9819 \\
\bottomrule
\end{tabular*}
\end{table}

Both trajectories are analyzed with the same unwrapped-coordinate pipeline. For each frame, the mass-weighted center of the P/S framework is subtracted from every atomic position. Analysis discards the first $10$ ps of production and averages the displacement tensor over every valid time origin and every atom of the selected species. For Li, the scalar mean-squared displacement~\cite{supp-refTransport} is
\begin{equation*}
M_{\rm Li}(\tau)=\frac{1}{N_{\rm Li}N_t(\tau)}\sum_{i\in{\rm Li}}\sum_{t_0}
\left|\widetilde{\mathbf r}_i(t_0+\tau)-\widetilde{\mathbf r}_i(t_0)\right|^2,
\end{equation*}
where $\widetilde{\mathbf r}_i$ is the unwrapped position after framework-drift subtraction and $N_t(\tau)$ counts valid origins. A linear fit to $M_{\rm Li}(\tau)$ has a free intercept and slope $6D_{\rm Li}$. The primary fit covers lag times $10$--$50$ ps, and two alternative fits cover $20$--$60$ and $40$--$100$ ps. The primary fits have $R^2=0.999994$ for HPX and $0.999996$ for cuEq. Across lag times $10$--$100$ ps, the Li MSD curves have RMSE $1.47034$\,\AA$^2$, or $1.228808\%$ of the mean HPX MSD over that same lag window. The MH-1 curves in main-text Figure~\ref{fig:lips-foundation-md}a,b show the Li MSDs and diffusion estimates. \suppfigref{SI-fig:lips-500ps-controls} shows the framework and single-time-origin Li MSDs.

\begin{table}[H]
\centering\small
\setlength{\tabcolsep}{4pt}
\caption{Li tracer diffusion coefficients and fit-window sensitivity. All numerical entries are in $10^{-5}$ cm$^2$\,s$^{-1}$. The last column is the sample standard deviation of four $100$ ps block estimates fitted over lag times $10$--$40$ ps.}
\label{SI-tab:lips-md-diffusion}
\begin{tabular*}{\textwidth}{@{\extracolsep{\fill}}lrrrr@{}}
\toprule
Backend & $10$--$50$ ps & $20$--$60$ ps & $40$--$100$ ps & Block SD \\
\midrule
HPX & 3.578774 & 3.562391 & 3.536370 & 0.188685 \\
cuEq & 3.496240 & 3.507964 & 3.548695 & 0.270099 \\
\bottomrule
\end{tabular*}
\end{table}

The primary cuEq diffusion coefficient is $2.306217\%$ lower than the HPX value. The four complete $100$ ps blocks start at production times $10$, $110$, $210$, and $310$ ps, with upper endpoints excluded (\supptabref{SI-tab:lips-md-blocks}). Each block is analyzed with all valid origins within that block. These standard deviations describe variation within one trajectory per backend, started from one matched initial condition.

\begin{table}[H]
\centering\small
\setlength{\tabcolsep}{5pt}
\caption{Individual $100$ ps block diffusion coefficients, in $10^{-5}$ cm$^2$\,s$^{-1}$. Each fit covers lag times $10$--$40$ ps.}
\label{SI-tab:lips-md-blocks}
\begin{tabular*}{\textwidth}{@{\extracolsep{\fill}}lrr@{}}
\toprule
Production-time block (ps) & HPX & cuEq \\
\midrule
$10$--$110$ & 3.635480 & 3.463643 \\
$110$--$210$ & 3.917614 & 3.311587 \\
$210$--$310$ & 3.459891 & 3.938763 \\
$310$--$410$ & 3.656454 & 3.491417 \\
\bottomrule
\end{tabular*}
\end{table}

\subsection{Same-Configuration Energy and Force Checks}\label{SI-sec:lips-md-precision}

We evaluate the eleven saved states at $0,50,\ldots,500$ ps from each backend's own trajectory with native FP64 MACE. This reference is evaluated with the stored FP32 checkpoint tensors cast to FP64 and the exact saved deployment coordinates and periodic cell. It checks numerical implementation differences on fixed configurations, separately from the MSD and diffusion comparison of independently evolved trajectories.

For each frame and Cartesian axis $a$, the force criterion compares
\begin{equation*}
\delta F_a=\max_i|F^{\rm deployed}_{ia}-F^{\rm ref}_{ia}|
\quad\hbox{with}\quad
b_a=32\epsilon_{32}\max\!\left(F_0,\max_i|F^{\rm ref}_{ia}|\right),
\end{equation*}
where $F_0=1$ eV\,\AA$^{-1}$ and $\epsilon_{32}=2^{-23}$. The total-energy tolerance is $32\epsilon_{32}\max(1\,\mathrm{eV},|E^{\rm ref}|)$. All three force axes and the energy must satisfy their respective tolerances for a frame to pass.

All eleven HPX frames pass both energy and force checks. The largest HPX force difference is $2.842728\times10^{-6}$ eV\,\AA$^{-1}$, at $150$ ps on $F_z$, with corresponding tolerance $1.337726\times10^{-5}$ eV\,\AA$^{-1}$. All eleven cuEq frames pass the energy check. Eight pass the complete force check (\supptabref{SI-tab:lips-md-precision}). The $F_y$ maxima at $50$, $100$, and $250$ ps exceed their tolerances (\supptabref{SI-tab:lips-md-precision-flags}).

\begin{table}[H]
\centering\small
\setlength{\tabcolsep}{3pt}
\caption{Native FP64 checks of eleven production frames per backend. Force-error and tolerance entries are in eV\,\AA$^{-1}$. Each tolerance corresponds to the frame and axis of that backend's largest absolute force error.}
\label{SI-tab:lips-md-precision}
\begin{tabular*}{\textwidth}{@{\extracolsep{\fill}}lrr rrl@{}}
\toprule
Backend & Energy passes & Force passes & Max. force error & Tolerance & Time/axis \\
\midrule
HPX & $11/11$ & $11/11$ & $2.842728\times10^{-6}$ & $1.337726\times10^{-5}$ & $150$ ps, $F_z$ \\
cuEq & $11/11$ & $8/11$ & $1.539830\times10^{-5}$ & $1.279987\times10^{-5}$ & $250$ ps, $F_y$ \\
\bottomrule
\end{tabular*}
\end{table}

\begin{table}[H]
\centering\small
\setlength{\tabcolsep}{5pt}
\caption{The three cuEq frame/axis checks above their force tolerances. Errors and tolerances are in eV\,\AA$^{-1}$. All energy checks pass.}
\label{SI-tab:lips-md-precision-flags}
\begin{tabular*}{\textwidth}{@{\extracolsep{\fill}}rlrr@{}}
\toprule
Time (ps) & Axis & Maximum absolute error & Tolerance \\
\midrule
50 & $F_y$ & $1.044880\times10^{-5}$ & $8.933157\times10^{-6}$ \\
100 & $F_y$ & $1.287739\times10^{-5}$ & $1.172820\times10^{-5}$ \\
250 & $F_y$ & $1.539830\times10^{-5}$ & $1.279987\times10^{-5}$ \\
\bottomrule
\end{tabular*}
\end{table}

\paragraph{Original sampling data and analysis entry points.}
The companion Zenodo deposit contains the four raw trajectory streams, each with $5{,}001$ frames sampled every $0.1$ ps, the $11$ fixed force states of each stream, the shared production-start states, the LAMMPS inputs and logs, the FP64 reference energies and forces, and the analysis code that recomputes the MSD curves and diffusion fits.

\subsection{OMat-0: 500 ps Molecular Dynamics}\label{SI-sec:lips-omat-md}

\paragraph{Model, initialization, and production.}
We repeat the $672$-atom Li$_7$P$_3$S$_{11}$ comparison with the LiPS-25 fine-tuned OMat-0 medium checkpoint selected at epoch $200$ (\suppdiscussionref{SI-sec:lips-finetuning}). All $9{,}063{,}204$ original model parameters, all $89$ elements, and the original \texttt{default} head are retained. Both backends share the same saved checkpoint and atomic reference energies. HPX runs with its default OMat-0 inference adapter and the native \texttt{mff/torch/kk} interface. The cuEq backend runs through ML-IAP/Kokkos with its direct edge-vector force route. The physical cutoff is $6$\,\AA{}, the neighbor skin is $0.5$\,\AA{}, and the HPX radial-table lower bound is $r_{\min}=0.5$\,\AA{}. Neighbor lists are updated dynamically.

Both backends import the same saved coordinates, velocities, and periodic images, taken after $10$ ps of HPX equilibration at $800$ K with the archived T-O checkpoint. Their imported positions differ from the stored state by at most $1.4211\times10^{-14}$\,\AA{}, within the recorded $2.1239\times10^{-13}$\,\AA{} tolerance. All three velocity components match exactly. Each production trajectory initializes an identical fresh NVT thermostat with damping time $0.1$ ps and integrates $500{,}000$ continuous steps of $1$ fs. Unwrapped coordinates and thermodynamic quantities are sampled every $0.1$ ps, with complete force states saved at $0,50,\ldots,500$ ps. Stored neural features and weights are FP32. Geometry, integration, and energy accumulation including ZBL remain in FP64. Execution is dynamic, without CUDA Graph, TF32, AMP, or BF16 compensation.

\paragraph{Complete-step performance and transport.}
The two production trajectories run on separate $40$\,GB A100 GPUs. Timing covers the complete $500{,}000$-step LAMMPS loop, including neighbor handling, force evaluation, integration, and periodic trajectory and restart output. Conversion, initial preparation, and post-production FP64 checks are outside this loop. Process peaks are measured with NVML throughout each deployment invocation. HPX achieves $2.694005\times$ the complete-step throughput with $41.316686\%$ lower peak process memory (\supptabref{SI-tab:omat-md-performance}).

\begin{table}[H]
\centering\small
\setlength{\tabcolsep}{4pt}\renewcommand{\arraystretch}{1.12}
\caption{Complete $500$ ps OMat-0 MD on one $40$\,GB A100 GPU per backend. Each trajectory contains $672$ atoms and $500{,}000$ steps of $1$ fs. Memory is the NVML deployment-process peak in GiB.}
\label{SI-tab:omat-md-performance}
\begin{tabular*}{\textwidth}{@{\extracolsep{\fill}}lrrrr@{}}
\toprule
Backend & ms/step & atom-steps/s & Process peak & Mean temperature (K) \\
\midrule
HPX & 10.782460 & 62,323.440 & 1.009766 & 799.3039 \\
cuEq & 29.048000 & 23,134.123 & 1.720703 & 799.9080 \\
\bottomrule
\end{tabular*}
\end{table}

\begin{figure}[!htbp]
\centering
\includegraphics{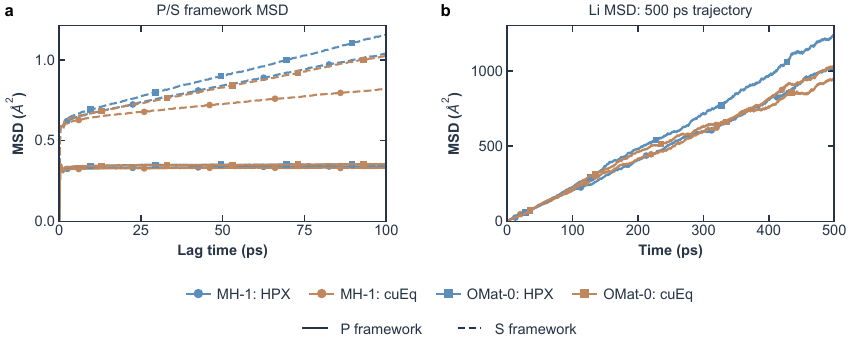}
\caption{Framework and single-time-origin controls for the paired $500$ ps Li$_7$P$_3$S$_{11}$ simulations. \textbf{a}, P/S framework mean-squared displacements averaged over all valid time origins after discarding the first $10$ ps. Solid and dashed curves identify P and S. \textbf{b}, Li mean-squared displacements from one production-time origin. Blue and coral identify HPX and cuEq, and circles and squares identify MH-1 and OMat-0. Both backends share weights and initial states within each model, with $672$ atoms, $800$ K and $1$ fs steps. All curves subtract mass-weighted P/S framework drift.}
\label{SI-fig:lips-500ps-controls}
\end{figure}

The unwrapped-coordinate analysis follows \suppmethodsref{SI-sec:lips-md-transport}: subtract mass-weighted P/S framework drift, discard the first $10$ ps, and average over every valid time origin. The primary diffusion fit covers lag times $10$--$50$ ps, with alternative windows of $20$--$60$ and $40$--$100$ ps (\supptabref{SI-tab:omat-md-diffusion}). The primary cuEq diffusion coefficient is $2.960391\%$ lower than HPX. Across lag times $10$--$100$ ps, the Li MSD root-mean-square difference is $5.494050$\,\AA$^2$, or $4.583196\%$ of the mean HPX MSD over the same interval. The OMat-0 curves in main-text Figure~\ref{fig:lips-foundation-md}a,b show the Li MSDs and diffusion estimates. \suppfigref{SI-fig:lips-500ps-controls} shows the framework and single-time-origin Li MSDs.

\begin{table}[H]
\centering\small
\setlength{\tabcolsep}{4pt}\renewcommand{\arraystretch}{1.12}
\caption{OMat-0 Li tracer diffusion coefficients and fit-window sensitivity. Values are in $10^{-5}$ cm$^2$\,s$^{-1}$. Block SD is the sample standard deviation of four $100$ ps blocks fitted over lag times $10$--$40$ ps.}
\label{SI-tab:omat-md-diffusion}
\begin{tabular*}{\textwidth}{@{\extracolsep{\fill}}lrrrr@{}}
\toprule
Backend & $10$--$50$ ps & $20$--$60$ ps & $40$--$100$ ps & Block SD \\
\midrule
HPX & 3.527668 & 3.556710 & 3.655285 & 0.148015 \\
cuEq & 3.423235 & 3.392378 & 3.408576 & 0.087779 \\
\bottomrule
\end{tabular*}
\end{table}
\begin{table}[H]
\centering\small
\setlength{\tabcolsep}{4pt}\renewcommand{\arraystretch}{1.12}
\caption{Individual $100$ ps OMat-0 block diffusion coefficients in $10^{-5}$ cm$^2$\,s$^{-1}$. Upper endpoints are excluded. Each fit uses lag times $10$--$40$ ps.}
\label{SI-tab:omat-md-blocks}
\begin{tabular*}{\textwidth}{@{\extracolsep{\fill}}lrr@{}}
\toprule
Production-time block (ps) & HPX & cuEq \\
\midrule
$10$--$110$ & 3.600027 & 3.564202 \\
$110$--$210$ & 3.717990 & 3.537504 \\
$210$--$310$ & 3.530579 & 3.544698 \\
$310$--$410$ & 3.363818 & 3.374700 \\
\bottomrule
\end{tabular*}
\end{table}

Four $100$ ps blocks begin at production times $10$, $110$, $210$, and $310$ ps, with upper endpoints excluded. Fits include every valid origin within each block and lag times $10$--$40$ ps. The sample standard deviations are $1.480155\times10^{-6}$ cm$^2$\,s$^{-1}$ for HPX and $8.777855\times10^{-7}$ cm$^2$\,s$^{-1}$ for cuEq.

\paragraph{Same-configuration energy and force checks.}
Native FP64 evaluation is computed from the stored FP32 checkpoint tensors cast to FP64 and each saved trajectory's exact coordinates and periodic cell. The eleven frames per backend are checked against the force and energy tolerances defined in \suppmethodsref{SI-sec:lips-md-precision}. All eleven HPX frames pass both checks. Its largest force error is $6.369935\times10^{-6}$ eV\,\AA$^{-1}$ at $150$ ps on $F_x$, against a tolerance of $1.307877\times10^{-5}$ eV\,\AA$^{-1}$. Both backends pass the energy check on all eleven frames. For cuEq, every saved frame has at least one force-axis maximum above its recorded tolerance. Its largest absolute force error is $2.167436\times10^{-5}$ eV\,\AA$^{-1}$ at $300$ ps on $F_x$, against $1.419167\times10^{-5}$ eV\,\AA$^{-1}$ (\supptabref{SI-tab:omat-md-precision}). \supptabref{SI-tab:omat-md-precision-flags} lists all $32$ flagged frame/axis entries with their errors and tolerances.

\begin{table}[H]
\centering\small
\setlength{\tabcolsep}{4pt}\renewcommand{\arraystretch}{1.12}
\caption{Native FP64 checks of eleven OMat-0 production frames per backend. Force errors and tolerances are in eV\,\AA$^{-1}$. Each tolerance corresponds to the frame and axis of that backend\textquotesingle s largest absolute force error.}
\label{SI-tab:omat-md-precision}
\begin{tabular*}{\textwidth}{@{\extracolsep{\fill}}lrrrrl@{}}
\toprule
Backend & Energy passes & Force passes & Max. force error & Tolerance & Time/axis \\
\midrule
HPX & $11/11$ & $11/11$ & $6.369935\times10^{-6}$ & $1.307877\times10^{-5}$ & $150$ ps, $F_x$ \\
cuEq & $11/11$ & $0/11$ & $2.167436\times10^{-5}$ & $1.419167\times10^{-5}$ & $300$ ps, $F_x$ \\
\bottomrule
\end{tabular*}
\end{table}
\begin{table}[H]
\centering\small
\setlength{\tabcolsep}{4pt}\renewcommand{\arraystretch}{1.12}
\caption{OMat-0 cuEq frame/axis checks above their recorded force tolerances. Errors and tolerances are in eV\,\AA$^{-1}$. All eleven energy checks pass.}
\label{SI-tab:omat-md-precision-flags}
\begin{tabular*}{\textwidth}{@{\extracolsep{\fill}}rlrr@{}}
\toprule
Time (ps) & Axis & Maximum absolute error & Original tolerance \\
\midrule
0 & $F_x$ & $1.623277\times10^{-5}$ & $1.345429\times10^{-5}$ \\
0 & $F_z$ & $1.647547\times10^{-5}$ & $1.339328\times10^{-5}$ \\
50 & $F_x$ & $1.801359\times10^{-5}$ & $1.093248\times10^{-5}$ \\
50 & $F_y$ & $2.021188\times10^{-5}$ & $1.800601\times10^{-5}$ \\
50 & $F_z$ & $1.977881\times10^{-5}$ & $1.405274\times10^{-5}$ \\
100 & $F_x$ & $1.694218\times10^{-5}$ & $1.514783\times10^{-5}$ \\
100 & $F_y$ & $1.472729\times10^{-5}$ & $1.316340\times10^{-5}$ \\
100 & $F_z$ & $1.872111\times10^{-5}$ & $1.251698\times10^{-5}$ \\
150 & $F_x$ & $1.489100\times10^{-5}$ & $1.358162\times10^{-5}$ \\
150 & $F_y$ & $1.528656\times10^{-5}$ & $1.465781\times10^{-5}$ \\
150 & $F_z$ & $1.771078\times10^{-5}$ & $1.238700\times10^{-5}$ \\
200 & $F_x$ & $2.090404\times10^{-5}$ & $1.237156\times10^{-5}$ \\
200 & $F_y$ & $1.561059\times10^{-5}$ & $1.236168\times10^{-5}$ \\
200 & $F_z$ & $1.942664\times10^{-5}$ & $1.251628\times10^{-5}$ \\
250 & $F_x$ & $1.643379\times10^{-5}$ & $1.242417\times10^{-5}$ \\
250 & $F_y$ & $1.899370\times10^{-5}$ & $1.262712\times10^{-5}$ \\
250 & $F_z$ & $1.422208\times10^{-5}$ & $1.384014\times10^{-5}$ \\
300 & $F_x$ & $2.167436\times10^{-5}$ & $1.419167\times10^{-5}$ \\
300 & $F_y$ & $1.915191\times10^{-5}$ & $1.702884\times10^{-5}$ \\
300 & $F_z$ & $2.163680\times10^{-5}$ & $1.708694\times10^{-5}$ \\
350 & $F_x$ & $1.715012\times10^{-5}$ & $1.617214\times10^{-5}$ \\
350 & $F_y$ & $1.843823\times10^{-5}$ & $1.100438\times10^{-5}$ \\
350 & $F_z$ & $1.750034\times10^{-5}$ & $1.067539\times10^{-5}$ \\
400 & $F_x$ & $1.329721\times10^{-5}$ & $1.020327\times10^{-5}$ \\
400 & $F_y$ & $1.454339\times10^{-5}$ & $1.193728\times10^{-5}$ \\
400 & $F_z$ & $2.021815\times10^{-5}$ & $1.051475\times10^{-5}$ \\
450 & $F_x$ & $1.883759\times10^{-5}$ & $1.193357\times10^{-5}$ \\
450 & $F_y$ & $1.798964\times10^{-5}$ & $1.628442\times10^{-5}$ \\
450 & $F_z$ & $1.640460\times10^{-5}$ & $1.296731\times10^{-5}$ \\
500 & $F_x$ & $2.010950\times10^{-5}$ & $1.110482\times10^{-5}$ \\
500 & $F_y$ & $1.897067\times10^{-5}$ & $1.332079\times10^{-5}$ \\
500 & $F_z$ & $1.955159\times10^{-5}$ & $1.155672\times10^{-5}$ \\
\bottomrule
\end{tabular*}
\end{table}

The R-H source records include the LAMMPS logs, NVML samples, native checkpoint, shared initial state and framewise FP64 comparisons. Recomputing the Li, P and S MSD curves from the two archived trajectories reproduced the OMat-0 all-origin MSD data for main-text Figure~\ref{fig:lips-foundation-md} and \suppfigref{SI-fig:lips-500ps-controls}.

\subsection{Microcanonical Energy Conservation}\label{SI-sec:lips-mh1-nve}
The LiPS-25 fine-tuned MH-1 checkpoint is propagated for $5$ ps in NVE with time steps of $1$ and $0.5$ fs. HPX on one and four GPUs and cuEq through ML-IAP on one GPU start from the identical $672$-atom state recorded at the beginning of the $500$ ps production runs, after its $10$ ps equilibration at $800$ K. The cell, positions, velocities, atom identities and periodic images are restored, and velocity Verlet integration proceeds without a thermostat or momentum correction. Each backend retains its MH-1 deployment path, with FP32 learned features and FP64 energy accumulation including ZBL. CUDA Graph, TF32, AMP and BF16 compensation remain disabled.

We sample total energy every $10$ fs and plot
\[
\Delta e(t)=[E_{\mathrm{total}}(t)-E_{\mathrm{total}}(0)]/N .
\]

At $1$ fs, the energy span is $0.01831$ meV\,atom$^{-1}$ for single-GPU HPX, $0.02113$ meV\,atom$^{-1}$ for single-GPU cuEq and $0.01677$ meV\,atom$^{-1}$ for four-GPU HPX. At $0.5$ fs, they decrease to $0.004680$, $0.004076$ and $0.004487$ meV\,atom$^{-1}$. Signed least-squares slopes over the full $5$ ps range from $3.04\times10^{-5}$ to $3.07\times10^{-4}$ meV\,atom$^{-1}$\,ps$^{-1}$. Neighbor lists are rebuilt dynamically, with no dangerous builds. The smallest separation observed at the $10$ fs samples is $1.7629$\,\AA.

The retained native-FP64 initial-state controls give a largest HPX force-component residual of $2.734\times10^{-6}$ eV\,\AA$^{-1}$, compared with $1.01\times10^{-5}$ eV\,\AA$^{-1}${} for cuEq. The corresponding four-GPU HPX forces differ from single-GPU HPX by at most $1.53\times10^{-6}$ eV\,\AA$^{-1}$. These initial controls meet the comparison criterion in \suppmethodsref{SI-sec:lips-md-precision}. The HPX replay restores the same positions, velocities, images and cell. The companion Zenodo deposit includes the replay code and the six thermodynamic series.

Additional $5$ ps replays evaluate the fine-tuned OMat-0 checkpoint with the same initialization procedure, time steps and rank counts. Across single-GPU cuEq and single-/four-GPU HPX, energy spans are $0.01847$--$0.02448$ meV\,atom$^{-1}$ at $1$ fs and $0.004619$--$0.005499$ meV\,atom$^{-1}$ at $0.5$ fs. The completed records retain the full thermodynamic series and deployment versions for each run.

\begin{figure}[!htbp]
\centering
\includegraphics{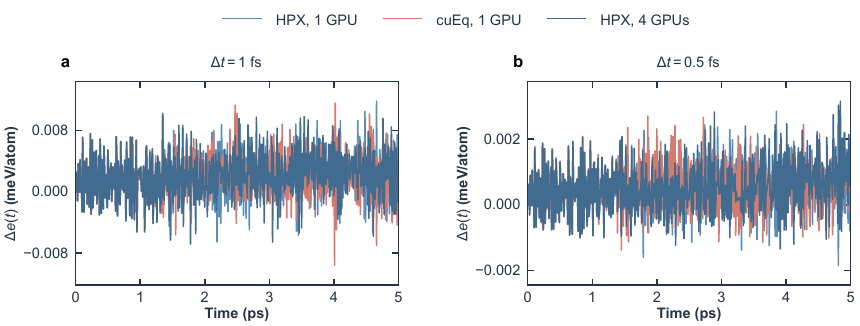}
\caption{Energy conservation in matched $5$ ps NVE simulations with the LiPS-25 fine-tuned MH-1 checkpoint. Both panels compare HPX on one and four GPUs with the cuEq controls through ML-IAP on one GPU at the same $672$ atoms and initial state. The time step is $1$ fs in \textbf{a} and $0.5$ fs in \textbf{b}. Curves show $\Delta e(t)=[E_{\mathrm{total}}(t)-E_{\mathrm{total}}(0)]/N$, sampled every $10$ fs. The initial state follows $10$ ps of equilibration at $800$ K. All implementations execute dynamically with FP32 learned features and FP64 energy accumulation including ZBL.}
\label{SI-fig:lips-mh1-nve}
\end{figure}

\subsection{Million-Atom \texorpdfstring{Li$_7$P$_3$S$_{11}$}{Li7P3S11} Dynamics}\label{SI-sec:lips-million-md}

\paragraph{System and continuous production.}
The LiPS-25 fine-tuned MH-1 checkpoint is the validation-selected epoch-$116$ model described in \suppdiscussionref{SI-sec:lips-finetuning}, with all $89$ species and all six original heads retained. The active head is \texttt{omat\_pbe}. A $6\times6\times6$ replication of the equilibrated $5376$-atom cell gives $1{,}161{,}216$ atoms, including $387{,}072$ Li ions. Independent initial velocities are drawn with seed $51122$. The saved preparation record supplies the full triclinic cell, coordinates and model metadata.

Four $40$\,GB A100 GPUs evaluate a single spatially decomposed periodic system with a $2\times2\times1$ MPI grid. The dedicated LAMMPS interface couples layer-wise feature exchanges with the half-bond force engine, at a $6$\,\AA{} cutoff, a $0.5$\,\AA{} neighbor skin and $r_{\min}=0.5$\,\AA{}. The NVT thermostat targets $800$ K with damping time $0.1$ ps, and the integration step is $1$ fs. Parameters and learned features are FP32. Energy accumulation, including ZBL, is performed in FP64. Execution is dynamic with CUDA Graph, TF32, AMP and BF16 compensation disabled.

Formal production starts after the $10$ ps pre-run and spans absolute steps $10{,}000$--$110{,}000$. Two consecutive $50$ ps segments give $100$ ps of formal sampling. Binary restarts preserve coordinates, velocities, thermostat state, compute identifiers and step numbering. Each continuation verifies the restored state before production. The production loops and subsequent endpoint checks complete successfully.

\begin{figure}[!htbp]
\centering
\includegraphics{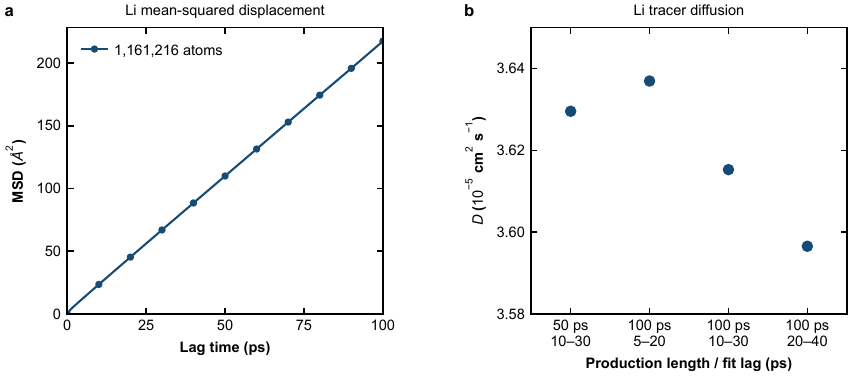}
\caption{Million-atom dynamics with the LiPS-25 fine-tuned MH-1 potential. \textbf{a}, All-time-origin Li MSD for $1{,}161{,}216$ atoms over $100$ ps of formal production. All $387{,}072$ Li ions enter the average after P/S framework-drift subtraction. \textbf{b}, Li tracer-diffusion estimates from the first $50$ ps and the full $100$ ps, with the production length and fitted lag window identified under each point. The primary lag window is $10$--$30$ ps, and the two alternative windows cover the full $100$ ps trajectory. The periodic system runs at $800$ K with $1$ fs steps on four A100 GPUs. The initial $10$ ps pre-run precedes the plotted production interval.}
\label{SI-fig:lips-million-md}
\end{figure}

\paragraph{Transport sampling and fit sensitivity.}
All $387{,}072$ Li ions have unwrapped coordinates saved every $1$ ps. The mass-weighted P/S framework center is recorded every $0.1$ ps and subtracted at each Li sampling time. Merging the two streams removes the repeated $50$ ps boundary frame, giving $101$ snapshots from formal times $0$ to $100$ ps. The tensor MSD averages over every Li ion and every valid time origin. Its trace gives the scalar Li MSD in \suppfigref{SI-fig:lips-million-md}. A free-intercept linear fit over lag times $10$--$30$ ps gives
\begin{equation*}
D_{\rm Li}=3.6152744\times10^{-5}\ \mathrm{cm^2\,s^{-1}}.
\end{equation*}

The first $50$ ps gives $3.6295310\times10^{-5}$ cm$^2$\,s$^{-1}$ under the same fit, a $0.3943\%$ change relative to the $100$ ps estimate. Fits of the full trajectory give $3.6369239\times10^{-5}$ cm$^2$\,s$^{-1}$ over $5$--$20$ ps and $3.5965525\times10^{-5}$ cm$^2$\,s$^{-1}$ over $20$--$40$ ps. Their largest relative change from the primary estimate is $0.5988\%$. The two successive $50$ ps blocks give $3.6295310\times10^{-5}$ and $3.6021800\times10^{-5}$ cm$^2$\,s$^{-1}$. The analysis retains the diffusion tensor and spatial-block resampling records alongside these time and fit-window checks.

\paragraph{Experimental Li self-diffusion.}
Mori et al. fitted a jump diffusion model to quasielastic neutron scattering (QENS) spectra of metastable crystalline Li$_7$P$_3$S$_{11}$ at $473$\,K. They obtained a Li self-diffusion coefficient of $(5.7\pm0.6)\times10^{-6}$\,cm$^2$\,s$^{-1}$ and a mean jump length of $4.3$\,\AA~\cite{supp-refMoriLi,supp-refQENSReview}. At $800$\,K, the simulated Li tracer diffusivity averaged over all $387{,}072$ Li ions was $3.62\times10^{-5}$\,cm$^2$\,s$^{-1}$.

\paragraph{Directional diffusion and displacement distributions.}
The analyses in main-text Figure~\ref{fig:lips-million-transport}c--f are computed from the same $101$ snapshots with P/S framework correction. For the unwrapped Li coordinates, define
\begin{align*}
\mathbf u_i(t,\tau)&=\mathbf r_i(t+\tau)-\mathbf r_i(t)
-\big[\mathbf R_{\mathrm{PS}}(t+\tau)-\mathbf R_{\mathrm{PS}}(t)\big],\\
\mathbf M(\tau)&=\langle\mathbf u_i\mathbf u_i^{\mathsf T}\rangle_{i,t},
\end{align*}
where $\mathbf R_{\mathrm{PS}}$ is the P/S mass-weighted center. The diffusion tensor is one half of the free-intercept slope of $\mathbf M$ over $10$--$30$ ps. Its full-$100$ ps eigenvectors define one fixed orthonormal basis for the full trajectory and both $50$ ps intervals. The principal diffusivities are $(3.0483,3.2985,4.4990)\times10^{-5}$ cm$^2$\,s$^{-1}$, with a fastest-to-slowest ratio of $1.476$. Interval-wise projections onto these same axes differ from the full-trajectory values by at most $0.71\%$.

For each lag $\tau=1,5,10,20$ ps, all Li ions and all valid time origins supply the displacement mean $\boldsymbol\mu_\tau$ and complete covariance $\boldsymbol\Sigma_\tau$. The Gaussian reference is $\mathcal N(\boldsymbol\mu_\tau,\boldsymbol\Sigma_\tau)$. Its displacement-length density integrates to unity in $dr$. Angular quadrature comprises $48$ Gauss--Legendre points in the polar cosine and $96$ uniform azimuthal points. We compare the fourth displacement moment with its Gaussian value~\cite{supp-refRahman}. The standardized displacement norm and its fourth-moment excess are
\begin{equation*}
w_i=\sqrt{(\mathbf u_i-\boldsymbol\mu_\tau)^{\mathsf T}
\boldsymbol\Sigma_\tau^{-1}(\mathbf u_i-\boldsymbol\mu_\tau)},
\qquad
A_4(\tau)=\frac{\langle w_i^4\rangle_{i,t}}{15}-1.
\end{equation*}

\begin{figure}[!htbp]
\centering
\includegraphics{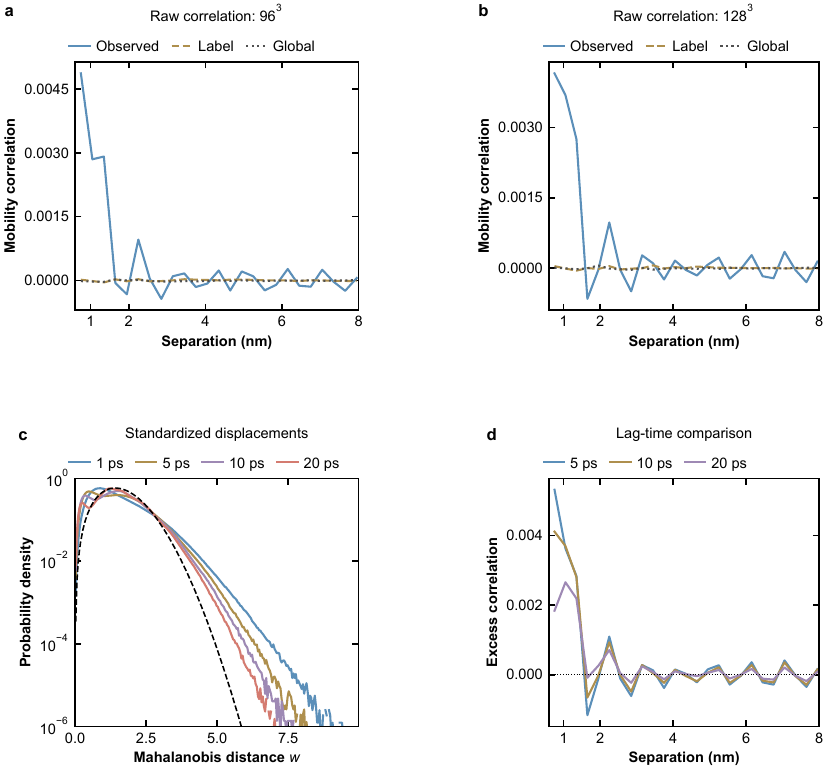}
\caption{Spatial and displacement-distribution checks for the million-atom Li$_7$P$_3$S$_{11}$ trajectory. \textbf{a},\textbf{b}, Raw normalized migration-activity covariances at a $10$ ps lag, with global and initial-label-conditioned permutation references for the $96^3$ and $128^3$ grids. The $0.6$--$8$ nm range is displayed. \textbf{c}, Densities of the covariance-standardized displacement norm $w$ at $1$, $5$, $10$ and $20$ ps. The black dashed curve is the $\chi_3$ Gaussian reference. \textbf{d}, Excess migration-activity covariances for $5$, $10$ and $20$ ps lags on the $128^3$ grid. The Source Data for Fig.~7 (\nolinkurl{main/Figure_7/data/million/}) include both grid resolutions, the fixed diffusion axes, all selected origin curves and the separate $50$ ps interval checks.}
\label{SI-fig:lips-million-transport-controls}
\end{figure}

The Gaussian reference for $w$ is the $\chi_3$ distribution, shown in \suppfigref{SI-fig:lips-million-transport-controls}c. The observed $A_4$ values are $0.5098$, $0.3576$, $0.2478$ and $0.1599$ at the four lags. Means and covariances estimated separately in each $50$ ps interval reproduce the positive excess and its decrease with lag.

\paragraph{Spatial covariance of Li migration activity.}
To quantify spatial fluctuations in mobility~\cite{supp-refDonati}, at each origin $t$ and lag $\tau$ define $q_i=|\mathbf u_i|^2$ and $m_i=q_i-N_{\mathrm{Li}}^{-1}\sum_jq_j$. Framework-drift-corrected origin positions are wrapped into the full triclinic cell and binned on uniform fractional-coordinate voxel grids. With voxel activity $A_v=\sum_{i\in v}m_i$ and occupancy $n_v$, the ordered distinct-particle pair sums at grid offset $h$ are
\begin{align*}
\mathcal N_h&=\operatorname{IFFT}\!\left(|\operatorname{FFT}(A)|^2\right)_h
-\mathbf1_{h=0}\sum_i m_i^2,\\
\mathcal P_h&=\operatorname{IFFT}\!\left(|\operatorname{FFT}(n)|^2\right)_h
-\mathbf1_{h=0}N_{\mathrm{Li}}.
\end{align*}

The subtraction removes each particle's self contribution and retains different particles in the same voxel. Cartesian minimum-image distances in the triclinic cell define $3$\,\AA{} radial bins $B$. Writing $\sigma_q^2(t,\tau)=N_{\mathrm{Li}}^{-1}\sum_i m_i^2$, the normalized activity covariance is
\begin{equation*}
C_B(\tau)=
\frac{\displaystyle\sum_t\sum_{h\in B}\mathcal N_h(t,\tau)}
{\displaystyle\sum_t\left[\sigma_q^2(t,\tau)\sum_{h\in B}\mathcal P_h(t)\right]}.
\end{equation*}

Thus pair sums and their variance-weighted counts are accumulated over each bin and all selected origins before division. Empty bins are masked. Analysis is performed on $96^3$ and $128^3$ grids at lags $5$, $10$ and $20$ ps, with origins spaced by $10$ ps. The voxel edges are approximately $3.1$ and $2.3$\,\AA{} for the two grids, and the displayed range starts at $6$\,\AA{}.

The initial label $b_i=(\mathrm{id}_i-1)\bmod5376$ identifies each atom in the original structure replicated to form the $216$ replicas. These labels remain fixed as ions diffuse and refer to original atom identity. At every origin, three permutations exchange activities among replicas with the same label. The random seed is $5112726$, and the same particle permutations are shared by both grids. Applying the identical spatial calculation to each permutation gives $C_B^\pi$. Main-text Figure~\ref{fig:lips-million-transport}f shows
\begin{equation*}
\Delta C_B=C_B-\langle C_B^\pi\rangle_\pi.
\end{equation*}

Global permutations over all Li ions provide an additional reference. The error bars represent one standard deviation across the three complete conditional permutation curves. Each $50$ ps interval also retains its own pair sums and matched reference.

At a $10$ ps lag, the pair-weighted excess averaged over $6$--$15$\,\AA{} is $0.00324$ and $0.00330$ for the $96^3$ and $128^3$ grids. Both trajectory intervals reproduce positive short-range averages, as do the $5$ and $20$ ps lag analyses. The $30$--$81$\,\AA{} interval has an average close to zero. The raw and permuted curves, standardized displacement distributions and lag dependence are shown in \suppfigref{SI-fig:lips-million-transport-controls}. All postprocessing runs in FP64.

\paragraph{Runtime, memory and endpoint checks.}
The two complete LAMMPS production loops total $368{,}950$ s for $100{,}000$ steps, giving $3.68950$ s/step and $314{,}735.33$ atom-steps/s. These loops include neighbor handling, communication, time integration, coordinate output and rolling restarts. Across the two segments, the largest deployment-process NVML peaks are $36.64648$ GiB on physical GPU $0$, $36.68555$ GiB on GPU $1$, $36.68359$ GiB on GPU $2$ and $36.63086$ GiB on GPU $3$.

Each segment endpoint checks $32$ selected atoms against native FP64 evaluations of the stored FP32 checkpoint. The selection includes atoms near internal MPI interfaces and atoms away from those interfaces. Reference crops retain the complete local energy dependencies. All component checks meet their recorded tolerances, with a maximum force difference of $1.41823\times10^{-6}$ eV\,\AA$^{-1}$ across the two endpoints.

\paragraph{Source records.}
Production runs use the HPX LAMMPS application. The companion Zenodo deposit contains the original Li-coordinate streams, P/S center records, LAMMPS inputs and logs, model and restart records, frozen production and analysis protocols, complete diffusion results, the directional, displacement-distribution and spatial transport analyses, independent definition checks, selected-origin statistics, permutation curves and figure inputs.

\clearpage
\subsection{Virial Stress and Constant-Pressure Molecular Dynamics}\label{SI-sec:lips-stress-npt}

We tested MACE-ICTC-HPX v0.1.0 with the same LiPS-25 checkpoints used for the $500$\,ps trajectories. We used the epoch-$200$ checkpoint for OMat-0 medium and the epoch-$116$ checkpoint for MH-1. Both models were fine-tuned on energies and forces. We evaluated stress predictions and parameter gradients at fixed weights.

\paragraph{Stress predictions.}
We obtained the reference stress from the virial tensor $\mathbf W$ and cell volume $V$ in LiPS-25~\cite{supp-refLiPS25} as $\boldsymbol{\sigma}=-\mathbf W/V$. We pooled the six independent components with equal weight across all $1{,}256$ test configurations, giving $7{,}536$ values per model. HPX and native MACE used the same neighbor graph and FP32 geometry, with the inputs promoted to FP64 for native MACE. The mean absolute difference between implementations was $1.60\times10^{-8}$\,eV\,\AA$^{-3}$ for OMat-0 and $5.16\times10^{-8}$\,eV\,\AA$^{-3}$ for MH-1 (\supptabref{SI-tab:lips-stress-test}).

\begin{table}[H]
\centering
\caption{Stress errors on the LiPS-25 test set. The first four columns of errors compare each implementation with the dataset labels. The last two compare HPX with native FP64 MACE at the same weights. All values are in meV\,\AA$^{-3}$.}
\label{SI-tab:lips-stress-test}
\begin{tabular*}{\textwidth}{@{\extracolsep{\fill}}lrrrrrr@{}}
\toprule
& \multicolumn{2}{c}{HPX vs labels} & \multicolumn{2}{c}{MACE vs labels} & \multicolumn{2}{c}{HPX vs MACE} \\
\cmidrule(lr){2-3}\cmidrule(lr){4-5}\cmidrule(l){6-7}
Model & MAE & RMSE & MAE & RMSE & MAE & Max. abs. diff. \\
\midrule
OMat-0 & 2.510 & 5.540 & 2.510 & 5.540 & $1.60\times10^{-5}$ & $1.07\times10^{-3}$ \\
MH-1 & 1.783 & 3.938 & 1.783 & 3.938 & $5.16\times10^{-5}$ & $5.60\times10^{-4}$ \\
\bottomrule
\end{tabular*}
\end{table}

\paragraph{Parameter gradients.}
We divided the first $32$ LiPS-25 training configurations into eight consecutive batches of four. The stress loss was $10\times$ the mean squared error over all nine tensor entries. The joint loss added the mean squared errors in energy per atom and Cartesian force components, using eV and \AA{} as the energy and length units. For each loss, we concatenated the gradients with respect to the original MACE parameters across batches. We report the $\ell_2$ norm of the difference from the native FP64 gradient divided by the norm of the FP64 gradient (\supptabref{SI-tab:lips-stress-gradient}).

To isolate the derivative of stress with respect to model parameters, we also supplied each implementation with the same loss derivative $\partial\mathcal L/\partial\boldsymbol{\sigma}$, evaluated at the native FP64 stress. For MH-1, the largest relative error in the HPX stress-loss gradient was $3.99\times10^{-3}$ on a single batch. On that batch the reference gradient norm was $7.75\times10^{-5}$. Fixing the loss derivative reduced the relative error to $3.62\times10^{-6}$, indicating that differences in predicted stress accounted for most of the discrepancy.

\begin{table}[H]
\centering
\caption{Relative parameter-gradient errors against native FP64 MACE. The last column uses the same derivative of the stress loss with respect to predicted stress in all implementations.}
\label{SI-tab:lips-stress-gradient}
\begin{tabular*}{\textwidth}{@{\extracolsep{\fill}}llrrr@{}}
\toprule
Model & Backend & Stress loss & Joint loss & Fixed $\partial\mathcal L/\partial\boldsymbol{\sigma}$ \\
\midrule
OMat-0 & HPX & $1.20\times10^{-5}$ & $1.98\times10^{-5}$ & $3.03\times10^{-7}$ \\
& Native MACE FP32 & $1.04\times10^{-5}$ & $2.35\times10^{-5}$ & $2.65\times10^{-6}$ \\
MH-1 & HPX & $1.47\times10^{-4}$ & $8.04\times10^{-5}$ & $5.10\times10^{-7}$ \\
& Native MACE FP32 & $1.73\times10^{-5}$ & $2.93\times10^{-5}$ & $1.65\times10^{-6}$ \\
\bottomrule
\end{tabular*}
\end{table}

\begin{figure}[H]
\centering
\includegraphics[width=0.94\linewidth]{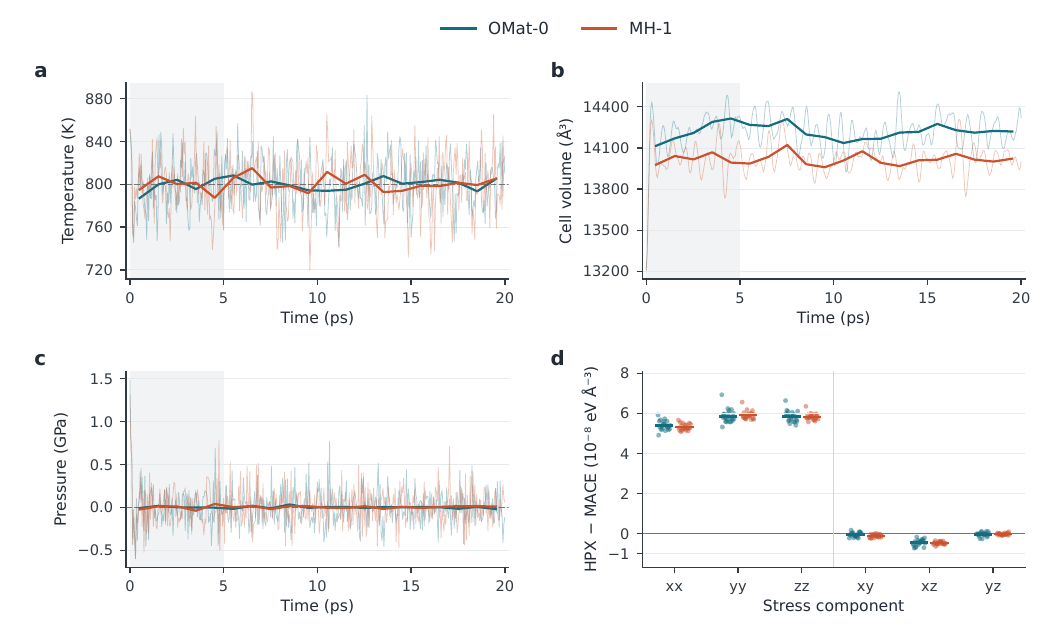}
\caption{Constant-pressure dynamics and stress in Li$_7$P$_3$S$_{11}$. \textbf{a--c}, Temperature, cell volume and total pressure. Thin lines show samples at $50$\,fs intervals and thick lines show successive $1$\,ps means. Shading marks the first $5$\,ps. Dashed lines indicate the temperature and pressure targets. \textbf{d}, Signed differences in configurational stress between HPX and native FP64 MACE. Each group contains $21$ frames sampled at $1$\,ps intervals. Horizontal bars indicate means.}
\label{SI-fig:lips-stress-npt}
\end{figure}

\clearpage
\paragraph{Constant-pressure trajectories.}
Starting from the same thermalized $672$-atom Li$_7$P$_3$S$_{11}$ cell and velocities, we ran one $20$\,ps isothermal--isobaric (NPT) trajectory per model on a single A100 GPU in LAMMPS. We used a $1$\,fs timestep, a target temperature of $800$\,K and an isotropic target pressure of $1$\,bar. We set the damping time to $0.1$\,ps for the thermostat and $1$\,ps for the barostat. We sampled every $50$\,fs and excluded the first $5$\,ps from the averages (\suppfigref{SI-fig:lips-stress-npt}a--c).

Over the final $15$\,ps, OMat-0 gave a mean temperature of $800.6$\,K, a mean volume of $14{,}218$\,\AA$^3$ and a mean density of $1.847$\,g\,cm$^{-3}$. For MH-1, the mean temperature was $801.3$\,K, the mean volume was $14{,}016$\,\AA$^3$ and the mean density was $1.874$\,g\,cm$^{-3}$. Mean pressure was approximately $0$\,bar for OMat-0 and $34$\,bar for MH-1. Across three consecutive $5$\,ps blocks, mean pressures ranged from $-53$ to $37$\,bar for OMat-0 and from $-21$ to $72$\,bar for MH-1. These fluctuations limit the precision of the $15$\,ps averages.

\paragraph{Cell-strain derivatives.}
Every $1$\,ps from $0$ to $20$\,ps, we evaluated native FP64 MACE at the same positions and cell as HPX. We compared native stresses with the negative of the LAMMPS virial pressure tensor, excluding the kinetic contribution. The root-mean-square difference was $4.05\times10^{-8}$\,eV\,\AA$^{-3}$ for OMat-0 and $4.03\times10^{-8}$\,eV\,\AA$^{-3}$ for MH-1. Across $252$ stress components the largest absolute difference was $6.93\times10^{-8}$\,eV\,\AA$^{-3}$. The mean signed differences for the normal components ranged from $5.32\times10^{-8}$ to $5.92\times10^{-8}$\,eV\,\AA$^{-3}$ (\suppfigref{SI-fig:lips-stress-npt}d).

At $0$, $10$ and $20$\,ps we also computed central differences of the native FP64 energy. For each component $\alpha\beta$, we applied $\mathbf I\pm h(\mathbf e_\alpha\otimes\mathbf e_\beta+\mathbf e_\beta\otimes\mathbf e_\alpha)/2$ to the cell at fixed fractional coordinates and rebuilt the neighbor graph. We divided the energy difference by $2hV$ using the undeformed volume. The maximum absolute difference from HPX stress was $7.96\times10^{-8}$\,eV\,\AA$^{-3}$ at $h=10^{-4}$ and $7.19\times10^{-8}$\,eV\,\AA$^{-3}$ at $h=5\times10^{-5}$.

\clearpage
\phantomsection

\end{document}